\documentclass[12pt,american]{article}
\usepackage[margin=1.25in]{geometry}
\usepackage[utf8]{inputenc}
\usepackage{xcolor}
\usepackage{colortbl}
\usepackage{array}
\usepackage{units}
\usepackage{mathtools}
\usepackage{multirow}
\usepackage{varwidth}
\usepackage{amsmath}
\usepackage{booktabs}
\usepackage{amsthm}
\usepackage{amssymb}
\usepackage{mathdots}
\usepackage{stmaryrd}
\usepackage{stackrel}
\usepackage{geometry}
\usepackage{setspace}
\PassOptionsToPackage{version=3}{mhchem}
\usepackage{mhchem}
\usepackage{esint}
\usepackage[authoryear,round]{natbib}
\usepackage[bookmarks=false,
 breaklinks=false,pdfborder={0 0 1},backref=false,colorlinks=false]
 {hyperref}
\hypersetup{
 citecolor=blue,linkcolor=blue}

\makeatletter

\providecommand{\tabularnewline}{\\}
\newenvironment{cellvarwidth}[1][t]
    {\begin{varwidth}[#1]{\linewidth}}
    {\@finalstrut\@arstrutbox\end{varwidth}}

\@ifundefined{date}{}{\date{}}

\usepackage{floatrow}
\usepackage{etoolbox}

\patchcmd{\NAT@citex}
{\@citea\NAT@hyper@{%
\NAT@nmfmt{\NAT@nm}%
\hyper@natlinkbreak{\NAT@aysep\NAT@spacechar}{\@citeb\@extra@b@citeb}%
\NAT@date}}
{\@citea\NAT@nmfmt{\NAT@nm}%
\NAT@aysep\NAT@spacechar\NAT@hyper@{\NAT@date}}{}{}

\patchcmd{\NAT@citex}
{\@citea\NAT@hyper@{%
\NAT@nmfmt{\NAT@nm}%
\hyper@natlinkbreak{\NAT@spacechar\NAT@@open\if*#1*\else#1\NAT@spacechar\fi}%
{\@citeb\@extra@b@citeb}%
\NAT@date}}
{\@citea\NAT@nmfmt{\NAT@nm}%
\NAT@spacechar\NAT@@open\if*#1*\else#1\NAT@spacechar\fi\NAT@hyper@{\NAT@date}}
{}{}

\usepackage{amsfonts}
\usepackage{soul}
\usepackage{amsthm}
\usepackage{bm}
\usepackage{times}
\usepackage{color}
\usepackage{rotating}
\usepackage{multirow}
\usepackage[font=small,labelfont=bf]{caption}
\usepackage{subcaption}
\usepackage{bigstrut}
\usepackage{array}
\usepackage{dcolumn}
\usepackage{lscape}
\usepackage{changepage}
\usepackage{adjustbox}
\usepackage{epstopdf}
\usepackage{listings}
\usepackage{nicefrac}\usepackage{tabularx}
\usepackage{ragged2e}\usepackage{array}
\usepackage{makecell}\usepackage{comment}
\usepackage{algorithm}
\usepackage{algpseudocode}
\usepackage{lscape}

\newcommand{\beq}{\begin{equation}}
\newcommand{\eeq}{\end{equation}}
\newcommand{\bea}{\begin{eqnarray}}
\newcommand{\eea}{\end{eqnarray}}
\newcommand{\ba}{\begin{array}}
\newcommand{\ea}{\end{array}}
\newcommand{\bi}{\begin{itemize}}
\newcommand{\ei}{\end{itemize}}
\newcommand{\ben}{\begin{enumerate}}
\newcommand{\een}{\end{enumerate}}

\long\def\symbolfootnote[#1]#2{\begingroup\def\thefootnote{\fnsymbol{footnote}}\footnote[#1]{#2}\endgroup}

\floatstyle{ruled} 
\newfloat{program}{thp}{lop}
\floatname{program}{Table}

\numberwithin{figure}{section}
\numberwithin{table}{section}
\theoremstyle{plain}
    \ifx\thechapter\undefined
      \newtheorem{assumption}{\protect\assumptionname}\else
      \newtheorem{assumption}{\protect\assumptionname}[chapter]
    \fi
\theoremstyle{definition}
    \ifx\thechapter\undefined
      \newtheorem{example}{\protect\examplename}\else
      \newtheorem{example}{\protect\examplename}[chapter]
    \fi
\theoremstyle{definition}
    \ifx\thechapter\undefined
      \newtheorem{defn}{\protect\definitionname}\else
      
    \fi
\theoremstyle{definition}
    \ifx\thechapter\undefined
      \newtheorem{remark}{\protect\remarkname}\else
      \newtheorem{remark}{\protect\remarkname}[chapter]
    \fi
\theoremstyle{plain}
\newtheorem*{criterion*}{\protect\criterionname}\allowdisplaybreaks

\PassOptionsToPackage{american}{babel}
\usepackage{babel}
\providecommand{\definitionname}{Definition}
\providecommand{\examplename}{Example}
\providecommand{\assumptionname}{Assumption}
\providecommand{\criterionname}{Criterion}
\providecommand{\remarkname}{Remark}
\newtheorem{theorem}{Theorem}\newtheorem{lemma}{Lemma}

\newcommand{\betav}{\boldsymbol{\beta}}

\DeclareUnicodeCharacter{2212}{-}

\AtBeginDocument{%

  }

\makeatother

\theoremstyle{plain}
\newtheorem{thm}{\protect\theoremname}
\theoremstyle{remark}
\newtheorem{rem}[thm]{\protect\remarkname}
\theoremstyle{plain}
\newtheorem{cor}[thm]{\protect\corollaryname}
\newtheorem{lem}[thm]{\protect\lemmaname}
\addto\captionsamerican{\renewcommand{\corollaryname}{Corollary}}
\addto\captionsamerican{\renewcommand{\examplename}{Example}}
\addto\captionsamerican{\renewcommand{\lemmaname}{Lemma}}
\addto\captionsamerican{\renewcommand{\remarkname}{Remark}}
\addto\captionsamerican{\renewcommand{\theoremname}{Theorem}}
\addto\captionsenglish{\renewcommand{\corollaryname}{Corollary}}
\addto\captionsenglish{\renewcommand{\examplename}{Example}}
\addto\captionsenglish{\renewcommand{\lemmaname}{Lemma}}
\addto\captionsenglish{\renewcommand{\remarkname}{Remark}}
\addto\captionsenglish{\renewcommand{\theoremname}{Theorem}}
\providecommand{\corollaryname}{Corollary}
\providecommand{\examplename}{Example}
\providecommand{\lemmaname}{Lemma}
\providecommand{\remarkname}{Remark}
\providecommand{\theoremname}{Theorem}

\begin{document}
\onehalfspacing
\title{{\Large{Distance Covariance for ICA-based Identification: Asymptotic Theory and Estimation}}}
\author{{\normalsize Mario Martinoli\footnotemark[1]\, \footnotemark[2]\,
\footnotemark[4] \hskip 0.5cm Damiano Di Francesco\footnotemark[1]
\hskip 0.5cm Alessio Moneta\footnotemark[1] \hskip 0.5cm Raffaello
Seri\footnotemark[2]} \\
{\footnotesize\textit{\footnotemark[1] Institute of Economics \&
L'EMbeDS, Sant'Anna School of Advanced Studies, Pisa}}{\footnotesize}\\
{\footnotesize{} }{\footnotesize\textit{\footnotemark[2] InsIDE Lab,
DiEco, University of Insubria}}}

\maketitle

\begin{abstract}
We establish the asymptotic properties of the distance covariance estimator for independent component analysis (ICA). We first derive its limiting distribution in a general setting and then extend the analysis to the case in which the independent components are estimated from the vector autoregressive (VAR) reduced-form innovations. Our results account for the estimation uncertainty of the reduced-form parameters and provide the basis for statistical inference on the contemporaneous impact matrix and the associated impulse responses. Monte Carlo simulations show that our estimator performs favorably in finite samples relative to alternative (semi-)nonparametric ICA estimator. Our outcomes provide a theoretical foundation for applications of ICA to models identification.

\end{abstract}
\thispagestyle{empty}

\begin{singlespace}
 \\

\end{singlespace}

\footnotetext[4]{Corresponding author. Sant'Anna School of Advanced
Studies, Piazza Martiri della Libertà 33, Pisa (Italy). Email: \textit{m.martinoli@santannapisa.it}

\noindent The first and third authors acknowledge support from the
project ``How good is your model? Empirical evaluation and validation
of quantitative models in economics'' (PRIN 20177FX2A7), funded by
MUR, and from the project ``SMaRT COnSTRUCT'' (CUP J53C24001460006),
in the context of FAIR, funded by NextGenerationEU. We are grateful
to Efrem Castelnuovo, Ferre De Graeve, James Duffy, Luca Fanelli,
Daniel Lewis, Sophocles Mavroeidis, Geert Mesters, Alessia Paccagnini,
and Majid al-Sadoon, as well as participants at the 35$^{th}$ EC$^{2}$
Conference, the Conference of the International Association for Applied
Econometrics (IAAE 2024), the 8$^{th}$ RCEA Time Series Econometrics
Workshop, the Conference on Computational and Financial Econometrics
(CFE 2023), and the Italian Congress of Econometrics and Empirical
Economics (ICEEE 2023), for insightful comments.}

\newpage\renewcommand*{\thefootnote}{\arabic{footnote}} \setcounter{footnote}{0}

\section{Introduction}\label{Sec-Intro}

The identification of latent signals from their observable mixtures is a fundamental problem in econometrics. Independent Component Analysis (ICA) provides a general framework for addressing this problem by exploiting the non-Gaussianity and mutual independence of latent sources. Without requiring parametric assumptions on the distribution of the latent sources, ICA identifies the linear transformation linking the latent sources to the observed variables, up to scale, sign, and permutation indeterminacies. This identification principle has applications in a variety of settings, including signal processing, simultaneous equation models, and structural vector autoregressive (SVAR) models.

The problem of identification in SVAR models is the problem of recovering the structural shocks and their contemporaneous effects from reduced-form innovations, which generally admit multiple observationally equivalent structural representations. Many approaches address this problem by imposing restrictions grounded on economic theory or background knowledge (e.g. short-run or sign restrictions), others rely on the observation of external exogenous variables (e.g. proxy SVAR). An alternative strategy exploits statistical properties of the reduced-form innovations, beyond those captured by their covariance matrix.  In particular, ICA exploits the mutual independence of the structural shocks to recover the linear transformation linking them to the VAR prediction errors.
In recent years, ICA has
been widely and increasingly considered in the econometric literature (see, e.g., \citealp{bonhomme2009consistent,Moneta-et-al-OBES-2013,Gourieroux-et-al-JoE-2017,Lanne-et-al-JoE-2017,Herwartz-Wang-JAE-2024}).

Our use of ICA has both empirical and theoretical motivations.
The empirical motivation rests on the widespread evidence of
non-Gaussianity in macroeconomic time series
\citep[see, for instance,][]{fagiolo2008output,
christiano2007fit,Curdia-et-al-JAE-2014}.
These departures from Gaussianity have also been exploited as
a source of identification in empirical works.
For example, \citet{Lanne-et-al-JoE-2017} and
\citet{Gourieroux-et-al-JoE-2017} estimate the contemporaneous
impact matrix of a VAR by maximum likelihood and pseudo-maximum likelihood,
respectively, exploiting independence and non-Gaussianity of the
structural shocks. They then test the short-run zero restrictions
implied by conventional recursive identification schemes, finding
evidence against some of these restrictions. More recently,
\citet{jarocinski2024estimating} exploits the pronounced fat tails
of financial-market surprises around Federal Reserve announcements
to distinguish four dimensions of monetary policy news. The
resulting shocks admit economic interpretations and broadly satisfy
restrictions used in earlier studies, although those restrictions
are not imposed in estimation.
These applications illustrate how information beyond second moments can be exploited to identify economically meaningful structural shocks without imposing a priori theoretical restrictions.

From a theoretical perspective, the appeal of ICA is that it allows
the contemporaneous effects of structural shocks to be estimated
without imposing zero, sign, or other restrictions derived from
economic theory. Under mutual independence, and provided that
at most one shock is Gaussian, the distribution of the reduced-form
innovations identifies the impact matrix, although only up to
scaling, signs, and permutation
\citep{Moneta-et-al-OBES-2013,lewis2025identification}.
Economic predictions concerning the responses to structural shocks can
therefore be tested as restrictions on a statistically identified
model. Economic considerations may nevertheless be needed to assign economic interpretations and labels to the recovered shocks
\citep{Lanne-et-al-JoE-2017,Gourieroux-et-al-JoE-2017}.
Testing such restrictions requires appropriate inference on the estimated structural parameters and impulse responses.

Operationally, our implementation of ICA proceeds in two steps. First, we whiten the estimated reduced-form innovations. Second, we search for an orthogonal rotation $\mathbf{O}$, that makes the resulting components as independent as possible. The whitening transformation and the estimated rotation jointly determine the contemporaneous impact matrix $\boldsymbol{\Psi}_{0}$---also called \textit{mixing matrix} in the ICA literature. We obtain the rotation by minimizing a dependence criterion based on 
\textit{distance covariance} (\textit{dCov}), as proposed by \citet{Matteson-Tsay-JASA-2017}. Several alternative criteria have been proposed to estimate
the mixing matrix. A non-exhaustive list includes the FastICA
algorithm by \citet{Hyvarinen-IEEETIT-1999}, the maximum likelihood
estimator by \citet{Lanne-et-al-JoE-2017}, the pseudo-maximum likelihood
estimator by \citet{Gourieroux-et-al-JoE-2017} and \citet{fiorentini2022discrete},
the approach based on the minimization of the Cram\'er--von Mises distance
by \citet{Herwartz-OBES-2018}, and the moment-based estimators by
\citet{lanne2021gmm}, \citet{guay2021identification}, \citet{keweloh2021generalized}.

The choice of \textit{dCov} is motivated by three reasons. First, \textit{dCov} provides a nonparametric measure of dependence and does not require specifying the marginal distributions of the structural shocks---under the assumption that at most one structural shock is Gaussian. Its use for ICA is therefore particularly appealing in SVAR applications, where the distribution of structural shocks is typically unknown. Second, despite the increasing use of \textit{dCov}-based ICA estimators, their asymptotic distribution has not yet been established when ICA is applied to estimated innovations in SVAR models. This is important because asymptotic inference on the contemporaneous impact matrix and the associated impulse responses requires accounting for the sampling uncertainty of the estimated structural shocks. The study of the asymptotic properties of the distCov estimator has been tackled by \citet[Theorem~2.2]{Matteson-Tsay-JASA-2017}, \citet[Proposition~2]{Davis-Ng-JoE-2023} and \citet[Sections~2~and~3]{davis2026independent} in different contexts, but without deriving its asymptotic distribution. Specifically, \citet{Matteson-Tsay-JASA-2017}
show that the PITdCovICA estimator, which is an ICA estimator based
on distance covariance after applying a smoothed probability-integral
transform to each component, is $\sqrt{T}$-consistent. However, they
apply their estimator directly on the residuals $\mathbf{u}_{t}$ rather than on
their estimates $\widehat{\mathbf{u}}_{t}$.
On the other hand, \citet{Davis-Ng-JoE-2023} and \citet{davis2026independent}
treat the case in which errors are estimated, and also consider fat-tailed
shocks with infinite variance. However, they only provide results
on the consistency of their ICA-based estimators. Third, Monte Carlo evidence suggests that the \textit{dCov} estimator performs favorably in finite samples relative to alternative (semi-)nonparametric ICA estimators, including FastICA (\citealp{Hyvarinen-Oja-NeuNet-2000,Moneta-et-al-OBES-2013}) and pseudo-maximum likelihood (\citealp{Gourieroux-et-al-JoE-2017}). In particular, it exhibits better performance when structural shocks are sub-Gaussian, skewed, or Laplace-distributed (see Appendix \ref{App-MC Comparison}).

In sum, the main contribution of this paper is the development of the asymptotic theory of the distance-covariance ICA estimator. We first establish the asymptotic properties of the \textit{dCov} estimator in a general setting, deriving its limiting distribution and providing the basis for statistical inference on the estimated mixing matrix. We then extend the analysis to SVAR models, accounting for the fact that the independent components are estimated from reduced-form VAR residuals rather than directly observed. This allows us to conduct inference on the contemporaneous impact matrix and the associated impulse responses. Finally, through Monte Carlo simulations, we assess the finite-sample performance of the proposed estimator relative to alternative ICA procedures. Our results provide a general framework for statistical inference by \textit{dCov}-ICA, with potentiality of applications that go beyond SVAR identification.

The rest of the paper is organized as follows. Section \ref{Sec-Ectr frame}
introduces the statistical framework. Section \ref{Sec-Theo dist}
provides the theoretical properties of \emph{dCov} in the general case.
Section \ref{Sec-SVAR DC} investigates the behavior of \emph{dCov} when
applied to a SVAR model. Section \ref{App-MC} studies the finite-sample
behaviour of the \emph{dCov} estimator. Section \ref{Sec-Conclusion} concludes.

\section{Statistical framework{\normalsize}}\label{Sec-Ectr frame}

We introduce a general statistical framework for the data generating
process. Specifically, we suppose that the data have been generated by the general linear model
\[
\mathbf{y}_{t}=\mathbf{A}_{0}\mathbf{x}_{t}+\mathbf{u}_{t}.
\]
For the time being, we do not yet impose that this is a VAR.
The parameters are estimated through a matrix $\widehat{\mathbf{A}}$.
In the most common case, $\widehat{\mathbf{A}}$ is the OLS estimator,
but we do not impose it. The residuals are defined as 
\[
\widehat{\mathbf{u}}_{t}\coloneqq\mathbf{y}_{t}-\widehat{\mathbf{A}}\mathbf{x}_{t}.
\]
The residuals are multiplied by a $\left(K\times K\right)$ matrix
$\widehat{\mathbf{S}}$, which converges in probability to a nonsingular
matrix $\mathbf{S}_{0}$. We define the scaled errors and residuals
as 
\begin{align*}
\mathbf{v}_{t} & \coloneqq\mathbf{S}_{0}\mathbf{u}_{t},\\
\widehat{\mathbf{v}}_{t} & \coloneqq\widehat{\mathbf{S}}\widehat{\mathbf{u}}_{t}.
\end{align*}
In the most common case, $\widehat{\mathbf{S}}$ is the inverse of
the lower triangular Cholesky factor of the estimated variance of
the errors, computed from the residuals $\widehat{\mathbf{u}}_{t}$.
The orthogonal matrix $\mathbf{O}=\mathbf{O}\left(\boldsymbol{\omega}\right)$
is a function of a vector $\boldsymbol{\omega}$, whose estimator
is $\widehat{\boldsymbol{\omega}}$. For $\widehat{\mathbf{O}}\coloneqq\mathbf{O}\left(\widehat{\boldsymbol{\omega}}\right)$
and $\mathbf{O}_{0}\coloneqq\mathbf{O}\left(\boldsymbol{\omega}_{0}\right)$,
we define 
\begin{align*}
\widehat{\boldsymbol{\varepsilon}}_{t} & \coloneqq\widehat{\mathbf{O}}\widehat{\mathbf{S}}\widehat{\mathbf{u}}_{t}=\widehat{\mathbf{O}}\widehat{\mathbf{v}}_{t},\\
\boldsymbol{\varepsilon}_{t} & \coloneqq\mathbf{O}_{0}\mathbf{S}_{0}\mathbf{u}_{t}=\mathbf{O}_{0}\mathbf{v}_{t},
\end{align*}
and $\boldsymbol{\Gamma}_{0}\coloneqq\mathbf{O}_{0}\mathbf{S}_{0}$,
so that $\boldsymbol{\varepsilon}_{t}=\boldsymbol{\Gamma}_{0}\mathbf{u}_{t}$.

Our framework covers several, non-mutually exclusive, cases of interest.

\begin{example}
{[}Classical ICA model{]} $\mathbf{x}_{t}$ is identically
null, and $\mathbf{y}_{t}\equiv\mathbf{u}_{t}$, obtained by setting
$\widehat{\mathbf{A}}\equiv\mathbf{0}$. This case encompasses classical blind source separation problems, in which the observed variables are contemporaneous mixtures of latent independent signals.

\begin{example}
{[}Simultaneous equation model{]} Consider a system of $K$ random endogenous variables $\mathbf{y}_t$, $K$ exogenous variables $\mathbf{x}_t$ and $K$ independent shocks $\boldsymbol{\varepsilon}_t$. This case includes simultaneous equation models (see, e.g., \citealp{lee2024locally}).

\begin{example}
{[}Known scaling matrix{]} $\widehat{\mathbf{S}}\equiv\mathbf{S}_{0}$
is known. This case is useful in Monte Carlo experiments where the
covariance matrix of the reduced-form innovations is known by construction.
Knowing $\mathbf{S}_{0}$ whitens the population errors and isolates
uncertainty associated with estimating the regression coefficients
and the orthogonal rotation. The choice $\mathbf{S}_{0}=\mathbf{I}_{K}$
covers the case in which no scaling is applied.

\begin{example}
{[}VAR($P$) with estimated whitening{]} $\mathbf{x}_{t}=\left(\mathbf{y}^{\prime}_{t-1},\dots,\mathbf{y}^{\prime}_{t-P}\right)^{\prime}$
and $\widehat{\mathbf{S}}$ is the inverse of the lower triangular
Cholesky factor $\widehat{\mathbf{D}}$ of the estimated variance
of the errors, considered in Section \ref{Sec-Our Theo}. The choice
$\widehat{\mathbf{S}}=\widehat{\mathbf{D}}^{-1}$ whitens the residuals,
and the structural shocks are then obtained as $\widehat{\boldsymbol{\varepsilon}}_{t}=\widehat{\mathbf{O}}\widehat{\mathbf{v}}_{t}$,
with their interpretation depending on the assumptions used to identify
the rotation.
\end{example}

\end{example}

\end{example}

\end{example}

The restriction to orthogonal matrices $\mathbf{O}\left(\boldsymbol{\omega}\right)$
cannot be dropped without introducing a normalization: for a nonorthogonal
$\mathbf{O}$, the criterion is not invariant to the scale of the
rows of $\mathbf{O}\widehat{\mathbf{S}}$ and it is minimized by matrices
whose rows tend to zero.

\section{Theoretical Properties of \emph{dCov} in the General Case{\normalsize}}\label{Sec-Theo dist}

In this section, we complement previous results (e.g., \citealp{Matteson-Tsay-JASA-2017,Davis-Ng-JoE-2023,davis2026independent}) by deriving the full asymptotic distribution of the \emph{dCov} ICA estimator based on estimated residuals in the general case. We first give some background theory, then, we provide convergence results for our estimator.

\subsection{Background theory{\normalsize}}\label{Sec-Back DC}

Let $\mathbf{x}\in\mathbb{R}^{m}$ and $\mathbf{y}\in\mathbb{R}^{n}$
be two random vectors that have some joint distribution with $\mathbb{E}\vert\mathbf{x}\vert<\infty$
and $\mathbb{E}\vert\mathbf{y}\vert<\infty$, where $\left|\cdot\right|$
is the Euclidean norm. We define the squared distance covariance between
these two vectors (see \citealp{Szekely-Rizzo-Bakirov-AoS-2007})
as
\begin{equation}
\mathcal{V}\left(\mathbf{x},\mathbf{y}\right)=\mathbb{E}\left(\left|\mathbf{x}-\mathbf{x}^{\star}\right|\left|\mathbf{y}-\mathbf{y}^{\star}\right|\right)+\mathbb{E}\left|\mathbf{x}-\mathbf{x}^{\star}\right|\mathbb{E}\left|\mathbf{y}-\mathbf{y}^{\star}\right|-2\mathbb{E}\left(\left|\mathbf{x}-\mathbf{x}^{\star}\right|\left|\mathbf{y}-\mathbf{y}^{\star\star}\right|\right),
\end{equation}
where $\left(\mathbf{x}^{\star},\mathbf{y}^{\star}\right)$ and $\left(\mathbf{x}^{\star\star},\mathbf{y}^{\star\star}\right)$
are i.i.d.\ copies of $\left(\mathbf{x},\mathbf{y}\right)$. For
brevity, we call $\mathcal{V}\left(\mathbf{x},\mathbf{y}\right)$
the distance covariance, although in \citet{Szekely-Rizzo-Bakirov-AoS-2007}
it is the \emph{squared} distance covariance. It is nonnegative, and
it is equal to $0$ if and only if $\mathbf{x}$ and $\mathbf{y}$
are independent.

Let us consider the sample $\{\left(\mathbf{x}_{t},\mathbf{y}_{t}\right)\}^{T}_{t=1}$,
where $\left(\mathbf{x}_{t},\mathbf{y}_{t}\right)\sim\left(\mathbf{x},\mathbf{y}\right)$.
We can write the sample distance covariance statistic (see \citealp{Szekely-Rizzo-Bakirov-AoS-2007})
as follows: 
\begin{align}
\mathcal{V}_{T}\left(\mathbf{x},\mathbf{y}\right)= & \left(\frac{1}{T^{2}}\sum_{1\leq j,i\leq T}\vert\mathbf{x}_{j}-\mathbf{x}_{i}\vert\vert\mathbf{y}_{j}-\mathbf{y}_{i}\vert\right)+\left(\frac{1}{T^{2}}\sum_{1\leq j,i\leq T}\vert\mathbf{x}_{j}-\mathbf{x}_{i}\vert\right)\\
 & \quad\times\left(\frac{1}{T^{2}}\sum_{1\leq j,i\leq T}\vert\mathbf{y}_{j}-\mathbf{y}_{i}\vert\right)-2\left(\frac{1}{T^{3}}\sum_{1\leq j,i,\ell\leq T}\vert\mathbf{x}_{j}-\mathbf{x}_{i}\vert\vert\mathbf{y}_{j}-\mathbf{y}_{\ell}\vert\right).\nonumber 
\end{align}
The consistency $\mathcal{V}_{T}\left(\mathbf{x},\mathbf{y}\right)\rightarrow_{\mathsf{as}}\mathcal{V}\left(\mathbf{x},\mathbf{y}\right)$
(for an i.i.d.\ sample) follows from Theorem 2 in \citet{Szekely-Rizzo-Bakirov-AoS-2007}
(see also \citealp{davis2026independent}).

Now, $\mathcal{V}_{T}$ can be written as 
\[
\mathcal{V}_{T}\left(\mathbf{x},\mathbf{y}\right)=\frac{1}{T^{2}}\sum_{j,i}A_{ji}B_{ji},
\]
where 
\begin{align*}
A_{ji}=a_{ji}-\frac{1}{T}\sum^{T}_{h=1}a_{hi}-\frac{1}{T}\sum^{T}_{\ell=1}a_{j\ell}+\frac{1}{T^{2}}\sum^{T}_{h,\ell=1}a_{h\ell},\\
B_{ji}=b_{ji}-\frac{1}{T}\sum^{T}_{h=1}b_{hi}-\frac{1}{T}\sum^{T}_{\ell=1}b_{j\ell}+\frac{1}{T^{2}}\sum^{T}_{h,\ell=1}b_{h\ell},
\end{align*}
and $a_{ji}\coloneqq\left|\mathbf{x}_{j}-\mathbf{x}_{i}\right|$ and
$b_{ji}\coloneqq\left|\mathbf{y}_{j}-\mathbf{y}_{i}\right|$ are the
pairwise distances of $\mathbf{x}$ and $\mathbf{y}$, respectively.
It can be shown that this is a von Mises or $V$-statistic but, as
an estimator of $\mathcal{V}$, has a bias of order $T^{-1}$. This
motivates the introduction of a corresponding $U$-statistic that
is an unbiased estimator of $\mathcal{V}$ and can be written as (see
\citealp{Huo-Szekely-Tech-2016}) 
\begin{align}
\mathcal{U}_{T}\left(\mathbf{x},\mathbf{y}\right) & =\tfrac{1}{T\left(T-3\right)}\sum_{1\le i,j\le T,i\neq j}\widetilde{A}_{ji}\widetilde{B}_{ji}\nonumber \\
 & =\tfrac{1}{T\left(T-3\right)}\sum_{1\le i,j\le T,i\neq j}\left|\mathbf{x}_{i}-\mathbf{x}_{j}\right|\left|\mathbf{y}_{i}-\mathbf{y}_{j}\right|\nonumber \\
 & \quad-\tfrac{2}{T\left(T-2\right)\left(T-3\right)}\sum^{T}_{i=1}\left(\sum_{1\le j\le T,i\neq j}\left|\mathbf{x}_{i}-\mathbf{x}_{j}\right|\right)\left(\sum_{1\le\ell\le T,i\neq\ell}\left|\mathbf{y}_{i}-\mathbf{y}_{\ell}\right|\right)\nonumber \\
 & \quad+\tfrac{1}{T\left(T-1\right)\left(T-2\right)\left(T-3\right)}\left(\sum_{1\le i,j\le T,i\neq j}\left|\mathbf{x}_{i}-\mathbf{x}_{j}\right|\right)\left(\sum_{1\le h,\ell\le T,h\neq\ell}\left|\mathbf{y}_{h}-\mathbf{y}_{\ell}\right|\right),\label{Eq-U_T}
\end{align}
where $\widetilde{A}_{ji}$ and $\widetilde{B}_{ji}$ are defined
as 
\begin{align*}
\widetilde{A}_{ji}=a_{ji}-\tfrac{1}{T-2}\sum^{T}_{h=1}a_{hi}-\tfrac{1}{T-2}\sum^{T}_{\ell=1}a_{j\ell}+\tfrac{1}{\left(T-1\right)\left(T-2\right)}\sum^{T}_{h,\ell=1}a_{h\ell},\\
\widetilde{B}_{ji}=b_{ji}-\tfrac{1}{T-2}\sum^{T}_{h=1}b_{hi}-\tfrac{1}{T-2}\sum^{T}_{\ell=1}b_{j\ell}+\tfrac{1}{\left(T-1\right)\left(T-2\right)}\sum^{T}_{h,\ell=1}b_{h\ell}.
\end{align*}

The asymptotic distribution of distance covariance has been originally
provided by \citet[Theorem~5~and~Corollary~2]{Szekely-Rizzo-Bakirov-AoS-2007}
(see also \citealp[Section~2.2]{szekely2013energy}), who showed that,
given two independent random vectors $\mathbf{x}$ and $\mathbf{y}$
with finite first moments, the sample distance covariance converges
in distribution to a quadratic form of centered Gaussian random variables.
For $T\rightarrow\infty$, 
\[
T\:\mathcal{V}_{T}\left(\mathbf{x},\mathbf{y}\right)\rightarrow_{\mathcal{D}}\sum^{\infty}_{i=1}\lambda_{i}z^{2}_{i},
\]
where $\{z_{i},i\geq1\}$ are i.i.d.\ standard normal random variables
and $\{\lambda_{i},i\geq1\}$ are the eigenvalues of an operator.
If, moreover, $\mathbb{E}\left|\mathbf{x}\right|^{2}<\infty$ and
$\mathbb{E}\left|\mathbf{y}\right|^{2}<\infty$, the results in \citet{Huo-Szekely-Tech-2016}
and the limit theorem for degenerate $U$-statistics \citep[Section~5.5.2]{Serfling-BOOK-1980}
give, for $T\rightarrow\infty$,
\[
T\:\mathcal{U}_{T}\left(\mathbf{x},\mathbf{y}\right)\rightarrow_{\mathcal{D}}\sum^{\infty}_{i=1}\lambda_{i}\left(z^{2}_{i}-1\right).
\]
The two moment conditions differ because of the centring. Indeed,
the limit of $T\:\mathcal{V}_{T}\left(\mathbf{x},\mathbf{y}\right)$
has mean $\sum^{\infty}_{i=1}\lambda_{i}=\mathbb{E}\left|\mathbf{x}-\mathbf{x}^{\prime}\right|\mathbb{E}\left|\mathbf{y}-\mathbf{y}^{\prime}\right|$,
where $\left(\mathbf{x}^{\prime},\mathbf{y}^{\prime}\right)$ is an
independent copy of $\left(\mathbf{x},\mathbf{y}\right)$, which is
finite under first moments; the centred limit of $T\:\mathcal{U}_{T}\left(\mathbf{x},\mathbf{y}\right)$
follows from the limit theorem for degenerate $U$-statistics, which
requires the kernel, a sum of products of distances, to be square
integrable.

\subsection{Convergence Results in the General Case{\normalsize}}\label{App-Gen distCov}

For a $\left(K\times K\right)$-matrix $\mathbf{S}$ and a matrix
$\mathbf{A}$ with the dimensions of $\mathbf{A}_{0}$, let 
\begin{align*}
\mathcal{U}_{T}\left(\boldsymbol{\omega};\mathbf{S},\mathbf{A}\right) & \coloneqq\sum^{K-1}_{k=1}\mathcal{U}_{T}\left(\mathbf{e}^{\prime}_{k}\mathbf{O}\left(\boldsymbol{\omega}\right)\mathbf{S}\left(\mathbf{y}_{t}-\mathbf{A}\mathbf{x}_{t}\right),\mathbf{E}^{\prime}_{k}\mathbf{O}\left(\boldsymbol{\omega}\right)\mathbf{S}\left(\mathbf{y}_{t}-\mathbf{A}\mathbf{x}_{t}\right)\right),\\
\mathcal{V}\left(\boldsymbol{\omega};\mathbf{S},\mathbf{A}\right) & \coloneqq\sum^{K-1}_{k=1}\mathcal{V}\left(\mathbf{e}^{\prime}_{k}\mathbf{O}\left(\boldsymbol{\omega}\right)\mathbf{S}\left(\mathbf{y}_{t}-\mathbf{A}\mathbf{x}_{t}\right),\mathbf{E}^{\prime}_{k}\mathbf{O}\left(\boldsymbol{\omega}\right)\mathbf{S}\left(\mathbf{y}_{t}-\mathbf{A}\mathbf{x}_{t}\right)\right),
\end{align*}
where the distance covariance in the second line is computed under
the stationary distribution of $\left(\mathbf{y}_{t},\mathbf{x}_{t}\right)$.
We denote by $\mathcal{G}_{T}\left(\boldsymbol{\omega};\mathbf{S},\mathbf{A}\right)$
and $\mathcal{G}\left(\boldsymbol{\omega};\mathbf{S},\mathbf{A}\right)$
the gradients with respect to $\boldsymbol{\omega}$ of $\mathcal{U}_{T}\left(\boldsymbol{\omega};\mathbf{S},\mathbf{A}\right)$
and $\mathcal{V}\left(\boldsymbol{\omega};\mathbf{S},\mathbf{A}\right)$;
in the former, the derivative of the Euclidean norm $\left|\mathbf{z}\right|$
is taken equal to $\nicefrac{\mathbf{z}^{\prime}}{\left|\mathbf{z}\right|}$
for $\mathbf{z}\neq\mathbf{0}$ and to $\mathbf{0}^{\prime}$ for
$\mathbf{z}=\mathbf{0}$. Let 
\begin{equation}
\mathbf{C}_{0}\coloneqq\left.\frac{\partial\mathcal{G}\left(\boldsymbol{\omega};\mathbf{S}_{0},\mathbf{A}_{0}\right)}{\partial\boldsymbol{\omega}^{\prime}}\right|_{\boldsymbol{\omega}=\boldsymbol{\omega}_{0}},\qquad\mathbf{M}_{1}\coloneqq\left.\frac{\partial\mathcal{G}\left(\boldsymbol{\omega}_{0};\mathbf{S},\mathbf{A}_{0}\right)}{\partial\mathrm{vec}\left(\mathbf{S}\right)^{\prime}}\right|_{\mathbf{S}=\mathbf{S}_{0}}.\label{Eq-C0 M1 gen}
\end{equation}
Finally, $\mathbf{O}_{j0}\coloneqq\left.\nicefrac{\partial\mathbf{O}\left(\boldsymbol{\omega}\right)}{\partial\omega_{j}}\right|_{\boldsymbol{\omega}=\boldsymbol{\omega}_{0}}$,
for $j=1,\dots,q_{\boldsymbol{\omega}}$, and 
\begin{equation}
\label{Eq-Kernel gen}
\mathbf{H}\left(\mathbf{u}_{t}\right)\coloneqq\left[\sum^{K-1}_{k=1}\left(H_{1kj}\left(\mathbf{u}_{t}\right)+H_{2kj}\left(\mathbf{u}_{t}\right)\right)\right]_{j=1,\dots,q_{\boldsymbol{\omega}}},
\end{equation}
is a vector of dimension $\left(q_{\boldsymbol{\omega}}\times1\right)$, where $H_{1kj}\left(\mathbf{u}_{t}\right)$ and $H_{2kj}\left(\mathbf{u}_{t}\right)$
are given in (\ref{Eq_h1kj}) and (\ref{Eq_h2kj}). We will need the
following assumptions.

\global\long\def\theassumption{DC1}%
 \begin{assumption} \label{Ass-Red form mom} (i) The errors $\left\{ \mathbf{u}_{t}\right\} $
are i.i.d.\ with zero mean, positive definite variance $\boldsymbol{\Sigma}_{\mathbf{u}}$
and $\mathbb{E}\left|\mathbf{u}_{t}\right|^{4+\eta}<\infty$ for some
$\eta>0$; for each $t$, $\mathbf{u}_{t}$ is independent of $\mathbf{x}_{t}$.\\
 (ii) The process $\left\{ \left(\mathbf{u}^{\prime}_{t},\mathbf{x}^{\prime}_{t}\right)^{\prime}\right\} $
is strictly stationary and absolutely regular, with $\beta$-mixing
coefficients $\beta_{j}\leq c\rho^{j}$ for some $c>0$ and $\rho\in\left(0,1\right)$,
and $\mathbb{E}\left|\mathbf{x}_{t}\right|^{4+\eta}<\infty$. \\
(iii) The components $\varepsilon_{kt}$ ($k=1,\ldots,K$) of $\boldsymbol{\varepsilon}_{t}=\boldsymbol{\Gamma}_{0}\mathbf{u}_{t}$
are mutually independent, non-Gaussian with at most one exception,
and have bounded densities $f_{\varepsilon_{k}}$. \end{assumption}

\global\long\def\theassumption{DC2}%
 \begin{assumption} \label{Ass-Omat} (i) The matrix $\mathbf{O}\left(\boldsymbol{\omega}\right)$
is orthogonal and is a $\mathcal{C}^{2}$-function of $\boldsymbol{\omega}$,
varying in a compact set $\Omega\subset\mathbb{R}^{q_{\boldsymbol{\omega}}}$.
\\
(ii) $\boldsymbol{\omega}_{0}$ belongs to the interior of $\Omega$,
and there is no other $\boldsymbol{\omega}\in\Omega$ such that $\mathbf{O}\left(\boldsymbol{\omega}\right)=\boldsymbol{\Lambda}\mathbf{P}\mathbf{O}_{0}$
for some signed permutation matrix $\boldsymbol{\Lambda}\mathbf{P}$.
\end{assumption}

\global\long\def\theassumption{DC3}%
 \begin{assumption} \label{Ass-Conv distCov} $\widehat{\mathbf{A}}-\mathbf{A}_{0}=O_{\mathbb{P}}\left(T^{-\frac{1}{2}}\right)$
and 
\[
\sqrt{T}\mathrm{vec}\left(\widehat{\mathbf{S}}-\mathbf{S}_{0}\right)=\frac{1}{\sqrt{T}}\sum^{T}_{t=1}\mathbf{s}\left(\mathbf{u}_{t}\right)+o_{\mathbb{P}}\left(1\right),
\]
for a function $\mathbf{s}$ such that $\mathbb{E}\mathbf{s}\left(\mathbf{u}_{t}\right)=\mathbf{0}$
and $\mathbb{E}\left|\mathbf{s}\left(\mathbf{u}_{t}\right)\right|^{2}<\infty$.
\end{assumption}

\global\long\def\theassumption{DC4}%
 \begin{assumption} \label{Ass-Inv Cmat} The matrix $\mathbf{C}_{0}$
is positive definite. \end{assumption}

The asymptotic distribution of the \emph{dCov} estimator in its general
case follows.
\begin{thm}
\label{Th-Asy distCov gen} Let $\widehat{\boldsymbol{\omega}}$ be
defined as 
\begin{align*}
\widehat{\boldsymbol{\omega}} & \coloneqq\underset{\boldsymbol{\omega}\in\Omega}{\arg\min}\;\widehat{\mathcal{U}}_{T}\left(\mathbf{O}\left(\boldsymbol{\omega}\right)\widehat{\mathbf{S}}\right),
\end{align*}
where 
\begin{align*}
\widehat{\mathcal{U}}_{T}\left(\mathbf{O}\left(\boldsymbol{\omega}\right)\widehat{\mathbf{S}}\right) & =\sum^{K-1}_{k=1}\widehat{\mathcal{U}}_{Tk}=\sum^{K-1}_{k=1}\mathcal{U}_{T}\left(\mathbf{e}^{\prime}_{k}\mathbf{O}\left(\boldsymbol{\omega}\right)\widehat{\mathbf{S}}\widehat{\mathbf{u}}_{t},\mathbf{E}^{\prime}_{k}\mathbf{O}\left(\boldsymbol{\omega}\right)\widehat{\mathbf{S}}\widehat{\mathbf{u}}_{t}\right)=\mathcal{U}_{T}\left(\boldsymbol{\omega};\widehat{\mathbf{S}},\widehat{\mathbf{A}}\right).
\end{align*}
Under Assumptions \ref{Ass-Red form mom}--\ref{Ass-Inv Cmat}, $\widehat{\boldsymbol{\omega}}\rightarrow_{\mathbb{P}}\boldsymbol{\omega}_{0}$
and 
\[
\sqrt{T}\left(\widehat{\boldsymbol{\omega}}-\boldsymbol{\omega}_{0}\right)=-\mathbf{C}^{-1}_{0}\frac{1}{\sqrt{T}}\sum^{T}_{t=1}\left(4\,\mathbf{H}\left(\mathbf{u}_{t}\right)+\mathbf{M}_{1}\mathbf{s}\left(\mathbf{u}_{t}\right)\right)+o_{\mathbb{P}}\left(1\right)\rightarrow_{\mathcal{D}}\mathcal{N}\left(\mathbf{0},\mathbf{C}^{-1}_{0}\mathbf{B}_{0}\mathbf{C}^{-1}_{0}\right),
\]
where $\mathbf{B}_{0}\coloneqq\mathbb{E}\left[\left(4\,\mathbf{H}\left(\mathbf{u}_{t}\right)+\mathbf{M}_{1}\mathbf{s}\left(\mathbf{u}_{t}\right)\right)\left(4\,\mathbf{H}\left(\mathbf{u}_{t}\right)+\mathbf{M}_{1}\mathbf{s}\left(\mathbf{u}_{t}\right)\right)^{\prime}\right]$, $\mathbf{C}_0$ and $\mathbf{M}_1$ are given in (\ref{Eq-C0 M1 gen}), and $\mathbf{H}\left(\mathbf{u}_t\right)$ is provided in (\ref{Eq-Kernel gen}).
\end{thm}

\section{Application to SVAR models{\normalsize}}\label{Sec-SVAR DC}

We now study the behavior of the \emph{dCov} estimator when applied to
a SVAR model.

\subsection{Econometric framework and assumptions}\label{Sec-Ass SVAR}

Consider a vector of $K$ time series ${\bf y}_{t}=\left(y_{1t},\dots,y_{Kt}\right)^{\prime}$,
with $t=1,\dots,T$, corresponding to a set of observed (macro)economic
variables. The underlying data generating process is represented by
the following SVAR model: 
\begin{equation}
\boldsymbol{\Gamma}_{0}\mathbf{y}_{t}=\boldsymbol{\Gamma}_{1}\mathbf{y}_{t-1}+\ldots+\boldsymbol{\Gamma}_{P}\mathbf{y}_{t-P}+\boldsymbol{\varepsilon}_{t},\label{Eq-SVAR_rw}
\end{equation}
where $\boldsymbol{\Gamma}_{0}$ and $\boldsymbol{\Gamma}_{p}$, for
$p=1,\dots,P$, are $\left(K\times K\right)$-matrices containing
the contemporaneous and lagged coefficients, respectively, and $\boldsymbol{\varepsilon}_{t}$
is the vector of structural shocks, a $K$-dimensional white noise
process with diagonal covariance matrix $\boldsymbol{\Sigma}_{\boldsymbol{\varepsilon}}$.
Equation (\ref{Eq-SVAR_rw}) may also include a constant, which we
do not consider here because it is not relevant for our purposes.
The reduced-form VAR model is 
\begin{align}
\mathbf{y}_{t} & =\mathbf{A}_{1}\mathbf{y}_{t-1}+\ldots+\mathbf{A}_{P}\mathbf{y}_{t-P}+\mathbf{u}_{t}\label{Eq-Red form rw}\\
 & =\mathbf{A}\mathbf{x}_{t}+\mathbf{u}_{t},\nonumber 
\end{align}
where $\mathbf{A}_{p}=\boldsymbol{\Gamma}^{-1}_{0}\boldsymbol{\Gamma}_{p}$,
for $p=1,\dots,P$, $\mathbf{A}\equiv\left(\mathbf{A}_{1},\dots,\mathbf{A}_{P}\right)$
is a matrix of dimension $\left(K\times\left(KP\right)\right)$, $\mathbf{x}_{t}=\left(\mathbf{y}^{\prime}_{t-1},\dots,\mathbf{y}^{\prime}_{t-P}\right)^{\prime}$
is a vector of dimension $\left(KP\times1\right)$ and $\mathbf{u}_{t}=\boldsymbol{\Gamma}^{-1}_{0}\boldsymbol{\varepsilon}_{t}$.

We refer to $\boldsymbol{\Gamma}^{-1}_{0}$ as the impact (mixing) matrix. We have $\boldsymbol{\Sigma}_{\mathbf{u}}=\mathbb{E}\left[\mathbf{u}_{t}\mathbf{u}^{\prime}_{t}\right]=\boldsymbol{\Gamma}^{-1}_{0}\boldsymbol{\Sigma}_{\boldsymbol{\varepsilon}}\boldsymbol{\Gamma}^{-1,\prime}_{0}$.
We apply a normalization, so that $\boldsymbol{\Sigma}_{\boldsymbol{\varepsilon}}=\mathbf{I}_{K}$
and $\boldsymbol{\Sigma}_{\mathbf{u}}=\boldsymbol{\Gamma}^{-1}_{0}\boldsymbol{\Gamma}^{-1,\prime}_{0}$.

We state the following assumption on the reduced-form residuals.

\global\long\def\theassumption{R1}%
 \begin{assumption} \label{Ass-Red form four} The reduced-form residuals
$\{\mathbf{u}_{t}\}$ are centered i.i.d.\ random variables with
finite fourth moments. \end{assumption}

Since our aim is to compare impulse response functions, $\mathbf{y}_{t}$
must be represented as a moving average (MA) process, as guaranteed
by the following assumption.

\global\long\def\theassumption{R2}%
 \begin{assumption} \label{Ass-RW_MA} (i) The process $\left\{ \mathbf{y}_{t}\right\} $
is stable, that is, $\det\left(\mathbf{I}_{K}-\mathbf{A}_{1}z-\dots-\mathbf{A}_{P}z^{P}\right)\neq0$,
$\forall z\in\mathbb{C},\left|z\right|\leq1$.\\
 (ii) The values $\mathbf{x}_{0}=\left(\mathbf{y}^{\prime}_{-1},\dots,\mathbf{y}^{\prime}_{-P}\right)^{\prime}$
are sampled from the ergodic distribution of the process $\left\{ \mathbf{y}_{t}\right\} $.
\end{assumption}

Assumptions \ref{Ass-Red form four} and \ref{Ass-RW_MA} ensure that
the process is ergodic (see \citealp{Mokkadem-AIHP-1990,Hess-Seri-Choirat-SPA-2010})
and admits the Wold MA representation: 
\begin{equation}
\mathbf{y}_{t}=\sum^{\infty}_{\ell=0}\boldsymbol{\Phi}_{\ell}\mathbf{u}_{t-\ell},
\end{equation}
where $\ensuremath{\boldsymbol{\Phi}_{0}=\mathbf{I}_{K}}$ and $\boldsymbol{\Phi}_{\ell}=\sum^{\ell}_{d=1}\boldsymbol{\Phi}_{\ell-d}\mathbf{A}_{d}$
for $\ell\geq1$ (with $\mathbf{A}_{d}=\mathbf{0}$ for $d>P$). In
particular, \ref{Ass-Red form four} is in line with the SVAR-ICA
literature (see, e.g., \citealp[p.~120]{Gourieroux-et-al-JoE-2017}),
and \ref{Ass-RW_MA} (ii) ensures that $\mathbf{y}_{-p}=\sum^{\infty}_{\ell=0}\boldsymbol{\Phi}_{\ell}\mathbf{u}_{-p-\ell}$,
for $p=1,\dots,P$. We can also write 
\begin{equation}
\mathbf{y}_{t}=\sum^{\infty}_{\ell=0}\boldsymbol{\Psi}_{\ell}\boldsymbol{\varepsilon}_{t-\ell},
\end{equation}
where $\boldsymbol{\Psi}_{0}=\boldsymbol{\Gamma}^{-1}_{0}$, and $\boldsymbol{\Psi}_{\ell}=\boldsymbol{\Phi}_{\ell}\boldsymbol{\Gamma}^{-1}_{0}$.
The entries of the matrices $\boldsymbol{\Psi}_{\ell}$, for $\ell=0,\dots,H$,
are the impulse response functions, that is, $\psi_{jk,\ell}=\frac{\partial y_{j,t+\ell}}{\partial\varepsilon_{k,t}}$
where $\psi_{jk,\ell}$ is the entry $(j,k)$ of $\boldsymbol{\Psi}_{\ell}$.
In the following, we will omit the subscript $\ell$ when it is clear
from the context.

To apply ICA, we need the following assumption (see, e.g., \citealp{Hyvarinen-et-al-BOOK-2001,Hyvarinen-PTRSA-2013}).

\global\long\def\theassumption{R3}%
 \begin{assumption} \label{Ass-NGIn} (i) The components $\varepsilon_{kt}$
($k=1,\ldots,K$) of $\boldsymbol{\varepsilon}_{t}$ are statistically
independent.\\
 (ii) The components $\varepsilon_{kt}$ ($k=1,\ldots,K$) of $\boldsymbol{\varepsilon}_{t}$
are non-Gaussian with at most one exception.\\
 (iii) The matrix $\boldsymbol{\Gamma}_{0}$ is invertible. \end{assumption}

In the first step, called ``whitening'', ICA linearly transforms
the data so that they become uncorrelated and have unit variance.
This can be done using the Cholesky factorization $\mathbf{D}\left(\boldsymbol{\sigma}\right)$
of $\boldsymbol{\Sigma}_{\mathbf{u}}$, such that $\mathbb{E}\left[\left(\mathbf{D}^{-1}\left(\boldsymbol{\sigma}\right)\mathbf{u}_{t}\right)\left(\mathbf{D}^{-1}\left(\boldsymbol{\sigma}\right)\mathbf{u}_{t}\right)^{\prime}\right]=\mathbf{I}_{K}$.\footnote{Whitening can be obtained equally through the spectral decomposition
of $\boldsymbol{\Sigma}_{\mathbf{u}}$. It is important to note that
Cholesky-whitening is not associated with the imposition of a recursive
structure on the impact matrix.}

In the second step, ICA identifies the orthogonal rotation of the
whitened data (i.e.\ $\mathbf{D}^{-1}\left(\boldsymbol{\sigma}\right)\mathbf{u}_{t}$)
that yields the least dependent components $\boldsymbol{\varepsilon}_{t}$.
Therefore, $\mathbf{O}\left(\boldsymbol{\omega}\right)\mathbf{D}^{-1}\left(\boldsymbol{\sigma}\right)\mathbf{u}_{t}=\boldsymbol{\varepsilon}_{t}$
and $\boldsymbol{\Psi}_{0}=\mathbf{D}\left(\boldsymbol{\sigma}\right)\mathbf{O}^{\prime}\left(\boldsymbol{\omega}\right)$,
where $\mathbf{O}\left(\boldsymbol{\omega}\right)$ is an orthogonal
matrix. 
The parameters of the model data are the following:
\begin{equation}
\boldsymbol{\beta}\coloneqq\left(\boldsymbol{\alpha}^{\prime},\boldsymbol{\sigma}^{\prime}\right)^{\prime},\;\;\boldsymbol{\nu}\coloneqq\left(\boldsymbol{\omega}^{\prime},\boldsymbol{\beta}^{\prime}\right)^{\prime},\label{Eq-Parameters}
\end{equation}
where $\boldsymbol{\alpha}\coloneqq\mathrm{vec}\left(\mathbf{A}\right)$
and $\boldsymbol{\sigma}\coloneqq\mathrm{vech}\left(\boldsymbol{\Sigma}_{\mathbf{u}}\right)$.
Moreover, we have 
\[
\mathcal{P}=\Omega\times\mathcal{B},
\]
where $\betav\in\mathcal{B}\subseteq\mathbb{R}^{q_{\betav}}$, with
$q_{\betav}=q_{\boldsymbol{\alpha}}+q_{\boldsymbol{\sigma}}$, $\boldsymbol{\omega}\in\Omega\subseteq\mathbb{R}^{q_{\boldsymbol{\omega}}}$,
$\mathcal{P}\subseteq\mathbb{R}^{q}$, with $q=q_{\boldsymbol{\omega}}+q_{\boldsymbol{\alpha}}+q_{\boldsymbol{\sigma}}$,
and $q_{\boldsymbol{\omega}}=\nicefrac{K\left(K-1\right)}{2}$, $q_{\boldsymbol{\alpha}}=K^{2}P$
and $q_{\boldsymbol{\sigma}}=\nicefrac{K\left(K+1\right)}{2}$ are
the dimensions of $\boldsymbol{\omega}$, $\boldsymbol{\alpha}$ and
$\boldsymbol{\sigma}$, respectively. For convenience, in the following,
we will write $\mathbf{D}$ instead of $\mathbf{D}\left(\boldsymbol{\sigma}\right)$
and $\mathbf{O}$ instead of $\mathbf{O}\left(\boldsymbol{\omega}\right)$
when clear from the context.

The objective is to apply \emph{dCov} to the elements of $\boldsymbol{\varepsilon}_{t}$.
Indeed, Assumption \ref{Ass-NGIn} (i), requiring that the elements
of $\boldsymbol{\varepsilon}_{t}$ are mutually independent at any
point in time, holds true if and only if $\mathcal{V}\left(\varepsilon_{kt},\boldsymbol{\varepsilon}_{\left(k+1\right):K,t}\right)=0$
for any $k=1,\dots,K-1$, where $\boldsymbol{\varepsilon}_{\left(k+1\right):K,t}\coloneqq\left(\varepsilon_{k+1,t},\dots,\varepsilon_{Kt}\right)^{\prime}$.
This implies that 
\begin{equation}
\mathcal{V}\left(\varepsilon_{1t},\boldsymbol{\varepsilon}_{2:K,t}\right)+\mathcal{V}\left(\varepsilon_{2t},\boldsymbol{\varepsilon}_{3:K,t}\right)+\dots+\mathcal{V}\left(\varepsilon_{K-1,t},\varepsilon_{Kt}\right)=\sum^{K-1}_{k=1}\mathcal{V}\left(\varepsilon_{kt},\boldsymbol{\varepsilon}_{\left(k+1\right):K,t}\right)=0\label{Eq-distCov eps}
\end{equation}
if and only if Assumption \ref{Ass-NGIn} (i) holds true. Now, we
know that $\boldsymbol{\varepsilon}_{t}=\boldsymbol{\Gamma}_{0}\mathbf{u}_{t}$,
where $\boldsymbol{\Gamma}_{0}$ is a matrix making the elements of
$\boldsymbol{\Gamma}_{0}\mathbf{u}_{t}$ mutually independent.

Let $\mathbf{e}_{k}$ be the $k$-th column of $\mathbf{I}_{K}$ and
$\mathbf{E}_{k}\coloneqq\left(\mathbf{e}_{k+1},\dots,\mathbf{e}_{K}\right)$,
a $\left(K\times\left(K-k\right)\right)$ matrix. Then 
\begin{align*}
\varepsilon_{kt} & =\mathbf{e}^{\prime}_{k}\boldsymbol{\varepsilon}_{t}=\mathbf{e}^{\prime}_{k}\boldsymbol{\Gamma}_{0}\mathbf{u}_{t},\\
\boldsymbol{\varepsilon}_{\left(k+1\right):K,t} & =\mathbf{E}^{\prime}_{k}\boldsymbol{\varepsilon}_{t}=\mathbf{E}^{\prime}_{k}\boldsymbol{\Gamma}_{0}\mathbf{u}_{t}.
\end{align*}
For a generic $\left(K\times K\right)$ matrix $\boldsymbol{\Gamma}$,
we define the population criterion 
\begin{equation}
\mathcal{V}\left(\boldsymbol{\Gamma}\right)\coloneqq\sum^{K-1}_{k=1}\mathcal{V}\left(\mathbf{e}^{\prime}_{k}\boldsymbol{\Gamma}\mathbf{u}_{t},\mathbf{E}^{\prime}_{k}\boldsymbol{\Gamma}\mathbf{u}_{t}\right).\label{Eq-Pop crit}
\end{equation}
By construction, $\mathcal{V}\left(\boldsymbol{\Gamma}\right)\geq0$
and $\mathcal{V}\left(\boldsymbol{\Gamma}_{0}\right)=0$, so that
$\boldsymbol{\Gamma}_{0}$ minimizes (\ref{Eq-Pop crit}). The minimizer
is not unique: $\mathcal{V}\left(\boldsymbol{\Gamma}\right)=0$ also
when $\boldsymbol{\Gamma}=\mathbf{N}\boldsymbol{\Gamma}_{0}$, where
$\mathbf{N}$ is the product of a permutation matrix and a diagonal
matrix, because the components of $\mathbf{N}\boldsymbol{\Gamma}_{0}\mathbf{u}_{t}=\mathbf{N}\boldsymbol{\varepsilon}_{t}$
are rescaled components of $\boldsymbol{\varepsilon}_{t}$ in a different
order, hence mutually independent. If the diagonal matrix is singular,
so is $\boldsymbol{\Gamma}$; for instance, $\mathcal{V}\left(\mathbf{0}\right)=0$.
We therefore restrict $\boldsymbol{\Gamma}$ to the matrices satisfying
$\boldsymbol{\Gamma}\boldsymbol{\Sigma}_{\mathbf{u}}\boldsymbol{\Gamma}^{\prime}=\mathbf{I}_{K}$,
which can be written as $\boldsymbol{\Gamma}=\mathbf{O}\mathbf{D}^{-1}_{0}$,
where $\mathbf{D}_{0}$ is the Cholesky factor of $\boldsymbol{\Sigma}_{\mathbf{u}}$
and $\mathbf{O}\in\mathcal{O}\left(K\right)$, the set of all $\left(K\times K\right)$
orthogonal matrices. Let $\mathbf{O}_{0}\coloneqq\boldsymbol{\Gamma}_{0}\mathbf{D}_{0}$.
Under Assumption \ref{Ass-NGIn}, $\mathcal{V}\left(\mathbf{O}\mathbf{D}^{-1}_{0}\right)=0$
if and only if $\mathbf{O}=\boldsymbol{\Lambda}\mathbf{P}\mathbf{O}_{0}$
for a signed permutation matrix $\boldsymbol{\Lambda}\mathbf{P}$
\citep[Theorem~11]{Comon-SP-1994}; this residual indeterminacy is
discussed at the end of this section. We parametrize $\mathbf{O}=\mathbf{O}\left(\boldsymbol{\omega}\right)$
through a vector $\boldsymbol{\omega}$ of dimension $q_{\boldsymbol{\omega}}$
(e.g., Givens angles).

The sample version of $\mathcal{V}\left(\mathbf{O}\left(\boldsymbol{\omega}\right)\mathbf{D}^{-1}_{0}\right)$
uses (\ref{Eq-U_T}) and is 
\[
\mathcal{U}_{T}\left(\mathbf{O}\left(\boldsymbol{\omega}\right)\mathbf{D}^{-1}_{0}\right)=\sum^{K-1}_{k=1}\mathcal{U}_{T}\left(\mathbf{e}^{\prime}_{k}\mathbf{O}\left(\boldsymbol{\omega}\right)\mathbf{D}^{-1}_{0}\mathbf{u}_{t},\mathbf{E}^{\prime}_{k}\mathbf{O}\left(\boldsymbol{\omega}\right)\mathbf{D}^{-1}_{0}\mathbf{u}_{t}\right).
\]
Its minimization provides an estimator of $\boldsymbol{\omega}$,
hence of $\boldsymbol{\Gamma}_{0}=\mathbf{O}_{0}\mathbf{D}^{-1}_{0}$.

In practice, the ICA procedure is applied to $\widehat{\mathbf{u}}_{t}$,
which are residuals. This has the effect of replacing $\mathbf{u}_{t}$
with $\widehat{\mathbf{u}}_{t}$ and $\mathbf{D}_{0}$ with $\widehat{\mathbf{D}}=\mathbf{D}\left(\widehat{\boldsymbol{\sigma}}\right)$,
the Cholesky factorization of $\widehat{\boldsymbol{\Sigma}}_{\mathbf{u}}$.
We acknowledge this fact by using $\widehat{\mathcal{U}}_{T}$ to
denote the sample distance computed using residuals: 
\begin{equation}
\widehat{\mathcal{U}}_{T}\left(\mathbf{O}\left(\boldsymbol{\omega}\right)\widehat{\mathbf{D}}^{-1}\right)=\sum^{K-1}_{k=1}\mathcal{U}_{T}\left(\mathbf{e}^{\prime}_{k}\mathbf{O}\left(\boldsymbol{\omega}\right)\widehat{\mathbf{D}}^{-1}\widehat{\mathbf{u}}_{t},\mathbf{E}^{\prime}_{k}\mathbf{O}\left(\boldsymbol{\omega}\right)\widehat{\mathbf{D}}^{-1}\widehat{\mathbf{u}}_{t}\right).\label{Eq-Obj mix}
\end{equation}
At the end, we have the following optimization problem: 
\[
\widehat{\boldsymbol{\omega}}\coloneqq\underset{\boldsymbol{\omega}\in\Omega}{\arg\min}\;\widehat{\mathcal{U}}_{T}\left(\mathbf{O}\left(\boldsymbol{\omega}\right)\widehat{\mathbf{D}}^{-1}\right),
\]
yielding the plug-in estimator $\widehat{\mathbf{O}}=\mathbf{O}\left(\widehat{\boldsymbol{\omega}}\right)$.

Summing up, $\mathbf{u}_{t}$ are the errors of the VAR, $\widehat{\mathbf{u}}_{t}$
are the residuals, $\mathbf{v}_{t}=\mathbf{D}^{-1}_{0}\mathbf{u}_{t}$
are the errors scaled by the Cholesky factorization of $\boldsymbol{\Sigma}_{\mathbf{u}}$,
$\widehat{\mathbf{v}}_{t}=\widehat{\mathbf{D}}^{-1}\widehat{\mathbf{u}}_{t}$
are the residuals scaled by the Cholesky factorization of $\widehat{\boldsymbol{\Sigma}}_{\mathbf{u}}$,
$\boldsymbol{\varepsilon}_{t}=\mathbf{O}_{0}\mathbf{D}^{-1}_{0}\mathbf{u}_{t}=\mathbf{O}_{0}\mathbf{v}_{t}$
are the independent innovations, and $\widehat{\boldsymbol{\varepsilon}}_{t}=\widehat{\mathbf{O}}\widehat{\mathbf{D}}^{-1}\widehat{\mathbf{u}}_{t}=\widehat{\mathbf{O}}\widehat{\mathbf{v}}_{t}$
are the estimated independent innovations.

\subsection{Convergence Results for SVAR Models{\normalsize}}\label{Sec-Our Theo}

We use the following notation: 
\begin{align*}
\mathbf{O}_{j} & \coloneqq\frac{\partial\mathbf{O}\left(\boldsymbol{\omega}\right)}{\partial\omega_{j}}, & \mathbf{O}_{j0} & \coloneqq\left.\frac{\partial\mathbf{O}\left(\boldsymbol{\omega}\right)}{\partial\omega_{j}}\right|_{\boldsymbol{\omega}_{0}}, & j & =1,\dots,q_{\boldsymbol{\omega}},
\end{align*}
and $\mathbf{O}_{0}\equiv\mathbf{O}\left(\boldsymbol{\omega}_{0}\right)=\boldsymbol{\Gamma}_{0}\mathbf{D}_{0}$,
so that $\boldsymbol{\varepsilon}_{t}=\mathbf{O}_{0}\mathbf{D}^{-1}_{0}\mathbf{u}_{t}$.

To study $\widehat{\boldsymbol{\omega}}$, it is convenient to make
explicit the dependence of the criterion on the estimated whitening
matrix and on the estimated VAR coefficients. For a vector $\boldsymbol{\sigma}$
that is the half-vectorization of a $\left(K\times K\right)$ positive
definite matrix, with lower triangular Cholesky factor $\mathbf{D}\left(\boldsymbol{\sigma}\right)$,
and a $\left(K\times KP\right)$ matrix $\mathbf{A}$, let 
\begin{align*}
\mathcal{U}_{T}\left(\boldsymbol{\omega};\boldsymbol{\sigma},\mathbf{A}\right) & \coloneqq\sum^{K-1}_{k=1}\mathcal{U}_{T}\left(\mathbf{e}^{\prime}_{k}\mathbf{O}\left(\boldsymbol{\omega}\right)\mathbf{D}^{-1}\left(\boldsymbol{\sigma}\right)\left(\mathbf{y}_{t}-\mathbf{A}\mathbf{x}_{t}\right),\mathbf{E}^{\prime}_{k}\mathbf{O}\left(\boldsymbol{\omega}\right)\mathbf{D}^{-1}\left(\boldsymbol{\sigma}\right)\left(\mathbf{y}_{t}-\mathbf{A}\mathbf{x}_{t}\right)\right),\\
\mathcal{V}\left(\boldsymbol{\omega};\boldsymbol{\sigma},\mathbf{A}\right) & \coloneqq\sum^{K-1}_{k=1}\mathcal{V}\left(\mathbf{e}^{\prime}_{k}\mathbf{O}\left(\boldsymbol{\omega}\right)\mathbf{D}^{-1}\left(\boldsymbol{\sigma}\right)\left(\mathbf{y}_{t}-\mathbf{A}\mathbf{x}_{t}\right),\mathbf{E}^{\prime}_{k}\mathbf{O}\left(\boldsymbol{\omega}\right)\mathbf{D}^{-1}\left(\boldsymbol{\sigma}\right)\left(\mathbf{y}_{t}-\mathbf{A}\mathbf{x}_{t}\right)\right),
\end{align*}
where the distance covariance in the second line is computed under
the stationary distribution of $\left(\mathbf{y}_{t},\mathbf{x}_{t}\right)$.
Thus, with an abuse of notation, 
\[
\widehat{\mathcal{U}}_{T}\left(\mathbf{O}\left(\boldsymbol{\omega}\right)\widehat{\mathbf{D}}^{-1}\right)=\mathcal{U}_{T}\left(\boldsymbol{\omega};\widehat{\boldsymbol{\sigma}},\widehat{\mathbf{A}}\right),\qquad\mathcal{V}\left(\boldsymbol{\omega};\boldsymbol{\sigma}_{0},\mathbf{A}_{0}\right)=\mathcal{V}\left(\mathbf{O}\left(\boldsymbol{\omega}\right)\mathbf{D}^{-1}_{0}\right),
\]
where $\widehat{\boldsymbol{\sigma}}\coloneqq\mathrm{vech}\left(\widehat{\boldsymbol{\Sigma}}_{\mathbf{u}}\right)$
and $\boldsymbol{\sigma}_{0}\coloneqq\mathrm{vech}\left(\boldsymbol{\Sigma}_{\mathbf{u}}\right)$;
see (\ref{Eq-Pop crit}). We denote by $\mathcal{G}_{T}\left(\boldsymbol{\omega};\boldsymbol{\sigma},\mathbf{A}\right)$
and $\mathcal{G}\left(\boldsymbol{\omega};\boldsymbol{\sigma},\mathbf{A}\right)$
the gradients with respect to $\boldsymbol{\omega}$ of $\mathcal{U}_{T}\left(\boldsymbol{\omega};\boldsymbol{\sigma},\mathbf{A}\right)$
and $\mathcal{V}\left(\boldsymbol{\omega};\boldsymbol{\sigma},\mathbf{A}\right)$;
in the former, the derivative of the Euclidean norm $\left|\mathbf{z}\right|$
is taken equal to $\mathbf{z}^{\prime}/\left|\mathbf{z}\right|$ for
$\mathbf{z}\neq\mathbf{0}$ and to $\mathbf{0}^{\prime}$ for $\mathbf{z}=\mathbf{0}$.

The asymptotic variance of $\widehat{\boldsymbol{\omega}}$ involves
the following objects. First, the $\left(q_{\boldsymbol{\omega}}\times q_{\boldsymbol{\omega}}\right)$
and $\ensuremath{\left(q_{\boldsymbol{\omega}}\times q_{\boldsymbol{\sigma}}\right)}$
matrices 
\begin{equation}
\mathbf{C}_{0}\coloneqq\left.\frac{\partial\mathcal{G}\left(\boldsymbol{\omega};\boldsymbol{\sigma}_{0},\mathbf{A}_{0}\right)}{\partial\boldsymbol{\omega}^{\prime}}\right|_{\boldsymbol{\omega}=\boldsymbol{\omega}_{0}},\qquad\mathbf{M}_{\boldsymbol{\sigma}}\coloneqq\left.\frac{\partial\mathcal{G}\left(\boldsymbol{\omega}_{0};\boldsymbol{\sigma},\mathbf{A}_{0}\right)}{\partial\boldsymbol{\sigma}^{\prime}}\right|_{\boldsymbol{\sigma}=\boldsymbol{\sigma}_{0}},\label{Eq-C0 M1}
\end{equation}
that is, the Hessian of $\mathcal{V}\left(\boldsymbol{\omega};\boldsymbol{\sigma}_{0},\mathbf{A}_{0}\right)$
at $\boldsymbol{\omega}_{0}$ and the derivative of its gradient with
respect to $\boldsymbol{\sigma}$. Lemma \ref{Lm-Hessian} in Appendix
\ref{App-Pr Theo 3}, together with the chain rule, shows that these
derivatives exist and gives them explicitly; it also shows that the
derivative of $\mathcal{G}\left(\boldsymbol{\omega}_{0};\boldsymbol{\sigma}_{0},\mathbf{A}\right)$
with respect to $\mathrm{vec}\left(\mathbf{A}\right)^{\prime}$ at
$\mathbf{A}_{0}$ is zero. Second, the $\left(q_{\boldsymbol{\omega}}\times1\right)$
vector
\begin{equation}
\label{Eq-Kernel SVAR}
\mathbf{H}\left(\mathbf{u}_{t}\right)\coloneqq\left[\sum^{K-1}_{k=1}\left(H_{1kj}\left(\mathbf{u}_{t}\right)+H_{2kj}\left(\mathbf{u}_{t}\right)\right)\right]_{j=1,\dots,q_{\boldsymbol{\omega}}},
\end{equation}
where $H_{1kj}\left(\mathbf{u}_{t}\right)$ and $H_{2kj}\left(\mathbf{u}_{t}\right)$,
defined in (\ref{Eq_h1kj}) and (\ref{Eq_h2kj}), are the first-order
projections of the kernels $h_{1kj}$ and $h_{2kj}$ of the $U$-statistic
$\mathcal{G}_{T}\left(\boldsymbol{\omega}_{0};\boldsymbol{\sigma}_{0},\mathbf{A}_{0}\right)$.
We define 
\begin{equation}
\mathbf{g}_{t}\coloneqq4\,\mathbf{H}\left(\mathbf{u}_{t}\right)+\mathbf{M}_{\boldsymbol{\sigma}}\mathrm{vech}\left(\mathbf{u}_{t}\mathbf{u}^{\prime}_{t}-\boldsymbol{\Sigma}_{\mathbf{u}}\right),\qquad\mathbf{B}_{0}\coloneqq\mathbb{E}\left[\mathbf{g}_{t}\mathbf{g}^{\prime}_{t}\right].\label{Eq-g B0}
\end{equation}
The factor $4$ is the degree of the kernel of the $U$-statistic
$\mathcal{G}_{T}\left(\boldsymbol{\omega}_{0};\boldsymbol{\sigma}_{0},\mathbf{A}_{0}\right)$.

We now need the following assumptions specific to the \emph{dCov} estimator.

\global\long\def\theassumption{DR1}%
 \begin{assumption} \label{Ass-Red form mom VAR} Each component
$\varepsilon_{kt}$ of $\boldsymbol{\varepsilon}_{t}$, $k=1,\dots,K$,
has a bounded density $f_{\varepsilon_{k}}$. \end{assumption}

\global\long\def\theassumption{DR2}%
 \begin{assumption} \label{Ass-Omat VAR} (i) The matrix $\mathbf{O}\left(\boldsymbol{\omega}\right)$
is orthogonal and is a $\mathcal{C}^{2}$-function of $\boldsymbol{\omega}$,
varying in a compact set $\Omega\subset\mathbb{R}^{q_{\boldsymbol{\omega}}}$.\\
 (ii) $\boldsymbol{\omega}_{0}$ belongs to the interior of $\Omega$,
$\mathbf{O}\left(\boldsymbol{\omega}_{0}\right)=\mathbf{O}_{0}$,
and there is no other $\boldsymbol{\omega}\in\Omega$ such that $\mathbf{O}\left(\boldsymbol{\omega}\right)=\boldsymbol{\Lambda}\mathbf{P}\mathbf{O}_{0}$
for some signed permutation matrix $\boldsymbol{\Lambda}\mathbf{P}$.
\end{assumption}

\global\long\def\theassumption{DR3}%
 \begin{assumption} \label{Ass-Conv distCov VAR} The errors satisfy
$\mathbb{E}\left|\mathbf{u}_{t}\right|^{4+\eta}<\infty$ for some
$\eta>0$. \end{assumption}

\global\long\def\theassumption{DR4}%
 \begin{assumption} \label{Ass-Inv Cmat VAR} The matrix $\mathbf{C}_{0}$
is positive definite. \end{assumption}

Assumption \ref{Ass-Red form mom VAR} guarantees that the density
of $\varepsilon_{kt}-\varepsilon^{\star}_{kt}$, where $\varepsilon^{\star}_{kt}$
is an independent copy of $\varepsilon_{kt}$, is bounded and continuous;
its value at zero, 
\[
\bar{f}_{k}\coloneqq\int_{\mathbb{R}}f^{2}_{\varepsilon_{k}}\left(x\right)\mathrm{d}x,
\]
enters $\mathbf{C}_{0}$ and $\mathbf{M}_{\boldsymbol{\sigma}}$.

Assumption \ref{Ass-Omat VAR} imposes smoothness of the mapping $\boldsymbol{\omega}\mapsto\mathbf{O}\left(\boldsymbol{\omega}\right)$
and selects one of the $2^{K}K!$ orthogonal matrices $\boldsymbol{\Lambda}\mathbf{P}\mathbf{O}_{0}$
that make the components of $\mathbf{O}\mathbf{D}^{-1}_{0}\mathbf{u}_{t}$
mutually independent. If $\mathbf{O}\left(\boldsymbol{\omega}\right)$
is parametrized by Givens angles, its determinant is $1$, and only
the $2^{K-1}K!$ matrices $\boldsymbol{\Lambda}\mathbf{P}\mathbf{O}_{0}$
with determinant $1$ can be selected; this is not restrictive, because
changing the sign of one shock does not affect independence. Together
with Assumption \ref{Ass-NGIn}, it guarantees that $\boldsymbol{\omega}_{0}$
is the unique minimizer of $\mathcal{V}\left(\boldsymbol{\omega};\boldsymbol{\sigma}_{0},\mathbf{A}_{0}\right)$
on $\Omega$.

Assumption \ref{Ass-Conv distCov VAR} slightly strengthens the moment
condition of Assumption \ref{Ass-Red form four}. The sample criterion
and its gradient must be studied as random functions of the parameters
$\left(\boldsymbol{\omega},\boldsymbol{\sigma},\mathbf{A}\right)$;
their kernels are sums of products of two norms of linear functions
of $\left(\mathbf{u}^{\prime}_{t},\mathbf{x}^{\prime}_{t}\right)^{\prime}$,
so that, under Assumption \ref{Ass-Conv distCov VAR}, they have moments
of order larger than two, uniformly in the parameters. This allows
us to apply the central limit theorem for $U$-processes of absolutely
regular sequences \citep{Arcones-Yu-JTP-1994}. Absolute regularity,
rather than strong mixing, is the natural condition here: the kernels
of $U$-statistics are evaluated at several observations at once,
and the limit theory for dependent observations compares their joint
distribution with the product of the marginal ones in total variation,
which is what the $\beta$-mixing coefficients measure \citep{Yoshihara-ZW-1976,Arcones-Yu-JTP-1994}.\footnote{The proof of the central limit theorem compares the expected value
of the kernel evaluated at observations far apart with the same expectation
computed as if these observations were independent. The difference
between the two expectations is $\int h\,\mathrm{d}\left(\mathbb{P}-\mathbb{Q}\right)$,
where $\mathbb{P}$ is the joint law and $\mathbb{Q}$ is the product
of the marginals. Bounding $\int h\,\mathrm{d}\left(\mathbb{P}-\mathbb{Q}\right)$
for every measurable $h$ requires controlling $\left|\mathbb{P}\left(A\right)-\mathbb{Q}\left(A\right)\right|$
over all sets $A$ of the product $\sigma$-field. That is the total
variation distance, and its supremum over the past and future $\sigma$-fields
is the $\beta$-mixing (absolute regularity) coefficient. By contrast,
$\alpha$-mixing controls $\mathbb{P}\left(A\times B\right)-\mathbb{Q}\left(A\times B\right)$
only on rectangles. Therefore, it bounds the covariances of products
of functions of the two groups of observations, but not $\int h\,\mathrm{d}\left(\mathbb{P}-\mathbb{Q}\right)$
for a general $h$, and the limit theory of $U$-statistics under
$\alpha$-mixing requires additional continuity conditions on $h$.} Uniform mixing, on the other hand, is too restrictive, since it fails
even for Gaussian autoregressions of order one. The proofs in Appendix
\ref{App-Pr Theo 3} do not use the VAR structure: they only require
$\left\{ \left(\mathbf{u}^{\prime}_{t},\mathbf{x}^{\prime}_{t}\right)^{\prime}\right\} $
to be absolutely regular with geometrically decaying coefficients
(Assumption \ref{Ass-Red form mom} (ii) in Appendix \ref{App-Gen distCov}),
so that they also cover regressions. For the VAR, this property holds
under Assumptions \ref{Ass-Red form four}--\ref{Ass-NGIn} and \ref{Ass-Red form mom VAR}
\citep[Theorem~5.1]{Mokkadem-AIHP-1990}, because $\mathbf{u}_{t}=\boldsymbol{\Gamma}^{-1}_{0}\boldsymbol{\varepsilon}_{t}$
has a density (see the proof of Theorem \ref{Th-Asy distCov}). Under
this property, we prove a uniform law of large numbers for $\mathcal{U}_{T}$
and the stochastic equicontinuity of $\mathcal{G}_{T}$; together
with the expansion of the population criterion in Lemma \ref{Lm-Hessian},
they yield a quadratic expansion of the sample criterion around $\boldsymbol{\omega}_{0}$,
from which Theorem \ref{Th-Asy distCov gen}, and hence Theorem \ref{Th-Asy distCov},
follows. No first-order condition is needed: the sample criterion
is not differentiable everywhere, and the proof only uses the fact
that $\widehat{\boldsymbol{\omega}}$ minimizes it.

Finally, Assumption \ref{Ass-Inv Cmat VAR} is a local identification
condition.

The asymptotic distribution of the \emph{dCov} estimator follows.
\begin{thm}
\label{Th-Asy distCov} Let $\widehat{\boldsymbol{\omega}}$ be defined
as 
\begin{align*}
\widehat{\boldsymbol{\omega}} & \coloneqq\underset{\boldsymbol{\omega}\in\Omega}{\arg\min}\;\widehat{\mathcal{U}}_{T}\left(\mathbf{O}\left(\boldsymbol{\omega}\right)\widehat{\mathbf{D}}^{-1}\right),
\end{align*}
where 
\begin{align*}
\widehat{\mathcal{U}}_{T}\left(\mathbf{O}\left(\boldsymbol{\omega}\right)\widehat{\mathbf{D}}^{-1}\right) & =\sum^{K-1}_{k=1}\widehat{\mathcal{U}}_{Tk}=\sum^{K-1}_{k=1}\mathcal{U}_{T}\left(\mathbf{e}^{\prime}_{k}\mathbf{O}\left(\boldsymbol{\omega}\right)\widehat{\mathbf{D}}^{-1}\widehat{\mathbf{u}}_{t},\mathbf{E}^{\prime}_{k}\mathbf{O}\left(\boldsymbol{\omega}\right)\widehat{\mathbf{D}}^{-1}\widehat{\mathbf{u}}_{t}\right).
\end{align*}
Here $\widehat{\mathbf{u}}_{t}=\mathbf{y}_{t}-\widehat{\mathbf{A}}\mathbf{x}_{t}$,
where $\widehat{\mathbf{A}}$ is the OLS estimator of $\mathbf{A}_{0}$,
and $\widehat{\mathbf{D}}$ is the Cholesky factor of $\widehat{\boldsymbol{\Sigma}}_{\mathbf{u}}$.
Under Assumptions \ref{Ass-Red form four}--\ref{Ass-NGIn} and \ref{Ass-Red form mom VAR}--\ref{Ass-Inv Cmat VAR},
\[
\sqrt{T}\left(\widehat{\boldsymbol{\omega}}-\boldsymbol{\omega}_{0}\right)=-\mathbf{C}^{-1}_{0}\frac{1}{\sqrt{T}}\sum^{T}_{t=1}\mathbf{g}_{t}+o_{\mathbb{P}}\left(1\right)\rightarrow_{\mathcal{D}}\mathcal{N}\left(\mathbf{0},\mathbf{C}^{-1}_{0}\mathbf{B}_{0}\mathbf{C}^{-1}_{0}\right),
\]
where $\mathbf{C}_0$ is provided in (\ref{Eq-C0 M1}), while $\mathbf{g}_t$ and $\mathbf{B}_0$ are given in (\ref{Eq-g B0}).
\end{thm}

The proof of Theorem \ref{Th-Asy distCov} is provided in Appendix
\ref{App-Pr Theo 1}.
\begin{rem}
\label{Rm-Struct var} Three features of Theorem \ref{Th-Asy distCov}
are worth stressing. First, the estimation of the VAR slope coefficients
$\mathbf{A}$ does not affect the limit distribution of $\widehat{\boldsymbol{\omega}}$,
while the estimation of the whitening matrix $\ensuremath{\mathbf{D}^{-1}\left(\boldsymbol{\sigma}\right)}$
does, through $\mathbf{M}_{\boldsymbol{\sigma}}$. Second, $\mathbf{C}_{0}$
cannot be obtained by differentiating the sample criterion twice:
for scalar arguments, the second derivative of $\left|\cdot\right|$
is zero almost everywhere, while the Hessian of the population criterion
involves the values $\bar{f}_{k}$ at zero of the densities of $\varepsilon_{kt}-\varepsilon^{\star}_{kt}$
(see Lemma \ref{Lm-Hessian}); the same terms enter $\mathbf{M}_{\boldsymbol{\sigma}}$.
Third, $\mathbf{C}^{-1}_{0}\mathbf{B}_{0}\mathbf{C}^{-1}_{0}$ can
be estimated by plug-in: in the formulas of Lemma \ref{Lm-Hessian},
in (\ref{Eq_h1kj})--(\ref{Eq_h2kj}) and in (\ref{Eq-g B0}), $\boldsymbol{\omega}_{0}$
is replaced by $\widehat{\boldsymbol{\omega}}$, $\mathbf{D}_{0}$
by $\widehat{\mathbf{D}}$, $\mathbf{u}_{t}$ by $\widehat{\mathbf{u}}_{t}$,
$\boldsymbol{\varepsilon}_{t}$ by $\widehat{\boldsymbol{\varepsilon}}_{t}$,
expectations over independent copies by averages over distinct indices,
conditional expectations given $\mathbf{u}_{1}$ by averages over
distinct indices with the first one fixed at $t$, and $\bar{f}_{k}$
by a kernel estimator of the density of $\varepsilon_{kt}-\varepsilon^{\star}_{kt}$
at zero, computed from the differences $\widehat{\varepsilon}_{kt}-\widehat{\varepsilon}_{ks}$,
$t\neq s$. We do not prove the consistency of this estimator here.
\end{rem}

Theorem \ref{Th-Asy distCov gen} in Section \ref{App-Gen distCov}
is a version of Theorem \ref{Th-Asy distCov} stated in a more general
setting. The proof of Theorem \ref{Th-Asy distCov gen} is provided
in Appendix \ref{App-Pr Theo gen}.

The impact matrix $\boldsymbol{\Psi}_{0}$ is identified up to the post-multiplication by a signed permutation
matrix $\mathbf{\Lambda}\mathbf{P}$, where $\mathbf{P}$ is a permutation
matrix and $\mathbf{\Lambda}$ is a diagonal matrix with diagonal entries equal to $\pm1$. The choice of the signed permutation corresponds to the choice
of $\boldsymbol{\omega}_{0}$ in Assumption \ref{Ass-Omat VAR} (ii).
Given a specific choice $\widehat{\boldsymbol{\Lambda}}\widehat{\mathbf{P}}$
of the signed permutation matrix, we denote the estimated $\boldsymbol{\Psi}_{0}$
as 
\[
\widehat{\boldsymbol{\Psi}}_{T}=\widehat{\boldsymbol{\Gamma}}^{-1}_{T}\widehat{\boldsymbol{\Lambda}}\widehat{\mathbf{P}}
\]
where $\widehat{\boldsymbol{\Gamma}}_{T}\coloneqq\widehat{\mathbf{O}}\widehat{\mathbf{D}}^{-1}$.

We now give the joint asymptotic distribution of the estimators of
the VAR coefficients, of the variance of the errors and of the rotation,
and the asymptotic distribution of the estimated impact matrix. We
take $\widehat{\boldsymbol{\Lambda}}\widehat{\mathbf{P}}=\mathbf{I}_{K}$,
so that $\widehat{\boldsymbol{\Psi}}_{T}=\widehat{\mathbf{D}}\widehat{\mathbf{O}}^{\prime}$
estimates $\boldsymbol{\Psi}_{0}=\mathbf{D}_{0}\mathbf{O}^{\prime}_{0}$;
for a different signed permutation matrix, it is enough to post-multiply
$\widehat{\boldsymbol{\Psi}}_{T}$ and $\boldsymbol{\Psi}_{0}$ by
it. The asymptotic distribution of $\widehat{\boldsymbol{\Psi}}_{T}$
also involves the derivative of the inverse Cholesky factor with respect
to $\boldsymbol{\sigma}$ \citep[see][Section~3.7]{Luetkepohl-BOOK-2005},
\[
\mathbf{S}_{\boldsymbol{\sigma}}\coloneqq\left.\frac{\partial\mathrm{vec}\left(\mathbf{D}^{-1}\left(\boldsymbol{\sigma}\right)\right)}{\partial\boldsymbol{\sigma}^{\prime}}\right|_{\boldsymbol{\sigma}_{0}}=-\left(\mathbf{D}^{-1,\prime}_{0}\otimes\mathbf{D}^{-1}_{0}\right)\mathbf{L}^{\prime}_{K}\left\{ \mathbf{L}_{K}\left(\mathbf{I}_{K^{2}}+\mathbf{K}_{KK}\right)\left(\mathbf{D}_{0}\otimes\mathbf{I}_{K}\right)\mathbf{L}^{\prime}_{K}\right\} ^{-1},
\]
where $\mathbf{L}_{K}$ is the $\left(\nicefrac{K\left(K+1\right)}{2\times K^{2}}\right)$
elimination matrix, such that $\mathrm{vech}\left(\mathbf{M}\right)=\mathbf{L}_{K}\mathrm{vec}\left(\mathbf{M}\right)$,
and $\mathbf{K}_{KK}$ is the $\left(K^{2}\times K^{2}\right)$ commutation
matrix, such that $\mathbf{K}_{KK}\mathrm{vec}\left(\mathbf{M}\right)=\mathrm{vec}\left(\mathbf{M}^{\prime}\right)$,
for any $\left(K\times K\right)$ matrix $\mathbf{M}$.
\begin{cor}
\label{Cor-Joint} Let $\widehat{\boldsymbol{\alpha}}\coloneqq\mathrm{vec}\left(\widehat{\mathbf{A}}\right)$,
$\boldsymbol{\alpha}_{0}\coloneqq\mathrm{vec}\left(\mathbf{A}_{0}\right)$,
$\widehat{\boldsymbol{\sigma}}\coloneqq\mathrm{vech}\left(\widehat{\boldsymbol{\Sigma}}_{\mathbf{u}}\right)$
and $\boldsymbol{\Sigma}_{\mathbf{x}}\coloneqq\mathbb{E}\left[\mathbf{x}_{t}\mathbf{x}^{\prime}_{t}\right]$.
Under the assumptions of Theorem \ref{Th-Asy distCov}, 
\begin{equation}
\sqrt{T}\left[\begin{array}{c}
\widehat{\boldsymbol{\alpha}}-\boldsymbol{\alpha}_{0}\\
\widehat{\boldsymbol{\sigma}}-\boldsymbol{\sigma}_{0}\\
\widehat{\boldsymbol{\omega}}-\boldsymbol{\omega}_{0}
\end{array}\right]=\frac{1}{\sqrt{T}}\sum^{T}_{t=1}\left[\begin{array}{c}
\left(\boldsymbol{\Sigma}^{-1}_{\mathbf{x}}\otimes\mathbf{I}_{K}\right)\left(\mathbf{x}_{t}\otimes\mathbf{u}_{t}\right)\\
\mathrm{vech}\left(\mathbf{u}_{t}\mathbf{u}^{\prime}_{t}-\boldsymbol{\Sigma}_{\mathbf{u}}\right)\\
-\mathbf{C}^{-1}_{0}\mathbf{g}_{t}
\end{array}\right]+o_{\mathbb{P}}\left(1\right),\label{Eq-Joint lin}
\end{equation}
and the right-hand side converges in distribution to a centred normal
vector, whose variance is the variance of the summand. In particular,
$\widehat{\boldsymbol{\alpha}}$ is asymptotically independent of
$\left(\widehat{\boldsymbol{\sigma}},\widehat{\boldsymbol{\omega}}\right)$,
with asymptotic variance $\boldsymbol{\Sigma}^{-1}_{\mathbf{x}}\otimes\boldsymbol{\Sigma}_{\mathbf{u}}$,
and the asymptotic covariance of $\sqrt{T}\left(\widehat{\boldsymbol{\sigma}}-\boldsymbol{\sigma}_{0}\right)$
and $\sqrt{T}\left(\widehat{\boldsymbol{\omega}}-\boldsymbol{\omega}_{0}\right)$
is $-\mathbb{E}\left[\mathrm{vech}\left(\mathbf{u}_{t}\mathbf{u}^{\prime}_{t}-\boldsymbol{\Sigma}_{\mathbf{u}}\right)\mathbf{g}^{\prime}_{t}\right]\mathbf{C}^{-1}_{0}$.
Moreover, 
\[
\sqrt{T}\,\mathrm{vec}\left(\widehat{\boldsymbol{\Psi}}_{T}-\boldsymbol{\Psi}_{0}\right)=\frac{1}{\sqrt{T}}\sum^{T}_{t=1}\boldsymbol{\psi}_{t}+o_{\mathbb{P}}\left(1\right)\rightarrow_{\mathcal{D}}\mathcal{N}\left(\mathbf{0},\mathbb{E}\left[\boldsymbol{\psi}_{t}\boldsymbol{\psi}^{\prime}_{t}\right]\right),
\]
where 
\[
\boldsymbol{\psi}_{t}\coloneqq-\left(\boldsymbol{\Psi}^{\prime}_{0}\otimes\mathbf{D}_{0}\right)\mathbf{S}_{\boldsymbol{\sigma}}\mathrm{vech}\left(\mathbf{u}_{t}\mathbf{u}^{\prime}_{t}-\boldsymbol{\Sigma}_{\mathbf{u}}\right)-\left[\mathrm{vec}\left(\mathbf{D}_{0}\mathbf{O}^{\prime}_{10}\right),\dots,\mathrm{vec}\left(\mathbf{D}_{0}\mathbf{O}^{\prime}_{q_{\boldsymbol{\omega}}0}\right)\right]\mathbf{C}^{-1}_{0}\mathbf{g}_{t},
\]
$\mathbf{C}_0$ is provided in (\ref{Eq-C0 M1}) and $\mathbf{g}_t$ is given in (\ref{Eq-g B0}).
\end{cor}

The proof of Corollary \ref{Cor-Joint} is provided in Appendix \ref{App-Pr Cor}.
The second term of $\boldsymbol{\psi}_{t}$ is the contribution of
the estimation of $\boldsymbol{\omega}$; it is correlated with the
first one, because $\mathbf{g}_{t}$ contains $\mathbf{M}_{\boldsymbol{\sigma}}\mathrm{vech}\left(\mathbf{u}_{t}\mathbf{u}^{\prime}_{t}-\boldsymbol{\Sigma}_{\mathbf{u}}\right)$,
and neither term can be neglected in the asymptotic variance of $\widehat{\boldsymbol{\Psi}}_{T}$,
and hence of the impulse response functions. The asymptotic independence
of $\widehat{\boldsymbol{\alpha}}$ and $\left(\widehat{\boldsymbol{\sigma}},\widehat{\boldsymbol{\omega}}\right)$
relies on $\mathbb{E}\left[\mathbf{x}_{t}\right]=\mathbf{0}$: if
the VAR includes a constant, the two blocks are correlated through
$\mathbb{E}\left[\mathbf{u}_{t}\mathrm{vech}\left(\mathbf{u}_{t}\mathbf{u}^{\prime}_{t}\right)^{\prime}\right]$
and $\mathbb{E}\left[\mathbf{u}_{t}\mathbf{g}^{\prime}_{t}\right]$.

\section{Finite-sample properties of \emph{dCov}}\label{App-MC}

This section studies the finite-sample behaviour of the distCov estimator. We consider four questions:
\begin{enumerate}
\item whether the normal approximations of Theorem \ref{Th-Asy distCov}
and Corollary \ref{Cor-Joint} are accurate for the sample sizes of
macroeconomic applications;
\item whether the plug-in estimators of the asymptotic variances (Remark
\ref{Rm-Struct var} and Corollary \ref{Cor-Joint}) give confidence
intervals with the nominal coverage;
\item how much is lost if the estimation of the whitening matrix (the term
$\mathbf{M}_{\boldsymbol{\sigma}}$ in $\mathbf{g}_{t}$) or of $\boldsymbol{\omega}$
(the second term of $\boldsymbol{\psi}_{t}$) is neglected;
\item how the plug-in intervals compare with bootstrap intervals.
\end{enumerate}

\subsection{Data generating processes}\label{App-MC DGP}

The data generating process is a VAR model of order $P=1$ 
\begin{equation}
\mathbf{y}_{t}=\mathbf{A}_{0}\mathbf{y}_{t-1}+\boldsymbol{\Psi}_{0}\boldsymbol{\varepsilon}_{t},\qquad t=-199,\dots,T,\label{Eq-MC DGP}
\end{equation}
started at $\mathbf{y}_{-200}=\mathbf{0}$. The first $200$ observations
are discarded, so that $\mathbf{y}_{0}$ is approximately drawn from
the stationary distribution (Assumption \ref{Ass-RW_MA} (ii)), and
the sample is $\mathbf{y}_{0},\mathbf{y}_{1},\dots,\mathbf{y}_{T}$,
with $\mathbf{x}_{t}=\mathbf{y}_{t-1}$. The VAR has no constant.
For $K=2$ and $K=3$, respectively, 
\begin{align*}
\mathbf{A}_{0} & =\left[\begin{array}{cc}
0.5 & 0.1\\
0.2 & 0.4
\end{array}\right],\quad\boldsymbol{\Psi}_{0}=\left[\begin{array}{cc}
1 & 0.5\\
0.3 & 1
\end{array}\right],\\
\mathbf{A}_{0} & =\left[\begin{array}{ccc}
0.5 & 0.1 & 0\\
0.1 & 0.4 & 0.1\\
0 & 0.2 & 0.3
\end{array}\right],\quad\boldsymbol{\Psi}_{0}=\left[\begin{array}{ccc}
1 & 0.4 & 0.2\\
0.3 & 1 & 0.4\\
0.1 & 0.3 & 1
\end{array}\right].
\end{align*}
The eigenvalues of $\mathbf{A}_{0}$ are $0.6$ and $0.3$ for $K=2$,
and $0.586$, $0.425$ and $0.189$ for $K=3$, so that both processes
are stable. The determinants of $\boldsymbol{\Psi}_{0}$ are $0.85$
and $0.774$.

The components of $\boldsymbol{\varepsilon}_{t}$ are independent,
with zero mean and unit variance, and are drawn from the following
distributions:
\begin{itemize}
\item \emph{Normal}: $\varepsilon\sim\mathcal{N}\left(0,1\right)$;
\item \emph{Laplace}: density $f\left(x\right)=2^{-1/2}\exp\left(-2^{1/2}\left|x\right|\right)$;
skewness $0$, excess kurtosis $3$;
\item \emph{Student} $t_{\nu}$ with $\nu\in\left\{ 5,10\right\} $: $\varepsilon=\left\{ \left(\nu-2\right)/\nu\right\} ^{1/2}\tau$,
where $\tau$ has a Student's $t$ distribution with $\nu$ degrees
of freedom; skewness $0$, excess kurtosis $6/\left(\nu-4\right)$,
i.e.\ $6$ for $\nu=5$ and $1$ for $\nu=10$;
\item \emph{Gamma}: $\varepsilon=\left(G-2\right)/2^{1/2}$, where $G$
has density $g\exp\left(-g\right)$ on $\left(0,\infty\right)$; skewness
$2^{1/2}$, excess kurtosis $3$;
\item \emph{Bimodal}: $\varepsilon=0.9\,B+0.19^{1/2}Z$, where $B$ takes
the values $-1$ and $1$ with probability $1/2$ and $Z\sim\mathcal{N}\left(0,1\right)$
is independent of $B$; skewness $0$, excess kurtosis $-1.312$.
\end{itemize}
For $\nu=5$, $\mathbb{E}\left|\varepsilon\right|^{4+\eta}<\infty$
for $\eta<1$, so that Assumption \ref{Ass-Conv distCov VAR} holds.

We consider different designs, for the Monte Carlo experiment. For $K=2$: (Laplace, Laplace), $\left(t_{5},t_{5}\right)$, (Gamma, Gamma),
(Bimodal, Bimodal), (Normal, Laplace), $\left(t_{10},t_{10}\right)$. For $K=3$: (Laplace, Laplace, Laplace), (Laplace, Gamma, Bimodal), (Normal,
Laplace, $t_{5}$). In Tables \ref{Tab-MC design}--\ref{Tab-MC Cor}, a design is identified by its shocks, and a design with identical shocks by one distribution
only. Two designs contain a Gaussian shock, which is allowed by Assumption
\ref{Ass-NGIn} (ii). The $t_{10}$ design is close to the Gaussian
case.

The orthogonal matrix is parametrized by Givens angles. For $K=2$,
\[
\mathbf{O}\left(\omega\right)=\left[\begin{array}{cc}
\cos\omega & -\sin\omega\\
\sin\omega & \cos\omega
\end{array}\right],
\]
and, for $K=3$ and $\boldsymbol{\omega}=\left(\omega_{1},\omega_{2},\omega_{3}\right)^{\prime}\in\left(-\pi,\pi\right]\times\left[-\pi/2,\pi/2\right]\times\left(-\pi,\pi\right]$,
\[
\mathbf{O}\left(\boldsymbol{\omega}\right)=\left[\begin{array}{ccc}
\cos\omega_{1} & -\sin\omega_{1} & 0\\
\sin\omega_{1} & \cos\omega_{1} & 0\\
0 & 0 & 1
\end{array}\right]\left[\begin{array}{ccc}
\cos\omega_{2} & 0 & -\sin\omega_{2}\\
0 & 1 & 0\\
\sin\omega_{2} & 0 & \cos\omega_{2}
\end{array}\right]\left[\begin{array}{ccc}
1 & 0 & 0\\
0 & \cos\omega_{3} & -\sin\omega_{3}\\
0 & \sin\omega_{3} & \cos\omega_{3}
\end{array}\right].
\]
With $\boldsymbol{\Sigma}_{\mathbf{u}}=\boldsymbol{\Psi}_{0}\boldsymbol{\Psi}^{\prime}_{0}$
and $\mathbf{D}_{0}$ its lower triangular Cholesky factor, the true
value $\boldsymbol{\omega}_{0}$ solves $\mathbf{O}\left(\boldsymbol{\omega}_{0}\right)=\mathbf{O}_{0}=\boldsymbol{\Psi}^{-1}_{0}\mathbf{D}_{0}$.
Both determinants of $\boldsymbol{\Psi}_{0}$ are positive, so $\det\mathbf{O}_{0}=\det\mathbf{D}_{0}/\det\boldsymbol{\Psi}_{0}>0$
and $\mathbf{O}_{0}$ is a rotation, as the parametrization requires.
We obtain $\omega_{0}=0.4636$ for $K=2$ and $\boldsymbol{\omega}_{0}=\left(0.3805,0.1836,0.3242\right)^{\prime}$
for $K=3$.

For $K=2$, we take $T\in\left\{ 250,500,1000,2000\right\} $ with
$R=10{,}000$ replications ($R=4000$ for $T=2000$). For $K=3$, we
take $T\in\left\{ 250,500,1000\right\} $ with $R=5000$ replications
($R=3000$ for $T=1000$). In the design with a Gaussian shock and
$T=250$, the estimation failed in $4$ replications, which are discarded.

\subsection{Estimators}\label{App-MC Est}

In each replication, we compute 
\[
\widehat{\mathbf{A}}=\left(\sum^{T}_{t=1}\mathbf{y}_{t}\mathbf{x}^{\prime}_{t}\right)\left(\sum^{T}_{t=1}\mathbf{x}_{t}\mathbf{x}^{\prime}_{t}\right)^{-1},\qquad\widehat{\mathbf{u}}_{t}=\mathbf{y}_{t}-\widehat{\mathbf{A}}\mathbf{x}_{t},\qquad\widehat{\boldsymbol{\Sigma}}_{\mathbf{u}}=\frac{1}{T-KP}\sum^{T}_{t=1}\widehat{\mathbf{u}}_{t}\widehat{\mathbf{u}}^{\prime}_{t},
\]
$\widehat{\boldsymbol{\sigma}}=\mathrm{vech}\left(\widehat{\boldsymbol{\Sigma}}_{\mathbf{u}}\right)$,
the lower triangular Cholesky factor $\widehat{\mathbf{D}}=\mathbf{D}\left(\widehat{\boldsymbol{\sigma}}\right)$
of $\widehat{\boldsymbol{\Sigma}}_{\mathbf{u}}$, and 
\begin{equation}
\widehat{\boldsymbol{\omega}}=\underset{\boldsymbol{\omega}\in\Omega}{\arg\min}\;\mathcal{U}_{T}\left(\boldsymbol{\omega};\widehat{\boldsymbol{\sigma}},\widehat{\mathbf{A}}\right),\qquad\widehat{\boldsymbol{\Psi}}_{T}=\widehat{\mathbf{D}}\mathbf{O}\left(\widehat{\boldsymbol{\omega}}\right)^{\prime},\label{Eq-MC est}
\end{equation}
where $\mathcal{U}_{T}$ is the $U$-statistic (\ref{Eq-U_T}) summed
over $k=1,\dots,K-1$ (see Section \ref{Sec-Our Theo}). The estimator
of $\boldsymbol{\Psi}_{0}$ is the one of Corollary \ref{Cor-Joint},
i.e.\ $\widehat{\boldsymbol{\Lambda}}\widehat{\mathbf{P}}=\mathbf{I}_{K}$.

The set $\Omega$ must contain $\boldsymbol{\omega}_{0}$ in its interior
and no other $\boldsymbol{\omega}$ such that $\mathbf{O}\left(\boldsymbol{\omega}\right)=\boldsymbol{\Lambda}\mathbf{P}\mathbf{O}_{0}$
for a signed permutation matrix $\boldsymbol{\Lambda}\mathbf{P}$
(Assumption \ref{Ass-Omat VAR} (ii)).

For $K=2$, $\mathbf{O}\left(\omega+\pi/2\right)=\mathbf{O}\left(\pi/2\right)\mathbf{O}\left(\omega\right)$,
and $\mathbf{O}\left(\pi/2\right)$ is a signed permutation matrix.
Hence the matrices $\boldsymbol{\Lambda}\mathbf{P}\mathbf{O}_{0}$
with determinant $1$ correspond to $\omega_{0}+m\pi/2$, $m\in\mathbb{Z}$,
and we take $\Omega=\left[\omega_{0}-\pi/4,\omega_{0}+\pi/4\right]$.
The criterion is evaluated at the $25$ points $\omega_{0}+\left(i-12\right)\pi/48$,
for $i=0,\dots,24$. Then Brent's method with tolerance $10^{-7}$ is
applied on the interval between the two grid points adjacent to the
best one.

For $K=3$, we take 
\[
\Omega=\left\{ \boldsymbol{\omega}\in\left(-\pi,\pi\right]\times\left[-\frac{\pi}{2},\frac{\pi}{2}\right]\times\left(-\pi,\pi\right]:\left\Vert \mathbf{O}\left(\boldsymbol{\omega}\right)-\mathbf{O}_{0}\right\Vert _{F}\leq\left\Vert \mathbf{O}\left(\boldsymbol{\omega}\right)-\boldsymbol{\Lambda}\mathbf{P}\mathbf{O}_{0}\right\Vert _{F}\text{ for all }\boldsymbol{\Lambda}\mathbf{P}\right\} ,
\]
where $\boldsymbol{\Lambda}\mathbf{P}$ ranges over the signed permutation
matrices with determinant $1$. In words, $\Omega$ is the set of
rotations that are at least as close to $\mathbf{O}_{0}$ as to any
other matrix $\boldsymbol{\Lambda}\mathbf{P}\mathbf{O}_{0}$. For
a rotation $\mathbf{O}$, let $\pi\left(\mathbf{O}\right)\coloneqq\boldsymbol{\Lambda}\mathbf{P}\mathbf{O}$,
where $\boldsymbol{\Lambda}\mathbf{P}$ minimizes $\left\Vert \boldsymbol{\Lambda}\mathbf{P}\mathbf{O}-\mathbf{O}_{0}\right\Vert _{F}$
over the $24$ signed permutation matrices with determinant $1$.
Since $\left\Vert \boldsymbol{\Lambda}\mathbf{P}\mathbf{O}-\mathbf{O}_{0}\right\Vert _{F}=\left\Vert \mathbf{O}-\left(\boldsymbol{\Lambda}\mathbf{P}\right)^{\prime}\mathbf{O}_{0}\right\Vert _{F}$,
$\mathbf{O}\left(\boldsymbol{\omega}\right)\in\left\{ \mathbf{O}\left(\boldsymbol{\omega}^{\prime}\right):\boldsymbol{\omega}^{\prime}\in\Omega\right\} $
if and only if $\pi\left(\mathbf{O}\left(\boldsymbol{\omega}\right)\right)=\mathbf{O}\left(\boldsymbol{\omega}\right)$.
The minimization proceeds in three steps:
\begin{enumerate}
\item we draw a subsample of $\min\left\{ T,300\right\} $ residuals without
replacement. We evaluate the criterion on the subsample at $60$ points
drawn uniformly on $\left(-\pi,\pi\right]\times\left[-\pi/2,\pi/2\right]\times\left(-\pi,\pi\right]$,
and run the optimization algorithm from the $3$ best ones. Let $\boldsymbol{\omega}_{s}$
be the end point with the smallest criterion;
\item we replace $\boldsymbol{\omega}_{s}$ with the angles of $\pi\left(\mathbf{O}\left(\boldsymbol{\omega}_{s}\right)\right)$;
\item on the full sample, we run the optimization algorithm with the gradient $\mathcal{G}_{T}\left(\boldsymbol{\omega};\widehat{\boldsymbol{\sigma}},\widehat{\mathbf{A}}\right)$
from $\boldsymbol{\omega}_{0}$. We run it also from the point obtained
in step 2, unless each of its coordinates differs by less than $0.05$
from those of the end point already found. If an end point $\boldsymbol{\omega}$
is outside $\Omega$, it is replaced with the angles of $\pi\left(\mathbf{O}\left(\boldsymbol{\omega}\right)\right)$
and the routine is run once more. End points that are still outside $\Omega$
are discarded, and $\widehat{\boldsymbol{\omega}}$ is the remaining
end point with the smallest criterion.
\end{enumerate}
The starting point $\boldsymbol{\omega}_{0}$ is used only to reduce
the probability of missing the global minimum on $\Omega$; the choice
between the end points is based on the value of the criterion. The
restriction to $\Omega$ is necessary, because for $K\geq3$ the criterion
is not invariant to permutations of the components of $\boldsymbol{\varepsilon}_{t}$.
Indeed, $\mathcal{V}\left(\varepsilon_{1t},\left(\varepsilon_{2t},\varepsilon_{3t}\right)\right)+\mathcal{V}\left(\varepsilon_{2t},\varepsilon_{3t}\right)$
and $\mathcal{V}\left(\varepsilon_{2t},\left(\varepsilon_{1t},\varepsilon_{3t}\right)\right)+\mathcal{V}\left(\varepsilon_{1t},\varepsilon_{3t}\right)$
differ when the components are dependent. As a consequence, an unrestricted
minimization may converge to a local minimum near $\boldsymbol{\Lambda}\mathbf{P}\mathbf{O}_{0}$
for some $\boldsymbol{\Lambda}\mathbf{P}\neq\mathbf{I}_{3}$, and
then $\pi\left(\cdot\right)$ applied to it does not give a minimum
on $\Omega$.

For finite $T$, the criterion is a sum of products of absolute values
and norms. Hence it is continuous but not everywhere differentiable,
and it has small irregularities around its minimum. Different optimizers
stop at points that differ by about $10^{-3}$ for $T=1000$. This
is about $3\%$ of the standard deviation of $\widehat{\boldsymbol{\omega}}$,
and therefore negligible for the results below.

\subsection{Variance estimators}\label{App-MC Var}

\subsubsection{Plug-in variances}\label{SubSec-Plug var}
A plug-in estimator of an asymptotic variance
replaces, in its expression, the true values of the parameters by
their estimates and the expectations by sample averages. Let $\widehat{\mathbf{v}}_{t}=\widehat{\mathbf{D}}^{-1}\widehat{\mathbf{u}}_{t}$,
$\widehat{\boldsymbol{\varepsilon}}_{t}=\mathbf{O}\left(\widehat{\boldsymbol{\omega}}\right)\widehat{\mathbf{v}}_{t}$
and, for functions $\phi$ of two or three observations and $\phi_{1}$,
$\phi_{2}$ of two observations, 
\begin{align*}
\widehat{\mathbb{E}}_{2}\left[\phi\right] & \coloneqq\frac{1}{T\left(T-1\right)}\sum_{t\neq s}\phi\left(\widehat{\mathbf{u}}_{t},\widehat{\mathbf{u}}_{s}\right),\\
\widehat{\mathbb{E}}_{3}\left[\phi\right] & \coloneqq\frac{1}{T\left(T-1\right)\left(T-2\right)}\sum_{t,s,r\text{ distinct}}\phi\left(\widehat{\mathbf{u}}_{t},\widehat{\mathbf{u}}_{s},\widehat{\mathbf{u}}_{r}\right),\\
\widehat{\mathbb{E}}_{4}\left[\phi_{1},\phi_{2}\right] & \coloneqq\frac{1}{T\left(T-1\right)\left(T-2\right)\left(T-3\right)}\sum_{t,s,r,v\text{ distinct}}\phi_{1}\left(\widehat{\mathbf{u}}_{t},\widehat{\mathbf{u}}_{s}\right)\phi_{2}\left(\widehat{\mathbf{u}}_{r},\widehat{\mathbf{u}}_{v}\right).
\end{align*}
These are the averages over distinct indices of Remark \ref{Rm-Struct var}.
When they are computed at the true values, $\widehat{\mathbb{E}}_{2}$,
$\widehat{\mathbb{E}}_{3}$ and $\widehat{\mathbb{E}}_{4}$ are unbiased
for the expectations of $\phi\left(\mathbf{u}_{1},\mathbf{u}_{2}\right)$
and $\phi\left(\mathbf{u}_{1},\mathbf{u}_{2},\mathbf{u}_{3}\right)$
and for the product $\mathbb{E}\left[\phi_{1}\left(\mathbf{u}_{1},\mathbf{u}_{2}\right)\right]\mathbb{E}\left[\phi_{2}\left(\mathbf{u}_{1},\mathbf{u}_{2}\right)\right]$,
respectively. The product $\widehat{\mathbb{E}}_{2}\left[\phi_{1}\right]\widehat{\mathbb{E}}_{2}\left[\phi_{2}\right]$
is instead biased, by the covariance of the two averages. This bias
is of order $T^{-1}$, but it is not negligible: in the Laplace design
with $\boldsymbol{\Psi}_{0}=\mathbf{I}_{2}$ and $T=300$, it increases
the estimate of $\mathbf{C}_{0}=0.125$ by $0.022$ on average.

$\widehat{\mathbf{C}}_{0}$ is (\ref{Eq-Hessian}) with the following
replacements: $\boldsymbol{\omega}_{0}$, $\boldsymbol{\sigma}_{0}$,
$\mathbf{A}_{0}$, $\mathbf{O}_{j0}$, $\mathbf{v}_{t}$ and $\boldsymbol{\varepsilon}_{t}$
by $\widehat{\boldsymbol{\omega}}$, $\widehat{\boldsymbol{\sigma}}$,
$\widehat{\mathbf{A}}$, $\mathbf{O}_{j}\left(\widehat{\boldsymbol{\omega}}\right)$,
$\widehat{\mathbf{v}}_{t}$ and $\widehat{\boldsymbol{\varepsilon}}_{t}$;
expectations of functions of two and of three observations by $\widehat{\mathbb{E}}_{2}$
and $\widehat{\mathbb{E}}_{3}$; products of two expectations, such
as $\mathbb{E}\left[f_{1kj}\left(\mathbf{u}_{1},\mathbf{u}_{2}\right)f_{1k\ell}\left(\mathbf{u}_{1},\mathbf{u}_{2}\right)\right]\mathbb{E}\left|Y_{1}-Y_{2}\right|$,
by $\widehat{\mathbb{E}}_{4}$; and $\bar{f}_{k}$ by 
\begin{equation}
\widehat{\bar{f}}_{k}=\frac{1}{T\left(T-1\right)}\sum_{t\neq s}\frac{1}{h_{k}}\varphi\left(\frac{\widehat{\varepsilon}_{kt}-\widehat{\varepsilon}_{ks}}{h_{k}}\right),\qquad h_{k}=2^{1/2}\min\left\{ \widehat{s}_{k},\frac{\widehat{q}_{k}}{1.349}\right\} T^{-2/5},\label{Eq-MC fbar}
\end{equation}
where $\varphi$ is the standard normal density, and $\widehat{s}_{k}$
and $\widehat{q}_{k}$ are the standard deviation and the interquartile
range of $\widehat{\varepsilon}_{k1},\dots,\widehat{\varepsilon}_{kT}$.
Indeed, $\bar{f}_{k}$ is the density of $\varepsilon_{kt}-\varepsilon^{\star}_{kt}$
at zero. The factor $2^{1/2}$ adapts the scale to the difference
of two independent copies, and the exponent $-2/5$ makes the bias
$O\left(h^{2}_{k}\right)$ of order $o\left(T^{-1/2}\right)$ when the density of the shocks, namely $f_{\varepsilon_{k}}$, is smooth.

$\widehat{\mathbf{M}}_{\boldsymbol{\sigma}}$ is computed column by
column. Let $\widehat{\mathbf{S}}_{\boldsymbol{\sigma}}$ be $\mathbf{S}_{\boldsymbol{\sigma}}$
with $\widehat{\mathbf{D}}$ in place of $\mathbf{D}_{0}$, so that
the $c$-th column of $\widehat{\mathbf{S}}_{\boldsymbol{\sigma}}$
is the vectorization of $\left.\partial\mathbf{D}^{-1}\left(\boldsymbol{\sigma}\right)/\partial\sigma_{c}\right|_{\boldsymbol{\sigma}=\widehat{\boldsymbol{\sigma}}}$,
where $\sigma_{c}$ is the $c$-th component of $\boldsymbol{\sigma}$.
By Lemma \ref{Lm-Hessian} (iii) and the chain rule, the $j$-th entry
of the $c$-th column of $\widehat{\mathbf{M}}_{\boldsymbol{\sigma}}$
is the same estimate as $\left(\widehat{\mathbf{C}}_{0}\right)_{j\ell}$
above, with $\mathbf{O}\left(\widehat{\boldsymbol{\omega}}\right)\left(\left.\partial\mathbf{D}^{-1}\left(\boldsymbol{\sigma}\right)/\partial\sigma_{c}\right|_{\boldsymbol{\sigma}=\widehat{\boldsymbol{\sigma}}}\right)\left(\widehat{\mathbf{u}}_{t}-\widehat{\mathbf{u}}_{s}\right)$
in place of $\mathbf{O}_{\ell}\left(\widehat{\boldsymbol{\omega}}\right)\left(\widehat{\mathbf{v}}_{t}-\widehat{\mathbf{v}}_{s}\right)$.

$\mathbf{H}\left(\mathbf{u}_{t}\right)$ is estimated by the Hoeffding
projection of the sample gradient. Let $h_{j}$ be the kernel of degree
$4$ of the $j$-th component of the $U$-statistic $\mathcal{G}_{T}\left(\boldsymbol{\omega};\boldsymbol{\sigma},\mathbf{A}\right)$
(see the proof of Lemma \ref{Lm-Uproc}). Then 
\begin{equation}
\widehat{H}_{j}\left(\widehat{\mathbf{u}}_{t}\right)=\frac{1}{4\left(T-1\right)\left(T-2\right)\left(T-3\right)}\sum_{\left(t_{1},t_{2},t_{3},t_{4}\right)\ni t}h_{j}\left(\widehat{\mathbf{u}}_{t_{1}},\widehat{\mathbf{u}}_{t_{2}},\widehat{\mathbf{u}}_{t_{3}},\widehat{\mathbf{u}}_{t_{4}}\right)-\mathcal{G}_{Tj}\left(\widehat{\boldsymbol{\omega}};\widehat{\boldsymbol{\sigma}},\widehat{\mathbf{A}}\right),\label{Eq-MC Hhat}
\end{equation}
where the sum is over the ordered quadruples of distinct indices that
contain $t$, and the kernel is evaluated at $\left(\widehat{\boldsymbol{\omega}},\widehat{\boldsymbol{\sigma}},\widehat{\mathbf{A}}\right)$.
Each index belongs to $4\left(T-1\right)\left(T-2\right)\left(T-3\right)$
of the $T\left(T-1\right)\left(T-2\right)\left(T-3\right)$ quadruples,
so that the first term of (\ref{Eq-MC Hhat}) averages to $\mathcal{G}_{Tj}$
over $t$, and $\sum^{T}_{t=1}\widehat{H}_{j}\left(\widehat{\mathbf{u}}_{t}\right)=0$.

Finally, following (\ref{Eq-g B0}), Theorem \ref{Th-Asy distCov}
and Corollary \ref{Cor-Joint}, 
\begin{align*}
\widehat{\mathbf{g}}_{t} & =4\,\widehat{\mathbf{H}}\left(\widehat{\mathbf{u}}_{t}\right)+\widehat{\mathbf{M}}_{\boldsymbol{\sigma}}\mathrm{vech}\left(\widehat{\mathbf{u}}_{t}\widehat{\mathbf{u}}^{\prime}_{t}-\widehat{\boldsymbol{\Sigma}}_{\mathbf{u}}\right),\qquad\widehat{\mathbf{B}}_{0} =\frac{1}{T}\sum^{T}_{t=1}\widehat{\mathbf{g}}_{t}\widehat{\mathbf{g}}^{\prime}_{t},\qquad\widehat{\mathbf{V}}_{\boldsymbol{\omega}}=\widehat{\mathbf{C}}^{-1}_{0}\widehat{\mathbf{B}}_{0}\widehat{\mathbf{C}}^{-1}_{0},\\
\widehat{\boldsymbol{\psi}}_{t} & =-\left(\widehat{\boldsymbol{\Psi}}^{\prime}_{T}\otimes\widehat{\mathbf{D}}\right)\widehat{\mathbf{S}}_{\boldsymbol{\sigma}}\mathrm{vech}\left(\widehat{\mathbf{u}}_{t}\widehat{\mathbf{u}}^{\prime}_{t}-\widehat{\boldsymbol{\Sigma}}_{\mathbf{u}}\right) \\
  & \, \quad -\left[\mathrm{vec}\left(\widehat{\mathbf{D}}\mathbf{O}_{1}\left(\widehat{\boldsymbol{\omega}}\right)^{\prime}\right),\dots,\mathrm{vec}\left(\widehat{\mathbf{D}}\mathbf{O}_{q_{\boldsymbol{\omega}}}\left(\widehat{\boldsymbol{\omega}}\right)^{\prime}\right)\right]\widehat{\mathbf{C}}^{-1}_{0}\widehat{\mathbf{g}}_{t}, \qquad \widehat{\mathbf{V}}_{\boldsymbol{\Psi}}=\frac{1}{T}\sum^{T}_{t=1}\widehat{\boldsymbol{\psi}}_{t}\widehat{\boldsymbol{\psi}}^{\prime}_{t}.
\end{align*}
The variance of $\widehat{\boldsymbol{\alpha}}$ is estimated by $\widehat{\boldsymbol{\Sigma}}^{-1}_{\mathbf{x}}\otimes\widehat{\boldsymbol{\Sigma}}_{\mathbf{u}}$,
with $\widehat{\boldsymbol{\Sigma}}_{\mathbf{x}}=T^{-1}\sum^{T}_{t=1}\mathbf{x}_{t}\mathbf{x}^{\prime}_{t}$.

All the averages over pairs, triples and quadruples of distinct indices
are computed with $O\left(T^{2}\right)$ operations, by writing them
in terms of row sums and matrix-vector products of $\left(T\times T\right)$
matrices. For instance, for symmetric matrices $\left[a_{ts}\right]$
and $\left[b_{ts}\right]$ with zero diagonal, 
\begin{align*}
\sum_{t,s,r\text{ distinct}}a_{ts}b_{tr} & =\sum^{T}_{t=1}a_{t\cdot}b_{t\cdot}-\sum^{T}_{t=1}\sum^{T}_{s=1}a_{ts}b_{ts},\\
\sum_{t,s,r,v\text{ distinct}}a_{ts}b_{rv} & =\left(\sum^{T}_{t=1}a_{t\cdot}\right)\left(\sum^{T}_{t=1}b_{t\cdot}\right)-4\sum^{T}_{t=1}a_{t\cdot}b_{t\cdot}+2\sum^{T}_{t=1}\sum^{T}_{s=1}a_{ts}b_{ts},
\end{align*}
where $a_{t\cdot}=\sum^{T}_{s=1}a_{ts}$ and $b_{t\cdot}=\sum^{T}_{s=1}b_{ts}$.

\subsubsection{Simplified variances}\label{SubSec-Simp var}
To measure the effect of the estimation
of the whitening matrix and of $\boldsymbol{\omega}$, we also compute:
\begin{itemize}
\item $\widehat{\mathbf{V}}_{\boldsymbol{\omega}}$ with $\widehat{\mathbf{g}}_{t}$
replaced by $4\,\widehat{\mathbf{H}}\left(\widehat{\mathbf{u}}_{t}\right)$,
which treats $\mathbf{D}_{0}$ as known ($\mathbf{M}_{\boldsymbol{\sigma}}=\mathbf{0}$);
\item $\widehat{\mathbf{V}}_{\boldsymbol{\Psi}}$ with $\widehat{\boldsymbol{\psi}}_{t}$
replaced by its first term, which treats $\boldsymbol{\omega}_{0}$
as known.
\end{itemize}
Both are inconsistent unless the omitted terms are zero.

\subsubsection{Asymptotic variances}\label{SubSec-Asy var}
The asymptotic variances $\mathbf{V}_{\boldsymbol{\omega}}=\mathbf{C}^{-1}_{0}\mathbf{B}_{0}\mathbf{C}^{-1}_{0}$
and $\mathbf{V}_{\boldsymbol{\Psi}}=\mathbb{E}\left[\boldsymbol{\psi}_{t}\boldsymbol{\psi}^{\prime}_{t}\right]$
have no closed form and are computed by simulation, separately for
each design, at the true values $\left(\boldsymbol{\omega}_{0},\boldsymbol{\sigma}_{0},\mathbf{A}_{0}\right)$
and with the true errors $\mathbf{u}_{t}$.

$\mathbf{C}_{0}$ and $\mathbf{M}_{\boldsymbol{\sigma}}$ are the
averages of the estimators above, computed with $\bar{f}_{k}=\int_{\mathbb{R}}f^{2}_{\varepsilon_{k}}\left(x\right)\mathrm{d}x$
obtained by numerical integration, over $4000$ independent samples
of size $2500$ for $K=2$, and over $3000$ samples of size $1500$
for $K=3$. The resulting relative standard errors of the diagonal
entries of $\mathbf{C}_{0}$ are at most $1.3\%$, except in the $t_{10}$
design, where they reach $5.2\%$.

The average of $\widehat{\mathbf{H}}\left(\mathbf{u}_{t}\right)\widehat{\mathbf{H}}\left(\mathbf{u}_{t}\right)^{\prime}$
overestimates $\mathbb{E}\left[\mathbf{H}\left(\mathbf{u}_{t}\right)\mathbf{H}\left(\mathbf{u}_{t}\right)^{\prime}\right]$,
by the variance of the estimation error of $\widehat{\mathbf{H}}$.
To avoid this bias, $\mathbf{B}_{0}$ is computed as follows. For
each of $n$ evaluation points $\mathbf{u}_{1},\dots,\mathbf{u}_{n}$,
$\mathbf{H}\left(\mathbf{u}_{i}\right)$ is estimated twice, by (\ref{Eq-MC Hhat})
applied to $\mathbf{u}_{i}$ together with each of two independent
reference samples of size $n$. This gives $\widetilde{\mathbf{H}}^{\left(1\right)}\left(\mathbf{u}_{i}\right)$
and $\widetilde{\mathbf{H}}^{\left(2\right)}\left(\mathbf{u}_{i}\right)$,
which are conditionally independent given $\mathbf{u}_{i}$, with
conditional mean $\mathbf{H}\left(\mathbf{u}_{i}\right)$. Hence 
\[
\mathbb{E}\left[\widetilde{\mathbf{g}}^{\left(1\right)}_{i}\widetilde{\mathbf{g}}^{\left(2\right)\prime}_{i}\right]=\mathbf{B}_{0},\qquad\widetilde{\mathbf{g}}^{\left(m\right)}_{i}=4\,\widetilde{\mathbf{H}}^{\left(m\right)}\left(\mathbf{u}_{i}\right)+\mathbf{M}_{\boldsymbol{\sigma}}\mathrm{vech}\left(\mathbf{u}_{i}\mathbf{u}^{\prime}_{i}-\boldsymbol{\Sigma}_{\mathbf{u}}\right),
\]
and $\mathbf{B}_{0}$ is estimated by the average of the symmetrized
products over the evaluation points and over $2000$ (for $K=2$)
or $1500$ (for $K=3$) independent sets of samples, with $n=2500$
and $n=1500$. $\mathbf{V}_{\boldsymbol{\Psi}}$ and the asymptotic
covariance of $\widehat{\boldsymbol{\sigma}}$ and $\widehat{\boldsymbol{\omega}}$
(Corollary \ref{Cor-Joint}) are obtained in the same way. The relative
standard errors of the diagonal entries of $\mathbf{B}_{0}$, computed
from the variability across the sets, are at most $1.4\%$, except
in the $t_{10}$ design, where they reach $3.6\%$.

We checked this procedure in a case that is not one of the designs:
$K=2$, Laplace shocks and $\boldsymbol{\Psi}_{0}=\mathbf{I}_{2}$.
In this case, $\mathbf{C}_{0}=0.125$ can be computed exactly, and
$\mathbf{B}_{0}=0.01471$ (hence $\mathbf{V}_{\boldsymbol{\omega}}=0.9415$)
by numerical integration. Smaller versions of the procedure give values
that differ from these by less than two Monte Carlo standard errors.

\subsection{Bootstrap}\label{App-MC Boot}

We compare the plug-in intervals with intervals obtained by the recursive
residual bootstrap for VAR models \citep[see, e.g.,][]{kilian2017structural}.
Let $\bar{\mathbf{u}}=\frac{1}{T}\sum^{T}_{t=1}\widehat{\mathbf{u}}_{t}$.
For $b=1,\dots,B$:
\begin{enumerate}
\item draw $\tau_{1},\dots,\tau_{T}$ independently and uniformly from $\left\{ 1,\dots,T\right\} $,
and set $\mathbf{u}^{\star}_{t}=\widehat{\mathbf{u}}_{\tau_{t}}-\bar{\mathbf{u}}$;
\item set $\mathbf{y}^{\star}_{0}=\mathbf{y}_{0}$ and $\mathbf{y}^{\star}_{t}=\widehat{\mathbf{A}}\mathbf{y}^{\star}_{t-1}+\mathbf{u}^{\star}_{t}$,
$t=1,\dots,T$;
\item compute the estimators of Section \ref{App-MC Est} and the plug-in
variances of Section \ref{App-MC Var} on $\mathbf{y}^{\star}_{0},\dots,\mathbf{y}^{\star}_{T}$,
with $\Omega$ defined around $\widehat{\boldsymbol{\omega}}$ instead
of $\boldsymbol{\omega}_{0}$ (for $K=2$, $\Omega=\left[\widehat{\omega}-\pi/4,\widehat{\omega}+\pi/4\right]$;
for $K=3$, $\mathbf{O}\left(\widehat{\boldsymbol{\omega}}\right)$
replaces $\mathbf{O}_{0}$ in the definition of $\Omega$ and of $\pi\left(\cdot\right)$).
This gives $\widehat{\boldsymbol{\omega}}^{\star}_{b}$, $\widehat{\boldsymbol{\Psi}}^{\star}_{b}$,
$\widehat{\mathbf{V}}^{\star}_{\boldsymbol{\omega},b}$ and $\widehat{\mathbf{V}}^{\star}_{\boldsymbol{\Psi},b}$.
\end{enumerate}
Defining $\Omega$ around $\widehat{\boldsymbol{\omega}}$ means that
the bootstrap estimates are labelled consistently with $\widehat{\boldsymbol{\omega}}$.

Let $\theta$ be a component of $\boldsymbol{\omega}_{0}$ or of $\mathrm{vec}\left(\boldsymbol{\Psi}_{0}\right)$,
with estimator $\widehat{\theta}$, plug-in variance $\widehat{V}_{\theta}$
(the corresponding diagonal entry of $\widehat{\mathbf{V}}_{\boldsymbol{\omega}}$
or $\widehat{\mathbf{V}}_{\boldsymbol{\Psi}}$), bootstrap estimates
$\widehat{\theta}^{\star}_{b}$ and bootstrap variances $\widehat{V}^{\star}_{\theta,b}$.
Let $\bar{\theta}^{\star}=B^{-1}\sum^{B}_{b=1}\widehat{\theta}^{\star}_{b}$,
let $q^{\star}_{p}$ be the $\left(B+1\right)p$-th smallest of $\widehat{\theta}^{\star}_{1},\dots,\widehat{\theta}^{\star}_{B}$,
and let $c^{\star}$ be the $0.95\left(B+1\right)$-th smallest of
$\left|\widehat{\theta}^{\star}_{b}-\widehat{\theta}\right|/\left(\widehat{V}^{\star}_{\theta,b}/T\right)^{1/2}$,
$b=1,\dots,B$. We take $B=1999$, so that $\left(B+1\right)p$ is
an integer for $p=0.025$, $0.95$ and $0.975$ \citep{davidson2000bootstrap}.
The nominal $95\%$ intervals are: 
\begin{align}
\mathrm{PI} & :\;\widehat{\theta}\pm1.96\left(\widehat{V}_{\theta}/T\right)^{1/2}, & \mathrm{BS} & :\;\widehat{\theta}\pm1.96\left\{ \frac{1}{B-1}\sum^{B}_{b=1}\left(\widehat{\theta}^{\star}_{b}-\bar{\theta}^{\star}\right)^{2}\right\} ^{1/2},\nonumber \\
\mathrm{PC} & :\;\left[q^{\star}_{0.025},q^{\star}_{0.975}\right], & \mathrm{BT} & :\;\widehat{\theta}\pm c^{\star}\left(\widehat{V}_{\theta}/T\right)^{1/2}.\label{Eq-MC boot int}
\end{align}
These are, respectively, the plug-in interval, the normal interval
with bootstrap standard error, the percentile interval and the symmetric
bootstrap-$t$ interval \citep[see][]{Hall-BOOK-2013}.

For the Wald test of $\mathrm{vec}\left(\boldsymbol{\Psi}_{0}\right)$,
we compare the critical value $\chi^{2}_{K^{2}}\left(0.95\right)$
with the $0.95\left(B+1\right)$-th smallest of the bootstrap statistics
\[
W^{\star}_{b}=T\,\mathrm{vec}\left(\widehat{\boldsymbol{\Psi}}^{\star}_{b}-\widehat{\boldsymbol{\Psi}}_{T}\right)^{\prime}\left(\widehat{\mathbf{V}}^{\star}_{\boldsymbol{\Psi},b}\right)^{-1}\mathrm{vec}\left(\widehat{\boldsymbol{\Psi}}^{\star}_{b}-\widehat{\boldsymbol{\Psi}}_{T}\right).
\]

The bootstrap-$t$ interval uses the plug-in variance as a normalization.
It can therefore correct the excess dispersion of $\widehat{\boldsymbol{\omega}}$
documented below, when this dispersion is reproduced in the bootstrap
samples. The consistency of the bootstrap for the \emph{dCov} estimator
is not proved in this paper, and the comparison is purely numerical.
Each bootstrap sample requires a full estimation, including the plug-in
variances, so that a Monte Carlo replication with the bootstrap costs
about $B+1$ replications without it. For this reason, the bootstrap
is applied to the designs with $K=2$ and Laplace, $t_{5}$, Gamma
and (Normal, Laplace) shocks, with $T\in\left\{ 250,500\right\} $,
$R=5000$ replications and $B=1999$ bootstrap samples. These are
the designs and sample sizes in which the plug-in intervals and the
Wald test show the largest distortions.

\subsection{Performance measures}\label{App-MC Meas}

Let $\theta$ be a component of $\boldsymbol{\omega}_{0}$, of $\mathrm{vec}\left(\boldsymbol{\Psi}_{0}\right)$
or of $\boldsymbol{\alpha}_{0}$. For replication $r=1,\dots,R$,
let $\widehat{\theta}^{\left(r\right)}$ be its estimate and $\widehat{V}^{\left(r\right)}$
an estimate of its asymptotic variance $V$, i.e.\ of the corresponding
diagonal entry of $\mathbf{V}_{\boldsymbol{\omega}}$, $\mathbf{V}_{\boldsymbol{\Psi}}$
or $\boldsymbol{\Sigma}^{-1}_{\mathbf{x}}\otimes\boldsymbol{\Sigma}_{\mathbf{u}}$.
Let $\bar{\theta}=R^{-1}\sum^{R}_{r=1}\widehat{\theta}^{\left(r\right)}$,
and let $\widehat{q}_{p}$ be the empirical $p$-quantile of $\widehat{\theta}^{\left(1\right)},\dots,\widehat{\theta}^{\left(R\right)}$.
We report 
\begin{align}
\mathrm{Bias} & =\bar{\theta}-\theta_{0}, & s_{\mathrm{MC}} & =\sqrt{T}\left\{ \frac{1}{R-1}\sum^{R}_{r=1}\left(\widehat{\theta}^{\left(r\right)}-\bar{\theta}\right)^{2}\right\} ^{1/2},\label{Eq-MC bias}\\
s_{\mathrm{IQR}} & =\sqrt{T}\,\frac{\widehat{q}_{0.75}-\widehat{q}_{0.25}}{1.349}, & s_{\mathrm{A}} & =V^{1/2},\qquad s_{\mathrm{PI}}=\underset{r=1,\dots,R}{\mathrm{median}}\left(\widehat{V}^{\left(r\right)}\right)^{1/2}.\label{Eq-MC sPI}
\end{align}
$s_{\mathrm{MC}}$ is the Monte Carlo standard deviation of $\sqrt{T}\left(\widehat{\theta}-\theta_{0}\right)$.
$s_{\mathrm{IQR}}$ is a robust version of it: $1.349$ is the interquartile
range of the standard normal distribution, so that $s_{\mathrm{IQR}}$
and $s_{\mathrm{MC}}$ coincide for normal estimates, while $s_{\mathrm{IQR}}$
is not affected by a small number of extreme estimates. $s_{\mathrm{A}}$
is the asymptotic standard deviation and $s_{\mathrm{PI}}$ the median
plug-in standard deviation. We also report the ratios 
\begin{equation}
\rho=\frac{s^{2}_{\mathrm{MC}}}{s^{2}_{\mathrm{A}}},\qquad\rho_{\mathrm{IQR}}=\frac{s^{2}_{\mathrm{IQR}}}{s^{2}_{\mathrm{A}}},\label{Eq-MC ratio}
\end{equation}
which tend to $1$ under Theorem \ref{Th-Asy distCov} and Corollary
\ref{Cor-Joint}, and the coverage probability of the nominal $95\%$
interval based on a variance $V^{\left(r\right)}$, 
\begin{equation}
\mathrm{CP}=\frac{1}{R}\sum^{R}_{r=1}\mathsf{1}\left\{ \left|\widehat{\theta}^{\left(r\right)}-\theta_{0}\right|\leq1.96\left(\frac{V^{\left(r\right)}}{T}\right)^{1/2}\right\} ,\label{Eq-MC CP}
\end{equation}
where $\mathsf{1}\left\{ \cdot\right\} $ is the indicator function.
$V^{\left(r\right)}$ is the plug-in variance (subscript $\mathrm{PI}$),
a simplified variance (subscripts $\mathbf{M}_{\boldsymbol{\sigma}}=\mathbf{0}$
and $\boldsymbol{\omega}$), or the asymptotic variance $V$ (subscript
$\mathrm{A}$). The Monte Carlo standard error of a coverage probability
close to $0.95$ is $\left(0.95\times0.05/R\right)^{1/2}$, i.e.\ $0.22$,
$0.31$, $0.34$ and $0.40$ percentage points for $R=10000$, $5000$,
$4000$ and $3000$.

For the joint test of $\mathrm{vec}\left(\boldsymbol{\Psi}_{0}\right)$,
we report the rejection frequency 
\begin{align}
\mathrm{RF}_{\mathrm{W}} & =\frac{1}{R}\sum^{R}_{r=1}\mathsf{1}\left\{ W^{\left(r\right)}>\chi^{2}_{K^{2}}\left(0.95\right)\right\}, \\
\qquad W^{\left(r\right)} & =T\,\mathrm{vec}\left(\widehat{\boldsymbol{\Psi}}^{\left(r\right)}_{T}-\boldsymbol{\Psi}_{0}\right)^{\prime}\left(\widehat{\mathbf{V}}^{\left(r\right)}_{\boldsymbol{\Psi}}\right)^{-1}\mathrm{vec}\left(\widehat{\boldsymbol{\Psi}}^{\left(r\right)}_{T}-\boldsymbol{\Psi}_{0}\right),\label{Eq-MC Wald}
\end{align}
and the percentage of replications in which $\widehat{\mathbf{C}}_{0}$
is positive definite ($\mathrm{PD}$). A $\widehat{\mathbf{C}}_{0}$
that is not positive definite still gives a positive semidefinite
$\widehat{\mathbf{V}}_{\boldsymbol{\omega}}=\widehat{\mathbf{C}}^{-1}_{0}\widehat{\mathbf{B}}_{0}\widehat{\mathbf{C}}^{-1}_{0}$,
so that all the replications are used.

To check the joint distribution of Corollary \ref{Cor-Joint}, we
compute the Monte Carlo correlations $r_{\boldsymbol{\alpha}\boldsymbol{\omega},ij}$
between $\widehat{\alpha}_{i}$ and $\widehat{\omega}_{j}$, which
should be close to zero, and the discrepancies between the Monte Carlo
and the asymptotic covariances of $\widehat{\sigma}_{i}$ and $\widehat{\omega}_{j}$,
in correlation units: 
\begin{align}
r_{\boldsymbol{\alpha}\boldsymbol{\omega},ij} & =\frac{\widehat{\mathrm{Cov}}\left(\widehat{\alpha}_{i},\widehat{\omega}_{j}\right)}{\widehat{\mathrm{sd}}\left(\widehat{\alpha}_{i}\right)\widehat{\mathrm{sd}}\left(\widehat{\omega}_{j}\right)},\label{Eq-MC r}\\
\Delta_{\boldsymbol{\sigma}\boldsymbol{\omega},ij} & =\frac{\widehat{\mathrm{Cov}}\left(\widehat{\sigma}_{i},\widehat{\omega}_{j}\right)-T^{-1}\left(-\mathbb{E}\left[\mathrm{vech}\left(\mathbf{u}_{t}\mathbf{u}^{\prime}_{t}-\boldsymbol{\Sigma}_{\mathbf{u}}\right)\mathbf{g}^{\prime}_{t}\right]\mathbf{C}^{-1}_{0}\right)_{ij}}{\widehat{\mathrm{sd}}\left(\widehat{\sigma}_{i}\right)\widehat{\mathrm{sd}}\left(\widehat{\omega}_{j}\right)},\label{Eq-MC Delta}
\end{align}
where $\widehat{\mathrm{Cov}}$ and $\widehat{\mathrm{sd}}$ are computed
over the $R$ replications. If Corollary \ref{Cor-Joint} gives a
good approximation, both quantities are of the order of the Monte
Carlo error $R^{-1/2}$, and their maxima over $\left(i,j\right)$
are a few times $R^{-1/2}$.

\subsection{Results}\label{App-MC Res}
\subsubsection{Strength of identification}\label{SubSec-Strength id}
The analysis of the strength of idenfication is reported in Table \ref{Tab-MC design}.
\begin{table}[!htbp]
\centering{\footnotesize\caption{Characteristics of the designs: values of $\bar{f}_{k}$, eigenvalues
of $\mathbf{C}_{0}$, asymptotic standard deviations $\left(\mathbf{C}^{-1}_{0}\mathbf{B}_{0}\mathbf{C}^{-1}_{0}\right)^{1/2}_{jj}$
of the components of $\sqrt{T}\left(\widehat{\boldsymbol{\omega}}-\boldsymbol{\omega}_{0}\right)$,
and the same quantities computed with $\mathbf{M}_{\boldsymbol{\sigma}}=\mathbf{0}$.}
\label{Tab-MC design} }{\footnotesize{}%
\resizebox{\columnwidth}{!}{
\begin{tabular}{cllllV{\linewidth}}
\toprule 
{\footnotesize$K$} & {\footnotesize Shocks} & {\footnotesize$\bar{f}_{k}$} & {\footnotesize Eigenvalues of $\mathbf{C}_{0}$} & {\footnotesize Asymptotic s.d.} & \begin{cellvarwidth}[t]
{\footnotesize Asymptotic s.d.,}\\
{\footnotesize$\mathbf{M}_{\boldsymbol{\sigma}}=\mathbf{0}$}
\end{cellvarwidth}\tabularnewline
\midrule 
{\footnotesize 2} & {\footnotesize Laplace} & {\footnotesize 0.354, 0.354} & {\footnotesize 0.125} & {\footnotesize 1.08} & {\footnotesize 0.83}\tabularnewline
{\footnotesize 2} & {\footnotesize$t_{5}$} & {\footnotesize 0.322, 0.322} & {\footnotesize 0.033} & {\footnotesize 1.81} & {\footnotesize 1.61}\tabularnewline
{\footnotesize 2} & {\footnotesize Gamma} & {\footnotesize 0.354, 0.354} & {\footnotesize 0.376} & {\footnotesize 0.95} & {\footnotesize 0.64}\tabularnewline
{\footnotesize 2} & {\footnotesize Bimodal} & {\footnotesize 0.328, 0.328} & {\footnotesize 0.587} & {\footnotesize 0.58} & {\footnotesize 0.43}\tabularnewline
{\footnotesize 2} & {\footnotesize Normal, Laplace} & {\footnotesize 0.282, 0.354} & {\footnotesize 0.101} & {\footnotesize 1.54} & {\footnotesize 1.55}\tabularnewline
{\footnotesize 2} & {\footnotesize$t_{10}$} & {\footnotesize 0.296, 0.296} & {\footnotesize 0.007} & {\footnotesize 3.69} & {\footnotesize 3.65}\tabularnewline
{\footnotesize 3} & {\footnotesize Laplace} & {\footnotesize 0.354, 0.354, 0.354} & {\footnotesize 0.072, 0.084, 0.128} & {\footnotesize 1.10, 0.98, 1.08} & {\footnotesize 0.95, 0.92, 0.87}\tabularnewline
{\footnotesize 3} & {\footnotesize Laplace, Gamma, Bimodal} & {\footnotesize 0.354, 0.354, 0.328} & {\footnotesize 0.145, 0.211, 0.495} & {\footnotesize 1.02, 0.86, 0.83} & {\footnotesize 0.91, 1.05, 0.74}\tabularnewline
{\footnotesize 3} & {\footnotesize Normal, Laplace, $t_{5}$} & {\footnotesize 0.282, 0.354, 0.322} & {\footnotesize 0.019, 0.042, 0.083} & {\footnotesize 1.73, 2.43, 1.50} & {\footnotesize 2.02, 3.52, 1.73}\tabularnewline
\bottomrule 
\end{tabular}}
}
\end{table}

The precision of $\widehat{\boldsymbol{\omega}}$
is governed by the curvature $\mathbf{C}_{0}$ of the population criterion
at $\boldsymbol{\omega}_{0}$. For $K=2$,
$\mathbf{C}_{0}$ is $0.587$ in the Bimodal design, $0.376$ (Gamma),
$0.125$ (Laplace), $0.101$ (Normal, Laplace), $0.033$ ($t_{5}$)
and $0.007$ ($t_{10}$). The asymptotic standard deviation of $\sqrt{T}\left(\widehat{\omega}-\omega_{0}\right)$
moves in the opposite direction, from $0.58$ to $3.69$. For $K=3$,
the smallest eigenvalue of $\mathbf{C}_{0}$ is $0.145$ in the design
(Laplace, Gamma, Bimodal), $0.072$ in the Laplace design and $0.019$
in the design with a Gaussian shock.

The last column of Table \ref{Tab-MC design} shows that the estimation
of the whitening matrix matters. For $K=2$, setting $\mathbf{M}_{\boldsymbol{\sigma}}=\mathbf{0}$
reduces the asymptotic standard deviation from $1.08$ to $0.83$
(Laplace), from $0.95$ to $0.64$ (Gamma) and from $0.58$ to $0.43$
(Bimodal), while it changes it very little in the designs (Normal,
Laplace) and $t_{10}$. For $K=3$, setting $\mathbf{M}_{\boldsymbol{\sigma}}=\mathbf{0}$
can also increase the asymptotic standard deviations. In the design
(Normal, Laplace, $t_{5}$), they increase from $1.73$, $2.43$ and
$1.50$ to $2.02$, $3.52$ and $1.73$. This is possible because
$\mathbf{B}_{0}$ contains the covariance between $4\,\mathbf{H}\left(\mathbf{u}_{t}\right)$
and $\mathbf{M}_{\boldsymbol{\sigma}}\mathrm{vech}\left(\mathbf{u}_{t}\mathbf{u}^{\prime}_{t}-\boldsymbol{\Sigma}_{\mathbf{u}}\right)$,
which can be negative.

\subsubsection{Results for $\widehat{\omega}$ with $K=2$}\label{SubSec-Omega hat K2}
The outcomes for $\widehat{\omega}$ with $K=2$ are summarized in Table \ref{Tab-MC K2 omega}.
\begin{table}[!htbp]
\centering{\footnotesize\caption{Results of the finite-sample analysis for $\widehat{\omega}$, $K=2$.}
\label{Tab-MC K2 omega} }{\footnotesize{}%
\begin{tabular}{llrrrrrrrrr}
\toprule 
{\footnotesize Shocks} & {\footnotesize$T$} & {\footnotesize Bias} & {\footnotesize$s_{\mathrm{MC}}$} & {\footnotesize$s_{\mathrm{IQR}}$} & {\footnotesize$s_{\mathrm{A}}$} & {\footnotesize$s_{\mathrm{PI}}$} & {\footnotesize$\mathrm{CP}_{\mathrm{PI}}$} & {\footnotesize$\mathrm{CP}_{\mathbf{M}_{\boldsymbol{\sigma}}=\mathbf{0}}$} & {\footnotesize$\mathrm{CP}_{\mathrm{A}}$} & {\footnotesize$\mathrm{PD}$}\tabularnewline
\midrule 
\multirow{4}{*}{{\footnotesize Laplace}} & {\footnotesize 250} & {\footnotesize -0.0008} & {\footnotesize 1.82} & {\footnotesize 1.38} & {\footnotesize 1.08} & {\footnotesize 1.94} & {\footnotesize 92.3} & {\footnotesize 88.8} & {\footnotesize 84.7} & {\footnotesize 88.7}\tabularnewline
 & {\footnotesize 500} & {\footnotesize -0.0005} & {\footnotesize 1.28} & {\footnotesize 1.22} & {\footnotesize 1.08} & {\footnotesize 1.49} & {\footnotesize 94.7} & {\footnotesize 90.7} & {\footnotesize 91.0} & {\footnotesize 98.4}\tabularnewline
 & {\footnotesize 1000} & {\footnotesize 0.0002} & {\footnotesize 1.16} & {\footnotesize 1.15} & {\footnotesize 1.08} & {\footnotesize 1.28} & {\footnotesize 95.5} & {\footnotesize 90.1} & {\footnotesize 93.4} & {\footnotesize 100.0}\tabularnewline
 & {\footnotesize 2000} & {\footnotesize 0.0002} & {\footnotesize 1.13} & {\footnotesize 1.10} & {\footnotesize 1.08} & {\footnotesize 1.18} & {\footnotesize 95.2} & {\footnotesize 88.8} & {\footnotesize 93.7} & {\footnotesize 100.0}\tabularnewline
\midrule 
\multirow{4}{*}{{\footnotesize$t_{5}$}} & {\footnotesize 250} & {\footnotesize -0.0147} & {\footnotesize 4.25} & {\footnotesize 3.01} & {\footnotesize 1.81} & {\footnotesize 2.37} & {\footnotesize 74.3} & {\footnotesize 71.2} & {\footnotesize 71.0} & {\footnotesize 66.6}\tabularnewline
 & {\footnotesize 500} & {\footnotesize 0.0011} & {\footnotesize 3.29} & {\footnotesize 2.49} & {\footnotesize 1.81} & {\footnotesize 2.87} & {\footnotesize 86.1} & {\footnotesize 82.8} & {\footnotesize 82.1} & {\footnotesize 70.8}\tabularnewline
 & {\footnotesize 1000} & {\footnotesize 0.0001} & {\footnotesize 2.36} & {\footnotesize 2.18} & {\footnotesize 1.81} & {\footnotesize 2.87} & {\footnotesize 91.4} & {\footnotesize 88.6} & {\footnotesize 88.6} & {\footnotesize 81.4}\tabularnewline
 & {\footnotesize 2000} & {\footnotesize 0.0006} & {\footnotesize 2.02} & {\footnotesize 1.98} & {\footnotesize 1.81} & {\footnotesize 2.55} & {\footnotesize 93.7} & {\footnotesize 90.9} & {\footnotesize 92.5} & {\footnotesize 91.0}\tabularnewline
\midrule 
\multirow{4}{*}{{\footnotesize Gamma}} & {\footnotesize 250} & {\footnotesize 0.0013} & {\footnotesize 1.01} & {\footnotesize 0.99} & {\footnotesize 0.95} & {\footnotesize 1.08} & {\footnotesize 96.0} & {\footnotesize 88.5} & {\footnotesize 93.4} & {\footnotesize 100.0}\tabularnewline
 & {\footnotesize 500} & {\footnotesize 0.0005} & {\footnotesize 0.98} & {\footnotesize 0.97} & {\footnotesize 0.95} & {\footnotesize 1.01} & {\footnotesize 95.3} & {\footnotesize 85.6} & {\footnotesize 94.4} & {\footnotesize 100.0}\tabularnewline
 & {\footnotesize 1000} & {\footnotesize 0.0000} & {\footnotesize 0.97} & {\footnotesize 0.97} & {\footnotesize 0.95} & {\footnotesize 0.98} & {\footnotesize 95.3} & {\footnotesize 83.1} & {\footnotesize 94.7} & {\footnotesize 100.0}\tabularnewline
 & {\footnotesize 2000} & {\footnotesize 0.0002} & {\footnotesize 0.94} & {\footnotesize 0.91} & {\footnotesize 0.95} & {\footnotesize 0.96} & {\footnotesize 94.6} & {\footnotesize 82.6} & {\footnotesize 94.5} & {\footnotesize 100.0}\tabularnewline
\midrule 
\multirow{4}{*}{{\footnotesize Bimodal}} & {\footnotesize 250} & {\footnotesize 0.0000} & {\footnotesize 0.61} & {\footnotesize 0.61} & {\footnotesize 0.58} & {\footnotesize 0.67} & {\footnotesize 96.9} & {\footnotesize 92.5} & {\footnotesize 93.4} & {\footnotesize 100.0}\tabularnewline
 & {\footnotesize 500} & {\footnotesize -0.0004} & {\footnotesize 0.59} & {\footnotesize 0.58} & {\footnotesize 0.58} & {\footnotesize 0.62} & {\footnotesize 96.1} & {\footnotesize 90.0} & {\footnotesize 94.3} & {\footnotesize 100.0}\tabularnewline
 & {\footnotesize 1000} & {\footnotesize -0.0002} & {\footnotesize 0.58} & {\footnotesize 0.58} & {\footnotesize 0.58} & {\footnotesize 0.60} & {\footnotesize 95.6} & {\footnotesize 87.8} & {\footnotesize 94.8} & {\footnotesize 100.0}\tabularnewline
 & {\footnotesize 2000} & {\footnotesize 0.0003} & {\footnotesize 0.59} & {\footnotesize 0.59} & {\footnotesize 0.58} & {\footnotesize 0.59} & {\footnotesize 95.3} & {\footnotesize 86.4} & {\footnotesize 94.8} & {\footnotesize 100.0}\tabularnewline
\midrule 
\multirow{4}{*}{\begin{cellvarwidth}[t]
{\footnotesize Normal,}\\
{\footnotesize Laplace}
\end{cellvarwidth}} & {\footnotesize 250} & {\footnotesize -0.0030} & {\footnotesize 2.30} & {\footnotesize 1.89} & {\footnotesize 1.54} & {\footnotesize 2.33} & {\footnotesize 91.6} & {\footnotesize 91.2} & {\footnotesize 86.6} & {\footnotesize 80.5}\tabularnewline
 & {\footnotesize 500} & {\footnotesize -0.0002} & {\footnotesize 1.80} & {\footnotesize 1.71} & {\footnotesize 1.54} & {\footnotesize 1.99} & {\footnotesize 95.0} & {\footnotesize 94.4} & {\footnotesize 91.3} & {\footnotesize 94.5}\tabularnewline
 & {\footnotesize 1000} & {\footnotesize -0.0001} & {\footnotesize 1.63} & {\footnotesize 1.61} & {\footnotesize 1.54} & {\footnotesize 1.76} & {\footnotesize 95.3} & {\footnotesize 94.9} & {\footnotesize 93.5} & {\footnotesize 99.3}\tabularnewline
 & {\footnotesize 2000} & {\footnotesize -0.0001} & {\footnotesize 1.58} & {\footnotesize 1.62} & {\footnotesize 1.54} & {\footnotesize 1.66} & {\footnotesize 95.2} & {\footnotesize 95.1} & {\footnotesize 94.4} & {\footnotesize 100.0}\tabularnewline
\midrule 
\multirow{4}{*}{{\footnotesize$t_{10}$}} & {\footnotesize 250} & {\footnotesize -0.0201} & {\footnotesize 6.52} & {\footnotesize 7.21} & {\footnotesize 3.69} & {\footnotesize 1.92} & {\footnotesize 51.1} & {\footnotesize 49.9} & {\footnotesize 66.5} & {\footnotesize 65.8}\tabularnewline
 & {\footnotesize 500} & {\footnotesize -0.0149} & {\footnotesize 7.92} & {\footnotesize 7.00} & {\footnotesize 3.69} & {\footnotesize 1.97} & {\footnotesize 53.5} & {\footnotesize 52.0} & {\footnotesize 65.4} & {\footnotesize 63.6}\tabularnewline
 & {\footnotesize 1000} & {\footnotesize -0.0078} & {\footnotesize 8.06} & {\footnotesize 5.77} & {\footnotesize 3.69} & {\footnotesize 2.39} & {\footnotesize 62.5} & {\footnotesize 60.7} & {\footnotesize 73.7} & {\footnotesize 59.5}\tabularnewline
 & {\footnotesize 2000} & {\footnotesize -0.0045} & {\footnotesize 6.50} & {\footnotesize 4.89} & {\footnotesize 3.69} & {\footnotesize 3.11} & {\footnotesize 73.7} & {\footnotesize 72.0} & {\footnotesize 83.5} & {\footnotesize 58.9}\tabularnewline
\bottomrule 
\end{tabular}
}
\vspace{0.2cm}

\begin{minipage}{1\textwidth}
\footnotesize \emph{Notes}: Bias, $s_{\mathrm{MC}}$, $s_{\mathrm{IQR}}$, $s_{\mathrm{A}}$ and $s_{\mathrm{PI}}$ are defined in (\ref{Eq-MC bias})--(\ref{Eq-MC sPI}); $\mathrm{CP}_{\mathrm{PI}}$, $\mathrm{CP}_{\mathbf{M}_{\boldsymbol{\sigma}}=\mathbf{0}}$ and $\mathrm{CP}_{\mathrm{A}}$ are the coverage probabilities (\ref{Eq-MC CP}), in percentage points, of the intervals based on the plug-in variance, on the plug-in variance with $\mathbf{M}_{\boldsymbol{\sigma}}=\mathbf{0}$ and on the asymptotic
variance; $\mathrm{PD}$ is the percentage of replications in which $\widehat{\mathbf{C}}_{0}$ is positive definite.
\end{minipage}
\end{table}

The bias is negligible; its largest absolute value is $0.020$ ($t_{10}$,
$T=250$), which is about $5\%$ of the standard deviation $s_{\mathrm{MC}}/\sqrt{T}=0.41$
of $\widehat{\omega}$ in the same design.

When $\mathbf{C}_{0}$ is large (Gamma, Bimodal), $s_{\mathrm{MC}}$
exceeds $s_{\mathrm{A}}$ by at most $7\%$ already for $T=250$,
and the plug-in intervals cover between $94.6\%$ and $96.9\%$ of
the time.

When $\mathbf{C}_{0}$ is small, $s_{\mathrm{MC}}$ exceeds $s_{\mathrm{A}}$
for small $T$ and approaches it as $T$ increases: (i) Laplace: $s_{\mathrm{MC}}$ is $1.82$, $1.28$, $1.16$ and $1.13$ for $T=250$, $500$, $1000$ and $2000$, against $s_{\mathrm{A}}=1.08$; (ii) (Normal, Laplace): $s_{\mathrm{MC}}$ is $2.30$, $1.80$, $1.63$ and $1.58$, against $s_{\mathrm{A}}=1.54$; (iii) $t_{5}$: $s_{\mathrm{MC}}$ is $4.25$, $3.29$, $2.36$ and $2.02$, against $s_{\mathrm{A}}=1.81$.

For small $T$, $s_{\mathrm{IQR}}$ is smaller than $s_{\mathrm{MC}}$;
for instance, it is $1.38$ against $1.82$ in the Laplace design
with $T=250$. Hence part of the excess dispersion is due to a small
number of large deviations. A heuristic explanation follows from the
proof of Theorem \ref{Th-Asy distCov gen}. In finite samples, the
curvature of the sample criterion around $\boldsymbol{\omega}_{0}$
is a random matrix $\mathbf{C}_{T}$, with $\mathbf{C}_{T}-\mathbf{C}_{0}=O_{\mathbb{P}}\left(T^{-1/2}\right)$,
and $\sqrt{T}\left(\widehat{\boldsymbol{\omega}}-\boldsymbol{\omega}_{0}\right)$
behaves like $-\mathbf{C}^{-1}_{T}\sqrt{T}\mathbf{W}_{T}$ rather
than $-\mathbf{C}^{-1}_{0}\sqrt{T}\mathbf{W}_{T}$. When the variability
of $\mathbf{C}_{T}$ is not small with respect to $\mathbf{C}_{0}$,
the factor $\mathbf{C}^{-1}_{T}$ increases the dispersion. Indeed,
for $K=2$, $\mathbb{E}\left[\mathbf{C}^{-2}_{T}\right]>\mathbf{C}^{-2}_{0}$
by Jensen's inequality, whenever $\mathbf{C}_{T}$ is positive, with
mean $\mathbf{C}_{0}$ and positive variance. Now, the variability
of $\mathbf{C}_{T}$ is large. For instance, in the Laplace design
with $\boldsymbol{\Psi}_{0}=\mathbf{I}_{2}$ (for which $\mathbf{C}_{0}=0.125$),
the standard deviation of the plug-in estimator of $\mathbf{C}_{0}$,
computed at the true values, is about $0.05$ for $T=500$ and $0.04$
for $T=1000$. The same mechanism explains why $\widehat{\mathbf{C}}_{0}$
is not always positive definite (column $\mathrm{PD}$).

The median plug-in standard deviation $s_{\mathrm{PI}}$ is larger
than $s_{\mathrm{A}}$ in all the designs except $t_{10}$. Moreover,
it is close to $s_{\mathrm{MC}}$, or larger, except in the $t_{5}$
design with $T\leq500$. Consequently, for small $T$ the plug-in
intervals cover better than the intervals based on the asymptotic
variance. For $T=250$, they cover $92.3\%$ of the time against $84.7\%$
(Laplace), and $91.6\%$ against $86.6\%$ (Normal, Laplace). This
agrees with the fact that $\widehat{\mathbf{C}}_{0}$, evaluated at
$\widehat{\boldsymbol{\omega}}$, reflects the curvature of the sample
criterion. For $T\geq500$, the plug-in intervals cover between $94.6\%$
and $96.1\%$ of the time in all the designs except $t_{5}$ and $t_{10}$.
In the $t_{5}$ design, their coverage is $74.3\%$, $86.1\%$, $91.4\%$
and $93.7\%$ for $T=250$, $500$, $1000$ and $2000$. In the $t_{10}$
design, identification is weak ($\mathbf{C}_{0}=0.007$). There, the
estimator is very dispersed ($s_{\mathrm{MC}}$ between $6.50$ and
$8.06$, against $s_{\mathrm{A}}=3.69$), $\widehat{\mathbf{C}}_{0}$
is positive definite in only $59\%$--$66\%$ of the replications,
and the plug-in intervals cover at most $73.7\%$ of the time.

The intervals that neglect the estimation of the whitening matrix
($\mathbf{M}_{\boldsymbol{\sigma}}=\mathbf{0}$) undercover, and the
undercoverage does not disappear as $T$ increases. For $T=2000$,
they cover $88.8\%$ (Laplace), $90.9\%$ ($t_{5}$), $82.6\%$ (Gamma)
and $86.4\%$ (Bimodal) of the time. As expected from Table \ref{Tab-MC design},
they are accurate in the design (Normal, Laplace), where $\mathbf{M}_{\boldsymbol{\sigma}}$
has almost no effect on the asymptotic variance.

\subsubsection{Results for $\widehat{\boldsymbol{\Psi}}_{T}$ with $K=2$}\label{SubSec-MC K2 Psi}
Table \ref{Tab-MC K2 Psi} shows the output for $\widehat{\boldsymbol{\Psi}}_{T}$ with $K=2$.
\begin{table}[!htbp]
\centering{\footnotesize\caption{Results of the finite-sample analysis for $\widehat{\boldsymbol{\Psi}}_{T}$, $K=2$.}
\label{Tab-MC K2 Psi} }{\footnotesize{}%
\begin{tabular}{llrrrrrrrr}
\toprule 
{\footnotesize Shocks} & {\footnotesize$T$} & {\footnotesize$\bar{\rho}$} & {\footnotesize$\bar{\rho}_{\mathrm{IQR}}$} & {\footnotesize$\overline{\mathrm{CP}}_{\mathrm{PI}}$} & {\footnotesize$\min\mathrm{CP}_{\mathrm{PI}}$} & {\footnotesize$\overline{\mathrm{CP}}_{\boldsymbol{\omega}}$} & {\footnotesize$\min\mathrm{CP}_{\boldsymbol{\omega}}$} & {\footnotesize$\overline{\mathrm{CP}}_{\mathrm{A}}$} & {\footnotesize$\mathrm{RF}_{\mathrm{W}}$}\tabularnewline
\midrule 
\multirow{4}{*}{{\footnotesize Laplace}} & {\footnotesize 250} & {\footnotesize 2.01} & {\footnotesize 1.35} & {\footnotesize 93.5} & {\footnotesize 92.4} & {\footnotesize 74.8} & {\footnotesize 49.8} & {\footnotesize 88.8} & {\footnotesize 16.8}\tabularnewline
 & {\footnotesize 500} & {\footnotesize 1.22} & {\footnotesize 1.14} & {\footnotesize 95.2} & {\footnotesize 94.7} & {\footnotesize 79.2} & {\footnotesize 55.2} & {\footnotesize 92.6} & {\footnotesize 11.2}\tabularnewline
 & {\footnotesize 1000} & {\footnotesize 1.08} & {\footnotesize 1.06} & {\footnotesize 95.3} & {\footnotesize 94.7} & {\footnotesize 81.8} & {\footnotesize 59.5} & {\footnotesize 94.1} & {\footnotesize 8.1}\tabularnewline
 & {\footnotesize 2000} & {\footnotesize 1.04} & {\footnotesize 1.05} & {\footnotesize 95.4} & {\footnotesize 95.2} & {\footnotesize 82.5} & {\footnotesize 59.7} & {\footnotesize 94.6} & {\footnotesize 6.5}\tabularnewline
\midrule 
\multirow{4}{*}{{\footnotesize$t_{5}$}} & {\footnotesize 250} & {\footnotesize 3.68} & {\footnotesize 1.98} & {\footnotesize 79.9} & {\footnotesize 73.9} & {\footnotesize 54.5} & {\footnotesize 27.2} & {\footnotesize 78.7} & {\footnotesize 36.6}\tabularnewline
 & {\footnotesize 500} & {\footnotesize 2.38} & {\footnotesize 1.44} & {\footnotesize 88.7} & {\footnotesize 85.6} & {\footnotesize 60.7} & {\footnotesize 31.9} & {\footnotesize 86.8} & {\footnotesize 23.8}\tabularnewline
 & {\footnotesize 1000} & {\footnotesize 1.42} & {\footnotesize 1.20} & {\footnotesize 93.2} & {\footnotesize 91.6} & {\footnotesize 65.8} & {\footnotesize 37.0} & {\footnotesize 91.4} & {\footnotesize 15.4}\tabularnewline
 & {\footnotesize 2000} & {\footnotesize 1.16} & {\footnotesize 1.07} & {\footnotesize 94.7} & {\footnotesize 93.5} & {\footnotesize 69.1} & {\footnotesize 41.0} & {\footnotesize 93.6} & {\footnotesize 11.8}\tabularnewline
\midrule 
\multirow{4}{*}{{\footnotesize Gamma}} & {\footnotesize 250} & {\footnotesize 1.06} & {\footnotesize 1.03} & {\footnotesize 94.9} & {\footnotesize 92.4} & {\footnotesize 82.3} & {\footnotesize 62.8} & {\footnotesize 94.4} & {\footnotesize 12.5}\tabularnewline
 & {\footnotesize 500} & {\footnotesize 1.03} & {\footnotesize 1.00} & {\footnotesize 94.6} & {\footnotesize 93.0} & {\footnotesize 84.1} & {\footnotesize 65.4} & {\footnotesize 94.6} & {\footnotesize 9.0}\tabularnewline
 & {\footnotesize 1000} & {\footnotesize 1.03} & {\footnotesize 1.02} & {\footnotesize 94.6} & {\footnotesize 93.6} & {\footnotesize 84.8} & {\footnotesize 66.3} & {\footnotesize 94.7} & {\footnotesize 7.3}\tabularnewline
 & {\footnotesize 2000} & {\footnotesize 1.02} & {\footnotesize 1.00} & {\footnotesize 94.7} & {\footnotesize 93.8} & {\footnotesize 86.1} & {\footnotesize 69.1} & {\footnotesize 94.6} & {\footnotesize 6.8}\tabularnewline
\midrule 
\multirow{4}{*}{{\footnotesize Bimodal}} & {\footnotesize 250} & {\footnotesize 1.07} & {\footnotesize 1.06} & {\footnotesize 95.8} & {\footnotesize 95.1} & {\footnotesize 82.9} & {\footnotesize 52.6} & {\footnotesize 94.1} & {\footnotesize 4.9}\tabularnewline
 & {\footnotesize 500} & {\footnotesize 1.02} & {\footnotesize 1.01} & {\footnotesize 95.6} & {\footnotesize 95.0} & {\footnotesize 83.5} & {\footnotesize 53.6} & {\footnotesize 94.7} & {\footnotesize 4.6}\tabularnewline
 & {\footnotesize 1000} & {\footnotesize 1.00} & {\footnotesize 1.00} & {\footnotesize 95.4} & {\footnotesize 95.2} & {\footnotesize 84.1} & {\footnotesize 54.5} & {\footnotesize 95.1} & {\footnotesize 5.1}\tabularnewline
 & {\footnotesize 2000} & {\footnotesize 1.02} & {\footnotesize 1.00} & {\footnotesize 95.0} & {\footnotesize 94.8} & {\footnotesize 83.9} & {\footnotesize 54.1} & {\footnotesize 94.7} & {\footnotesize 4.5}\tabularnewline
\midrule 
\multirow{4}{*}{\begin{cellvarwidth}[t]
{\footnotesize Normal,}\\
{\footnotesize Laplace}
\end{cellvarwidth}} & {\footnotesize 250} & {\footnotesize 1.97} & {\footnotesize 1.37} & {\footnotesize 92.8} & {\footnotesize 91.1} & {\footnotesize 65.5} & {\footnotesize 28.2} & {\footnotesize 88.3} & {\footnotesize 13.8}\tabularnewline
 & {\footnotesize 500} & {\footnotesize 1.29} & {\footnotesize 1.19} & {\footnotesize 95.0} & {\footnotesize 93.9} & {\footnotesize 69.4} & {\footnotesize 30.2} & {\footnotesize 92.0} & {\footnotesize 8.8}\tabularnewline
 & {\footnotesize 1000} & {\footnotesize 1.11} & {\footnotesize 1.08} & {\footnotesize 95.3} & {\footnotesize 94.5} & {\footnotesize 71.8} & {\footnotesize 31.9} & {\footnotesize 93.8} & {\footnotesize 7.1}\tabularnewline
 & {\footnotesize 2000} & {\footnotesize 1.05} & {\footnotesize 1.05} & {\footnotesize 95.2} & {\footnotesize 94.9} & {\footnotesize 72.7} & {\footnotesize 32.0} & {\footnotesize 94.5} & {\footnotesize 5.7}\tabularnewline
\midrule 
\multirow{4}{*}{{\footnotesize$t_{10}$}} & {\footnotesize 250} & {\footnotesize 2.90} & {\footnotesize 3.03} & {\footnotesize 61.1} & {\footnotesize 50.1} & {\footnotesize 34.5} & {\footnotesize 9.4} & {\footnotesize 74.1} & {\footnotesize 55.9}\tabularnewline
 & {\footnotesize 500} & {\footnotesize 4.32} & {\footnotesize 2.98} & {\footnotesize 61.5} & {\footnotesize 52.7} & {\footnotesize 33.9} & {\footnotesize 10.4} & {\footnotesize 72.5} & {\footnotesize 50.7}\tabularnewline
 & {\footnotesize 1000} & {\footnotesize 4.56} & {\footnotesize 2.18} & {\footnotesize 68.1} & {\footnotesize 62.1} & {\footnotesize 35.3} & {\footnotesize 11.7} & {\footnotesize 78.5} & {\footnotesize 40.6}\tabularnewline
 & {\footnotesize 2000} & {\footnotesize 3.01} & {\footnotesize 1.61} & {\footnotesize 77.5} & {\footnotesize 73.9} & {\footnotesize 38.5} & {\footnotesize 13.5} & {\footnotesize 85.2} & {\footnotesize 28.5}\tabularnewline
\bottomrule 
\end{tabular}
}
\vspace{0.2cm}

\begin{minipage}{1\textwidth}
\footnotesize \emph{Notes}: $\bar{\rho}$
and $\bar{\rho}_{\mathrm{IQR}}$ are the averages over the $K^{2}$
entries of $\boldsymbol{\Psi}_{0}$ of the ratios (\ref{Eq-MC ratio});
$\overline{\mathrm{CP}}$ and $\min\mathrm{CP}$ are the average and
the minimum over the entries of the coverage probabilities (\ref{Eq-MC CP}),
in percentage points, of the intervals based on the plug-in variance
of Corollary \ref{Cor-Joint} (subscript $\mathrm{PI}$), on its first
term only (subscript $\boldsymbol{\omega}$, i.e.\ $\boldsymbol{\omega}$
treated as known) and on the asymptotic variance (subscript $\mathrm{A}$);
$\mathrm{RF}_{\mathrm{W}}$ is the rejection frequency (\ref{Eq-MC Wald}),
in percentage points, of the Wald test of nominal size $5\%$.
\end{minipage}

\end{table}

The ratios $\bar{\rho}$ approach $1$
as $T$ increases, for instance from $2.01$ to $1.04$ (Laplace)
and from $3.68$ to $1.16$ ($t_{5}$). They are smaller than the
corresponding ratios for $\widehat{\omega}$, because $\widehat{\boldsymbol{\Psi}}_{T}$
also depends on $\widehat{\mathbf{D}}$, whose distribution is closer
to the normal one. For $T\geq500$, in all the designs except $t_{5}$
and $t_{10}$, the average coverage of the plug-in intervals is between
$94.6\%$ and $95.6\%$, and the minimum coverage over the entries
is at least $93.0\%$. In the $t_{5}$ design, the average coverage
is $79.9\%$, $88.7\%$, $93.2\%$ and $94.7\%$ for $T=250$, $500$,
$1000$ and $2000$.

The intervals that treat $\boldsymbol{\omega}$ as known undercover
severely, and the undercoverage does not disappear as $T$ increases.
Excluding the $t_{10}$ design, their average coverage is between
$54.5\%$ and $86.1\%$, and their minimum coverage over the entries
is between $27.2\%$ and $69.1\%$. In all the designs and for all
$T$, the minimum is attained at the entry $\left(1,2\right)$. Since
$\mathbf{D}_{0}$ is lower triangular, this entry is $\left(\mathbf{D}_{0}\right)_{11}\sin\omega_{0}$,
so that its variability comes mainly from $\widehat{\omega}$. This
confirms that the second term of $\boldsymbol{\psi}_{t}$ in Corollary
\ref{Cor-Joint} cannot be omitted.

The Wald test is oversized for small $T$: its rejection frequency
is $16.8\%$ (Laplace) and $36.6\%$ ($t_{5}$) for $T=250$. It approaches
$5\%$ as $T$ increases: for $T=2000$, it is $6.5\%$, $11.8\%$,
$6.8\%$, $4.5\%$ and $5.7\%$ in the first five designs. In the
Bimodal design, it is close to $5\%$ for all $T$.

\subsubsection{Results for $K=3$}\label{SubSec-MC K3}
For $K=3$ (Tables \ref{Tab-MC K3 omega} and \ref{Tab-MC K3 Psi}), the conclusions are similar.
\begin{table}[!htbp]
\centering{\footnotesize\caption{Results of the finite-sample analysis for $\widehat{\boldsymbol{\omega}}$, $K=3$.}
\label{Tab-MC K3 omega} }{\footnotesize{}%
\begin{tabular}{llrrrrrrrr}
\toprule 
{\footnotesize Shocks} & {\footnotesize$T$} & {\footnotesize$\bar{\rho}$} & {\footnotesize$\bar{\rho}_{\mathrm{IQR}}$} & {\footnotesize$\overline{s_{\mathrm{PI}}/s_{\mathrm{A}}}$} & {\footnotesize$\overline{\mathrm{CP}}_{\mathrm{PI}}$} & {\footnotesize$\min\mathrm{CP}_{\mathrm{PI}}$} & {\footnotesize$\overline{\mathrm{CP}}_{\mathbf{M}_{\boldsymbol{\sigma}}=\mathbf{0}}$} & {\footnotesize$\overline{\mathrm{CP}}_{\mathrm{A}}$} & {\footnotesize$\mathrm{PD}$}\tabularnewline
\midrule 
\multirow{3}{*}{{\footnotesize Laplace}} & {\footnotesize 250} & {\footnotesize 5.70} & {\footnotesize 2.31} & {\footnotesize 3.36} & {\footnotesize 94.3} & {\footnotesize 93.6} & {\footnotesize 92.9} & {\footnotesize 76.2} & {\footnotesize 52.3}\tabularnewline
 & {\footnotesize 500} & {\footnotesize 1.80} & {\footnotesize 1.45} & {\footnotesize 1.98} & {\footnotesize 97.5} & {\footnotesize 97.3} & {\footnotesize 95.9} & {\footnotesize 88.1} & {\footnotesize 91.8}\tabularnewline
 & {\footnotesize 1000} & {\footnotesize 1.26} & {\footnotesize 1.19} & {\footnotesize 1.35} & {\footnotesize 96.6} & {\footnotesize 96.2} & {\footnotesize 94.5} & {\footnotesize 91.6} & {\footnotesize 99.9}\tabularnewline
\midrule 
\multirow{3}{*}{\begin{cellvarwidth}[t]
{\footnotesize Laplace,}\\
{\footnotesize Gamma,}\\
{\footnotesize Bimodal}
\end{cellvarwidth}} & {\footnotesize 250} & {\footnotesize 1.34} & {\footnotesize 1.24} & {\footnotesize 1.45} & {\footnotesize 97.5} & {\footnotesize 97.2} & {\footnotesize 97.6} & {\footnotesize 91.2} & {\footnotesize 98.2}\tabularnewline
 & {\footnotesize 500} & {\footnotesize 1.16} & {\footnotesize 1.13} & {\footnotesize 1.18} & {\footnotesize 96.2} & {\footnotesize 95.8} & {\footnotesize 96.1} & {\footnotesize 93.0} & {\footnotesize 100.0}\tabularnewline
 & {\footnotesize 1000} & {\footnotesize 1.09} & {\footnotesize 1.06} & {\footnotesize 1.08} & {\footnotesize 95.6} & {\footnotesize 94.8} & {\footnotesize 95.4} & {\footnotesize 94.0} & {\footnotesize 100.0}\tabularnewline
\midrule 
\multirow{3}{*}{\begin{cellvarwidth}[t]
{\footnotesize Normal,}\\
{\footnotesize Laplace,}\\
{\footnotesize$t_{5}$}
\end{cellvarwidth}} & {\footnotesize 250} & {\footnotesize 3.78} & {\footnotesize 2.15} & {\footnotesize 2.24} & {\footnotesize 90.5} & {\footnotesize 88.0} & {\footnotesize 90.5} & {\footnotesize 76.2} & {\footnotesize 18.5}\tabularnewline
 & {\footnotesize 500} & {\footnotesize 2.26} & {\footnotesize 1.56} & {\footnotesize 2.25} & {\footnotesize 95.3} & {\footnotesize 92.6} & {\footnotesize 95.4} & {\footnotesize 84.7} & {\footnotesize 37.2}\tabularnewline
 & {\footnotesize 1000} & {\footnotesize 1.48} & {\footnotesize 1.23} & {\footnotesize 1.93} & {\footnotesize 96.9} & {\footnotesize 95.6} & {\footnotesize 97.5} & {\footnotesize 90.2} & {\footnotesize 65.4}\tabularnewline
\bottomrule 
\end{tabular}
}
\vspace{0.2cm}

\begin{minipage}{1\textwidth}
\footnotesize \emph{Notes}: Averages (bar) and minima over the three components of $\boldsymbol{\omega}$ of the ratios (\ref{Eq-MC ratio}), of $s_{\mathrm{PI}}/s_{\mathrm{A}}$ and of the coverage probabilities (\ref{Eq-MC CP}), in percentage points; the subscripts are as in Table \ref{Tab-MC K2 omega}. $\mathrm{PD}$
is the percentage of replications in which $\widehat{\mathbf{C}}_{0}$ is positive definite.
\end{minipage}
\end{table}

\begin{table}[!htbp]
\centering{\footnotesize\caption{Results of the finite-sample analysis for $\widehat{\boldsymbol{\Psi}}_{T}$, $K=3$.}
\label{Tab-MC K3 Psi} }{\footnotesize{}%
\begin{tabular}{llrrrrrrrr}
\toprule 
{\footnotesize Shocks} & {\footnotesize$T$} & {\footnotesize$\bar{\rho}$} & {\footnotesize$\bar{\rho}_{\mathrm{IQR}}$} & {\footnotesize$\overline{\mathrm{CP}}_{\mathrm{PI}}$} & {\footnotesize$\min\mathrm{CP}_{\mathrm{PI}}$} & {\footnotesize$\overline{\mathrm{CP}}_{\boldsymbol{\omega}}$} & {\footnotesize$\min\mathrm{CP}_{\boldsymbol{\omega}}$} & {\footnotesize$\overline{\mathrm{CP}}_{\mathrm{A}}$} & {\footnotesize$\mathrm{RF}_{\mathrm{W}}$}\tabularnewline
\midrule 
\multirow{3}{*}{{\footnotesize Laplace}} & {\footnotesize 250} & {\footnotesize 3.79} & {\footnotesize 1.87} & {\footnotesize 94.4} & {\footnotesize 93.6} & {\footnotesize 60.3} & {\footnotesize 19.9} & {\footnotesize 81.6} & {\footnotesize 36.8}\tabularnewline
 & {\footnotesize 500} & {\footnotesize 1.50} & {\footnotesize 1.30} & {\footnotesize 97.2} & {\footnotesize 96.0} & {\footnotesize 68.2} & {\footnotesize 24.5} & {\footnotesize 90.3} & {\footnotesize 17.9}\tabularnewline
 & {\footnotesize 1000} & {\footnotesize 1.17} & {\footnotesize 1.11} & {\footnotesize 96.3} & {\footnotesize 94.7} & {\footnotesize 71.6} & {\footnotesize 26.0} & {\footnotesize 93.1} & {\footnotesize 9.9}\tabularnewline
\midrule
\multirow{3}{*}{\begin{cellvarwidth}[t]
{\footnotesize Laplace,}\\
{\footnotesize Gamma,}\\
{\footnotesize Bimodal}
\end{cellvarwidth}} & {\footnotesize 250} & {\footnotesize 1.21} & {\footnotesize 1.15} & {\footnotesize 97.1} & {\footnotesize 94.6} & {\footnotesize 73.8} & {\footnotesize 29.3} & {\footnotesize 92.6} & {\footnotesize 13.4}\tabularnewline
 & {\footnotesize 500} & {\footnotesize 1.10} & {\footnotesize 1.09} & {\footnotesize 95.9} & {\footnotesize 93.9} & {\footnotesize 75.7} & {\footnotesize 30.2} & {\footnotesize 93.8} & {\footnotesize 9.2}\tabularnewline
 & {\footnotesize 1000} & {\footnotesize 1.04} & {\footnotesize 1.04} & {\footnotesize 95.4} & {\footnotesize 93.9} & {\footnotesize 77.2} & {\footnotesize 32.1} & {\footnotesize 94.6} & {\footnotesize 8.0}\tabularnewline
\midrule 
\multirow{3}{*}{\begin{cellvarwidth}[t]
{\footnotesize Normal,}\\
{\footnotesize Laplace,}\\
{\footnotesize$t_{5}$}
\end{cellvarwidth}} & {\footnotesize 250} & {\footnotesize 3.18} & {\footnotesize 1.96} & {\footnotesize 91.1} & {\footnotesize 86.9} & {\footnotesize 46.0} & {\footnotesize 6.5} & {\footnotesize 79.1} & {\footnotesize 48.2}\tabularnewline
 & {\footnotesize 500} & {\footnotesize 2.01} & {\footnotesize 1.46} & {\footnotesize 95.6} & {\footnotesize 92.1} & {\footnotesize 52.0} & {\footnotesize 7.8} & {\footnotesize 86.5} & {\footnotesize 29.5}\tabularnewline
 & {\footnotesize 1000} & {\footnotesize 1.40} & {\footnotesize 1.20} & {\footnotesize 96.9} & {\footnotesize 95.3} & {\footnotesize 55.9} & {\footnotesize 8.6} & {\footnotesize 90.9} & {\footnotesize 17.9}\tabularnewline
\bottomrule 
\end{tabular}
}
\vspace{0.2cm}

\begin{minipage}{1\textwidth}
\footnotesize \emph{Notes}: $\bar{\rho}$ and $\bar{\rho}_{\mathrm{IQR}}$ are the averages over the $K^{2}$ entries of $\boldsymbol{\Psi}_{0}$ of the ratios (\ref{Eq-MC ratio}); $\overline{\mathrm{CP}}$ and $\min\mathrm{CP}$ are the average and
the minimum over the entries of the coverage probabilities (\ref{Eq-MC CP}),
in percentage points, of the intervals based on the plug-in variance
of Corollary \ref{Cor-Joint} (subscript $\mathrm{PI}$), on its first
term only (subscript $\boldsymbol{\omega}$, i.e.\ $\boldsymbol{\omega}$
treated as known) and on the asymptotic variance (subscript $\mathrm{A}$);
$\mathrm{RF}_{\mathrm{W}}$ is the rejection frequency (\ref{Eq-MC Wald}),
in percentage points, of the Wald test of nominal size $5\%$.
\end{minipage}
\end{table}

In the design (Laplace, Gamma, Bimodal), $\bar{\rho}$ is between
$1.09$ and $1.34$ for $\widehat{\boldsymbol{\omega}}$, and between
$1.04$ and $1.21$ for $\widehat{\boldsymbol{\Psi}}_{T}$. The average
coverage of the plug-in intervals for $\boldsymbol{\omega}_{0}$ and
$\boldsymbol{\Psi}_{0}$ is between $95.4\%$ and $97.5\%$.

In the Laplace design, $\bar{\rho}$ for $\widehat{\boldsymbol{\omega}}$
decreases from $5.70$ to $1.26$ as $T$ increases from $250$ to
$1000$. The average coverage of the plug-in intervals for $\boldsymbol{\omega}_{0}$
is $94.3\%$, $97.5\%$ and $96.6\%$, so that they are conservative
for $T\geq500$. Indeed, $s_{\mathrm{PI}}$ exceeds $s_{\mathrm{A}}$
by $35\%$ on average even for $T=1000$. The intervals based on the
asymptotic variance undercover for small $T$ ($76.2\%$ for $T=250$).
For $T=250$, $\widehat{\mathbf{C}}_{0}$ is positive definite in
only $52.3\%$ of the replications.

In the design with a Gaussian shock, the smallest eigenvalue of $\mathbf{C}_{0}$
is small. $\widehat{\mathbf{C}}_{0}$ is positive definite in only
$18.5\%$, $37.2\%$ and $65.4\%$ of the replications for $T=250$,
$500$ and $1000$, and $s_{\mathrm{PI}}$ is about twice $s_{\mathrm{A}}$.
The average coverage of the plug-in intervals for $\boldsymbol{\omega}_{0}$
is $90.5\%$, $95.3\%$ and $96.9\%$.

The intervals for $\boldsymbol{\omega}_{0}$ with $\mathbf{M}_{\boldsymbol{\sigma}}=\mathbf{0}$
cover between $90.5\%$ and $97.6\%$ of the time on average, close
to the plug-in intervals. This agrees with Table \ref{Tab-MC design},
where setting $\mathbf{M}_{\boldsymbol{\sigma}}=\mathbf{0}$ decreases
some asymptotic standard deviations and increases others.

For $\widehat{\boldsymbol{\Psi}}_{T}$, the average coverage of the
plug-in intervals is between $91.1\%$ and $97.2\%$. The intervals
that treat $\boldsymbol{\omega}$ as known have minimum coverage between
$6.5\%$ and $32.1\%$. In all the designs and for all $T$, this
minimum is attained at the entry $\left(1,3\right)$, which is $\left(\mathbf{D}_{0}\right)_{11}\left(\mathbf{O}_{0}\right)_{31}$.
The Wald test is oversized for small $T$ ($36.8\%$ in the Laplace
design and $48.2\%$ in the design with a Gaussian shock, for $T=250$),
and its rejection frequency decreases to $9.9\%$, $8.0\%$ and $17.9\%$
for $T=1000$.

\subsubsection{Joint distribution}\label{SubSec-Joint dist}
The behavior of the joint distribution is reported in Table \ref{Tab-MC Cor}.
\begin{table}[!htbp]
\centering{\footnotesize\caption{Checks of Corollary \ref{Cor-Joint} at the largest sample size.}
\label{Tab-MC Cor} }{\footnotesize{}%
\begin{tabular}{cllrrrrrr}
\toprule 
{\footnotesize$K$} & {\footnotesize Shocks} & {\footnotesize$T$} & {\footnotesize$R$} & {\footnotesize$\overline{\mathrm{CP}}_{\boldsymbol{\alpha}}$} & {\footnotesize$\max\left|r_{\boldsymbol{\alpha}\boldsymbol{\omega}}\right|$} & {\footnotesize$\max\left|\Delta_{\boldsymbol{\sigma}\boldsymbol{\omega}}\right|$} & {\footnotesize$R^{-1/2}$} & {\footnotesize$\widehat{\bar{f}}_{k}/\bar{f}_{k}$}\tabularnewline
\midrule 
{\footnotesize 2} & {\footnotesize Laplace} & {\footnotesize 2000} & {\footnotesize 4000} & {\footnotesize 95.0} & {\footnotesize 0.010} & {\footnotesize 0.022} & {\footnotesize 0.016} & {\footnotesize 0.995}\tabularnewline
{\footnotesize 2} & {\footnotesize$t_{5}$} & {\footnotesize 2000} & {\footnotesize 4000} & {\footnotesize 94.9} & {\footnotesize 0.008} & {\footnotesize 0.013} & {\footnotesize 0.016} & {\footnotesize 0.996}\tabularnewline
{\footnotesize 2} & {\footnotesize Gamma} & {\footnotesize 2000} & {\footnotesize 4000} & {\footnotesize 94.9} & {\footnotesize 0.030} & {\footnotesize 0.028} & {\footnotesize 0.016} & {\footnotesize 0.995}\tabularnewline
{\footnotesize 2} & {\footnotesize Bimodal} & {\footnotesize 2000} & {\footnotesize 4000} & {\footnotesize 95.2} & {\footnotesize 0.022} & {\footnotesize 0.008} & {\footnotesize 0.016} & {\footnotesize 0.993}\tabularnewline
{\footnotesize 2} & {\footnotesize Normal,Laplace} & {\footnotesize 2000} & {\footnotesize 4000} & {\footnotesize 95.0} & {\footnotesize 0.017} & {\footnotesize 0.014} & {\footnotesize 0.016} & {\footnotesize 0.997}\tabularnewline
{\footnotesize 2} & {\footnotesize$t_{10}$} & {\footnotesize 2000} & {\footnotesize 4000} & {\footnotesize 94.7} & {\footnotesize 0.024} & {\footnotesize 0.009} & {\footnotesize 0.016} & {\footnotesize 0.999}\tabularnewline
{\footnotesize 3} & {\footnotesize Laplace} & {\footnotesize 1000} & {\footnotesize 3000} & {\footnotesize 95.1} & {\footnotesize 0.030} & {\footnotesize 0.044} & {\footnotesize 0.018} & {\footnotesize 0.992}\tabularnewline
{\footnotesize 3} & {\footnotesize Laplace, Gamma, Bimodal} & {\footnotesize 1000} & {\footnotesize 3000} & {\footnotesize 94.9} & {\footnotesize 0.033} & {\footnotesize 0.030} & {\footnotesize 0.018} & {\footnotesize 0.989}\tabularnewline
{\footnotesize 3} & {\footnotesize Normal, Laplace, $t_{5}$} & {\footnotesize 1000} & {\footnotesize 3000} & {\footnotesize 95.3} & {\footnotesize 0.037} & {\footnotesize 0.039} & {\footnotesize 0.018} & {\footnotesize 0.994}\tabularnewline
\bottomrule 
\end{tabular}
}
\vspace{0.2cm}

\begin{minipage}{1\textwidth}
\footnotesize \emph{Notes}: $\overline{\mathrm{CP}}_{\boldsymbol{\alpha}}$:
average over the entries of $\boldsymbol{\alpha}_{0}$ of the coverage probabilities (\ref{Eq-MC CP}), in percentage points, of the intervals based on $\widehat{\boldsymbol{\Sigma}}^{-1}_{\mathbf{x}}\otimes\widehat{\boldsymbol{\Sigma}}_{\mathbf{u}}$; $\max\left|r_{\boldsymbol{\alpha}\boldsymbol{\omega}}\right|$ and
$\max\left|\Delta_{\boldsymbol{\sigma}\boldsymbol{\omega}}\right|$: see (\ref{Eq-MC r})--(\ref{Eq-MC Delta}); $R^{-1/2}$ is the order of magnitude of the Monte Carlo error of a correlation; last column: median over the replications of $\widehat{\bar{f}}_{k}/\bar{f}_{k}$, averaged over $k$.
\end{minipage}
\end{table}

The intervals for $\boldsymbol{\alpha}_{0}$ have average coverage between $94.7\%$
and $95.3\%$. The largest absolute correlation between an entry of
$\widehat{\boldsymbol{\alpha}}$ and one of $\widehat{\boldsymbol{\omega}}$
is between $0.008$ and $0.037$, and the largest discrepancy (\ref{Eq-MC Delta})
is between $0.008$ and $0.044$. These are maxima over $K^{2}q_{\boldsymbol{\omega}}$
(respectively, $q_{\boldsymbol{\sigma}}q_{\boldsymbol{\omega}}$)
pairs, i.e.\ over $4$ (respectively, $3$) pairs for $K=2$ and
over $27$ (respectively, $18$) pairs for $K=3$. Each quantity has
a Monte Carlo error of order $R^{-1/2}$, i.e.\ $0.016$ for $K=2$
and $0.018$ for $K=3$. Thus, the results agree with the asymptotic
independence of $\widehat{\boldsymbol{\alpha}}$ and $\left(\widehat{\boldsymbol{\sigma}},\widehat{\boldsymbol{\omega}}\right)$,
and with the asymptotic covariance of $\widehat{\boldsymbol{\sigma}}$
and $\widehat{\boldsymbol{\omega}}$ in Corollary \ref{Cor-Joint}.
The kernel estimator (\ref{Eq-MC fbar}) of $\bar{f}_{k}$ has a median
relative error of at most $1.1\%$.

\subsubsection{Bootstrap}\label{SubSec-Bootstrap}
Table \ref{Tab-MC boot} shows the output of the bootstrap analysis. The bootstrap results
are based on $R=5000$ replications with $B=1999$ bootstrap samples each. Hence, the Monte Carlo standard error of a coverage probability close to $95\%$ is $0.31$ percentage points.
\begin{table}[!htbp]
\centering{\footnotesize\caption{Results of the plug-in and bootstrap intervals.}
\label{Tab-MC boot} }{\footnotesize{}%
\resizebox{\columnwidth}{!}{
\begin{tabular}{cllrrrrrrrrrr}
\toprule
 &  &  & \multicolumn{4}{c}{{\footnotesize$\widehat{\boldsymbol{\omega}}$}} & \multicolumn{4}{c}{{\footnotesize$\widehat{\boldsymbol{\Psi}}_{T}$}} & \multicolumn{2}{c}{{\footnotesize$\mathrm{RF}_{\mathrm{W}}$}}\tabularnewline
{\footnotesize$K$} & {\footnotesize Shocks} & {\footnotesize$T$} & {\footnotesize$\mathrm{PI}$} & {\footnotesize$\mathrm{BS}$} & {\footnotesize$\mathrm{PC}$} & {\footnotesize$\mathrm{BT}$} & {\footnotesize$\mathrm{PI}$} & {\footnotesize$\mathrm{BS}$} & {\footnotesize$\mathrm{PC}$} & {\footnotesize$\mathrm{BT}$} & {\footnotesize$\chi^{2}$} & {\footnotesize Bootstrap}\tabularnewline
\midrule 
\multirow{2}{*}{{\footnotesize 2}} & \multirow{2}{*}{{\footnotesize Laplace}} & {\footnotesize 250} & {\footnotesize 92.2} & {\footnotesize 99.3} & {\footnotesize 99.0} & {\footnotesize 98.8} & {\footnotesize 93.2} & {\footnotesize 98.3} & {\footnotesize 96.3} & {\footnotesize 98.6} & {\footnotesize 18.1} & {\footnotesize 1.5}\tabularnewline
 &  & {\footnotesize 500} & {\footnotesize 94.9} & {\footnotesize 98.5} & {\footnotesize 98.2} & {\footnotesize 99.4} & {\footnotesize 95.2} & {\footnotesize 97.5} & {\footnotesize 96.5} & {\footnotesize 98.3} & {\footnotesize 10.5} & {\footnotesize 1.5}\tabularnewline
\midrule 
\multirow{2}{*}{{\footnotesize 2}} & \multirow{2}{*}{{\footnotesize$t_{5}$}} & {\footnotesize 250} & {\footnotesize 74.5} & {\footnotesize 98.4} & {\footnotesize 97.5} & {\footnotesize 92.1} & {\footnotesize 80.0} & {\footnotesize 96.9} & {\footnotesize 94.8} & {\footnotesize 93.4} & {\footnotesize 36.6} & {\footnotesize 9.5}\tabularnewline
 &  & {\footnotesize 500} & {\footnotesize 86.3} & {\footnotesize 99.2} & {\footnotesize 99.2} & {\footnotesize 98.3} & {\footnotesize 89.2} & {\footnotesize 98.8} & {\footnotesize 97.3} & {\footnotesize 98.3} & {\footnotesize 22.9} & {\footnotesize 2.1}\tabularnewline
\midrule 
\multirow{2}{*}{{\footnotesize 2}} & \multirow{2}{*}{{\footnotesize Gamma}} & {\footnotesize 250} & {\footnotesize 95.8} & {\footnotesize 96.4} & {\footnotesize 96.4} & {\footnotesize 96.7} & {\footnotesize 94.5} & {\footnotesize 94.3} & {\footnotesize 93.6} & {\footnotesize 95.2} & {\footnotesize 12.5} & {\footnotesize 4.5}\tabularnewline
 &  & {\footnotesize 500} & {\footnotesize 95.5} & {\footnotesize 95.7} & {\footnotesize 95.7} & {\footnotesize 95.9} & {\footnotesize 94.8} & {\footnotesize 94.5} & {\footnotesize 94.2} & {\footnotesize 95.2} & {\footnotesize 8.8} & {\footnotesize 4.2}\tabularnewline
\midrule 
\multirow{2}{*}{{\footnotesize 2}} & \multirow{2}{*}{{\footnotesize Normal, Laplace}} & {\footnotesize 250} & {\footnotesize 91.7} & {\footnotesize 98.5} & {\footnotesize 98.2} & {\footnotesize 98.7} & {\footnotesize 92.7} & {\footnotesize 98.2} & {\footnotesize 96.6} & {\footnotesize 98.6} & {\footnotesize 13.6} & {\footnotesize 1.3}\tabularnewline
 &  & {\footnotesize 500} & {\footnotesize 94.9} & {\footnotesize 97.6} & {\footnotesize 97.2} & {\footnotesize 99.1} & {\footnotesize 95.2} & {\footnotesize 97.5} & {\footnotesize 96.4} & {\footnotesize 98.6} & {\footnotesize 9.2} & {\footnotesize 1.4}\tabularnewline
\bottomrule 
\end{tabular}
}
}
\vspace{0.2cm}

\begin{minipage}{1\textwidth}
\footnotesize \emph{Notes}: Coverage probabilities (\ref{Eq-MC CP}),
in percentage points, of the nominal $95\%$ intervals (\ref{Eq-MC boot int}):
plug-in ($\mathrm{PI}$), normal with bootstrap standard error ($\mathrm{BS}$),
percentile ($\mathrm{PC}$) and symmetric bootstrap-$t$ ($\mathrm{BT}$),
averaged over the components of $\boldsymbol{\omega}_{0}$ and over
the entries of $\boldsymbol{\Psi}_{0}$. $\mathrm{RF}_{\mathrm{W}}$:
rejection frequency, in percentage points, of the Wald test (\ref{Eq-MC Wald})
of nominal size $5\%$, with the critical value $\chi^{2}_{K^{2}}\left(0.95\right)$
and with the bootstrap critical value.
\end{minipage}
\end{table}

In the Gamma design, in which $\mathbf{C}_{0}$ is large, all the
intervals have coverage close to the nominal one, between $93.6\%$
and $96.7\%$. The bootstrap critical value corrects the size of the
Wald test: the rejection frequency decreases from $12.5\%$ to $4.5\%$
for $T=250$, and from $8.8\%$ to $4.2\%$ for $T=500$.

In the other three designs, $\mathbf{C}_{0}$ is small, and the bootstrap
intervals are conservative. For $\boldsymbol{\omega}_{0}$, they cover
between $97.2\%$ and $99.4\%$ of the time, except the bootstrap-$t$
interval in the $t_{5}$ design with $T=250$ ($92.1\%$). For $\boldsymbol{\Psi}_{0}$,
the percentile intervals are the closest to the nominal level, with
average coverage between $94.8\%$ and $97.3\%$, while the other
bootstrap intervals cover between $93.4\%$ and $98.8\%$. With the
bootstrap critical value, the Wald test is undersized, with rejection
frequencies between $1.3\%$ and $2.1\%$, except in the $t_{5}$
design with $T=250$ ($9.5\%$, against $36.6\%$ with the $\chi^{2}$
critical value).

The bootstrap is most useful in the $t_{5}$ design with $T=250$.
There, the plug-in intervals undercover ($74.5\%$ for $\boldsymbol{\omega}_{0}$
and $80.0\%$ for $\boldsymbol{\Psi}_{0}$), while the bootstrap intervals
cover between $92.1\%$ and $98.4\%$ ($\boldsymbol{\omega}_{0}$)
and between $93.4\%$ and $96.9\%$ ($\boldsymbol{\Psi}_{0}$).

A possible explanation of the conservativeness is the following. The
bootstrap samples are generated from the empirical distribution of
the residual vectors, in which the components of $\widehat{\boldsymbol{\varepsilon}}_{t}$
are only approximately independent. When $\mathbf{C}_{0}$ is small,
identification is therefore weaker in the bootstrap samples than in
the original ones, and the bootstrap estimates are more dispersed
than $\widehat{\boldsymbol{\omega}}$.

\subsubsection{Summary}\label{SubSec-Summary}
The main results of the Monte Carlo experiments, can be summarized as follows. First, the plug-in intervals of Remark \ref{Rm-Struct var} and Corollary
\ref{Cor-Joint} are accurate when the shocks are clearly non-Gaussian,
already for $T=250$.

Second, when the curvature $\mathbf{C}_{0}$ of the population criterion is
small, the dispersion of $\widehat{\boldsymbol{\omega}}$ exceeds
its asymptotic value for $T\leq1000$. For $K=2$, the plug-in intervals
then undercover for $T=250$ and have approximately the nominal coverage
for $T\geq500$, except in the $t_{5}$ design. For $K=3$, they are
conservative for $T\geq500$.

Third, when the shocks are fat-tailed distrubuted and approach Gaussianity (i.e. the $t_{10}$ design), identification is too weak for the asymptotic approximation to be useful with $T\leq2000$.

Fourth, neglecting the estimation of $\boldsymbol{\omega}$ in the variance
of $\widehat{\boldsymbol{\Psi}}_{T}$ leads to undercoverage,
which does not disappear as $T$ increases. For $K=2$, the same holds
when the estimation of the whitening matrix is neglected in the variance
of $\widehat{\boldsymbol{\omega}}$.

Fifth, the Wald test on all entries in $\boldsymbol{\Psi}_{0}$ requires
larger samples than the individual intervals. The critical value of the bootstrap
 corrects its size when $\mathbf{C}_{0}$ is large but is
 conservative when $\mathbf{C}_{0}$ is small.

Sixth, the bootstrap intervals are close to the nominal level when $\mathbf{C}_{0}$
is large and conservative when it is small. They are preferable to
 plug-in intervals only in the design with the heaviest tails ($t_{5}$)
and the smallest sample size.

\section{Conclusion{\normalsize}}\label{Sec-Conclusion}

We study the theoretical properties of the \emph{dCov} estimator. We complete previous studies (\citealp{Matteson-Tsay-JASA-2017,Davis-Ng-JoE-2023,davis2026independent}), which investigate only the consistency of the estimator, fully characterizing its asymptotic distribution.

We first focus on the convergence results in the general case, which includes static frameworks such as the classical ICA model. Then, we investigate the behavior of the \emph{dCov} estimator when applied to VAR models, and we also characterize the asymptotic distribution of the (structural) impulse response functions. Importantly, we show that the VAR slope coefficients $\mathbf{A}$ does not affect the limit distribution of $\widehat{\boldsymbol{\omega}}$.

Finally, we provide an extensive Monte Carlo experiment to test the finite-sample properties of the proposed estimator. The evidence shows that the plug-in intervals are accurate when the shocks are clearly non-Gaussian, the bootstrap intervals are preferable to plug-in intervals only in the design with the heaviest tails and the smallest sample size, and \emph{dCov} performs better than FastICA (\citealp{Hyvarinen-Oja-NeuNet-2000}) and pseudo-maximum likelihood (\citealp{Gourieroux-et-al-JoE-2017}) when the shocks are sub-Gaussians, skewed or Laplace-distributed.

\newpage{}

\appendix

\section{Proofs}

\subsection{Preliminary Lemmas{\normalsize}}\label{App-Pr Theo 3}

We first prove some lemmas on the population and on the sample criterion 
and then the Theorem \ref{Th-Asy distCov gen}.

For a given $k\in\left\{ 1,\dots,K-1\right\} $ and given $\left(\boldsymbol{\omega},\mathbf{S},\mathbf{A}\right)$,
let 
\[
X_{t}\coloneqq\mathbf{e}^{\prime}_{k}\mathbf{O}\left(\boldsymbol{\omega}\right)\mathbf{S}\left(\mathbf{y}_{t}-\mathbf{A}\mathbf{x}_{t}\right),\qquad Y_{t}\coloneqq\mathbf{E}^{\prime}_{k}\mathbf{O}\left(\boldsymbol{\omega}\right)\mathbf{S}\left(\mathbf{y}_{t}-\mathbf{A}\mathbf{x}_{t}\right),
\]
so that $X_{t}=\varepsilon_{kt}$ and $Y_{t}=\boldsymbol{\varepsilon}_{\left(k+1\right):K,t}$
at $\left(\boldsymbol{\omega}_{0},\mathbf{S}_{0},\mathbf{A}_{0}\right)$.
The subscripts $1,2,3,4$ denote independent copies of $\left(\mathbf{u}^{\prime}_{t},\mathbf{x}^{\prime}_{t}\right)^{\prime}$
and the corresponding values of $\mathbf{y}_{t}$, $\mathbf{v}_{t}$,
$\boldsymbol{\varepsilon}_{t}$, $X_{t}$ and $Y_{t}$. Then 
\begin{align}
\mathcal{V}\left(\boldsymbol{\omega};\mathbf{S},\mathbf{A}\right) & =\sum^{K-1}_{k=1}\left\{ \mathbb{E}\left[\left|X_{1}-X_{2}\right|\left|Y_{1}-Y_{2}\right|\right]+\mathbb{E}\left|X_{1}-X_{2}\right|\mathbb{E}\left|Y_{1}-Y_{2}\right|\right.\nonumber \\
 & \quad\left.-2\mathbb{E}\left[\left|X_{1}-X_{2}\right|\left|Y_{1}-Y_{3}\right|\right]\right\} .\label{Eq-V explicit}
\end{align}

For $k=1,\dots,K$, let $f_{\varepsilon_{k}}$ be the density of $\varepsilon_{kt}$
(Assumption \ref{Ass-Red form mom} (iii)). For ease of notation,
in the proofs we write $f_{k}$ instead of $f_{\varepsilon_{k}}$.
Let $\bar{f}_{k}\coloneqq\int_{\mathbb{R}}f^{2}_{\varepsilon_{k}}\left(x\right)\mathrm{d}x$,
which is finite because $\int_{\mathbb{R}}f^{2}_{\varepsilon_{k}}\left(x\right)\mathrm{d}x\leq\sup f_{\varepsilon_{k}}\int_{\mathbb{R}}f_{\varepsilon_{k}}\left(x\right)\mathrm{d}x=\sup f_{\varepsilon_{k}}$.
The density of $Z\coloneqq\varepsilon_{k1}-\varepsilon_{k2}$ is 
\[
f_{Z}\left(z\right)=\int_{\mathbb{R}}f_{\varepsilon_{k}}\left(z+x\right)f_{\varepsilon_{k}}\left(x\right)\mathrm{d}x,
\]
so that $f_{Z}\left(0\right)=\bar{f}_{k}$. By the Cauchy--Schwarz
inequality, for all $z$ and $z^{\prime}$, 
\begin{align*}
f_{Z}\left(z\right) & \leq\left(\int_{\mathbb{R}}f^{2}_{\varepsilon_{k}}\left(z+x\right)\mathrm{d}x\right)^{\frac{1}{2}}\left(\int_{\mathbb{R}}f^{2}_{\varepsilon_{k}}\left(x\right)\mathrm{d}x\right)^{\frac{1}{2}}=\bar{f}_{k},\\
\left|f_{Z}\left(z^{\prime}\right)-f_{Z}\left(z\right)\right| & \leq\left(\int_{\mathbb{R}}\left\{ f_{\varepsilon_{k}}\left(x+z^{\prime}-z\right)-f_{\varepsilon_{k}}\left(x\right)\right\} ^{2}\mathrm{d}x\right)^{\frac{1}{2}}\bar{f}^{\frac{1}{2}}_{k}.
\end{align*}
The first inequality gives $0\leq f_{Z}\leq f_{Z}\left(0\right)=\bar{f}_{k}$.
The right-hand side of the second one depends only on $z^{\prime}-z$
and tends to zero as $z^{\prime}-z\rightarrow0$, by the continuity
of translations in $L^{2}$; hence $f_{Z}$ is uniformly continuous.

In the proofs, ``of smaller order'' means $o\left(\left|\boldsymbol{\omega}-\boldsymbol{\omega}_{0}\right|+\left\Vert \mathbf{S}-\mathbf{S}_{0}\right\Vert _{F}+\left\Vert \mathbf{A}-\mathbf{A}_{0}\right\Vert _{F}\right)$
as $\left(\boldsymbol{\omega},\mathbf{S},\mathbf{A}\right)\rightarrow\left(\boldsymbol{\omega}_{0},\mathbf{S}_{0},\mathbf{A}_{0}\right)$.

We define
\begin{align*}
f_{1kj}\left(\mathbf{u}_{t},\mathbf{u}_{s}\right) & \coloneqq\frac{\left(\varepsilon_{kt}-\varepsilon_{ks}\right)}{\left|\varepsilon_{kt}-\varepsilon_{ks}\right|}\mathbf{e}^{\prime}_{k}\mathbf{O}_{j0}\left(\mathbf{v}_{t}-\mathbf{v}_{s}\right),\\
f_{2kj}\left(\mathbf{u}_{t},\mathbf{u}_{s}\right) & \coloneqq\frac{\left(\boldsymbol{\varepsilon}_{\left(k+1\right):K,t}-\boldsymbol{\varepsilon}_{\left(k+1\right):K,s}\right)^{\prime}}{\left|\boldsymbol{\varepsilon}_{\left(k+1\right):K,t}-\boldsymbol{\varepsilon}_{\left(k+1\right):K,s}\right|}\mathbf{E}^{\prime}_{k}\mathbf{O}_{j0}\left(\mathbf{v}_{t}-\mathbf{v}_{s}\right),\\
f_{3kj\ell}\left(\mathbf{u}_{t},\mathbf{u}_{s}\right) & \coloneqq\frac{\left(\mathbf{v}_{t}-\mathbf{v}_{s}\right)^{\prime}\mathbf{O}^{\prime}_{j0}\mathbf{E}_{k}\mathbf{E}^{\prime}_{k}\mathbf{O}_{\ell0}\left(\mathbf{v}_{t}-\mathbf{v}_{s}\right)-f_{2kj}\left(\mathbf{u}_{t},\mathbf{u}_{s}\right)f_{2k\ell}\left(\mathbf{u}_{t},\mathbf{u}_{s}\right)}{\left|\boldsymbol{\varepsilon}_{\left(k+1\right):K,t}-\boldsymbol{\varepsilon}_{\left(k+1\right):K,s}\right|}.
\end{align*}

\begin{lem}
\label{Lm-Fact0}For $t\neq s$ and $\left(\mathbf{S},\mathbf{A}\right)=\left(\mathbf{S}_{0},\mathbf{A}_{0}\right)$,
almost surely, 
\begin{align*}
\left.\frac{\partial\left|X_{t}-X_{s}\right|}{\partial\omega_{j}}\right|_{\boldsymbol{\omega}=\boldsymbol{\omega}_{0}} & =f_{1kj}\left(\mathbf{u}_{t},\mathbf{u}_{s}\right),\\
\left.\frac{\partial\left|Y_{t}-Y_{s}\right|}{\partial\omega_{j}}\right|_{\boldsymbol{\omega}=\boldsymbol{\omega}_{0}} & =f_{2kj}\left(\mathbf{u}_{t},\mathbf{u}_{s}\right),\\
\left.\frac{\partial^{2}\left|Y_{t}-Y_{s}\right|}{\partial\omega_{j}\partial\omega_{\ell}}\right|_{\boldsymbol{\omega}=\boldsymbol{\omega}_{0}} & =f_{3kj\ell}\left(\mathbf{u}_{t},\mathbf{u}_{s}\right)\\
 & \quad+\frac{\left(\boldsymbol{\varepsilon}_{\left(k+1\right):K,t}-\boldsymbol{\varepsilon}_{\left(k+1\right):K,s}\right)^{\prime}}{\left|\boldsymbol{\varepsilon}_{\left(k+1\right):K,t}-\boldsymbol{\varepsilon}_{\left(k+1\right):K,s}\right|}\mathbf{E}^{\prime}_{k}\mathbf{O}_{j\ell0}\left(\mathbf{v}_{t}-\mathbf{v}_{s}\right),
\end{align*}
where $\mathbf{O}_{j\ell0}\coloneqq\left.\partial^{2}\mathbf{O}\left(\boldsymbol{\omega}\right)/\partial\omega_{j}\partial\omega_{\ell}\right|_{\boldsymbol{\omega}=\boldsymbol{\omega}_{0}}$.
\end{lem}

\emph{Proof of Lemma }\ref{Lm-Fact0}\emph{.} For $t\neq s$, the
derivative of $\left|X_{t}-X_{s}\right|$ with respect to $\omega_{j}$
at $\left(\boldsymbol{\omega}_{0},\mathbf{S}_{0},\mathbf{A}_{0}\right)$
can be obtained as follows. At $\left(\mathbf{S},\mathbf{A}\right)=\left(\mathbf{S}_{0},\mathbf{A}_{0}\right)$,
$\mathbf{y}_{t}-\mathbf{A}_{0}\mathbf{x}_{t}=\mathbf{u}_{t}$ and
$\mathbf{S}_{0}\mathbf{u}_{t}=\mathbf{v}_{t}$, so that 
\[
X_{t}-X_{s}=\mathbf{e}^{\prime}_{k}\mathbf{O}\left(\boldsymbol{\omega}\right)\left(\mathbf{v}_{t}-\mathbf{v}_{s}\right),\qquad\frac{\partial\left(X_{t}-X_{s}\right)}{\partial\omega_{j}}=\mathbf{e}^{\prime}_{k}\mathbf{O}_{j}\left(\mathbf{v}_{t}-\mathbf{v}_{s}\right).
\]
At $\boldsymbol{\omega}_{0}$, $X_{t}-X_{s}=\mathbf{e}^{\prime}_{k}\mathbf{O}_{0}\left(\mathbf{v}_{t}-\mathbf{v}_{s}\right)=\varepsilon_{kt}-\varepsilon_{ks}$,
which is almost surely different from zero, since it has a density.
As the gradient of $\left|z\right|$ at $z\neq0$ is $z/\left|z\right|$,
the chain rule gives 
\begin{align*}
\left.\frac{\partial\left|X_{t}-X_{s}\right|}{\partial\omega_{j}}\right|_{\boldsymbol{\omega}=\boldsymbol{\omega}_{0}} & =\left.\frac{X_{t}-X_{s}}{\left|X_{t}-X_{s}\right|}\frac{\partial\left(X_{t}-X_{s}\right)}{\partial\omega_{j}}\right|_{\boldsymbol{\omega}=\boldsymbol{\omega}_{0}}\\
 & =\frac{\varepsilon_{kt}-\varepsilon_{ks}}{\left|\varepsilon_{kt}-\varepsilon_{ks}\right|}\mathbf{e}^{\prime}_{k}\mathbf{O}_{j0}\left(\mathbf{v}_{t}-\mathbf{v}_{s}\right).
\end{align*}
This is the first formula.

In the same way, $Y_{t}-Y_{s}=\mathbf{E}^{\prime}_{k}\mathbf{O}\left(\boldsymbol{\omega}\right)\left(\mathbf{v}_{t}-\mathbf{v}_{s}\right)$,
$\partial\left(Y_{t}-Y_{s}\right)/\partial\omega_{j}=\mathbf{E}^{\prime}_{k}\mathbf{O}_{j}\left(\mathbf{v}_{t}-\mathbf{v}_{s}\right)$
and, at $\boldsymbol{\omega}_{0}$, $Y_{t}-Y_{s}=\boldsymbol{\varepsilon}_{\left(k+1\right):K,t}-\boldsymbol{\varepsilon}_{\left(k+1\right):K,s}$,
which is almost surely different from $\mathbf{0}$. As the gradient
of $\left|\mathbf{z}\right|$ at $\mathbf{z}\neq\mathbf{0}$ is $\mathbf{z}^{\prime}/\left|\mathbf{z}\right|$,
the chain rule gives 
\[
\left.\frac{\partial\left|Y_{t}-Y_{s}\right|}{\partial\omega_{j}}\right|_{\boldsymbol{\omega}=\boldsymbol{\omega}_{0}}=\frac{\left(\boldsymbol{\varepsilon}_{\left(k+1\right):K,t}-\boldsymbol{\varepsilon}_{\left(k+1\right):K,s}\right)^{\prime}}{\left|\boldsymbol{\varepsilon}_{\left(k+1\right):K,t}-\boldsymbol{\varepsilon}_{\left(k+1\right):K,s}\right|}\mathbf{E}^{\prime}_{k}\mathbf{O}_{j0}\left(\mathbf{v}_{t}-\mathbf{v}_{s}\right)=f_{2kj}\left(\mathbf{u}_{t},\mathbf{u}_{s}\right).
\]

For the third formula, we use the Hessian of $\left|\mathbf{z}\right|$
at $\mathbf{z}\neq\mathbf{0}$, which is $\left\{ \mathbf{I}-\mathbf{z}\mathbf{z}^{\prime}/\left|\mathbf{z}\right|^{2}\right\} /\left|\mathbf{z}\right|$.
Therefore
\begin{align*}
\left.\frac{\partial^{2}\left|Y_{t}-Y_{s}\right|}{\partial\omega_{j}\partial\omega_{\ell}}\right|_{\boldsymbol{\omega}=\boldsymbol{\omega}_{0}} & =\left.\frac{\partial}{\partial\omega_{j}}\left[\frac{\left(Y_{t}-Y_{s}\right)^{\prime}}{\left|Y_{t}-Y_{s}\right|}\frac{\partial\left(Y_{t}-Y_{s}\right)}{\partial\omega_{\ell}}\right]\right|_{\boldsymbol{\omega}=\boldsymbol{\omega}_{0}}\\
 & =\left.\left[\left\{ \frac{\partial}{\partial\omega_{j}}\frac{Y_{t}-Y_{s}}{\left|Y_{t}-Y_{s}\right|}\right\} ^{\prime}\frac{\partial\left(Y_{t}-Y_{s}\right)}{\partial\omega_{\ell}}+\frac{\left(Y_{t}-Y_{s}\right)^{\prime}}{\left|Y_{t}-Y_{s}\right|}\frac{\partial^{2}\left(Y_{t}-Y_{s}\right)}{\partial\omega_{j}\partial\omega_{\ell}}\right]\right|_{\boldsymbol{\omega}=\boldsymbol{\omega}_{0}}\\
 & =\left[\frac{1}{\left|Y_{t}-Y_{s}\right|}\frac{\partial\left(Y_{t}-Y_{s}\right)^{\prime}}{\partial\omega_{j}}\left\{ \mathbf{I}-\frac{\left(Y_{t}-Y_{s}\right)\left(Y_{t}-Y_{s}\right)^{\prime}}{\left|Y_{t}-Y_{s}\right|^{2}}\right\} \frac{\partial\left(Y_{t}-Y_{s}\right)}{\partial\omega_{\ell}}\right.\\
 & \quad\left.\left.+\frac{\left(Y_{t}-Y_{s}\right)^{\prime}}{\left|Y_{t}-Y_{s}\right|}\frac{\partial^{2}\left(Y_{t}-Y_{s}\right)}{\partial\omega_{j}\partial\omega_{\ell}}\right]\right|_{\boldsymbol{\omega}=\boldsymbol{\omega}_{0}}\\
 & =\frac{\left(\mathbf{v}_{t}-\mathbf{v}_{s}\right)^{\prime}\mathbf{O}^{\prime}_{j0}\mathbf{E}_{k}}{\left|Y_{t}-Y_{s}\right|}\left\{ \mathbf{I}-\frac{\left(Y_{t}-Y_{s}\right)\left(Y_{t}-Y_{s}\right)^{\prime}}{\left|Y_{t}-Y_{s}\right|^{2}}\right\} \mathbf{E}^{\prime}_{k}\mathbf{O}_{\ell0}\left(\mathbf{v}_{t}-\mathbf{v}_{s}\right)\\
 & \quad+\frac{\left(Y_{t}-Y_{s}\right)^{\prime}}{\left|Y_{t}-Y_{s}\right|}\mathbf{E}^{\prime}_{k}\left.\frac{\partial^{2}\mathbf{O}\left(\boldsymbol{\omega}\right)}{\partial\omega_{j}\partial\omega_{\ell}}\right|_{\boldsymbol{\omega}=\boldsymbol{\omega}_{0}}\left(\mathbf{v}_{t}-\mathbf{v}_{s}\right),
\end{align*}
At $\boldsymbol{\omega}_{0}$, $Y_{t}-Y_{s}=\boldsymbol{\varepsilon}_{\left(k+1\right):K,t}-\boldsymbol{\varepsilon}_{\left(k+1\right):K,s}$
and $\mathbf{O}_{j}=\mathbf{O}_{j0}$, so that the first term becomes
$f_{3kj\ell}\left(\mathbf{u}_{t},\mathbf{u}_{s}\right)$, and the
second term becomes the last term in the statement, by the definition
of $\mathbf{O}_{j\ell0}$. QED
\begin{rem}
\label{Rm-Ojl0}The term of Lemma \ref{Lm-Fact0} that contains $\mathbf{O}_{j\ell0}$
does not enter $\mathbf{C}_{0}$ in Lemma \ref{Lm-Hessian}. The reason
is the following. Let $\mathcal{V}\left(\boldsymbol{\Gamma}\right)$
be the population criterion (\ref{Eq-Pop crit}) at a generic $\left(K\times K\right)$
matrix $\boldsymbol{\Gamma}$, so that 
\[
\mathcal{V}\left(\boldsymbol{\omega};\mathbf{S}_{0},\mathbf{A}_{0}\right)=\mathcal{V}\left(\mathbf{O}\left(\boldsymbol{\omega}\right)\mathbf{S}_{0}\right)=\sum^{K-1}_{k=1}\mathcal{V}\left(\mathbf{e}^{\prime}_{k}\mathbf{O}\left(\boldsymbol{\omega}\right)\mathbf{v}_{t},\mathbf{E}^{\prime}_{k}\mathbf{O}\left(\boldsymbol{\omega}\right)\mathbf{v}_{t}\right).
\]
In the second derivative of $\mathcal{V}\left(\mathbf{O}\left(\boldsymbol{\omega}\right)\mathbf{S}_{0}\right)$
with respect to $\omega_{j}$ and $\omega_{\ell}$ at $\boldsymbol{\omega}_{0}$,
the terms that contain $\mathbf{O}_{j\ell0}$ are those of the derivative
of $\tau\mapsto\mathcal{V}\left(\boldsymbol{\Gamma}_{0}+\tau\mathbf{O}_{j\ell0}\mathbf{S}_{0}\right)$
at $\tau=0$. Since $\mathcal{V}\left(\boldsymbol{\Gamma}\right)\geq0$
for every $\boldsymbol{\Gamma}$ and $\mathcal{V}\left(\boldsymbol{\Gamma}_{0}\right)=0$,
this function has a minimum at $\tau=0$, and its derivative there
is zero. This argument is made rigorous in the step ``Changing the
derivatives'' of the proof of Lemma \ref{Lm-Hessian}: there, $\sum^{q_{\boldsymbol{\omega}}}_{\ell=1}\left(\omega_{\ell}-\omega_{0\ell}\right)\mathbf{O}_{j\ell0}$
is the part of the change of $\mathbf{O}_{j}$ that is linear in $\boldsymbol{\omega}-\boldsymbol{\omega}_{0}$,
and the total contribution of the changes of the derivatives is shown
to be zero.
\end{rem}

\begin{lem}
\label{Lm-Fact1}For vectors $\mathbf{z}\neq\mathbf{0}$ and $\mathbf{c}$
of the same dimension, 
\[
0\leq\left|\mathbf{z}+\mathbf{c}\right|-\left|\mathbf{z}\right|-\frac{\mathbf{z}^{\prime}\mathbf{c}}{\left|\mathbf{z}\right|}\leq\min\left\{ 2\left|\mathbf{c}\right|,\frac{\left|\mathbf{c}\right|^{2}}{\left|\mathbf{z}\right|}\right\} .
\]
If, in addition, $\mathbf{z}+\mathbf{c}\neq\mathbf{0}$,
\[
\left|\frac{\mathbf{z}+\mathbf{c}}{\left|\mathbf{z}+\mathbf{c}\right|}-\frac{\mathbf{z}}{\left|\mathbf{z}\right|}-\frac{1}{\left|\mathbf{z}\right|}\left\{ \mathbf{I}-\frac{\mathbf{z}\mathbf{z}^{\prime}}{\left|\mathbf{z}\right|^{2}}\right\} \mathbf{c}\right|\leq\frac{4\left|\mathbf{c}\right|}{\left|\mathbf{z}\right|}\min\left\{ 1,\frac{\left|\mathbf{c}\right|}{\left|\mathbf{z}\right|}\right\} .
\]
\end{lem}

\emph{Proof of Lemma }\ref{Lm-Fact1}\emph{.} Let $\mathbf{z}\neq\mathbf{0}$
and $\mathbf{c}$ be vectors of the same dimension, and let $R\coloneqq\left|\mathbf{z}+\mathbf{c}\right|-\left|\mathbf{z}\right|-\mathbf{z}^{\prime}\mathbf{c}/\left|\mathbf{z}\right|$.
Then 
\[
\left|\mathbf{z}\right|R=\left|\mathbf{z}\right|\left|\mathbf{z}+\mathbf{c}\right|-\mathbf{z}^{\prime}\left(\mathbf{z}+\mathbf{c}\right)\geq0
\]
by the Cauchy--Schwarz inequality. Moreover, since $\left|\mathbf{c}\right|^{2}=\left|\mathbf{z}+\mathbf{c}\right|^{2}-2\mathbf{z}^{\prime}\left(\mathbf{z}+\mathbf{c}\right)+\left|\mathbf{z}\right|^{2}$,
\begin{align*}
\left|\mathbf{z}\right|R & =\left|\mathbf{c}\right|^{2}-\left\{ \left|\mathbf{z}+\mathbf{c}\right|^{2}+\left|\mathbf{z}\right|^{2}-\left|\mathbf{z}\right|\left|\mathbf{z}+\mathbf{c}\right|-\mathbf{z}^{\prime}\left(\mathbf{z}+\mathbf{c}\right)\right\} \\
 & \leq\left|\mathbf{c}\right|^{2}-\left\{ \left|\mathbf{z}+\mathbf{c}\right|^{2}+\left|\mathbf{z}\right|^{2}-2\left|\mathbf{z}\right|\left|\mathbf{z}+\mathbf{c}\right|\right\} =\left|\mathbf{c}\right|^{2}-\left(\left|\mathbf{z}+\mathbf{c}\right|-\left|\mathbf{z}\right|\right)^{2}\leq\left|\mathbf{c}\right|^{2},
\end{align*}
where we have used again $\mathbf{z}^{\prime}\left(\mathbf{z}+\mathbf{c}\right)\leq\left|\mathbf{z}\right|\left|\mathbf{z}+\mathbf{c}\right|$.
From this we get $R\le\left|\mathbf{c}\right|^{2}/\left|\mathbf{z}\right|$.
A second bound, useful when $\left|\mathbf{z}\right|$ is small, follows
directly from the definition of $R$: 
\[
R=\left(\left|\mathbf{z}+\mathbf{c}\right|-\left|\mathbf{z}\right|\right)-\frac{\mathbf{z}^{\prime}\mathbf{c}}{\left|\mathbf{z}\right|}\leq\left|\left|\mathbf{z}+\mathbf{c}\right|-\left|\mathbf{z}\right|\right|+\frac{\left|\mathbf{z}^{\prime}\mathbf{c}\right|}{\left|\mathbf{z}\right|}\leq\left|\mathbf{c}\right|+\left|\mathbf{c}\right|=2\left|\mathbf{c}\right|,
\]
where $\left|\left|\mathbf{z}+\mathbf{c}\right|-\left|\mathbf{z}\right|\right|\leq\left|\mathbf{c}\right|$
follows from the triangle inequalities $\left|\mathbf{z}+\mathbf{c}\right|\leq\left|\mathbf{z}\right|+\left|\mathbf{c}\right|$
and $\left|\mathbf{z}\right|\leq\left|\mathbf{z}+\mathbf{c}\right|+\left|\mathbf{c}\right|$,
and $\left|\mathbf{z}^{\prime}\mathbf{c}\right|\leq\left|\mathbf{z}\right|\left|\mathbf{c}\right|$
is the Cauchy--Schwarz inequality. Hence 
\[
0\leq\left|\mathbf{z}+\mathbf{c}\right|-\left|\mathbf{z}\right|-\frac{\mathbf{z}^{\prime}\mathbf{c}}{\left|\mathbf{z}\right|}\leq\min\left\{ 2\left|\mathbf{c}\right|,\frac{\left|\mathbf{c}\right|^{2}}{\left|\mathbf{z}\right|}\right\} .
\]

Now let also $\mathbf{z}+\mathbf{c}\neq\mathbf{0}$. Since 
\[
\frac{\mathbf{z}+\mathbf{c}}{\left|\mathbf{z}+\mathbf{c}\right|}-\frac{\mathbf{z}}{\left|\mathbf{z}\right|}=\frac{\mathbf{c}}{\left|\mathbf{z}\right|}+\frac{\mathbf{z}+\mathbf{c}}{\left|\mathbf{z}+\mathbf{c}\right|}\frac{\left|\mathbf{z}\right|-\left|\mathbf{z}+\mathbf{c}\right|}{\left|\mathbf{z}\right|}
\]
and $\left|\left|\mathbf{z}\right|-\left|\mathbf{z}+\mathbf{c}\right|\right|\leq\left|\mathbf{c}\right|$,
we have 
\begin{align*}
\left|\frac{\mathbf{z}+\mathbf{c}}{\left|\mathbf{z}+\mathbf{c}\right|}-\frac{\mathbf{z}}{\left|\mathbf{z}\right|}\right| & =\left|\frac{\mathbf{c}}{\left|\mathbf{z}\right|}+\frac{\mathbf{z}+\mathbf{c}}{\left|\mathbf{z}+\mathbf{c}\right|}\frac{\left|\mathbf{z}\right|-\left|\mathbf{z}+\mathbf{c}\right|}{\left|\mathbf{z}\right|}\right|\\
 & \le\frac{\left|\mathbf{c}\right|}{\left|\mathbf{z}\right|}+\frac{\left|\left|\mathbf{z}\right|-\left|\mathbf{z}+\mathbf{c}\right|\right|}{\left|\mathbf{z}\right|}\le\frac{2\left|\mathbf{c}\right|}{\left|\mathbf{z}\right|}
\end{align*}
and 
\[
\left|\frac{\mathbf{z}+\mathbf{c}}{\left|\mathbf{z}+\mathbf{c}\right|}-\frac{\mathbf{z}}{\left|\mathbf{z}\right|}\right|\leq\left|\frac{\mathbf{z}+\mathbf{c}}{\left|\mathbf{z}+\mathbf{c}\right|}\right|+\left|\frac{\mathbf{z}}{\left|\mathbf{z}\right|}\right|\le2.
\]
Finally, $\left|\frac{\mathbf{z}+\mathbf{c}}{\left|\mathbf{z}+\mathbf{c}\right|}-\frac{\mathbf{z}}{\left|\mathbf{z}\right|}\right|\le\min\left\{ 2,\frac{2\left|\mathbf{c}\right|}{\left|\mathbf{z}\right|}\right\} $.
We have
\[
\frac{\mathbf{z}+\mathbf{c}}{\left|\mathbf{z}+\mathbf{c}\right|}-\frac{\mathbf{z}}{\left|\mathbf{z}\right|}-\frac{1}{\left|\mathbf{z}\right|}\left\{ \mathbf{I}-\frac{\mathbf{z}\mathbf{z}^{\prime}}{\left|\mathbf{z}\right|^{2}}\right\} \mathbf{c}=\left\{ \frac{\mathbf{z}+\mathbf{c}}{\left|\mathbf{z}+\mathbf{c}\right|}-\frac{\mathbf{z}}{\left|\mathbf{z}\right|}-\frac{\mathbf{c}}{\left|\mathbf{z}\right|}\right\} +\frac{\mathbf{z}}{\left|\mathbf{z}\right|}\frac{\mathbf{z}^{\prime}\mathbf{c}}{\left|\mathbf{z}\right|^{2}}.
\]
From the definition of $R$, we have $\left|\mathbf{z}\right|-\left|\mathbf{z}+\mathbf{c}\right|=-R-\mathbf{z}^{\prime}\mathbf{c}/\left|\mathbf{z}\right|$.
The term in braces is equal to 
\[
\frac{\mathbf{z}+\mathbf{c}}{\left|\mathbf{z}+\mathbf{c}\right|}\frac{\left|\mathbf{z}\right|-\left|\mathbf{z}+\mathbf{c}\right|}{\left|\mathbf{z}\right|}=-\frac{\mathbf{z}+\mathbf{c}}{\left|\mathbf{z}+\mathbf{c}\right|}\frac{\mathbf{z}^{\prime}\mathbf{c}}{\left|\mathbf{z}\right|^{2}}-\frac{\mathbf{z}+\mathbf{c}}{\left|\mathbf{z}+\mathbf{c}\right|}\frac{R}{\left|\mathbf{z}\right|}.
\]
Collecting the two terms that contain $\mathbf{z}^{\prime}\mathbf{c}/\left|\mathbf{z}\right|^{2}$,
\[
\frac{\mathbf{z}+\mathbf{c}}{\left|\mathbf{z}+\mathbf{c}\right|}-\frac{\mathbf{z}}{\left|\mathbf{z}\right|}-\frac{1}{\left|\mathbf{z}\right|}\left\{ \mathbf{I}-\frac{\mathbf{z}\mathbf{z}^{\prime}}{\left|\mathbf{z}\right|^{2}}\right\} \mathbf{c}=\left\{ \frac{\mathbf{z}}{\left|\mathbf{z}\right|}-\frac{\mathbf{z}+\mathbf{c}}{\left|\mathbf{z}+\mathbf{c}\right|}\right\} \frac{\mathbf{z}^{\prime}\mathbf{c}}{\left|\mathbf{z}\right|^{2}}-\frac{\mathbf{z}+\mathbf{c}}{\left|\mathbf{z}+\mathbf{c}\right|}\frac{R}{\left|\mathbf{z}\right|}.
\]
Taking norms, and using $\left|\mathbf{z}^{\prime}\mathbf{c}\right|\leq\left|\mathbf{z}\right|\left|\mathbf{c}\right|$,
$\left|\left(\mathbf{z}+\mathbf{c}\right)/\left|\mathbf{z}+\mathbf{c}\right|\right|=1$
and the bounds on the difference of the unit vectors and on $\left|R\right|$
obtained above, 
\begin{align*}
\left|\frac{\mathbf{z}+\mathbf{c}}{\left|\mathbf{z}+\mathbf{c}\right|}-\frac{\mathbf{z}}{\left|\mathbf{z}\right|}-\frac{1}{\left|\mathbf{z}\right|}\left\{ \mathbf{I}-\frac{\mathbf{z}\mathbf{z}^{\prime}}{\left|\mathbf{z}\right|^{2}}\right\} \mathbf{c}\right| & \leq\left|\frac{\mathbf{z}}{\left|\mathbf{z}\right|}-\frac{\mathbf{z}+\mathbf{c}}{\left|\mathbf{z}+\mathbf{c}\right|}\right|\frac{\left|\mathbf{c}\right|}{\left|\mathbf{z}\right|}+\frac{\left|R\right|}{\left|\mathbf{z}\right|}\\
 & \leq\frac{\left|\mathbf{c}\right|}{\left|\mathbf{z}\right|}\min\left\{ 2,\frac{2\left|\mathbf{c}\right|}{\left|\mathbf{z}\right|}\right\} +\frac{1}{\left|\mathbf{z}\right|}\min\left\{ 2\left|\mathbf{c}\right|,\frac{\left|\mathbf{c}\right|^{2}}{\left|\mathbf{z}\right|}\right\} \\
 & =\frac{\left|\mathbf{c}\right|}{\left|\mathbf{z}\right|}\left[2\min\left\{ 1,\frac{\left|\mathbf{c}\right|}{\left|\mathbf{z}\right|}\right\} +\min\left\{ 2,\frac{\left|\mathbf{c}\right|}{\left|\mathbf{z}\right|}\right\} \right]\\
 & \leq\frac{4\left|\mathbf{c}\right|}{\left|\mathbf{z}\right|}\min\left\{ 1,\frac{\left|\mathbf{c}\right|}{\left|\mathbf{z}\right|}\right\} ,
\end{align*}
where the last inequality follows from $\min\left\{ 2,a\right\} \leq2\min\left\{ 1,a\right\} $
for $a\geq0$ (if $a\leq1$, $\min\left\{ 2,a\right\} =a\leq2a$;
if $a>1$, $\min\left\{ 2,a\right\} \leq2$). QED
\begin{lem}
\label{Lm-Fact2}If a scalar random variable $Z$ has a density $f_{Z}$
continuous at zero and is independent of $\left(\xi,W\right)$, with
$\mathbb{E}\left|W\right|+\mathbb{E}\left|\xi W\right|<\infty$, then,
for $\lambda\in\left[\frac{1}{2},2\right]$, 
\[
\mathbb{E}\left[\left\{ \mathrm{sign}\left(\lambda Z+\xi\right)-\mathrm{sign}\left(Z\right)\right\} W\right]=\frac{2f_{Z}\left(0\right)}{\lambda}\mathbb{E}\left[\xi W\right]+\mathbb{E}\left[rW\right],
\]
where $\left|r\right|\leq4\left|\xi\right|\sup_{\left|z\right|\leq2\left|\xi\right|}\left|f_{Z}\left(z\right)-f_{Z}\left(0\right)\right|$.
\end{lem}

\emph{Proof of Lemma }\ref{Lm-Fact2}\emph{.} Let $F_{Z}$ be the
distribution function of $Z$, which is continuous. Since $Z$ has
a density and is independent of $\xi$, almost surely $\lambda Z+\xi\neq0$
and $Z\neq0$; as $\lambda>0$, $\mathrm{sign}\left(\lambda Z+\xi\right)=1-2\cdot\mathsf{1}\left\{ Z\le-\xi/\lambda\right\} $
and $\mathrm{sign}\left(Z\right)=1-2\cdot\mathsf{1}\left\{ Z\le0\right\} $
almost surely. By independence, conditionally on $\xi$ and $W$,
\begin{align}
 & \mathbb{E}\left[\mathrm{sign}\left(\lambda Z+\xi\right)-\mathrm{sign}\left(Z\right)\left|\xi,W\right.\right]\nonumber \\
 & \quad=2\mathbb{P}\left(Z\le0\right)-2\mathbb{P}\left(Z\le-\xi/\lambda\left|\xi,W\right.\right)=2F_{Z}\left(0\right)-2F_{Z}\left(-\xi/\lambda\right)\nonumber \\
 & \quad=2\int^{0}_{-\xi/\lambda}f_{Z}\left(z\right)\mathrm{d}z=\frac{2f_{Z}\left(0\right)}{\lambda}\xi+r,\label{Eq-DifferenceOfIndicators}
\end{align}
where $r\coloneqq2\int^{0}_{-\xi/\lambda}\left\{ f_{Z}\left(z\right)-f_{Z}\left(0\right)\right\} \mathrm{d}z$
and, as $1/\lambda\leq2$,
\[
\left|r\right|\leq\frac{2\left|\xi\right|}{\lambda}\sup_{\left|z\right|\leq\left|\xi\right|/\lambda}\left|f_{Z}\left(z\right)-f_{Z}\left(0\right)\right|\leq4\left|\xi\right|\sup_{\left|z\right|\leq2\left|\xi\right|}\left|f_{Z}\left(z\right)-f_{Z}\left(0\right)\right|.
\]
We multiply \eqref{Eq-DifferenceOfIndicators} by $W$ and we note
that all the terms are integrable: the factor in braces on the left-hand
side is bounded by $2$, $\mathbb{E}\left|W\right|+\mathbb{E}\left|\xi W\right|<\infty$,
and $rW$ is the difference of the other two terms. Taking expectations,
\[
\mathbb{E}\left[\left\{ \mathrm{sign}\left(\lambda Z+\xi\right)-\mathrm{sign}\left(Z\right)\right\} W\right]=\frac{2f_{Z}\left(0\right)}{\lambda}\mathbb{E}\left[\xi W\right]+\mathbb{E}\left[rW\right].
\]
QED
\begin{lem}
\label{Lm-Hessian} Let Assumptions \ref{Ass-Red form mom} and \ref{Ass-Omat}
hold.\\
(i) $\mathcal{V}\left(\boldsymbol{\omega};\mathbf{S},\mathbf{A}\right)$
is continuous. In a neighbourhood of $\left(\boldsymbol{\omega}_{0},\mathbf{S}_{0},\mathbf{A}_{0}\right)$,
it is differentiable with respect to $\boldsymbol{\omega}$, and $\mathcal{G}\left(\boldsymbol{\omega};\mathbf{S},\mathbf{A}\right)$
is obtained by differentiating under the expectation signs in (\ref{Eq-V explicit}),
with $\mathbf{z}^{\prime}/\left|\mathbf{z}\right|$ as the derivative
of $\left|\mathbf{z}\right|$.\\
(ii) $\mathcal{G}\left(\boldsymbol{\omega}_{0};\mathbf{S}_{0},\mathbf{A}_{0}\right)=\mathbf{0}$
and, as $\left(\boldsymbol{\omega},\mathbf{S},\mathbf{A}\right)\rightarrow\left(\boldsymbol{\omega}_{0},\mathbf{S}_{0},\mathbf{A}_{0}\right)$,
\begin{align*}
\mathcal{G}\left(\boldsymbol{\omega};\mathbf{S},\mathbf{A}\right) & =\mathbf{C}_{0}\left(\boldsymbol{\omega}-\boldsymbol{\omega}_{0}\right)+\mathbf{M}_{1}\mathrm{vec}\left(\mathbf{S}-\mathbf{S}_{0}\right)\\
 & \quad+o\left(\left|\boldsymbol{\omega}-\boldsymbol{\omega}_{0}\right|+\left\Vert \mathbf{S}-\mathbf{S}_{0}\right\Vert _{F}+\left\Vert \mathbf{A}-\mathbf{A}_{0}\right\Vert _{F}\right).
\end{align*}
In particular, the derivatives in (\ref{Eq-C0 M1 gen}) exist, and
the derivative of $\mathcal{G}\left(\boldsymbol{\omega}_{0};\mathbf{S}_{0},\mathbf{A}\right)$
with respect to $\mathrm{vec}\left(\mathbf{A}\right)^{\prime}$ at
$\mathbf{A}_{0}$ is zero.\\
(iii) The $\left(j,\ell\right)$ entry of $\mathbf{C}_{0}$ is 
\begin{align}
\left(\mathbf{C}_{0}\right)_{j\ell} & =\sum^{K-1}_{k=1}2\bar{f}_{k}\mathbb{E}\left[f_{1kj}\left(\mathbf{u}_{1},\mathbf{u}_{2}\right)f_{1k\ell}\left(\mathbf{u}_{1},\mathbf{u}_{2}\right)\left\{ \left|Y_{1}-Y_{2}\right|+\mathbb{E}\left|Y_{1}-Y_{2}\right|-2\left|Y_{1}-Y_{3}\right|\right\} \right]\nonumber \\
 & \quad+\sum^{K-1}_{k=1}\mathbb{E}\left[f_{1kj}\left(\mathbf{u}_{1},\mathbf{u}_{2}\right)\left\{ f_{2k\ell}\left(\mathbf{u}_{1},\mathbf{u}_{2}\right)-2f_{2k\ell}\left(\mathbf{u}_{1},\mathbf{u}_{3}\right)\right\} \right]\nonumber \\
 & \quad+\sum^{K-1}_{k=1}\mathbb{E}\left[f_{1k\ell}\left(\mathbf{u}_{1},\mathbf{u}_{2}\right)\left\{ f_{2kj}\left(\mathbf{u}_{1},\mathbf{u}_{2}\right)-2f_{2kj}\left(\mathbf{u}_{1},\mathbf{u}_{3}\right)\right\} \right]\nonumber \\
 & \quad+\sum^{K-2}_{k=1}\left\{ \mathbb{E}\left[\left|X_{1}-X_{2}\right|f_{3kj\ell}\left(\mathbf{u}_{1},\mathbf{u}_{2}\right)\right]+\mathbb{E}\left|X_{1}-X_{2}\right|\mathbb{E}\left[f_{3kj\ell}\left(\mathbf{u}_{1},\mathbf{u}_{2}\right)\right]\right.\nonumber \\
 & \quad\quad\left.-2\mathbb{E}\left[\left|X_{1}-X_{2}\right|f_{3kj\ell}\left(\mathbf{u}_{1},\mathbf{u}_{3}\right)\right]\right\} \nonumber \\
 & \quad+2\bar{f}_{K}\mathbb{E}\left[\left(\left|X_{1}-X_{2}\right|+\mathbb{E}\left|X_{1}-X_{2}\right|\right)f_{2,K-1,j}\left(\mathbf{u}_{1},\mathbf{u}_{2}\right)f_{2,K-1,\ell}\left(\mathbf{u}_{1},\mathbf{u}_{2}\right)\right]\nonumber \\
 & \quad-4\bar{f}_{K}\mathbb{E}\left[\left|X_{1}-X_{2}\right|f_{2,K-1,j}\left(\mathbf{u}_{1},\mathbf{u}_{3}\right)f_{2,K-1,\ell}\left(\mathbf{u}_{1},\mathbf{u}_{3}\right)\right],\label{Eq-Hessian}
\end{align}
where $X_{t}$ and $Y_{t}$ are evaluated at $\left(\boldsymbol{\omega}_{0},\mathbf{S}_{0},\mathbf{A}_{0}\right)$
and, in the last two lines, $k=K-1$. For a $\left(K\times K\right)$
matrix $\dot{\mathbf{S}}$, the $j$-th entry of $\mathbf{M}_{1}\mathrm{vec}\left(\dot{\mathbf{S}}\right)$
is given by (\ref{Eq-Hessian}) where, in the definitions of $f_{1k\ell}$,
$f_{2k\ell}$ and $f_{3kj\ell}$, $\mathbf{O}_{\ell0}\left(\mathbf{v}_{t}-\mathbf{v}_{s}\right)$
is replaced by $\mathbf{O}_{0}\dot{\mathbf{S}}\left(\mathbf{u}_{t}-\mathbf{u}_{s}\right)$.
\end{lem}

\emph{Proof of Lemma \ref{Lm-Hessian}.} The proof has two parts.
In part (i), we differentiate $\mathcal{V}$ once under the expectation
signs. To this end, we show that the difference quotients converge
almost surely (by Lemma \ref{Lm-Fact1}), and that they are bounded
by an integrable random variable that does not depend on the increment
(by the Lipschitz bound \eqref{Eq-BoundDiffQuot}); dominated convergence
then gives the result. This argument cannot be repeated to obtain
the second derivatives: for a scalar argument, the derivative of the
norm is a sign, whose derivative is zero almost everywhere, while
the expectation of a sign multiplied by a smooth factor has a nonzero
derivative, coming from the density at zero of the argument of the
sign. Therefore, in parts (ii)--(iii), we expand the difference $\mathcal{G}\left(\boldsymbol{\omega};\mathbf{S},\mathbf{A}\right)-\mathcal{G}\left(\boldsymbol{\omega}_{0};\mathbf{S}_{0},\mathbf{A}_{0}\right)$
directly. Each term of the gradient is the expectation of the product
of a derivative of the argument of a norm and of other factors (signs,
norms and unit vectors), and we treat in turn the change of the derivative,
the change of the other factors and the change of both. The changes
of the derivatives give no contribution, because they add up to the
derivative of a nonnegative function at its minimum. The changes of
the other factors give $\mathbf{C}_{0}\left(\boldsymbol{\omega}-\boldsymbol{\omega}_{0}\right)+\mathbf{M}_{1}\mathrm{vec}\left(\mathbf{S}-\mathbf{S}_{0}\right)$:
the changes of norms and unit vectors are expanded with Lemma \ref{Lm-Fact1},
the changes of signs with Lemma \ref{Lm-Fact2}, which produces the
terms in $\bar{f}_{k}$, while the terms in $\mathbf{A}-\mathbf{A}_{0}$
vanish. The changes of both, and the remainders of the expansions,
are of smaller order by dominated convergence.

We need the following fact, preliminary to the application of Lemma
\ref{Lm-Fact2}. Since $\mathbf{y}_{t}=\mathbf{A}_{0}\mathbf{x}_{t}+\mathbf{u}_{t}$
and $\mathbf{u}_{t}=\mathbf{S}^{-1}_{0}\mathbf{O}^{\prime}_{0}\boldsymbol{\varepsilon}_{t}$,
\begin{align*}
X_{1}-X_{2} & =\mathbf{e}^{\prime}_{k}\mathbf{O}\left(\boldsymbol{\omega}\right)\mathbf{S}\left\{ \mathbf{u}_{1}-\mathbf{u}_{2}-\left(\mathbf{A}-\mathbf{A}_{0}\right)\left(\mathbf{x}_{1}-\mathbf{x}_{2}\right)\right\} \\
 & =\mathbf{a}^{\prime}\left(\boldsymbol{\varepsilon}_{1}-\boldsymbol{\varepsilon}_{2}\right)-\mathbf{e}^{\prime}_{k}\mathbf{O}\left(\boldsymbol{\omega}\right)\mathbf{S}\left(\mathbf{A}-\mathbf{A}_{0}\right)\left(\mathbf{x}_{1}-\mathbf{x}_{2}\right),
\end{align*}
where $\mathbf{a}^{\prime}\coloneqq\mathbf{e}^{\prime}_{k}\mathbf{O}\left(\boldsymbol{\omega}\right)\mathbf{S}\mathbf{S}^{-1}_{0}\mathbf{O}^{\prime}_{0}$.
The matrix $\mathbf{O}\left(\boldsymbol{\omega}\right)$ is continuous
in $\boldsymbol{\omega}$, being $\mathcal{C}^{2}$ by Assumption
\ref{Ass-Omat} (i) and, since the entries of a product of matrices
are polynomials in the entries of the factors, $\mathbf{a}^{\prime}$
is continuous in $\left(\boldsymbol{\omega},\mathbf{S}\right)$. At
$\left(\boldsymbol{\omega}_{0},\mathbf{S}_{0}\right)$, since $\mathbf{O}_{0}$
is orthogonal, 
\[
\mathbf{a}^{\prime}=\mathbf{e}^{\prime}_{k}\mathbf{O}_{0}\mathbf{S}_{0}\mathbf{S}^{-1}_{0}\mathbf{O}^{\prime}_{0}=\mathbf{e}^{\prime}_{k}\mathbf{O}_{0}\mathbf{O}^{\prime}_{0}=\mathbf{e}^{\prime}_{k}.
\]
At a general $\left(\boldsymbol{\omega},\mathbf{S}\right)$, as $\mathbf{I}=\sum_{m}\mathbf{e}_{m}\mathbf{e}^{\prime}_{m}$,
$\mathbf{a}^{\prime}=\mathbf{a}^{\prime}\mathbf{e}_{k}\mathbf{e}^{\prime}_{k}+\mathbf{a}^{\prime}\sum_{m\neq k}\mathbf{e}_{m}\mathbf{e}^{\prime}_{m}$.
Hence 
\begin{align}
X_{1}-X_{2} & =\mathbf{a}^{\prime}\mathbf{e}_{k}\left(\varepsilon_{k1}-\varepsilon_{k2}\right)+\left\{ \sum_{m\neq k}\left(\mathbf{a}^{\prime}\mathbf{e}_{m}\right)\left(\varepsilon_{m1}-\varepsilon_{m2}\right)-\mathbf{e}^{\prime}_{k}\mathbf{O}\left(\boldsymbol{\omega}\right)\mathbf{S}\left(\mathbf{A}-\mathbf{A}_{0}\right)\left(\mathbf{x}_{1}-\mathbf{x}_{2}\right)\right\} \nonumber \\
 & =\lambda\left(\varepsilon_{k1}-\varepsilon_{k2}\right)+\xi,\label{Eq-DeltaX}
\end{align}
with $\lambda\coloneqq\mathbf{a}^{\prime}\mathbf{e}_{k}$ and 
\[
\xi\coloneqq\sum_{m\neq k}\left(\mathbf{a}^{\prime}\mathbf{e}_{m}\right)\left(\varepsilon_{m1}-\varepsilon_{m2}\right)-\mathbf{e}^{\prime}_{k}\mathbf{O}\left(\boldsymbol{\omega}\right)\mathbf{S}\left(\mathbf{A}-\mathbf{A}_{0}\right)\left(\mathbf{x}_{1}-\mathbf{x}_{2}\right).
\]
Since $\lambda$ is continuous and equal to $1$ at $\left(\boldsymbol{\omega}_{0},\mathbf{S}_{0}\right)$,
$\lambda\in\left[\frac{1}{2},2\right]$ in a neighbourhood of $\left(\boldsymbol{\omega}_{0},\mathbf{S}_{0},\mathbf{A}_{0}\right)$.
Moreover, $\xi$ is a function of $\left(\varepsilon_{m1},\varepsilon_{m2}\right)_{m\neq k}$
and $\left(\mathbf{x}_{1},\mathbf{x}_{2}\right)$, which are independent
of $\left(\varepsilon_{k1},\varepsilon_{k2}\right)$, because the
components of $\boldsymbol{\varepsilon}_{t}$ are independent (Assumption
\ref{Ass-Red form mom} (iii)), $\boldsymbol{\varepsilon}_{t}=\boldsymbol{\Gamma}_{0}\mathbf{u}_{t}$
is independent of $\mathbf{x}_{t}$ (Assumption \ref{Ass-Red form mom}
(i)) and the copies $1$ and $2$ are independent. The same argument,
with $\mathbf{e}^{\prime}_{K}$ in place of $\mathbf{e}^{\prime}_{k}$,
applies to the last component of $Y_{1}-Y_{2}$ and of $Y_{1}-Y_{3}$.

(i) \emph{Continuity and domination.} Let $\mathcal{N}$ be a compact
set of pairs $\left(\mathbf{S},\mathbf{A}\right)$, and let $C$ be
the maximum of $\left\Vert \mathbf{O}\left(\boldsymbol{\omega}\right)\mathbf{S}\right\Vert _{F}$
and $\left\Vert \mathbf{O}\left(\boldsymbol{\omega}\right)\mathbf{S}\left(\mathbf{A}-\mathbf{A}_{0}\right)\right\Vert _{F}$
over $\boldsymbol{\omega}\in\Omega$ and $\left(\mathbf{S},\mathbf{A}\right)\in\mathcal{N}$,
which is finite because $\mathbf{O}\left(\boldsymbol{\omega}\right)$
is continuous and $\Omega\times\mathcal{N}$ is compact. Since $\mathbf{y}_{t}-\mathbf{A}\mathbf{x}_{t}=\mathbf{u}_{t}-\left(\mathbf{A}-\mathbf{A}_{0}\right)\mathbf{x}_{t}$,
\begin{equation}
X_{t}-X_{s}=\mathbf{e}^{\prime}_{k}\mathbf{O}\left(\boldsymbol{\omega}\right)\mathbf{S}\left(\mathbf{u}_{t}-\mathbf{u}_{s}\right)-\mathbf{e}^{\prime}_{k}\mathbf{O}\left(\boldsymbol{\omega}\right)\mathbf{S}\left(\mathbf{A}-\mathbf{A}_{0}\right)\left(\mathbf{x}_{t}-\mathbf{x}_{s}\right),\label{Eq-X_t-X_s}
\end{equation}
and $Y_{t}-Y_{s}$ is the same expression with $\mathbf{E}^{\prime}_{k}$
in place of $\mathbf{e}^{\prime}_{k}$. As $\left|\mathbf{e}^{\prime}_{k}\mathbf{v}\right|\leq\left|\mathbf{v}\right|$,
$\left|\mathbf{E}^{\prime}_{k}\mathbf{v}\right|\leq\left|\mathbf{v}\right|$
and $\left|\mathbf{M}\mathbf{v}\right|\leq\left\Vert \mathbf{M}\right\Vert _{F}\left|\mathbf{v}\right|$
for any matrix $\mathbf{M}$ and vector $\mathbf{v}$, 
\[
\left|X_{t}-X_{s}\right|\leq C\left(\left|\mathbf{u}_{t}-\mathbf{u}_{s}\right|+\left|\mathbf{x}_{t}-\mathbf{x}_{s}\right|\right),\qquad\left|Y_{t}-Y_{s}\right|\leq C\left(\left|\mathbf{u}_{t}-\mathbf{u}_{s}\right|+\left|\mathbf{x}_{t}-\mathbf{x}_{s}\right|\right).
\]
Let $\left(\widetilde{\boldsymbol{\omega}},\widetilde{\mathbf{S}},\widetilde{\mathbf{A}}\right)\in\Omega\times\mathcal{N}$
be another point, and denote with a tilde the corresponding values
of $X_{t}$ and $Y_{t}$. By the triangle inequality and the same
argument, 
\[
\left|\left|X_{t}-X_{s}\right|-\left|\widetilde{X}_{t}-\widetilde{X}_{s}\right|\right|\leq\left|X_{t}-X_{s}-\left(\widetilde{X}_{t}-\widetilde{X}_{s}\right)\right|\leq\kappa\left(\left|\mathbf{u}_{t}-\mathbf{u}_{s}\right|+\left|\mathbf{x}_{t}-\mathbf{x}_{s}\right|\right),
\]
and similarly for $Y_{t}$, where 
\[
\kappa\coloneqq\max\left\{ \left\Vert \mathbf{O}\left(\boldsymbol{\omega}\right)\mathbf{S}-\mathbf{O}\left(\widetilde{\boldsymbol{\omega}}\right)\widetilde{\mathbf{S}}\right\Vert _{F},\left\Vert \mathbf{O}\left(\boldsymbol{\omega}\right)\mathbf{S}\left(\mathbf{A}-\mathbf{A}_{0}\right)-\mathbf{O}\left(\widetilde{\boldsymbol{\omega}}\right)\widetilde{\mathbf{S}}\left(\widetilde{\mathbf{A}}-\mathbf{A}_{0}\right)\right\Vert _{F}\right\} 
\]
tends to zero as $\left(\widetilde{\boldsymbol{\omega}},\widetilde{\mathbf{S}},\widetilde{\mathbf{A}}\right)\rightarrow\left(\boldsymbol{\omega},\mathbf{S},\mathbf{A}\right)$,
because $\mathbf{O}$ is continuous. Writing $\left|X\right|\left|Y\right|-\left|\widetilde{X}\right|\left|\widetilde{Y}\right|=\left(\left|X\right|-\left|\widetilde{X}\right|\right)\left|Y\right|+\left|\widetilde{X}\right|\left(\left|Y\right|-\left|\widetilde{Y}\right|\right)$,
we get 
\begin{equation}
\left|\left|X_{1}-X_{2}\right|\left|Y_{1}-Y_{2}\right|-\left|\widetilde{X}_{1}-\widetilde{X}_{2}\right|\left|\widetilde{Y}_{1}-\widetilde{Y}_{2}\right|\right|\leq2C\kappa\left(\left|\mathbf{u}_{1}-\mathbf{u}_{2}\right|+\left|\mathbf{x}_{1}-\mathbf{x}_{2}\right|\right)^{2},\label{Eq-BoundDiffQuot}
\end{equation}
and similarly for $\left|X_{1}-X_{2}\right|\left|Y_{1}-Y_{3}\right|$,
with $\left(\left|\mathbf{u}_{1}-\mathbf{u}_{2}\right|+\left|\mathbf{x}_{1}-\mathbf{x}_{2}\right|\right)\left(\left|\mathbf{u}_{1}-\mathbf{u}_{3}\right|+\left|\mathbf{x}_{1}-\mathbf{x}_{3}\right|\right)$
on the right-hand side, and for $\mathbb{E}\left|X_{1}-X_{2}\right|\mathbb{E}\left|Y_{1}-Y_{2}\right|$.
Since $\mathbb{E}\left|\mathbf{u}_{t}\right|^{2}+\mathbb{E}\left|\mathbf{x}_{t}\right|^{2}<\infty$,
the expectations of the right-hand sides are finite multiples of $\kappa$.
Taking expectations in (\ref{Eq-V explicit}), $\left|\mathcal{V}\left(\boldsymbol{\omega};\mathbf{S},\mathbf{A}\right)-\mathcal{V}\left(\widetilde{\boldsymbol{\omega}};\widetilde{\mathbf{S}},\widetilde{\mathbf{A}}\right)\right|$
is bounded by a constant times $\kappa$, and $\mathcal{V}$ is continuous
on $\Omega\times\mathcal{N}$.

\emph{Differentiability.} Let $\left(\boldsymbol{\omega},\mathbf{S},\mathbf{A}\right)$
belong to a neighbourhood of $\left(\boldsymbol{\omega}_{0},\mathbf{S}_{0},\mathbf{A}_{0}\right)$
in which $\lambda\in\left[\frac{1}{2},2\right]$ and such that a closed
ball of radius $\bar{h}>0$ centred at $\boldsymbol{\omega}$ is contained
in $\Omega$ (this is possible because $\boldsymbol{\omega}_{0}$
is an interior point).

First, $X_{1}\neq X_{2}$, $Y_{1}\neq Y_{2}$ and $Y_{1}\neq Y_{3}$
almost surely. Indeed, by \eqref{Eq-DeltaX}, $X_{1}-X_{2}=\lambda\left(\varepsilon_{k1}-\varepsilon_{k2}\right)+\xi$,
with $\lambda\neq0$ and $\xi$ independent of $\varepsilon_{k1}-\varepsilon_{k2}$;
conditioning on $\xi$, 
\[
\mathbb{P}\left(X_{1}=X_{2}\right)=\mathbb{E}\left[\mathbb{P}\left(\varepsilon_{k1}-\varepsilon_{k2}=-\xi/\lambda\left|\xi\right.\right)\right]=0,
\]
because $\varepsilon_{k1}-\varepsilon_{k2}$ has a density. The same
argument, applied to the last component of $Y_{1}-Y_{2}$ and of $Y_{1}-Y_{3}$,
shows that these vectors are almost surely different from zero.

Second, fix $j$, let $0<\left|h\right|\leq\bar{h}$, and let $\boldsymbol{\omega}^{h}$
be the vector obtained by adding $h$ to the $j$-th component of
$\boldsymbol{\omega}$, so that $X^{h}_{t}$ and $Y^{h}_{t}$ are
computed at $\boldsymbol{\omega}^{h}$. Fix a realization such that
$X_{1}\neq X_{2}$ and $Y_{1}\neq Y_{2}$, i.e. in the event $\left\{ X_{1}\neq X_{2},Y_{1}\neq Y_{2}\right\} $,
which has probability one. Since $\mathbf{O}$ is differentiable,
\begin{align}
\frac{X^{h}_{1}-X^{h}_{2}-\left(X_{1}-X_{2}\right)}{h} & =\mathbf{e}^{\prime}_{k}\frac{\mathbf{O}\left(\boldsymbol{\omega}^{h}\right)-\mathbf{O}\left(\boldsymbol{\omega}\right)}{h}\mathbf{S}\left\{ \mathbf{u}_{1}-\mathbf{u}_{2}-\left(\mathbf{A}-\mathbf{A}_{0}\right)\left(\mathbf{x}_{1}-\mathbf{x}_{2}\right)\right\} \nonumber \\
 & \rightarrow\mathbf{e}^{\prime}_{k}\mathbf{O}_{j}\left(\boldsymbol{\omega}\right)\mathbf{S}\left\{ \mathbf{u}_{1}-\mathbf{u}_{2}-\left(\mathbf{A}-\mathbf{A}_{0}\right)\left(\mathbf{x}_{1}-\mathbf{x}_{2}\right)\right\} \nonumber \\
 & =\frac{\partial\left(X_{1}-X_{2}\right)}{\partial\omega_{j}},\label{Eq-DerivativeOfDeltaX}
\end{align}
and in the same way, with $\mathbf{E}^{\prime}_{k}$ in place of $\mathbf{e}^{\prime}_{k}$,
$\left\{ Y^{h}_{1}-Y^{h}_{2}-\left(Y_{1}-Y_{2}\right)\right\} /h\rightarrow\partial\left(Y_{1}-Y_{2}\right)/\partial\omega_{j}$.
In particular, $X^{h}_{1}-X^{h}_{2}\rightarrow X_{1}-X_{2}$ and $Y^{h}_{1}-Y^{h}_{2}\rightarrow Y_{1}-Y_{2}$.

Apply Lemma \ref{Lm-Fact1} with $\mathbf{z}=Y_{1}-Y_{2}\neq\mathbf{0}$
and $\mathbf{c}=Y^{h}_{1}-Y^{h}_{2}-\left(Y_{1}-Y_{2}\right)$: 
\[
\left|\frac{\left|Y^{h}_{1}-Y^{h}_{2}\right|-\left|Y_{1}-Y_{2}\right|}{h}-\frac{\left(Y_{1}-Y_{2}\right)^{\prime}}{\left|Y_{1}-Y_{2}\right|}\frac{\mathbf{c}}{h}\right|\leq\frac{\left|\mathbf{c}\right|^{2}}{\left|h\right|\left|Y_{1}-Y_{2}\right|}=\left|\frac{\mathbf{c}}{h}\right|\frac{\left|\mathbf{c}\right|}{\left|Y_{1}-Y_{2}\right|}\rightarrow0,
\]
because $\mathbf{c}/h$ converges and $\mathbf{c}\rightarrow\mathbf{0}$.
Since $\mathbf{c}/h\rightarrow\partial\left(Y_{1}-Y_{2}\right)/\partial\omega_{j}$,
\[
\frac{\left|Y^{h}_{1}-Y^{h}_{2}\right|-\left|Y_{1}-Y_{2}\right|}{h}\rightarrow\frac{\left(Y_{1}-Y_{2}\right)^{\prime}}{\left|Y_{1}-Y_{2}\right|}\frac{\partial\left(Y_{1}-Y_{2}\right)}{\partial\omega_{j}}.
\]
The same argument with $z=X_{1}-X_{2}\neq0$, for which $\mathbf{z}^{\prime}\mathbf{c}/\left|\mathbf{z}\right|=\mathrm{sign}\left(z\right)c$,
gives 
\[
\frac{\left|X^{h}_{1}-X^{h}_{2}\right|-\left|X_{1}-X_{2}\right|}{h}\rightarrow\mathrm{sign}\left(X_{1}-X_{2}\right)\frac{\partial\left(X_{1}-X_{2}\right)}{\partial\omega_{j}}.
\]
Finally, writing 
\begin{align*}
 & \quad\left|X^{h}_{1}-X^{h}_{2}\right|\left|Y^{h}_{1}-Y^{h}_{2}\right|-\left|X_{1}-X_{2}\right|\left|Y_{1}-Y_{2}\right|\\
 & =\left(\left|X^{h}_{1}-X^{h}_{2}\right|-\left|X_{1}-X_{2}\right|\right)\left|Y^{h}_{1}-Y^{h}_{2}\right|\\
 & \quad+\left|X_{1}-X_{2}\right|\left(\left|Y^{h}_{1}-Y^{h}_{2}\right|-\left|Y_{1}-Y_{2}\right|\right),
\end{align*}
dividing by $h$ and using $\left|Y^{h}_{1}-Y^{h}_{2}\right|\rightarrow\left|Y_{1}-Y_{2}\right|$,
we obtain, almost surely, as $h\rightarrow0$, 
\begin{align*}
 & \frac{\left|X^{h}_{1}-X^{h}_{2}\right|\left|Y^{h}_{1}-Y^{h}_{2}\right|-\left|X_{1}-X_{2}\right|\left|Y_{1}-Y_{2}\right|}{h}\\
 & \quad\rightarrow\mathrm{sign}\left(X_{1}-X_{2}\right)\frac{\partial\left(X_{1}-X_{2}\right)}{\partial\omega_{j}}\left|Y_{1}-Y_{2}\right|+\left|X_{1}-X_{2}\right|\frac{\left(Y_{1}-Y_{2}\right)^{\prime}}{\left|Y_{1}-Y_{2}\right|}\frac{\partial\left(Y_{1}-Y_{2}\right)}{\partial\omega_{j}}.
\end{align*}
To prove differentiability under the integral sign, we use dominated
convergence and we show that the difference quotient is bounded by
a quantity independent of $h$. We start from \eqref{Eq-BoundDiffQuot},
and we note that, by the mean value theorem applied to $\mathbf{O}$,
the quantity $\kappa$ computed for the two points $\boldsymbol{\omega}$
and $\boldsymbol{\omega}^{h}$ is at most $\left|h\right|L$, where
$L$ is the maximum of $\left\Vert \left(\partial\mathbf{O}\left(\bar{\boldsymbol{\omega}}\right)/\partial\omega_{j}\right)\mathbf{S}\right\Vert _{F}$
and $\left\Vert \left(\partial\mathbf{O}\left(\bar{\boldsymbol{\omega}}\right)/\partial\omega_{j}\right)\mathbf{S}\left(\mathbf{A}-\mathbf{A}_{0}\right)\right\Vert _{F}$
over $\bar{\boldsymbol{\omega}}$ in the ball. The difference quotient
is therefore bounded in absolute value by $2CL\left(\left|\mathbf{u}_{1}-\mathbf{u}_{2}\right|+\left|\mathbf{x}_{1}-\mathbf{x}_{2}\right|\right)^{2}$,
which is integrable and does not depend on $h$. By dominated convergence,
$\mathbb{E}\left[\left|X_{1}-X_{2}\right|\left|Y_{1}-Y_{2}\right|\right]$
is differentiable with respect to $\omega_{j}$, and its derivative
is the expectation of the almost sure limit above. The same argument
applies to $\mathbb{E}\left|X_{1}-X_{2}\right|$, $\mathbb{E}\left|Y_{1}-Y_{2}\right|$
and $\mathbb{E}\left[\left|X_{1}-X_{2}\right|\left|Y_{1}-Y_{3}\right|\right]$;
for $\mathbb{E}\left|X_{1}-X_{2}\right|\mathbb{E}\left|Y_{1}-Y_{2}\right|$
we use the product rule. Hence the partial derivatives of $\mathcal{V}$
with respect to $\boldsymbol{\omega}$ exist and are obtained by differentiating
under the expectation sign; the convention for the derivative of $\left|\mathbf{z}\right|$
at $\mathbf{z}=\mathbf{0}$ is irrelevant, since this event has probability
zero.

Third, these partial derivatives are continuous in $\left(\boldsymbol{\omega},\mathbf{S},\mathbf{A}\right)$
in the neighbourhood. For instance, as the parameters converge, the
integrand $\mathrm{sign}\left(X_{1}-X_{2}\right)\left(\partial\left(X_{1}-X_{2}\right)/\partial\omega_{j}\right)\left|Y_{1}-Y_{2}\right|$
converges almost surely, because $\mathrm{sign}\left(\cdot\right)$
is continuous outside zero and $X_{1}-X_{2}\neq0$ almost surely at
the limit point, while $X_{1}-X_{2}$, $Y_{1}-Y_{2}$ and 
\[
\frac{\partial\left(X_{1}-X_{2}\right)}{\partial\omega_{j}}=\mathbf{e}^{\prime}_{k}\frac{\partial\mathbf{O}\left(\boldsymbol{\omega}\right)}{\partial\omega_{j}}\mathbf{S}\left\{ \mathbf{u}_{1}-\mathbf{u}_{2}-\left(\mathbf{A}-\mathbf{A}_{0}\right)\left(\mathbf{x}_{1}-\mathbf{x}_{2}\right)\right\} 
\]
are continuous in the parameters; moreover, the integrand is bounded
by $CL\left(\left|\mathbf{u}_{1}-\mathbf{u}_{2}\right|+\left|\mathbf{x}_{1}-\mathbf{x}_{2}\right|\right)^{2}$.
Dominated convergence gives continuity, and the other terms are treated
in the same way. Since its partial derivatives are continuous, $\mathcal{V}$
is continuously differentiable with respect to $\boldsymbol{\omega}$
in the neighbourhood, and $\mathcal{G}\left(\boldsymbol{\omega};\mathbf{S},\mathbf{A}\right)$
is the vector of these partial derivatives.

(ii)--(iii) Since $\mathcal{V}\left(\boldsymbol{\omega};\mathbf{S},\mathbf{A}\right)\geq0$,
$\mathcal{V}\left(\boldsymbol{\omega}_{0};\mathbf{S}_{0},\mathbf{A}_{0}\right)=0$
(the components of $\boldsymbol{\varepsilon}_{t}$ are independent)
and $\boldsymbol{\omega}_{0}$ is an interior point, $\mathcal{G}\left(\boldsymbol{\omega}_{0};\mathbf{S}_{0},\mathbf{A}_{0}\right)=\mathbf{0}$.
By (i), the $j$-th component of $\mathcal{G}\left(\boldsymbol{\omega};\mathbf{S},\mathbf{A}\right)$
is obtained by differentiating (\ref{Eq-V explicit}) under the expectation
signs: it is the sum over $k$ of six terms, such as $\mathbb{E}\left[\mathrm{sign}\left(X_{1}-X_{2}\right)\left|Y_{1}-Y_{2}\right|\partial\left(X_{1}-X_{2}\right)/\partial\omega_{j}\right]$,
each of which is linear in one of the derivatives $\partial\left(X_{1}-X_{2}\right)/\partial\omega_{j}$,
$\partial\left(Y_{1}-Y_{2}\right)/\partial\omega_{j}$ and $\partial\left(Y_{1}-Y_{3}\right)/\partial\omega_{j}$,
whose values at $\left(\boldsymbol{\omega}_{0},\mathbf{S}_{0},\mathbf{A}_{0}\right)$
are $\mathbf{e}^{\prime}_{k}\mathbf{O}_{j0}\left(\mathbf{v}_{1}-\mathbf{v}_{2}\right)$,
$\mathbf{E}^{\prime}_{k}\mathbf{O}_{j0}\left(\mathbf{v}_{1}-\mathbf{v}_{2}\right)$
and $\mathbf{E}^{\prime}_{k}\mathbf{O}_{j0}\left(\mathbf{v}_{1}-\mathbf{v}_{3}\right)$;
the other factors are signs and norms. Each of the six terms has the
form $\mathbb{E}\left[\Phi D\right]$, where $D$ is one of the derivatives
$\partial\left(X_{1}-X_{2}\right)/\partial\omega_{j}$, $\partial\left(Y_{1}-Y_{2}\right)/\partial\omega_{j}$
and $\partial\left(Y_{1}-Y_{3}\right)/\partial\omega_{j}$, and $\Phi$
is the product of the remaining factors: signs, norms and, for the
terms that are products of two expectations, the expectation that
does not contain $D$. Denoting with a subscript $0$ the values at
$\left(\boldsymbol{\omega}_{0},\mathbf{S}_{0},\mathbf{A}_{0}\right)$,
\[
\Phi D-\Phi_{0}D_{0}=\Phi_{0}\left(D-D_{0}\right)+\left(\Phi-\Phi_{0}\right)D_{0}+\left(\Phi-\Phi_{0}\right)\left(D-D_{0}\right).
\]
We call the three terms on the right-hand side the changes of the
derivatives, of the other factors, and of both, and we treat them
in turn.

\emph{Changing the derivatives.} From \eqref{Eq-DerivativeOfDeltaX},
\[
\frac{\partial\left(X_{1}-X_{2}\right)}{\partial\omega_{j}}=\mathbf{e}^{\prime}_{k}\mathbf{O}_{j}\mathbf{S}\mathbf{S}^{-1}_{0}\mathbf{O}^{\prime}_{0}\left(\boldsymbol{\varepsilon}_{1}-\boldsymbol{\varepsilon}_{2}\right)-\mathbf{e}^{\prime}_{k}\mathbf{O}_{j}\mathbf{S}\left(\mathbf{A}-\mathbf{A}_{0}\right)\left(\mathbf{x}_{1}-\mathbf{x}_{2}\right),
\]
whose value at $\left(\boldsymbol{\omega}_{0},\mathbf{S}_{0},\mathbf{A}_{0}\right)$
is $\mathbf{e}^{\prime}_{k}\mathbf{O}_{j0}\mathbf{O}^{\prime}_{0}\left(\boldsymbol{\varepsilon}_{1}-\boldsymbol{\varepsilon}_{2}\right)=\mathbf{e}^{\prime}_{k}\mathbf{O}_{j0}\left(\mathbf{v}_{1}-\mathbf{v}_{2}\right)$.
Hence, 
\begin{align}
 & \quad\frac{\partial\left(X_{1}-X_{2}\right)}{\partial\omega_{j}}-\left.\frac{\partial\left(X_{1}-X_{2}\right)}{\partial\omega_{j}}\right|_{\left(\boldsymbol{\omega},\mathbf{S},\mathbf{A}\right)=\left(\boldsymbol{\omega}_{0},\mathbf{S}_{0},\mathbf{A}_{0}\right)}\nonumber \\
 & =\mathbf{e}^{\prime}_{k}\left\{ \mathbf{P}\left(\boldsymbol{\varepsilon}_{1}-\boldsymbol{\varepsilon}_{2}\right)-\mathbf{Q}\left(\mathbf{x}_{1}-\mathbf{x}_{2}\right)\right\} ,\label{Eq-D-D_0}\\
\mathbf{P} & \coloneqq\mathbf{O}_{j}\mathbf{S}\mathbf{S}^{-1}_{0}\mathbf{O}^{\prime}_{0}-\mathbf{O}_{j0}\mathbf{O}^{\prime}_{0},\nonumber \\
\mathbf{Q} & \coloneqq\mathbf{O}_{j}\mathbf{S}\left(\mathbf{A}-\mathbf{A}_{0}\right),\nonumber 
\end{align}
and, in the same way, the changes of $\partial\left(Y_{1}-Y_{2}\right)/\partial\omega_{j}$
and $\partial\left(Y_{1}-Y_{3}\right)/\partial\omega_{j}$ are 
\[
\mathbf{E}^{\prime}_{k}\left\{ \mathbf{P}\left(\boldsymbol{\varepsilon}_{1}-\boldsymbol{\varepsilon}_{2}\right)-\mathbf{Q}\left(\mathbf{x}_{1}-\mathbf{x}_{2}\right)\right\} \quad\text{and}\quad\mathbf{E}^{\prime}_{k}\left\{ \mathbf{P}\left(\boldsymbol{\varepsilon}_{1}-\boldsymbol{\varepsilon}_{3}\right)-\mathbf{Q}\left(\mathbf{x}_{1}-\mathbf{x}_{3}\right)\right\} .
\]
 The matrices $\mathbf{P}$ and $\mathbf{Q}$ do not depend on $k$,
and, since $\mathbf{O}$ is $\mathcal{C}^{2}$, 
\[
\left\Vert \mathbf{P}\right\Vert _{F}+\left\Vert \mathbf{Q}\right\Vert _{F}=O\left(\left|\boldsymbol{\omega}-\boldsymbol{\omega}_{0}\right|+\left\Vert \mathbf{S}-\mathbf{S}_{0}\right\Vert _{F}+\left\Vert \mathbf{A}-\mathbf{A}_{0}\right\Vert _{F}\right).
\]

Write $\mathbf{c}_{ts}\coloneqq\mathbf{P}\left(\boldsymbol{\varepsilon}_{t}-\boldsymbol{\varepsilon}_{s}\right)-\mathbf{Q}\left(\mathbf{x}_{t}-\mathbf{x}_{s}\right)$,
so that the changes of the three derivatives are $\mathbf{e}^{\prime}_{k}\mathbf{c}_{12}$,
$\mathbf{E}^{\prime}_{k}\mathbf{c}_{12}$ and $\mathbf{E}^{\prime}_{k}\mathbf{c}_{13}$.
We have to prove that the sum over $k$ and over the six terms of
$\mathbb{E}\left[\Phi_{0}\left(D-D_{0}\right)\right]$ is zero. The
single terms are not zero in general, so the proof must use the whole
sum. We will express $D-D_{0}$ through \eqref{Eq-D-D_0} and the
corresponding formulas for $Y_{1}-Y_{2}$.

The idea is the following. At $\left(\boldsymbol{\omega}_{0},\mathbf{S}_{0},\mathbf{A}_{0}\right)$
we have $X_{t}=\varepsilon_{kt}$ and $Y_{t}=\boldsymbol{\varepsilon}_{\left(k+1\right):K,t}$.
If $\boldsymbol{\varepsilon}_{t}$ is replaced by $\boldsymbol{\varepsilon}_{t}+\mathbf{P}\boldsymbol{\varepsilon}_{t}-\mathbf{Q}\mathbf{x}_{t}$
for every $t$, the differences $\varepsilon_{k1}-\varepsilon_{k2}$,
$\boldsymbol{\varepsilon}_{\left(k+1\right):K,1}-\boldsymbol{\varepsilon}_{\left(k+1\right):K,2}$
and $\boldsymbol{\varepsilon}_{\left(k+1\right):K,1}-\boldsymbol{\varepsilon}_{\left(k+1\right):K,3}$
change by $\mathbf{e}^{\prime}_{k}\mathbf{c}_{12}$, $\mathbf{E}^{\prime}_{k}\mathbf{c}_{12}$
and $\mathbf{E}^{\prime}_{k}\mathbf{c}_{13}$, that is, by $D-D_{0}$.
We multiply this perturbation by a real number $\tau$, compute (\ref{Eq-V explicit})
from the perturbed errors, and differentiate with respect to $\tau$
at $\tau=0$. This gives the same six terms as the differentiation
with respect to $\omega_{j}$ in (i), with two differences: the factors
$\Phi$ are evaluated at $\tau=0$, where they are equal to $\Phi_{0}$,
and the derivatives $D$ are replaced by the derivatives of the perturbed
differences with respect to $\tau$, which are $D-D_{0}$. Hence this
derivative is the sum we are interested in. On the other hand, since
the same perturbation is applied for every $t$, (\ref{Eq-V explicit})
computed from the perturbed errors is still a sum of squared distance
covariances. It is therefore nonnegative, and it is zero at $\tau=0$,
where the errors are not perturbed. Hence $\tau=0$ is a minimum point,
and the derivative there is zero.

We now give the details. For $\tau\in\mathbb{R}$, let 
\[
X^{\tau}_{t}\coloneqq\mathbf{e}^{\prime}_{k}\left\{ \boldsymbol{\varepsilon}_{t}+\tau\left(\mathbf{P}\boldsymbol{\varepsilon}_{t}-\mathbf{Q}\mathbf{x}_{t}\right)\right\} ,\qquad Y^{\tau}_{t}\coloneqq\mathbf{E}^{\prime}_{k}\left\{ \boldsymbol{\varepsilon}_{t}+\tau\left(\mathbf{P}\boldsymbol{\varepsilon}_{t}-\mathbf{Q}\mathbf{x}_{t}\right)\right\} ,
\]
so that $X^{0}_{t}=\varepsilon_{kt}$ and $Y^{0}_{t}=\boldsymbol{\varepsilon}_{\left(k+1\right):K,t}$
are the values of $X_{t}$ and $Y_{t}$ at $\left(\boldsymbol{\omega}_{0},\mathbf{S}_{0},\mathbf{A}_{0}\right)$,
and 
\[
X^{\tau}_{t}-X^{\tau}_{s}=X^{0}_{t}-X^{0}_{s}+\tau\mathbf{e}^{\prime}_{k}\mathbf{c}_{ts},\qquad Y^{\tau}_{t}-Y^{\tau}_{s}=Y^{0}_{t}-Y^{0}_{s}+\tau\mathbf{E}^{\prime}_{k}\mathbf{c}_{ts}.
\]
Let $f\left(\tau\right)$ be (\ref{Eq-V explicit}) with $X_{t}$
and $Y_{t}$ replaced by $X^{\tau}_{t}$ and $Y^{\tau}_{t}$: 
\begin{align*}
f\left(\tau\right) & \coloneqq\sum^{K-1}_{k=1}\left\{ \mathbb{E}\left[\left|X^{\tau}_{1}-X^{\tau}_{2}\right|\left|Y^{\tau}_{1}-Y^{\tau}_{2}\right|\right]+\mathbb{E}\left|X^{\tau}_{1}-X^{\tau}_{2}\right|\mathbb{E}\left|Y^{\tau}_{1}-Y^{\tau}_{2}\right|\right.\\
 & \quad\left.-2\mathbb{E}\left[\left|X^{\tau}_{1}-X^{\tau}_{2}\right|\left|Y^{\tau}_{1}-Y^{\tau}_{3}\right|\right]\right\} .
\end{align*}

We show that $\tau=0$ is a minimum point of $f$. Each term in braces
is the squared distance covariance between $X^{\tau}_{t}$ and $Y^{\tau}_{t}$,
so that $f\left(\tau\right)\geq0$. For $\tau=0$, $X^{0}_{t}=\varepsilon_{kt}$
and $Y^{0}_{t}=\boldsymbol{\varepsilon}_{\left(k+1\right):K,t}$ are
independent, so that $f\left(0\right)=0$.

We obtain the derivative of $f$ at $\tau=0$. Consider the first
term in braces. We have 
\begin{multline*}
\left|X^{\tau}_{1}-X^{\tau}_{2}\right|\left|Y^{\tau}_{1}-Y^{\tau}_{2}\right|-\left|X^{0}_{1}-X^{0}_{2}\right|\left|Y^{0}_{1}-Y^{0}_{2}\right|\\
=\left(\left|X^{\tau}_{1}-X^{\tau}_{2}\right|-\left|X^{0}_{1}-X^{0}_{2}\right|\right)\left|Y^{\tau}_{1}-Y^{\tau}_{2}\right|+\left|X^{0}_{1}-X^{0}_{2}\right|\left(\left|Y^{\tau}_{1}-Y^{\tau}_{2}\right|-\left|Y^{0}_{1}-Y^{0}_{2}\right|\right).
\end{multline*}
Since the components of $\boldsymbol{\varepsilon}_{t}$ have densities,
$X^{0}_{1}\neq X^{0}_{2}$ and $Y^{0}_{1}\neq Y^{0}_{2}$ almost surely.
The absolute value and the Euclidean norm are differentiable at nonzero
points. Hence the right-hand side divided by $\tau$ converges almost
surely, as $\tau\to0$, to 
\[
\mathrm{sign}\left(X^{0}_{1}-X^{0}_{2}\right)\left|Y^{0}_{1}-Y^{0}_{2}\right|\mathbf{e}^{\prime}_{k}\mathbf{c}_{12}+\left|X^{0}_{1}-X^{0}_{2}\right|\frac{\left(Y^{0}_{1}-Y^{0}_{2}\right)^{\prime}}{\left|Y^{0}_{1}-Y^{0}_{2}\right|}\mathbf{E}^{\prime}_{k}\mathbf{c}_{12}.
\]
By the triangle inequality, $\left|\left|X^{\tau}_{1}-X^{\tau}_{2}\right|-\left|X^{0}_{1}-X^{0}_{2}\right|\right|\leq\left|\tau\right|\left|\mathbf{e}^{\prime}_{k}\mathbf{c}_{12}\right|$
and $\left|\left|Y^{\tau}_{1}-Y^{\tau}_{2}\right|-\left|Y^{0}_{1}-Y^{0}_{2}\right|\right|\leq\left|\tau\right|\left|\mathbf{E}^{\prime}_{k}\mathbf{c}_{12}\right|$.
Therefore, for $0<\left|\tau\right|\leq1$, the right-hand side divided
by $\tau$ is bounded in absolute value by 
\[
\left|\mathbf{e}^{\prime}_{k}\mathbf{c}_{12}\right|\left(\left|Y^{0}_{1}-Y^{0}_{2}\right|+\left|\mathbf{E}^{\prime}_{k}\mathbf{c}_{12}\right|\right)+\left|X^{0}_{1}-X^{0}_{2}\right|\left|\mathbf{E}^{\prime}_{k}\mathbf{c}_{12}\right|.
\]
This bound is integrable by the Cauchy--Schwarz inequality, since
$\boldsymbol{\varepsilon}_{t}$ and $\mathbf{x}_{t}$ have finite
second moments. By dominated convergence, the derivative at $\tau=0$
of the first term in braces is the expectation of the limit. The other
two terms are treated in the same way, using the product rule for
the product of expectations. We obtain 
\begin{align*}
\left.\frac{\partial f\left(\tau\right)}{\partial\tau}\right|_{\tau=0} & =\sum^{K-1}_{k=1}\left\{ \mathbb{E}\left[\mathrm{sign}\left(X^{0}_{1}-X^{0}_{2}\right)\left|Y^{0}_{1}-Y^{0}_{2}\right|\mathbf{e}^{\prime}_{k}\mathbf{c}_{12}\right]\right.\\
 & \quad+\mathbb{E}\left[\left|X^{0}_{1}-X^{0}_{2}\right|\frac{\left(Y^{0}_{1}-Y^{0}_{2}\right)^{\prime}}{\left|Y^{0}_{1}-Y^{0}_{2}\right|}\mathbf{E}^{\prime}_{k}\mathbf{c}_{12}\right]\\
 & \quad+\mathbb{E}\left[\mathrm{sign}\left(X^{0}_{1}-X^{0}_{2}\right)\mathbb{E}\left|Y^{0}_{1}-Y^{0}_{2}\right|\mathbf{e}^{\prime}_{k}\mathbf{c}_{12}\right]\\
 & \quad+\mathbb{E}\left[\mathbb{E}\left|X^{0}_{1}-X^{0}_{2}\right|\frac{\left(Y^{0}_{1}-Y^{0}_{2}\right)^{\prime}}{\left|Y^{0}_{1}-Y^{0}_{2}\right|}\mathbf{E}^{\prime}_{k}\mathbf{c}_{12}\right]\\
 & \quad-2\mathbb{E}\left[\mathrm{sign}\left(X^{0}_{1}-X^{0}_{2}\right)\left|Y^{0}_{1}-Y^{0}_{3}\right|\mathbf{e}^{\prime}_{k}\mathbf{c}_{12}\right]\\
 & \quad\left.-2\mathbb{E}\left[\left|X^{0}_{1}-X^{0}_{2}\right|\frac{\left(Y^{0}_{1}-Y^{0}_{3}\right)^{\prime}}{\left|Y^{0}_{1}-Y^{0}_{3}\right|}\mathbf{E}^{\prime}_{k}\mathbf{c}_{13}\right]\right\} .
\end{align*}
In each line, the factor multiplying $\mathbf{e}^{\prime}_{k}\mathbf{c}_{12}$,
$\mathbf{E}^{\prime}_{k}\mathbf{c}_{12}$ or $\mathbf{E}^{\prime}_{k}\mathbf{c}_{13}$
is the factor $\Phi$ of the corresponding term evaluated at $X_{t}=X^{0}_{t}$
and $Y_{t}=Y^{0}_{t}$, that is, $\Phi_{0}$. The quantities $\mathbf{e}^{\prime}_{k}\mathbf{c}_{12}$,
$\mathbf{E}^{\prime}_{k}\mathbf{c}_{12}$ and $\mathbf{E}^{\prime}_{k}\mathbf{c}_{13}$
are the changes $D-D_{0}$. Hence the right-hand side is the sum over
$k$ and over the six terms of $\mathbb{E}\left[\Phi_{0}\left(D-D_{0}\right)\right]$.

Since $f\left(\tau\right)\geq0=f\left(0\right)$, the quotient $\left\{ f\left(\tau\right)-f\left(0\right)\right\} /\tau$
is nonnegative for $\tau>0$ and nonpositive for $\tau<0$. Letting
$\tau\to0$ from the right and from the left, the derivative of $f$
at $\tau=0$ is both $\geq0$ and $\leq0$, hence zero. Therefore
the sum over $k$ and over the six terms of $\mathbb{E}\left[\Phi_{0}\left(D-D_{0}\right)\right]$
is zero.

\emph{Changing the other factors.} At $\left(\boldsymbol{\omega}_{0},\mathbf{S}_{0},\mathbf{A}_{0}\right)$,
$X_{1}-X_{2}=\varepsilon_{k1}-\varepsilon_{k2}$, so the change of
$X_{1}-X_{2}$ is $X_{1}-X_{2}-\left(\varepsilon_{k1}-\varepsilon_{k2}\right)$.
From \eqref{Eq-X_t-X_s} and $\varepsilon_{k1}-\varepsilon_{k2}=\mathbf{e}^{\prime}_{k}\mathbf{O}_{0}\mathbf{S}_{0}\left(\mathbf{u}_{1}-\mathbf{u}_{2}\right)$,
we have 
\begin{align}
X_{1}-X_{2}-\left(\varepsilon_{k1}-\varepsilon_{k2}\right) & =\mathbf{e}^{\prime}_{k}\left\{ \mathbf{O}\left(\boldsymbol{\omega}\right)\mathbf{S}-\mathbf{O}_{0}\mathbf{S}_{0}\right\} \left(\mathbf{u}_{1}-\mathbf{u}_{2}\right)\nonumber \\
 & \quad-\mathbf{e}^{\prime}_{k}\mathbf{O}\left(\boldsymbol{\omega}\right)\mathbf{S}\left(\mathbf{A}-\mathbf{A}_{0}\right)\left(\mathbf{x}_{1}-\mathbf{x}_{2}\right).\label{Eq-DeltaX-DeltaEps_1}
\end{align}
We isolate the terms that are linear in $\boldsymbol{\omega}-\boldsymbol{\omega}_{0}$,
$\mathbf{S}-\mathbf{S}_{0}$ and $\mathbf{A}-\mathbf{A}_{0}$. In
the first term we write 
\begin{align*}
\mathbf{O}\left(\boldsymbol{\omega}\right)\mathbf{S}-\mathbf{O}_{0}\mathbf{S}_{0} & =\left\{ \mathbf{O}\left(\boldsymbol{\omega}\right)-\mathbf{O}_{0}\right\} \mathbf{S}_{0}+\mathbf{O}_{0}\left(\mathbf{S}-\mathbf{S}_{0}\right)+\left\{ \mathbf{O}\left(\boldsymbol{\omega}\right)-\mathbf{O}_{0}\right\} \left(\mathbf{S}-\mathbf{S}_{0}\right),\\
\mathbf{O}\left(\boldsymbol{\omega}\right)-\mathbf{O}_{0} & =\sum^{q_{\boldsymbol{\omega}}}_{\ell=1}\left(\omega_{\ell}-\omega_{0\ell}\right)\mathbf{O}_{\ell0}+\left\{ \mathbf{O}\left(\boldsymbol{\omega}\right)-\mathbf{O}_{0}-\sum^{q_{\boldsymbol{\omega}}}_{\ell=1}\left(\omega_{\ell}-\omega_{0\ell}\right)\mathbf{O}_{\ell0}\right\} ,
\end{align*}
the second identity being used in the term with $\mathbf{S}_{0}$.
In the second term we write $\mathbf{O}\left(\boldsymbol{\omega}\right)\mathbf{S}=\mathbf{O}_{0}\mathbf{S}_{0}+\left\{ \mathbf{O}\left(\boldsymbol{\omega}\right)\mathbf{S}-\mathbf{O}_{0}\mathbf{S}_{0}\right\} $.
Using $\mathbf{S}_{0}\left(\mathbf{u}_{1}-\mathbf{u}_{2}\right)=\mathbf{v}_{1}-\mathbf{v}_{2}$,
we obtain 
\begin{align}
X_{1}-X_{2}-\left(\varepsilon_{k1}-\varepsilon_{k2}\right) & =\sum^{q_{\boldsymbol{\omega}}}_{\ell=1}\left(\omega_{\ell}-\omega_{0\ell}\right)\mathbf{e}^{\prime}_{k}\mathbf{O}_{\ell0}\left(\mathbf{v}_{1}-\mathbf{v}_{2}\right)+\mathbf{e}^{\prime}_{k}\mathbf{O}_{0}\left(\mathbf{S}-\mathbf{S}_{0}\right)\left(\mathbf{u}_{1}-\mathbf{u}_{2}\right)\nonumber \\
 & \quad-\mathbf{e}^{\prime}_{k}\mathbf{O}_{0}\mathbf{S}_{0}\left(\mathbf{A}-\mathbf{A}_{0}\right)\left(\mathbf{x}_{1}-\mathbf{x}_{2}\right)\nonumber \\
 & \quad+\mathbf{e}^{\prime}_{k}\left\{ \mathbf{O}\left(\boldsymbol{\omega}\right)-\mathbf{O}_{0}-\sum^{q_{\boldsymbol{\omega}}}_{\ell=1}\left(\omega_{\ell}-\omega_{0\ell}\right)\mathbf{O}_{\ell0}\right\} \left(\mathbf{v}_{1}-\mathbf{v}_{2}\right)\nonumber \\
 & \quad+\mathbf{e}^{\prime}_{k}\left\{ \mathbf{O}\left(\boldsymbol{\omega}\right)-\mathbf{O}_{0}\right\} \left(\mathbf{S}-\mathbf{S}_{0}\right)\left(\mathbf{u}_{1}-\mathbf{u}_{2}\right)\nonumber \\
 & \quad-\mathbf{e}^{\prime}_{k}\left\{ \mathbf{O}\left(\boldsymbol{\omega}\right)\mathbf{S}-\mathbf{O}_{0}\mathbf{S}_{0}\right\} \left(\mathbf{A}-\mathbf{A}_{0}\right)\left(\mathbf{x}_{1}-\mathbf{x}_{2}\right).\label{Eq-DeltaX-DeltaEps}
\end{align}
The first three terms are linear in $\boldsymbol{\omega}-\boldsymbol{\omega}_{0}$,
$\mathbf{S}-\mathbf{S}_{0}$ and $\mathbf{A}-\mathbf{A}_{0}$. The
last three are of second order and they can be bounded as follows.
Indeed, $\mathbf{O}\left(\boldsymbol{\omega}\right)$ is twice continuously
differentiable and $\mathbf{O}_{\ell0}$ is its derivative with respect
to $\omega_{\ell}$ at $\boldsymbol{\omega}_{0}$. By Taylor's theorem,
for $\boldsymbol{\omega}$ in a neighbourhood of $\boldsymbol{\omega}_{0}$,
\[
\left\Vert \mathbf{O}\left(\boldsymbol{\omega}\right)-\mathbf{O}_{0}-\sum^{q_{\boldsymbol{\omega}}}_{\ell=1}\left(\omega_{\ell}-\omega_{0\ell}\right)\mathbf{O}_{\ell0}\right\Vert _{F}\leq C\left|\boldsymbol{\omega}-\boldsymbol{\omega}_{0}\right|^{2},\qquad\left\Vert \mathbf{O}\left(\boldsymbol{\omega}\right)-\mathbf{O}_{0}\right\Vert _{F}\leq C\left|\boldsymbol{\omega}-\boldsymbol{\omega}_{0}\right|,
\]
for a constant $C$. Moreover, $\left\Vert \mathbf{O}\left(\boldsymbol{\omega}\right)\mathbf{S}-\mathbf{O}_{0}\mathbf{S}_{0}\right\Vert _{F}\leq\left\Vert \mathbf{O}\left(\boldsymbol{\omega}\right)-\mathbf{O}_{0}\right\Vert _{F}\left\Vert \mathbf{S}\right\Vert _{F}+\left\Vert \mathbf{O}_{0}\right\Vert _{F}\left\Vert \mathbf{S}-\mathbf{S}_{0}\right\Vert _{F}$.
For any matrix $\mathbf{M}$ and vector $\mathbf{z}$, $\left|\mathbf{e}^{\prime}_{k}\mathbf{M}\mathbf{z}\right|\leq\left\Vert \mathbf{M}\right\Vert _{F}\left|\mathbf{z}\right|$,
and $\left|\mathbf{v}_{1}-\mathbf{v}_{2}\right|\leq\left\Vert \mathbf{S}_{0}\right\Vert _{F}\left|\mathbf{u}_{1}-\mathbf{u}_{2}\right|$.
Hence, for $\left(\boldsymbol{\omega},\mathbf{S}\right)$ in a neighbourhood
of $\left(\boldsymbol{\omega}_{0},\mathbf{S}_{0}\right)$, the last
three terms are bounded by a multiple of 
\[
\left(\left|\mathbf{u}_{1}-\mathbf{u}_{2}\right|+\left|\mathbf{x}_{1}-\mathbf{x}_{2}\right|\right)\left(\left|\boldsymbol{\omega}-\boldsymbol{\omega}_{0}\right|+\left\Vert \mathbf{S}-\mathbf{S}_{0}\right\Vert _{F}+\left\Vert \mathbf{A}-\mathbf{A}_{0}\right\Vert _{F}\right)^{2}.
\]
The changes $Y_{1}-Y_{2}-\left(\boldsymbol{\varepsilon}_{\left(k+1\right):K,1}-\boldsymbol{\varepsilon}_{\left(k+1\right):K,2}\right)$
and $Y_{1}-Y_{3}-\left(\boldsymbol{\varepsilon}_{\left(k+1\right):K,1}-\boldsymbol{\varepsilon}_{\left(k+1\right):K,3}\right)$
are obtained in the same way, with $\mathbf{E}^{\prime}_{k}$ in place
of $\mathbf{e}^{\prime}_{k}$ (and the subscript $3$ in place of
$2$), using $\left|\mathbf{E}^{\prime}_{k}\mathbf{M}\mathbf{z}\right|\leq\left\Vert \mathbf{M}\right\Vert _{F}\left|\mathbf{z}\right|$.
Products of the changes of two factors give contributions of smaller
order. Indeed, each $\Phi$ is the product of a norm, $\left|X_{1}-X_{2}\right|$,
$\left|Y_{1}-Y_{2}\right|$ or $\left|Y_{1}-Y_{3}\right|$ (or its
expectation), and of a sign or a unit vector. Let $\delta\coloneqq\left|\boldsymbol{\omega}-\boldsymbol{\omega}_{0}\right|+\left\Vert \mathbf{S}-\mathbf{S}_{0}\right\Vert _{F}+\left\Vert \mathbf{A}-\mathbf{A}_{0}\right\Vert _{F}\leq1$.
By the triangle inequality, the change of the norm is at most the
norm of the change of its argument, hence, by \eqref{Eq-DeltaX-DeltaEps},
at most
\[
C\delta\left(\left|\mathbf{u}_{1}-\mathbf{u}_{2}\right|+\left|\mathbf{x}_{1}-\mathbf{x}_{2}\right|+\left|\mathbf{u}_{1}-\mathbf{u}_{3}\right|+\left|\mathbf{x}_{1}-\mathbf{x}_{3}\right|\right).
\]
The change of the sign or of the unit vector is at most $2$ and tends
to zero almost surely, because its argument at $\left(\boldsymbol{\omega}_{0},\mathbf{S}_{0},\mathbf{A}_{0}\right)$
is almost surely different from zero. Hence the product of the two
changes and of $D_{0}$, divided by $\delta$, tends to zero almost
surely and is bounded by \[2C\left(\left|\mathbf{u}_{1}-\mathbf{u}_{2}\right|+\left|\mathbf{x}_{1}-\mathbf{x}_{2}\right|+\left|\mathbf{u}_{1}-\mathbf{u}_{3}\right|+\left|\mathbf{x}_{1}-\mathbf{x}_{3}\right|\right)\left|D_{0}\right|,\]
which is integrable. Dominated convergence gives the result.

We now compute the contribution of the change of each factor, keeping
the terms that are linear in $\boldsymbol{\omega}-\boldsymbol{\omega}_{0}$;
they give $\mathbf{C}_{0}\left(\boldsymbol{\omega}-\boldsymbol{\omega}_{0}\right)$.
The terms that are linear in $\mathbf{S}-\mathbf{S}_{0}$ are obtained
in the same way, with $\mathbf{O}_{0}\left(\mathbf{S}-\mathbf{S}_{0}\right)\left(\mathbf{u}_{t}-\mathbf{u}_{s}\right)$
in place of $\sum^{q_{\boldsymbol{\omega}}}_{\ell=1}\left(\omega_{\ell}-\omega_{0\ell}\right)\mathbf{O}_{\ell0}\left(\mathbf{v}_{t}-\mathbf{v}_{s}\right)$,
and give $\mathbf{M}_{1}\mathrm{vec}\left(\mathbf{S}-\mathbf{S}_{0}\right)$.
The terms that are linear in $\mathbf{A}-\mathbf{A}_{0}$ vanish (see
below).

Let us start from the change of $\left|X_{1}-X_{2}\right|$. This
factor appears in the terms 
\begin{align*}
 & \mathbb{E}\left[\left|X_{1}-X_{2}\right|\frac{\left(Y_{1}-Y_{2}\right)^{\prime}}{\left|Y_{1}-Y_{2}\right|}\frac{\partial\left(Y_{1}-Y_{2}\right)}{\partial\omega_{j}}\right],\\
 & \mathbb{E}\left|X_{1}-X_{2}\right|\mathbb{E}\left[\frac{\left(Y_{1}-Y_{2}\right)^{\prime}}{\left|Y_{1}-Y_{2}\right|}\frac{\partial\left(Y_{1}-Y_{2}\right)}{\partial\omega_{j}}\right],\\
 & -2\mathbb{E}\left[\left|X_{1}-X_{2}\right|\frac{\left(Y_{1}-Y_{3}\right)^{\prime}}{\left|Y_{1}-Y_{3}\right|}\frac{\partial\left(Y_{1}-Y_{3}\right)}{\partial\omega_{j}}\right].
\end{align*}
At $\left(\boldsymbol{\omega}_{0},\mathbf{S}_{0},\mathbf{A}_{0}\right)$,
the factor multiplying $\left|X_{1}-X_{2}\right|$ in the first term
is 
\[
\frac{\left(\boldsymbol{\varepsilon}_{\left(k+1\right):K,1}-\boldsymbol{\varepsilon}_{\left(k+1\right):K,2}\right)^{\prime}}{\left|\boldsymbol{\varepsilon}_{\left(k+1\right):K,1}-\boldsymbol{\varepsilon}_{\left(k+1\right):K,2}\right|}\mathbf{E}^{\prime}_{k}\mathbf{O}_{j0}\left(\mathbf{v}_{1}-\mathbf{v}_{2}\right)=f_{2kj}\left(\mathbf{u}_{1},\mathbf{u}_{2}\right).
\]
Similarly, in the second and third terms the factors are $\mathbb{E}\left[f_{2kj}\left(\mathbf{u}_{1},\mathbf{u}_{2}\right)\right]$
and $f_{2kj}\left(\mathbf{u}_{1},\mathbf{u}_{3}\right)$. Let $z\coloneqq\varepsilon_{k1}-\varepsilon_{k2}$
and let $c\coloneqq X_{1}-X_{2}-z$ be the change of $X_{1}-X_{2}$.
Then 
\[
\left|X_{1}-X_{2}\right|-\left|z\right|=\mathrm{sign}\left(z\right)c+R,
\]
where, by Lemma \ref{Lm-Fact1} (for scalars, $z/\left|z\right|=\mathrm{sign}\left(z\right)$),
$0\leq R\leq\min\left\{ 2\left|c\right|,c^{2}/\left|z\right|\right\} $;
we show below that $R$ is of smaller order. Hence the part of the
change of $\left|X_{1}-X_{2}\right|$ that is linear in $\boldsymbol{\omega}-\boldsymbol{\omega}_{0}$
is $\mathrm{sign}\left(z\right)$ times the part of $c$ that is linear
in $\boldsymbol{\omega}-\boldsymbol{\omega}_{0}$, that is, by the
expansion of $c$,
\[
\sum^{q_{\boldsymbol{\omega}}}_{\ell=1}\left(\omega_{\ell}-\omega_{0\ell}\right)\mathrm{sign}\left(\varepsilon_{k1}-\varepsilon_{k2}\right)\mathbf{e}^{\prime}_{k}\mathbf{O}_{\ell0}\left(\mathbf{v}_{1}-\mathbf{v}_{2}\right)=\sum^{q_{\boldsymbol{\omega}}}_{\ell=1}\left(\omega_{\ell}-\omega_{0\ell}\right)f_{1k\ell}\left(\mathbf{u}_{1},\mathbf{u}_{2}\right).
\]
Multiplying by $f_{2kj}\left(\mathbf{u}_{1},\mathbf{u}_{2}\right)$,
$\mathbb{E}\left[f_{2kj}\left(\mathbf{u}_{1},\mathbf{u}_{2}\right)\right]$
and $f_{2kj}\left(\mathbf{u}_{1},\mathbf{u}_{3}\right)$ and taking
expectations, the change of $\left|X_{1}-X_{2}\right|$ contributes
\begin{align*}
 & \quad\sum^{q_{\boldsymbol{\omega}}}_{\ell=1}\left(\omega_{\ell}-\omega_{0\ell}\right)\left\{ \mathbb{E}\left[f_{1k\ell}\left(\mathbf{u}_{1},\mathbf{u}_{2}\right)f_{2kj}\left(\mathbf{u}_{1},\mathbf{u}_{2}\right)\right]+\mathbb{E}\left[f_{1k\ell}\left(\mathbf{u}_{1},\mathbf{u}_{2}\right)\right]\mathbb{E}\left[f_{2kj}\left(\mathbf{u}_{1},\mathbf{u}_{2}\right)\right]\right.\\
 & \quad\quad\left.-2\mathbb{E}\left[f_{1k\ell}\left(\mathbf{u}_{1},\mathbf{u}_{2}\right)f_{2kj}\left(\mathbf{u}_{1},\mathbf{u}_{3}\right)\right]\right\} \\
 & =\sum^{q_{\boldsymbol{\omega}}}_{\ell=1}\left(\omega_{\ell}-\omega_{0\ell}\right)\mathbb{E}\left[f_{1k\ell}\left(\mathbf{u}_{1},\mathbf{u}_{2}\right)\left\{ f_{2kj}\left(\mathbf{u}_{1},\mathbf{u}_{2}\right)-2f_{2kj}\left(\mathbf{u}_{1},\mathbf{u}_{3}\right)\right\} \right],
\end{align*}
because $\mathbb{E}\left[f_{2kj}\left(\mathbf{u}_{1},\mathbf{u}_{2}\right)\right]=0$
(see below). Summed over $k$, this gives the third line of (\ref{Eq-Hessian}).

Now we consider the change of $\left|Y_{1}-Y_{2}\right|$ and $\left|Y_{1}-Y_{3}\right|$.
These factors appear in the terms 
\begin{align*}
 & \mathbb{E}\left[\mathrm{sign}\left(X_{1}-X_{2}\right)\left|Y_{1}-Y_{2}\right|\frac{\partial\left(X_{1}-X_{2}\right)}{\partial\omega_{j}}\right],\\
 & \mathbb{E}\left[\mathrm{sign}\left(X_{1}-X_{2}\right)\frac{\partial\left(X_{1}-X_{2}\right)}{\partial\omega_{j}}\right]\mathbb{E}\left|Y_{1}-Y_{2}\right|,\\
 & -2\mathbb{E}\left[\mathrm{sign}\left(X_{1}-X_{2}\right)\left|Y_{1}-Y_{3}\right|\frac{\partial\left(X_{1}-X_{2}\right)}{\partial\omega_{j}}\right].
\end{align*}
At $\left(\boldsymbol{\omega}_{0},\mathbf{S}_{0},\mathbf{A}_{0}\right)$,
$\mathrm{sign}\left(X_{1}-X_{2}\right)\partial\left(X_{1}-X_{2}\right)/\partial\omega_{j}=\mathrm{sign}\left(\varepsilon_{k1}-\varepsilon_{k2}\right)\mathbf{e}^{\prime}_{k}\mathbf{O}_{j0}\left(\mathbf{v}_{1}-\mathbf{v}_{2}\right)=f_{1kj}\left(\mathbf{u}_{1},\mathbf{u}_{2}\right)$.
Let $\mathbf{z}\coloneqq\boldsymbol{\varepsilon}_{\left(k+1\right):K,1}-\boldsymbol{\varepsilon}_{\left(k+1\right):K,2}$
and let $\mathbf{c}\coloneqq Y_{1}-Y_{2}-\mathbf{z}$ be the change
of $Y_{1}-Y_{2}$. Then 
\[
\left|Y_{1}-Y_{2}\right|-\left|\mathbf{z}\right|=\frac{\mathbf{z}^{\prime}}{\left|\mathbf{z}\right|}\mathbf{c}+R,
\]
where, by Lemma \ref{Lm-Fact1}, $0\leq R\leq\min\left\{ 2\left|\mathbf{c}\right|,\left|\mathbf{c}\right|^{2}/\left|\mathbf{z}\right|\right\} $;
we show below that $R$ is of smaller order. Hence the part of the
change of $\left|Y_{1}-Y_{2}\right|$ that is linear in $\boldsymbol{\omega}-\boldsymbol{\omega}_{0}$
is $\mathbf{z}^{\prime}/\left|\mathbf{z}\right|$ times the part of
$\mathbf{c}$ that is linear in $\boldsymbol{\omega}-\boldsymbol{\omega}_{0}$,
that is,
\[
\sum^{q_{\boldsymbol{\omega}}}_{\ell=1}\left(\omega_{\ell}-\omega_{0\ell}\right)\frac{\mathbf{z}^{\prime}}{\left|\mathbf{z}\right|}\mathbf{E}^{\prime}_{k}\mathbf{O}_{\ell0}\left(\mathbf{v}_{1}-\mathbf{v}_{2}\right)=\sum^{q_{\boldsymbol{\omega}}}_{\ell=1}\left(\omega_{\ell}-\omega_{0\ell}\right)f_{2k\ell}\left(\mathbf{u}_{1},\mathbf{u}_{2}\right),
\]
and similarly for $\left|Y_{1}-Y_{3}\right|$, with $f_{2k\ell}\left(\mathbf{u}_{1},\mathbf{u}_{3}\right)$.
Hence the change of these factors contributes 
\[
\sum^{q_{\boldsymbol{\omega}}}_{\ell=1}\left(\omega_{\ell}-\omega_{0\ell}\right)\mathbb{E}\left[f_{1kj}\left(\mathbf{u}_{1},\mathbf{u}_{2}\right)\left\{ f_{2k\ell}\left(\mathbf{u}_{1},\mathbf{u}_{2}\right)-2f_{2k\ell}\left(\mathbf{u}_{1},\mathbf{u}_{3}\right)\right\} \right],
\]
where the contribution of the second term, $\mathbb{E}\left[f_{1kj}\left(\mathbf{u}_{1},\mathbf{u}_{2}\right)\right]\mathbb{E}\left[f_{2k\ell}\left(\mathbf{u}_{1},\mathbf{u}_{2}\right)\right]$,
is zero because $\mathbb{E}\left[f_{1kj}\left(\mathbf{u}_{1},\mathbf{u}_{2}\right)\right]=0$
(see below). Summed over $k$, this gives the second line of (\ref{Eq-Hessian}).

Now we consider the change of $\left(Y_{1}-Y_{2}\right)/\left|Y_{1}-Y_{2}\right|$
and $\left(Y_{1}-Y_{3}\right)/\left|Y_{1}-Y_{3}\right|$, for $k\leq K-2$.
These factors appear in the three terms displayed for the change of
$\left|X_{1}-X_{2}\right|$, where at $\left(\boldsymbol{\omega}_{0},\mathbf{S}_{0},\mathbf{A}_{0}\right)$
they are multiplied by $\left|X_{1}-X_{2}\right|=\left|\varepsilon_{k1}-\varepsilon_{k2}\right|$
(or its expectation) and by $\partial\left(Y_{1}-Y_{2}\right)/\partial\omega_{j}=\mathbf{E}^{\prime}_{k}\mathbf{O}_{j0}\left(\mathbf{v}_{1}-\mathbf{v}_{2}\right)$.
Let $\mathbf{z}\coloneqq\boldsymbol{\varepsilon}_{\left(k+1\right):K,1}-\boldsymbol{\varepsilon}_{\left(k+1\right):K,2}$
and $\mathbf{c}\coloneqq Y_{1}-Y_{2}-\mathbf{z}$. By Lemma \ref{Lm-Fact1},
the norm of
\[
\frac{Y_{1}-Y_{2}}{\left|Y_{1}-Y_{2}\right|}-\frac{\mathbf{z}}{\left|\mathbf{z}\right|}-\frac{1}{\left|\mathbf{z}\right|}\left(\mathbf{I}-\frac{\mathbf{z}\mathbf{z}^{\prime}}{\left|\mathbf{z}\right|^{2}}\right)\mathbf{c}
\]
is bounded by $4\left(\left|\mathbf{c}\right|/\left|\mathbf{z}\right|\right)\min\left\{ 1,\left|\mathbf{c}\right|/\left|\mathbf{z}\right|\right\} $;
we show below that this remainder is of smaller order. Hence the part
of the change of $\left(Y_{1}-Y_{2}\right)/\left|Y_{1}-Y_{2}\right|$
that is linear in $\boldsymbol{\omega}-\boldsymbol{\omega}_{0}$ is
$\left(\mathbf{I}-\mathbf{z}\mathbf{z}^{\prime}/\left|\mathbf{z}\right|^{2}\right)/\left|\mathbf{z}\right|$
times the part of $\mathbf{c}$ that is linear in $\boldsymbol{\omega}-\boldsymbol{\omega}_{0}$,
that is,
\[
\sum^{q_{\boldsymbol{\omega}}}_{\ell=1}\left(\omega_{\ell}-\omega_{0\ell}\right)\frac{1}{\left|\mathbf{z}\right|}\left(\mathbf{I}-\frac{\mathbf{z}\mathbf{z}^{\prime}}{\left|\mathbf{z}\right|^{2}}\right)\mathbf{E}^{\prime}_{k}\mathbf{O}_{\ell0}\left(\mathbf{v}_{1}-\mathbf{v}_{2}\right).
\]
Transposing and multiplying by $\mathbf{E}^{\prime}_{k}\mathbf{O}_{j0}\left(\mathbf{v}_{1}-\mathbf{v}_{2}\right)$
gives 
\begin{align*}
 & \quad\sum^{q_{\boldsymbol{\omega}}}_{\ell=1}\left(\omega_{\ell}-\omega_{0\ell}\right)\frac{\left(\mathbf{v}_{1}-\mathbf{v}_{2}\right)^{\prime}\mathbf{O}^{\prime}_{\ell0}\mathbf{E}_{k}\mathbf{E}^{\prime}_{k}\mathbf{O}_{j0}\left(\mathbf{v}_{1}-\mathbf{v}_{2}\right)-\dfrac{\mathbf{z}^{\prime}\mathbf{E}^{\prime}_{k}\mathbf{O}_{\ell0}\left(\mathbf{v}_{1}-\mathbf{v}_{2}\right)}{\left|\mathbf{z}\right|}\dfrac{\mathbf{z}^{\prime}\mathbf{E}^{\prime}_{k}\mathbf{O}_{j0}\left(\mathbf{v}_{1}-\mathbf{v}_{2}\right)}{\left|\mathbf{z}\right|}}{\left|\mathbf{z}\right|}\\
 & =\sum^{q_{\boldsymbol{\omega}}}_{\ell=1}\left(\omega_{\ell}-\omega_{0\ell}\right)f_{3kj\ell}\left(\mathbf{u}_{1},\mathbf{u}_{2}\right),
\end{align*}
since the two fractions in the numerator are $f_{2k\ell}\left(\mathbf{u}_{1},\mathbf{u}_{2}\right)$
and $f_{2kj}\left(\mathbf{u}_{1},\mathbf{u}_{2}\right)$, and the
quadratic form is a scalar, hence equal to its transpose $\left(\mathbf{v}_{1}-\mathbf{v}_{2}\right)^{\prime}\mathbf{O}^{\prime}_{j0}\mathbf{E}_{k}\mathbf{E}^{\prime}_{k}\mathbf{O}_{\ell0}\left(\mathbf{v}_{1}-\mathbf{v}_{2}\right)$.
By Lemma \ref{Lm-Fact0}, $f_{3kj\ell}\left(\mathbf{u}_{1},\mathbf{u}_{2}\right)$
is the part of the second derivative of $\left|Y_{1}-Y_{2}\right|$
at $\boldsymbol{\omega}_{0}$ that does not contain $\mathbf{O}_{j\ell0}$;
the part containing $\mathbf{O}_{j\ell0}$ comes from the change of
the derivatives, whose total contribution is zero (see Remark \ref{Rm-Ojl0}).
Similarly for $\left(Y_{1}-Y_{3}\right)/\left|Y_{1}-Y_{3}\right|$,
with $f_{3kj\ell}\left(\mathbf{u}_{1},\mathbf{u}_{3}\right)$. Hence
the change of these factors contributes 
\begin{align*}
 & \sum^{q_{\boldsymbol{\omega}}}_{\ell=1}\left(\omega_{\ell}-\omega_{0\ell}\right)\left\{ \mathbb{E}\left[\left|\varepsilon_{k1}-\varepsilon_{k2}\right|f_{3kj\ell}\left(\mathbf{u}_{1},\mathbf{u}_{2}\right)\right]+\mathbb{E}\left|\varepsilon_{k1}-\varepsilon_{k2}\right|\mathbb{E}\left[f_{3kj\ell}\left(\mathbf{u}_{1},\mathbf{u}_{2}\right)\right]\right.\\
 & \quad\left.-2\mathbb{E}\left[\left|\varepsilon_{k1}-\varepsilon_{k2}\right|f_{3kj\ell}\left(\mathbf{u}_{1},\mathbf{u}_{3}\right)\right]\right\} .
\end{align*}
Summed over $k\leq K-2$, these are the terms in $f_{3kj\ell}$ in
(\ref{Eq-Hessian}). For $k=K-1$, $\left(Y_{1}-Y_{2}\right)/\left|Y_{1}-Y_{2}\right|$
is a sign and is treated below with Lemma \ref{Lm-Fact2}.

It remains to show that the parts of the changes that are not linear
are of smaller order. They are the remainders bounded in Lemma \ref{Lm-Fact1},
for the norms and for the unit vectors, and the second-order terms
in the expansions \eqref{Eq-DeltaX-DeltaEps} of the changes of $X_{1}-X_{2}$,
$Y_{1}-Y_{2}$ and $Y_{1}-Y_{3}$. We show that their contributions
are $o\left(\delta\right)$, where $\delta\coloneqq\left|\boldsymbol{\omega}-\boldsymbol{\omega}_{0}\right|+\left\Vert \mathbf{S}-\mathbf{S}_{0}\right\Vert _{F}+\left\Vert \mathbf{A}-\mathbf{A}_{0}\right\Vert _{F}$;
below, $C$ denotes a constant that may change from one occurrence
to the next. To this end, note that each such contribution is the
expectation of a nonlinear part multiplied by factors evaluated at
$\left(\boldsymbol{\omega}_{0},\mathbf{S}_{0},\mathbf{A}_{0}\right)$.
We show that this product, divided by $\delta$, tends to zero almost
surely as $\delta\to0$. We also show that, for $\delta\leq1$, it
is bounded by an integrable random variable that does not depend on
$\left(\boldsymbol{\omega},\mathbf{S},\mathbf{A}\right)$. The result
then follows by dominated convergence.

We use three facts. First, by the exact expression of $X_{1}-X_{2}-\left(\varepsilon_{k1}-\varepsilon_{k2}\right)$
obtained in \eqref{Eq-DeltaX-DeltaEps}, this change is bounded in
absolute value by $C\delta\left(\left|\mathbf{u}_{1}-\mathbf{u}_{2}\right|+\left|\mathbf{x}_{1}-\mathbf{x}_{2}\right|\right)$,
and its nonlinear part by $C\delta^{2}\left(\left|\mathbf{u}_{1}-\mathbf{u}_{2}\right|+\left|\mathbf{x}_{1}-\mathbf{x}_{2}\right|\right)$.
The same holds for the changes of $Y_{1}-Y_{2}$ and $Y_{1}-Y_{3}$,
with the subscript $3$ in place of $2$ in the latter. Second, $\left|\varepsilon_{k1}-\varepsilon_{k2}\right|$,
$\left|f_{1kj}\left(\mathbf{u}_{1},\mathbf{u}_{2}\right)\right|$,
$\left|f_{2kj}\left(\mathbf{u}_{1},\mathbf{u}_{2}\right)\right|$
and $\left|\mathbf{E}^{\prime}_{k}\mathbf{O}_{j0}\left(\mathbf{v}_{1}-\mathbf{v}_{2}\right)\right|$
are bounded by $C\left|\mathbf{u}_{1}-\mathbf{u}_{2}\right|$; the
same quantities with the copy $3$ in place of $2$ are bounded by
$C\left|\mathbf{u}_{1}-\mathbf{u}_{3}\right|$. Third, since the components
of $\boldsymbol{\varepsilon}_{t}$ have densities, $\varepsilon_{k1}\neq\varepsilon_{k2}$
and $\boldsymbol{\varepsilon}_{\left(k+1\right):K,1}\neq\boldsymbol{\varepsilon}_{\left(k+1\right):K,2}$
almost surely.

We first prove the claim for the changes of $\left|X_{1}-X_{2}\right|$,
$\left|Y_{1}-Y_{2}\right|$ and $\left|Y_{1}-Y_{3}\right|$. Consider
the change of $\left|X_{1}-X_{2}\right|$. Let $z\coloneqq\varepsilon_{k1}-\varepsilon_{k2}$,
$c\coloneqq X_{1}-X_{2}-z$ and $R\coloneqq\left|X_{1}-X_{2}\right|-\left|z\right|-\mathrm{sign}\left(z\right)c$.
Writing $c$ as the sum of its linear and nonlinear parts, the nonlinear
part of the change of $\left|X_{1}-X_{2}\right|$ is the sum of two
terms: $\mathrm{sign}\left(z\right)$ multiplied by the nonlinear
part of $c$, and $R$. Divided by $\delta$, the first term is bounded
by $C\delta\left(\left|\mathbf{u}_{1}-\mathbf{u}_{2}\right|+\left|\mathbf{x}_{1}-\mathbf{x}_{2}\right|\right)$.
Since $0\leq R\leq2\left|c\right|$ and $R\leq c^{2}/\left|z\right|$,
\[
\frac{R}{\delta}\leq2C\left(\left|\mathbf{u}_{1}-\mathbf{u}_{2}\right|+\left|\mathbf{x}_{1}-\mathbf{x}_{2}\right|\right),\qquad\frac{R}{\delta}\leq C\delta\frac{\left(\left|\mathbf{u}_{1}-\mathbf{u}_{2}\right|+\left|\mathbf{x}_{1}-\mathbf{x}_{2}\right|\right)^{2}}{\left|z\right|}.
\]
The second bound tends to zero almost surely because $z\neq0$ almost
surely. The other factors are bounded by $C\left(\left|\mathbf{u}_{1}-\mathbf{u}_{2}\right|+\left|\mathbf{u}_{1}-\mathbf{u}_{3}\right|\right)$,
or are constants. Hence the product divided by $\delta$ tends to
zero almost surely and, for $\delta\leq1$, is bounded by $C\left\{ 1+\sum^{3}_{t=1}\left(\left|\mathbf{u}_{t}\right|+\left|\mathbf{x}_{t}\right|\right)\right\} ^{2}$.
This bound is integrable because $\mathbf{u}_{t}$ and $\mathbf{x}_{t}$
have finite second moments. Therefore, by dominated convergence, the
contribution of the nonlinear part of the change of $\left|X_{1}-X_{2}\right|$
is $o\left(\delta\right)$. The change of $\left|Y_{1}-Y_{2}\right|$
is treated in the same way, with $z$, $c$, $\mathrm{sign}\left(z\right)$
and $R$ replaced by $\mathbf{z}\coloneqq\boldsymbol{\varepsilon}_{\left(k+1\right):K,1}-\boldsymbol{\varepsilon}_{\left(k+1\right):K,2}$,
$\mathbf{c}\coloneqq Y_{1}-Y_{2}-\mathbf{z}$, $\mathbf{z}^{\prime}/\left|\mathbf{z}\right|$
and $\left|Y_{1}-Y_{2}\right|-\left|\mathbf{z}\right|-\mathbf{z}^{\prime}\mathbf{c}/\left|\mathbf{z}\right|$;
the change of $\left|Y_{1}-Y_{3}\right|$ is treated in the same way,
with the copy $3$ in place of $2$.

We now prove the claim for the changes of $\left(Y_{1}-Y_{2}\right)/\left|Y_{1}-Y_{2}\right|$
and $\left(Y_{1}-Y_{3}\right)/\left|Y_{1}-Y_{3}\right|$, for $k\leq K-2$.
Let $\mathbf{z}\coloneqq\boldsymbol{\varepsilon}_{\left(k+1\right):K,1}-\boldsymbol{\varepsilon}_{\left(k+1\right):K,2}$
and $\mathbf{c}\coloneqq Y_{1}-Y_{2}-\mathbf{z}$. The change of $\left(Y_{1}-Y_{2}\right)/\left|Y_{1}-Y_{2}\right|$
is $\left(\mathbf{I}-\mathbf{z}\mathbf{z}^{\prime}/\left|\mathbf{z}\right|^{2}\right)\mathbf{c}/\left|\mathbf{z}\right|$
plus a remainder whose norm, by Lemma \ref{Lm-Fact1}, is bounded
by $4\left(\left|\mathbf{c}\right|/\left|\mathbf{z}\right|\right)\min\left\{ 1,\left|\mathbf{c}\right|/\left|\mathbf{z}\right|\right\} $.
Writing $\mathbf{c}$ as the sum of its linear and nonlinear parts,
the nonlinear part of the change is the sum of two terms: $\left(\mathbf{I}-\mathbf{z}\mathbf{z}^{\prime}/\left|\mathbf{z}\right|^{2}\right)/\left|\mathbf{z}\right|$
multiplied by the nonlinear part of $\mathbf{c}$, and the remainder
bounded by $4\left(\left|\mathbf{c}\right|/\left|\mathbf{z}\right|\right)\min\left\{ 1,\left|\mathbf{c}\right|/\left|\mathbf{z}\right|\right\} $.
To bound $\mathbf{c}$ we use \eqref{Eq-DeltaX-DeltaEps_1} and to
bound its nonlinear part we use \eqref{Eq-DeltaX-DeltaEps}. Since
$\left|\left(\mathbf{I}-\mathbf{z}\mathbf{z}^{\prime}/\left|\mathbf{z}\right|^{2}\right)\mathbf{w}\right|\leq\left|\mathbf{w}\right|$
for every vector $\mathbf{w}$, the two terms divided by $\delta$
are bounded by 
\[
C\delta\frac{\left|\mathbf{u}_{1}-\mathbf{u}_{2}\right|+\left|\mathbf{x}_{1}-\mathbf{x}_{2}\right|}{\left|\mathbf{z}\right|}
\]
and
\[
C\frac{\left|\mathbf{u}_{1}-\mathbf{u}_{2}\right|+\left|\mathbf{x}_{1}-\mathbf{x}_{2}\right|}{\left|\mathbf{z}\right|}\min\left\{ 1,C\delta\frac{\left|\mathbf{u}_{1}-\mathbf{u}_{2}\right|+\left|\mathbf{x}_{1}-\mathbf{x}_{2}\right|}{\left|\mathbf{z}\right|}\right\} .
\]
Both bounds tend to zero almost surely, since $\mathbf{z}\neq\mathbf{0}$
almost surely. For $\delta\leq1$, both are bounded by $C\left(\left|\mathbf{u}_{1}-\mathbf{u}_{2}\right|+\left|\mathbf{x}_{1}-\mathbf{x}_{2}\right|\right)/\left|\mathbf{z}\right|$.
The other factors are $\left|\varepsilon_{k1}-\varepsilon_{k2}\right|$
(or its expectation) and $\mathbf{E}^{\prime}_{k}\mathbf{O}_{j0}\left(\mathbf{v}_{1}-\mathbf{v}_{2}\right)$,
each bounded by $C\left|\mathbf{u}_{1}-\mathbf{u}_{2}\right|$ (or
a constant). Hence the product divided by $\delta$ is bounded by
\[
C\frac{\left(1+\left|\mathbf{u}_{1}\right|+\left|\mathbf{u}_{2}\right|+\left|\mathbf{x}_{1}\right|+\left|\mathbf{x}_{2}\right|\right)^{3}}{\left|\boldsymbol{\varepsilon}_{\left(k+1\right):K,1}-\boldsymbol{\varepsilon}_{\left(k+1\right):K,2}\right|}.
\]
To apply dominated convergence, it remains to show that this bound
is integrable. Let $d\coloneqq K-k\geq2$ be the dimension of $\mathbf{z}$.

On $\left\{ \left|\mathbf{z}\right|>1\right\} $, the bound is at
most $C\left(1+\left|\mathbf{u}_{1}\right|+\left|\mathbf{u}_{2}\right|+\left|\mathbf{x}_{1}\right|+\left|\mathbf{x}_{2}\right|\right)^{3}$,
which is integrable because $\mathbf{u}_{t}$ and $\mathbf{x}_{t}$
have finite third moments.

On $\left\{ \left|\mathbf{z}\right|\leq1\right\} $, we remove $\boldsymbol{\varepsilon}_{\left(k+1\right):K,2}$
from the numerator of the bound. Let $\boldsymbol{\varepsilon}_{1:k,2}\coloneqq\left(\varepsilon_{12},\dots,\varepsilon_{k2}\right)^{\prime}$.
We have $\mathbf{u}_{2}=\mathbf{S}^{-1}_{0}\mathbf{O}^{\prime}_{0}\boldsymbol{\varepsilon}_{2}$,
$\left|\boldsymbol{\varepsilon}_{2}\right|\leq\left|\boldsymbol{\varepsilon}_{1:k,2}\right|+\left|\boldsymbol{\varepsilon}_{\left(k+1\right):K,2}\right|$,
$\boldsymbol{\varepsilon}_{\left(k+1\right):K,2}=\boldsymbol{\varepsilon}_{\left(k+1\right):K,1}-\mathbf{z}$
and $\left|\boldsymbol{\varepsilon}_{\left(k+1\right):K,1}\right|\leq\left|\boldsymbol{\varepsilon}_{1}\right|=\left|\mathbf{O}_{0}\mathbf{S}_{0}\mathbf{u}_{1}\right|\leq C\left|\mathbf{u}_{1}\right|$.
Hence, on $\left\{ \left|\mathbf{z}\right|\leq1\right\} $, 
\[
\left|\mathbf{u}_{2}\right|\leq C\left|\boldsymbol{\varepsilon}_{2}\right|\leq C\left(\left|\boldsymbol{\varepsilon}_{1:k,2}\right|+\left|\boldsymbol{\varepsilon}_{\left(k+1\right):K,1}\right|+1\right)\leq C\left(\left|\boldsymbol{\varepsilon}_{1:k,2}\right|+\left|\mathbf{u}_{1}\right|+1\right)
\]
and
\[
C\frac{\left(1+\left|\mathbf{u}_{1}\right|+\left|\mathbf{u}_{2}\right|+\left|\mathbf{x}_{1}\right|+\left|\mathbf{x}_{2}\right|\right)^{3}}{\left|\boldsymbol{\varepsilon}_{\left(k+1\right):K,1}-\boldsymbol{\varepsilon}_{\left(k+1\right):K,2}\right|}\le C\frac{\left(1+\left|\mathbf{u}_{1}\right|+\left|\boldsymbol{\varepsilon}_{1:k,2}\right|+\left|\mathbf{x}_{1}\right|+\left|\mathbf{x}_{2}\right|\right)^{3}}{\left|\mathbf{z}\right|},
\]
whose numerator does not depend on $\boldsymbol{\varepsilon}_{\left(k+1\right):K,2}$.
The vector $\left(\mathbf{u}_{1},\mathbf{x}_{1}\right)$ belongs to
another copy. Moreover, $\boldsymbol{\varepsilon}_{2}$ is independent
of $\mathbf{x}_{2}$, and the components of $\boldsymbol{\varepsilon}_{2}$
are independent. Hence $\boldsymbol{\varepsilon}_{\left(k+1\right):K,2}$
is independent of $\left(\mathbf{u}_{1},\mathbf{x}_{1},\mathbf{x}_{2},\boldsymbol{\varepsilon}_{1:k,2}\right)$.

Therefore, conditionally on $\left(\mathbf{u}_{1},\mathbf{x}_{1},\mathbf{x}_{2},\boldsymbol{\varepsilon}_{1:k,2}\right)$,
$\boldsymbol{\varepsilon}_{\left(k+1\right):K,1}=\mathbf{E}^{\prime}_{k}\mathbf{O}_{0}\mathbf{S}_{0}\mathbf{u}_{1}$
is fixed and $\boldsymbol{\varepsilon}_{\left(k+1\right):K,2}$ has
the density $f_{\boldsymbol{\varepsilon}_{\left(k+1\right):K,2}}\left(\mathbf{b}\right)\coloneqq f_{k+1}\left(b_{1}\right)\cdots f_{K}\left(b_{K-k}\right)$,
whose supremum is $\sup f_{k+1}\cdots\sup f_{K}<\infty$. Hence, with
the change of variables $\mathbf{w}=\boldsymbol{\varepsilon}_{\left(k+1\right):K,1}-\mathbf{b}$,
\begin{align*}
 & \quad\mathbb{E}\left[\left.\left|\mathbf{z}\right|^{-1}\mathsf{1}\left\{ \left|\mathbf{z}\right|\leq1\right\} \right|\mathbf{u}_{1},\mathbf{x}_{1},\mathbf{x}_{2},\boldsymbol{\varepsilon}_{1:k,2}\right]\\
 & =\int_{\mathbb{R}^{d}}\frac{\mathsf{1}\left\{ \left|\boldsymbol{\varepsilon}_{\left(k+1\right):K,1}-\mathbf{b}\right|\leq1\right\} }{\left|\boldsymbol{\varepsilon}_{\left(k+1\right):K,1}-\mathbf{b}\right|}f_{\boldsymbol{\varepsilon}_{\left(k+1\right):K,2}}\left(\mathbf{b}\right)\mathrm{d}\mathbf{b}\\
 & =\int_{\left|\mathbf{w}\right|\leq1}\frac{f_{\boldsymbol{\varepsilon}_{\left(k+1\right):K,2}}\left(\boldsymbol{\varepsilon}_{\left(k+1\right):K,1}-\mathbf{w}\right)}{\left|\mathbf{w}\right|}\mathrm{d}\mathbf{w}\leq\sup f_{\boldsymbol{\varepsilon}_{\left(k+1\right):K,2}}\int_{\left|\mathbf{w}\right|\leq1}\left|\mathbf{w}\right|^{-1}\mathrm{d}\mathbf{w}.
\end{align*}
In polar coordinates, $\int_{\left|\mathbf{w}\right|\leq1}\left|\mathbf{w}\right|^{-1}\mathrm{d}\mathbf{w}=s_{d}\int^{1}_{0}r^{d-2}\mathrm{d}r=s_{d}/\left(d-1\right)<\infty$,
where $s_{d}$ is the area of the unit sphere in $\mathbb{R}^{d}$;
here we use $d\geq2$. Hence the bound is integrable on $\left\{ \left|\mathbf{z}\right|\leq1\right\} $
as well and, by dominated convergence, the contribution of the nonlinear
part of the change of $\left(Y_{1}-Y_{2}\right)/\left|Y_{1}-Y_{2}\right|$
is $o\left(\delta\right)$.

The change of $\left(Y_{1}-Y_{3}\right)/\left|Y_{1}-Y_{3}\right|$
is treated in the same way, with the subscript $3$ in place of $2$;
the copy $2$, which still appears in the factor $\left|\varepsilon_{k1}-\varepsilon_{k2}\right|$,
is independent of $\boldsymbol{\varepsilon}_{\left(k+1\right):K,3}$
and is treated like $\left(\mathbf{u}_{1},\mathbf{x}_{1}\right)$.
For $k=K-1$ we have $d=1$, the integral diverges, and this argument
fails. This is why, for $k=K-1$, $\left(Y_{1}-Y_{2}\right)/\left|Y_{1}-Y_{2}\right|$,
which is then a sign, is treated with Lemma \ref{Lm-Fact2}.

We consider the change of $\mathrm{sign}\left(X_{1}-X_{2}\right)$.
Let $Z\coloneqq\varepsilon_{k1}-\varepsilon_{k2}$. By \eqref{Eq-DeltaX},
$X_{1}-X_{2}=\lambda Z+\xi$, where $\lambda$ is close to $1$ and
$\xi$ is independent of $Z$; hence the change of $\mathrm{sign}\left(X_{1}-X_{2}\right)$
is $\mathrm{sign}\left(\lambda Z+\xi\right)-\mathrm{sign}\left(Z\right)$.
In the three terms containing it, this factor is multiplied, at $\left(\boldsymbol{\omega}_{0},\mathbf{S}_{0},\mathbf{A}_{0}\right)$,
by a random variable $W$ equal to $\mathbf{e}^{\prime}_{k}\mathbf{O}_{j0}\left(\mathbf{v}_{1}-\mathbf{v}_{2}\right)$
times $\left|\boldsymbol{\varepsilon}_{\left(k+1\right):K,1}-\boldsymbol{\varepsilon}_{\left(k+1\right):K,2}\right|$,
$\mathbb{E}\left|\boldsymbol{\varepsilon}_{\left(k+1\right):K,1}-\boldsymbol{\varepsilon}_{\left(k+1\right):K,2}\right|$
or $-2\left|\boldsymbol{\varepsilon}_{\left(k+1\right):K,1}-\boldsymbol{\varepsilon}_{\left(k+1\right):K,3}\right|$.
To apply Lemma \ref{Lm-Fact2}, we need $Z$ independent of $\left(\xi,W\right)$.
By \eqref{Eq-DeltaX}, $\xi$ is a function of $\left(\varepsilon_{m1},\varepsilon_{m2}\right)_{m\neq k}$
and $\left(\mathbf{x}_{1},\mathbf{x}_{2}\right)$. The same holds
for $W$, possibly with the subscript $3$: indeed, $\mathbf{e}^{\prime}_{k}\mathbf{O}_{j0}\left(\mathbf{v}_{1}-\mathbf{v}_{2}\right)=\mathbf{e}^{\prime}_{k}\mathbf{O}_{j0}\mathbf{O}^{\prime}_{0}\left(\boldsymbol{\varepsilon}_{1}-\boldsymbol{\varepsilon}_{2}\right)$
does not contain $Z$, because differentiating $\mathbf{O}\left(\boldsymbol{\omega}\right)\mathbf{O}\left(\boldsymbol{\omega}\right)^{\prime}=\mathbf{I}_{K}$
with respect to $\omega_{j}$ at $\boldsymbol{\omega}_{0}$ shows
that $\mathbf{O}_{j0}\mathbf{O}^{\prime}_{0}$ is skew-symmetric,
so that its $\left(k,k\right)$ entry is zero, and the other factors
of $W$ contain only components of index larger than $k$. Since the
components of $\boldsymbol{\varepsilon}_{t}$ are independent and
independent of $\mathbf{x}_{t}$, and the copies are independent,
$Z$ is independent of $\left(\xi,W\right)$. Since the density of
$Z$ at zero is $\bar{f}_{k}$, Lemma \ref{Lm-Fact2} gives 
\[
\mathbb{E}\left[\left\{ \mathrm{sign}\left(\lambda Z+\xi\right)-\mathrm{sign}\left(Z\right)\right\} W\right]=\frac{2\bar{f}_{k}}{\lambda}\mathbb{E}\left[\xi W\right]+\mathbb{E}\left[rW\right].
\]
Here $1/\lambda=1+O\left(\delta\right)$. Moreover, $\mathbb{E}\left[rW\right]=o\left(\delta\right)$.
Indeed, since $r=2\int^{0}_{-\xi/\lambda}\left\{ f_{Z}\left(z\right)-f_{Z}\left(0\right)\right\} \mathrm{d}z$,
\[
\left|r\right|\leq2\frac{\left|\xi\right|}{\lambda}\sup_{\left|z\right|\leq\left|\xi\right|/\lambda}\left|f_{Z}\left(z\right)-f_{Z}\left(0\right)\right|.
\]
In \eqref{Eq-DeltaX}, the coefficients of $\varepsilon_{i1}-\varepsilon_{i2}$,
$i\neq k$, and of $\mathbf{x}_{1}-\mathbf{x}_{2}$ in $\xi$ vanish
at $\left(\boldsymbol{\omega}_{0},\mathbf{S}_{0},\mathbf{A}_{0}\right)$
and are bounded by $C\delta$, so that $\left|\xi\right|\leq C\delta\left(\left|\mathbf{u}_{1}-\mathbf{u}_{2}\right|+\left|\mathbf{x}_{1}-\mathbf{x}_{2}\right|\right)$;
moreover, $\lambda\geq1/2$ for $\delta$ small. Hence 
\[
\frac{\left|r\right|}{\delta}\le4C\left(\left|\mathbf{u}_{1}-\mathbf{u}_{2}\right|+\left|\mathbf{x}_{1}-\mathbf{x}_{2}\right|\right)\sup_{\left|z\right|\leq2C\delta\left(\left|\mathbf{u}_{1}-\mathbf{u}_{2}\right|+\left|\mathbf{x}_{1}-\mathbf{x}_{2}\right|\right)}\left|f_{Z}\left(z\right)-f_{Z}\left(0\right)\right|.
\]
The supremum tends to zero as $\delta\to0$, because $f_{Z}$ is continuous
at zero, and is at most $2\bar{f}_{k}$, because $0\leq f_{Z}\leq\bar{f}_{k}$.
Therefore $rW/\delta\to0$ almost surely, and 
\[
\frac{\left|rW\right|}{\delta}\leq8C\bar{f}_{k}\left(\left|\mathbf{u}_{1}-\mathbf{u}_{2}\right|+\left|\mathbf{x}_{1}-\mathbf{x}_{2}\right|\right)\left|W\right|,
\]
which is integrable because $\left|W\right|\leq C\left|\mathbf{u}_{1}-\mathbf{u}_{2}\right|\left(1+\left|\mathbf{u}_{1}\right|+\left|\mathbf{u}_{2}\right|+\left|\mathbf{u}_{3}\right|\right)$
and $\mathbf{u}_{t}$ and $\mathbf{x}_{t}$ have finite third moments.
By dominated convergence, $\mathbb{E}\left[rW\right]/\delta\to0$.

Since $X_{1}-X_{2}=\lambda Z+\xi$, $\xi$ differs from the change
$X_{1}-X_{2}-Z$ by $\left(\lambda-1\right)Z$. Moreover, $\mathbb{E}\left[ZW\right]=\mathbb{E}\left[Z\right]\mathbb{E}\left[W\right]=0$,
therefore 
\begin{align*}
\mathbb{E}\left[\xi W\right] & =\mathbb{E}\left[\left(X_{1}-X_{2}-\lambda Z\right)W\right]\\
 & =\mathbb{E}\left\{ \left[\left(X_{1}-X_{2}-Z\right)-\left(\lambda-1\right)Z\right]W\right\} \\
 & =\mathbb{E}\left[\left(X_{1}-X_{2}-Z\right)W\right]-\left(\lambda-1\right)\mathbb{E}\left[ZW\right]\\
 & =\mathbb{E}\left[\left(X_{1}-X_{2}-Z\right)W\right].
\end{align*}
The part of this expectation that is linear in $\boldsymbol{\omega}-\boldsymbol{\omega}_{0}$
is $\sum^{q_{\boldsymbol{\omega}}}_{\ell=1}\left(\omega_{\ell}-\omega_{0\ell}\right)\mathbb{E}\left[\mathbf{e}^{\prime}_{k}\mathbf{O}_{\ell0}\left(\mathbf{v}_{1}-\mathbf{v}_{2}\right)W\right]$.
Since 
\[
\mathbf{e}^{\prime}_{k}\mathbf{O}_{\ell0}\left(\mathbf{v}_{1}-\mathbf{v}_{2}\right)\mathbf{e}^{\prime}_{k}\mathbf{O}_{j0}\left(\mathbf{v}_{1}-\mathbf{v}_{2}\right)=f_{1k\ell}\left(\mathbf{u}_{1},\mathbf{u}_{2}\right)f_{1kj}\left(\mathbf{u}_{1},\mathbf{u}_{2}\right),
\]
the three terms give the terms in $2\bar{f}_{k}$ in (\ref{Eq-Hessian}).
For $k=K-1$, $Y_{t}$ is scalar, and the changes of $\mathrm{sign}\left(Y_{1}-Y_{2}\right)$
and $\mathrm{sign}\left(Y_{1}-Y_{3}\right)$ are treated in the same
way, with $Z=\varepsilon_{K1}-\varepsilon_{K2}$ and $Z=\varepsilon_{K1}-\varepsilon_{K3}$;
they give the terms in $\bar{f}_{K}$.

Then we turn to the terms in $\mathbf{A}-\mathbf{A}_{0}$. In the
expansion of the change of $X_{1}-X_{2}$, the term that is linear
in $\mathbf{A}-\mathbf{A}_{0}$ is $-\mathbf{e}^{\prime}_{k}\mathbf{O}_{0}\mathbf{S}_{0}\left(\mathbf{A}-\mathbf{A}_{0}\right)\left(\mathbf{x}_{1}-\mathbf{x}_{2}\right)$;
in the changes of $Y_{1}-Y_{2}$ and $Y_{1}-Y_{3}$ it is $-\mathbf{E}^{\prime}_{k}\mathbf{O}_{0}\mathbf{S}_{0}\left(\mathbf{A}-\mathbf{A}_{0}\right)\left(\mathbf{x}_{1}-\mathbf{x}_{2}\right)$
and $-\mathbf{E}^{\prime}_{k}\mathbf{O}_{0}\mathbf{S}_{0}\left(\mathbf{A}-\mathbf{A}_{0}\right)\left(\mathbf{x}_{1}-\mathbf{x}_{3}\right)$.
In each of the computations above, the contribution of $\mathbf{A}-\mathbf{A}_{0}$
is obtained by using these terms in place of the parts that are linear
in $\boldsymbol{\omega}-\boldsymbol{\omega}_{0}$. For instance, the
change of $\left|X_{1}-X_{2}\right|$ contributes 
\[
-\mathbb{E}\left[f_{2kj}\left(\mathbf{u}_{1},\mathbf{u}_{2}\right)\mathrm{sign}\left(\varepsilon_{k1}-\varepsilon_{k2}\right)\mathbf{e}^{\prime}_{k}\mathbf{O}_{0}\mathbf{S}_{0}\left(\mathbf{A}-\mathbf{A}_{0}\right)\left(\mathbf{x}_{1}-\mathbf{x}_{2}\right)\right].
\]
Each contribution has the form $\mathbb{E}\left[\phi\,\mathbf{b}^{\prime}\left(\mathbf{x}_{1}-\mathbf{x}_{2}\right)\right]$
or $\mathbb{E}\left[\phi\,\mathbf{b}^{\prime}\left(\mathbf{x}_{1}-\mathbf{x}_{3}\right)\right]$.
Here $\mathbf{b}$ is a nonrandom vector, and $\phi$ is a function
of $\left(\boldsymbol{\varepsilon}_{1},\boldsymbol{\varepsilon}_{2},\boldsymbol{\varepsilon}_{3}\right)$,
because all the other factors are evaluated at $\left(\boldsymbol{\omega}_{0},\mathbf{S}_{0},\mathbf{A}_{0}\right)$.
By Assumption \ref{Ass-Red form mom} (i), $\left(\mathbf{x}_{1},\mathbf{x}_{2},\mathbf{x}_{3}\right)$
is independent of $\left(\boldsymbol{\varepsilon}_{1},\boldsymbol{\varepsilon}_{2},\boldsymbol{\varepsilon}_{3}\right)$.
Moreover, $\mathbb{E}\left[\mathbf{x}_{1}-\mathbf{x}_{2}\right]=\mathbb{E}\left[\mathbf{x}_{1}-\mathbf{x}_{3}\right]=\mathbf{0}$,
since $\mathbf{x}_{1}$, $\mathbf{x}_{2}$, $\mathbf{x}_{3}$ have
the same distribution. Hence $\mathbb{E}\left[\phi\,\mathbf{b}^{\prime}\left(\mathbf{x}_{1}-\mathbf{x}_{2}\right)\right]=\mathbb{E}\left[\phi\right]\mathbf{b}^{\prime}\mathbb{E}\left[\mathbf{x}_{1}-\mathbf{x}_{2}\right]=0$,
and similarly with $3$ in place of $2$. This also proves that the
derivative of $\mathcal{G}\left(\boldsymbol{\omega}_{0};\mathbf{S}_{0},\mathbf{A}\right)$
with respect to $\mathrm{vec}\left(\mathbf{A}\right)^{\prime}$ at
$\mathbf{A}_{0}$ is zero.

Now we show that $\mathbb{E}\left[f_{1kj}\left(\mathbf{u}_{1},\mathbf{u}_{2}\right)\right]=\mathbb{E}\left[f_{2kj}\left(\mathbf{u}_{1},\mathbf{u}_{2}\right)\right]=0$,
as used above. First, $f_{1kj}\left(\mathbf{u}_{1},\mathbf{u}_{2}\right)$
is the product of $\mathrm{sign}\left(Z\right)$ and $\mathbf{e}^{\prime}_{k}\mathbf{O}_{j0}\mathbf{O}^{\prime}_{0}\left(\boldsymbol{\varepsilon}_{1}-\boldsymbol{\varepsilon}_{2}\right)$,
which are independent and have zero mean. Second, in $f_{2kj}\left(\mathbf{u}_{1},\mathbf{u}_{2}\right)$,
write $\mathbf{E}^{\prime}_{k}\mathbf{O}_{j0}\left(\mathbf{v}_{1}-\mathbf{v}_{2}\right)=\mathbf{E}^{\prime}_{k}\mathbf{O}_{j0}\mathbf{O}^{\prime}_{0}\left(\boldsymbol{\varepsilon}_{1}-\boldsymbol{\varepsilon}_{2}\right)$.
The components of $\boldsymbol{\varepsilon}_{1}-\boldsymbol{\varepsilon}_{2}$
with index at most $k$ are independent of $\boldsymbol{\varepsilon}_{\left(k+1\right):K,1}-\boldsymbol{\varepsilon}_{\left(k+1\right):K,2}$
and have zero mean, so their contribution has zero mean. The remaining
part is the quadratic form of $\boldsymbol{\varepsilon}_{\left(k+1\right):K,1}-\boldsymbol{\varepsilon}_{\left(k+1\right):K,2}$
in the skew-symmetric matrix $\mathbf{E}^{\prime}_{k}\mathbf{O}_{j0}\mathbf{O}^{\prime}_{0}\mathbf{E}_{k}$,
divided by its norm, and is therefore identically zero.

\emph{Changing both.} Since 
\[
\left|D-D_{0}\right|\leq\left(\left\Vert \mathbf{P}\right\Vert _{F}+\left\Vert \mathbf{Q}\right\Vert _{F}\right)\sum^{3}_{t=1}\left(\left|\boldsymbol{\varepsilon}_{t}\right|+\left|\mathbf{x}_{t}\right|\right),
\]
$\Phi-\Phi_{0}\rightarrow0$ almost surely (the arguments of the signs
and of the unit vectors are almost surely different from zero) and
$\left|\Phi-\Phi_{0}\right|\leq C\left\{ 1+\sum^{3}_{t=1}\left(\left|\boldsymbol{\varepsilon}_{t}\right|+\left|\mathbf{x}_{t}\right|\right)\right\} $,
dominated convergence gives $\mathbb{E}\left[\left(\Phi-\Phi_{0}\right)\left(D-D_{0}\right)\right]/\left(\left\Vert \mathbf{P}\right\Vert _{F}+\left\Vert \mathbf{Q}\right\Vert _{F}\right)\rightarrow0$,
so that these terms are of smaller order.

Collecting the terms that are linear in $\boldsymbol{\omega}-\boldsymbol{\omega}_{0}$
and $\mathbf{S}-\mathbf{S}_{0}$ gives $\mathbf{C}_{0}\left(\boldsymbol{\omega}-\boldsymbol{\omega}_{0}\right)+\mathbf{M}_{1}\mathrm{vec}\left(\mathbf{S}-\mathbf{S}_{0}\right)$,
with the entries in (iii). QED
\begin{lem}
\label{Lm-Uproc} Let Assumptions \ref{Ass-Red form mom} and \ref{Ass-Omat}
hold, and let $\mathcal{N}$ be a compact neighbourhood of $\left(\mathbf{S}_{0},\mathbf{A}_{0}\right)$.
Then:\\
(i) $\sup\left|\mathcal{U}_{T}\left(\boldsymbol{\omega};\mathbf{S},\mathbf{A}\right)-\mathcal{V}\left(\boldsymbol{\omega};\mathbf{S},\mathbf{A}\right)\right|=O_{\mathbb{P}}\left(T^{-\frac{1}{2}}\right)$,
where the supremum is taken over $\boldsymbol{\omega}\in\Omega$ and
$\left(\mathbf{S},\mathbf{A}\right)\in\mathcal{N}$;\\
(ii) for every sequence $\delta_{T}\rightarrow0$, $\sup\left|\mathcal{G}_{T}\left(\boldsymbol{\omega};\mathbf{S},\mathbf{A}\right)-\mathcal{G}\left(\boldsymbol{\omega};\mathbf{S},\mathbf{A}\right)-\mathcal{G}_{T}\left(\boldsymbol{\omega}_{0};\mathbf{S}_{0},\mathbf{A}_{0}\right)\right|=o_{\mathbb{P}}\left(T^{-\frac{1}{2}}\right)$,
where the supremum is taken over $\left|\boldsymbol{\omega}-\boldsymbol{\omega}_{0}\right|+\left\Vert \mathbf{S}-\mathbf{S}_{0}\right\Vert _{F}+\left\Vert \mathbf{A}-\mathbf{A}_{0}\right\Vert _{F}\leq\delta_{T}$.
\end{lem}

\emph{Proof of Lemma \ref{Lm-Uproc}.} By \citet[Section~2]{Huo-Szekely-Tech-2016},
$\mathcal{U}_{T}\left(\boldsymbol{\omega};\mathbf{S},\mathbf{A}\right)$
is a $U$-statistic of degree four in the vectors $\left(\mathbf{u}^{\prime}_{t},\mathbf{x}^{\prime}_{t}\right)^{\prime}$:
it is the average, over the $T\left(T-1\right)\left(T-2\right)\left(T-3\right)$
quadruples of distinct indices $\left(t_{1},t_{2},t_{3},t_{4}\right)$,
of the kernel 
\begin{align*}
 & \quad h\left(\left(\mathbf{u}^{\prime}_{t_{1}},\mathbf{x}^{\prime}_{t_{1}}\right)^{\prime},\left(\mathbf{u}^{\prime}_{t_{2}},\mathbf{x}^{\prime}_{t_{2}}\right)^{\prime},\left(\mathbf{u}^{\prime}_{t_{3}},\mathbf{x}^{\prime}_{t_{3}}\right)^{\prime},\left(\mathbf{u}^{\prime}_{t_{4}},\mathbf{x}^{\prime}_{t_{4}}\right)^{\prime}\right)\\
 & \coloneqq\sum^{K-1}_{k=1}\left(a_{t_{1}t_{2}}b_{t_{1}t_{2}}-2a_{t_{1}t_{2}}b_{t_{1}t_{3}}+a_{t_{1}t_{2}}b_{t_{3}t_{4}}\right),
\end{align*}
where $a_{ts}\coloneqq\left|X_{t}-X_{s}\right|$ and $b_{ts}\coloneqq\left|Y_{t}-Y_{s}\right|$.
By (\ref{Eq-V explicit}), the expectation of the kernel when its
four arguments are independent copies of $\left(\mathbf{u}^{\prime}_{t},\mathbf{x}^{\prime}_{t}\right)^{\prime}$
is $\mathcal{V}\left(\boldsymbol{\omega};\mathbf{S},\mathbf{A}\right)$.
Similarly, $\mathcal{G}_{T}\left(\boldsymbol{\omega};\mathbf{S},\mathbf{A}\right)$
is the $U$-statistic whose kernel is the derivative of this kernel
with respect to $\boldsymbol{\omega}$, and, by Lemma \ref{Lm-Hessian}
(i), its expectation under independent arguments is $\mathcal{G}\left(\boldsymbol{\omega};\mathbf{S},\mathbf{A}\right)$
near $\left(\boldsymbol{\omega}_{0},\mathbf{S}_{0},\mathbf{A}_{0}\right)$.

Let $\mathbf{w}_{i}\coloneqq\left(\mathbf{u}^{\prime}_{t_{i}},\mathbf{x}^{\prime}_{t_{i}}\right)^{\prime}$,
$i=1,\dots,4$, be the four arguments of the kernels and let $\mathbf{z}$
be one of $\mathbf{w}_{1}-\mathbf{w}_{2}$, $\mathbf{w}_{1}-\mathbf{w}_{3}$
and $\mathbf{w}_{3}-\mathbf{w}_{4}$. Each term of the kernels of
$\mathcal{U}_{T}\left(\boldsymbol{\omega};\mathbf{S},\mathbf{A}\right)$
and $\mathcal{G}_{T}\left(\boldsymbol{\omega};\mathbf{S},\mathbf{A}\right)$
is the product of at most three factors of the form $\left|\boldsymbol{\alpha}^{\prime}\mathbf{z}\right|$,
$\mathrm{sign}\left(\boldsymbol{\alpha}^{\prime}\mathbf{z}\right)$,
$\boldsymbol{\alpha}^{\prime}\mathbf{z}$, $\left|\mathbf{B}\mathbf{z}\right|$
and $\mathbf{z}^{\prime}\mathbf{B}^{\prime}\mathbf{B}_{1}\mathbf{z}/\left|\mathbf{B}\mathbf{z}\right|$,
where, in each factor, $\boldsymbol{\alpha}$, $\mathbf{B}$ and $\mathbf{B}_{1}$
depend continuously on the parameters. For instance, using $\mathbf{y}_{t}-\mathbf{A}\mathbf{x}_{t}=\left[\mathbf{I}_{K},-\left(\mathbf{A}-\mathbf{A}_{0}\right)\right]\left(\mathbf{u}^{\prime}_{t},\mathbf{x}^{\prime}_{t}\right)^{\prime}$,
\begin{align*}
b_{t_{1}t_{3}} & =\left|\boldsymbol{\varepsilon}_{\left(k+1\right):K,t_{1}}-\boldsymbol{\varepsilon}_{\left(k+1\right):K,t_{3}}\right|\\
 & =\left|\mathbf{E}^{\prime}_{k}\mathbf{O}\left(\boldsymbol{\omega}\right)\mathbf{S}\left(\left(\mathbf{y}_{t_{1}}-\mathbf{A}\mathbf{x}_{t_{1}}\right)-\left(\mathbf{y}_{t_{3}}-\mathbf{A}\mathbf{x}_{t_{3}}\right)\right)\right|\\
 & =\left|\mathbf{E}^{\prime}_{k}\mathbf{O}\left(\boldsymbol{\omega}\right)\mathbf{S}\left[\mathbf{I}_{K},-\left(\mathbf{A}-\mathbf{A}_{0}\right)\right]\left(\mathbf{w}_{1}-\mathbf{w}_{3}\right)\right|\\
 & =\left|\mathbf{B}\left(\mathbf{w}_{1}-\mathbf{w}_{3}\right)\right|
\end{align*}
with $\mathbf{B}=\mathbf{E}^{\prime}_{k}\mathbf{O}\left(\boldsymbol{\omega}\right)\mathbf{S}\left[\mathbf{I}_{K},-\left(\mathbf{A}-\mathbf{A}_{0}\right)\right]$.

Now we show through a standard argument that each term of the kernel
ranges over a VC-subgraph class as the parameters vary. Each such
product has the form $sP\left(Q/R\right)^{1/2}$, where $P$, $Q$,
$R$ are polynomials in the four arguments with $Q\geq0$, and $s$
is a product of signs of polynomials; for instance, $\left|\boldsymbol{\alpha}^{\prime}\mathbf{z}\right|\mathbf{z}^{\prime}\mathbf{B}^{\prime}\mathbf{B}_{1}\mathbf{z}/\left|\mathbf{B}\mathbf{z}\right|$
has $s=1$, $P=\mathbf{z}^{\prime}\mathbf{B}^{\prime}\mathbf{B}_{1}\mathbf{z}$,
$Q=\left(\boldsymbol{\alpha}^{\prime}\mathbf{z}\right)^{2}$ and $R=\mathbf{z}^{\prime}\mathbf{B}^{\prime}\mathbf{B}\mathbf{z}$
(where $R=0$, the product is zero). Its subgraph, the set of $\left(\mathbf{w}_{1},\dots,\mathbf{w}_{4},\tau\right)$
such that $\tau<sP\left(Q/R\right)^{1/2}$, is determined by the signs
of a few polynomials. Indeed, for $\tau\geq0$ the inequality holds
if and only if $R>0$, $sP>0$ and $\tau^{2}R<P^{2}Q$, and for $\tau<0$
it holds if and only if $R=0$, or $sP\geq0$, or $\tau^{2}R>P^{2}Q$.
Hence the subgraph is a finite union of intersections of sets of the
form $\left\{ p>0\right\} $ or $\left\{ p\leq0\right\} $, where
$p$ is one of finitely many polynomials in $\left(\mathbf{w}_{1},\dots,\mathbf{w}_{4},\tau\right)$:
$\tau$, $R$, $\tau^{2}R-P^{2}Q$, $P$, and the polynomials whose
signs form $s$. The pattern of unions and intersections does not
depend on the parameters. Only the coefficients of these polynomials
do, and their degrees are bounded, so each of them ranges over a finite-dimensional
vector space of polynomials. Since the sets $\left\{ p>0\right\} $,
with $p$ ranging over a finite-dimensional vector space, form a VC
class, and finite unions, intersections and complements of VC classes
are VC classes \citep[Lemmas~2.6.15 and 2.6.17]{van-der-Vaart-Wellner-BOOK-1996},
the subgraphs form a VC class. Hence, each term ranges over a VC-subgraph
class \citep[Section~2.6]{van-der-Vaart-Wellner-BOOK-1996}, and the
kernels and the components of their derivatives range over Euclidean
classes \citep[Section~2]{Pakes-Pollard-Eco-1989}. These classes
have an envelope proportional to the square of $1$ plus the sum of
the norms of the four arguments, which has finite moments of order
$2+\eta/2$ under Assumption \ref{Ass-Red form mom} (i)--(ii), both
for independent arguments and for the arguments $\left(\mathbf{u}^{\prime}_{t_{1}},\mathbf{x}^{\prime}_{t_{1}}\right)^{\prime},\dots,\left(\mathbf{u}^{\prime}_{t_{4}},\mathbf{x}^{\prime}_{t_{4}}\right)^{\prime}$.
Since $\left(\mathbf{u}^{\prime}_{t},\mathbf{x}^{\prime}_{t}\right)^{\prime}$
is absolutely regular with geometrically decaying coefficients, the
central limit theorem for $U$-processes of absolutely regular sequences
\citep{Arcones-Yu-JTP-1994} implies that $\sqrt{T}\left\{ \mathcal{U}_{T}\left(\boldsymbol{\omega};\mathbf{S},\mathbf{A}\right)-\mathcal{V}\left(\boldsymbol{\omega};\mathbf{S},\mathbf{A}\right)\right\} $,
indexed by $\boldsymbol{\omega}\in\Omega$ and $\left(\mathbf{S},\mathbf{A}\right)\in\mathcal{N}$,
and $\sqrt{T}\left\{ \mathcal{G}_{T}\left(\boldsymbol{\omega};\mathbf{S},\mathbf{A}\right)-\mathcal{G}\left(\boldsymbol{\omega};\mathbf{S},\mathbf{A}\right)\right\} $,
indexed by a neighbourhood of $\left(\boldsymbol{\omega}_{0},\mathbf{S}_{0},\mathbf{A}_{0}\right)$,
converge weakly to tight centred Gaussian processes. Part (i) follows.

As to (ii), denote by a subscript $j$ the $j$-th component of a
vector, let $\mathbb{G}_{j}$ be the tight centred Gaussian limit
of $\sqrt{T}\left\{ \mathcal{G}_{Tj}\left(\boldsymbol{\omega};\mathbf{S},\mathbf{A}\right)-\mathcal{G}_{j}\left(\boldsymbol{\omega};\mathbf{S},\mathbf{A}\right)\right\} $,
and let 
\[
\rho_{j}\left(\boldsymbol{\omega},\mathbf{S},\mathbf{A}\right)\coloneqq\left(\mathbb{E}\left[\left\{ \mathbb{G}_{j}\left(\boldsymbol{\omega},\mathbf{S},\mathbf{A}\right)-\mathbb{G}_{j}\left(\boldsymbol{\omega}_{0},\mathbf{S}_{0},\mathbf{A}_{0}\right)\right\} ^{2}\right]\right)^{\frac{1}{2}}
\]
be the intrinsic semimetric of $\mathbb{G}_{j}$, with one argument
fixed at $\left(\boldsymbol{\omega}_{0},\mathbf{S}_{0},\mathbf{A}_{0}\right)$.
Weak convergence to a tight Gaussian limit implies that the process
is asymptotically uniformly equicontinuous in probability with respect
to the intrinsic semimetric of the limit \citep[Section~1.5]{van-der-Vaart-Wellner-BOOK-1996}.
Since $\mathcal{G}\left(\boldsymbol{\omega}_{0};\mathbf{S}_{0},\mathbf{A}_{0}\right)=\mathbf{0}$,
this gives that, for every $\epsilon>0$, there is $\vartheta>0$
such that 
\[
\limsup_{T\rightarrow\infty}\mathbb{P}\left(\sup_{\rho_{j}\left(\boldsymbol{\omega},\mathbf{S},\mathbf{A}\right)<\vartheta}\sqrt{T}\left|\mathcal{G}_{Tj}\left(\boldsymbol{\omega};\mathbf{S},\mathbf{A}\right)-\mathcal{G}_{j}\left(\boldsymbol{\omega};\mathbf{S},\mathbf{A}\right)-\mathcal{G}_{Tj}\left(\boldsymbol{\omega}_{0};\mathbf{S}_{0},\mathbf{A}_{0}\right)\right|>\epsilon\right)<\epsilon.
\]
Therefore (ii) follows if $\rho_{j}\left(\boldsymbol{\omega},\mathbf{S},\mathbf{A}\right)\rightarrow0$
as $\left(\boldsymbol{\omega},\mathbf{S},\mathbf{A}\right)\rightarrow\left(\boldsymbol{\omega}_{0},\mathbf{S}_{0},\mathbf{A}_{0}\right)$.
Indeed, in that case, for $T$ large, every $\left(\boldsymbol{\omega},\mathbf{S},\mathbf{A}\right)$
with $\left|\boldsymbol{\omega}-\boldsymbol{\omega}_{0}\right|+\left\Vert \mathbf{S}-\mathbf{S}_{0}\right\Vert _{F}+\left\Vert \mathbf{A}-\mathbf{A}_{0}\right\Vert _{F}\leq\delta_{T}$
satisfies $\rho_{j}\left(\boldsymbol{\omega},\mathbf{S},\mathbf{A}\right)<\vartheta$.
We now show that $\rho_{j}\left(\boldsymbol{\omega},\mathbf{S},\mathbf{A}\right)\rightarrow0$.

To do so, we need to characterize this quantity. In this paragraph,
expectations of functions of $\mathbf{w}_{1},\dots,\mathbf{w}_{4}$
are taken with $\mathbf{w}_{1},\dots,\mathbf{w}_{4}$ independent
copies of $\left(\mathbf{u}^{\prime}_{t},\mathbf{x}^{\prime}_{t}\right)^{\prime}$.
The difference $\mathcal{G}_{Tj}\left(\boldsymbol{\omega};\mathbf{S},\mathbf{A}\right)-\mathcal{G}_{Tj}\left(\boldsymbol{\omega}_{0};\mathbf{S}_{0},\mathbf{A}_{0}\right)$
is a $U$-statistic with kernel 
\[
d\left(\mathbf{w}_{1},\dots,\mathbf{w}_{4}\right)\coloneqq\left.\frac{\partial h\left(\mathbf{w}_{1},\dots,\mathbf{w}_{4}\right)}{\partial\omega_{j}}\right|_{\left(\boldsymbol{\omega},\mathbf{S},\mathbf{A}\right)}-\left.\frac{\partial h\left(\mathbf{w}_{1},\dots,\mathbf{w}_{4}\right)}{\partial\omega_{j}}\right|_{\left(\boldsymbol{\omega}_{0},\mathbf{S}_{0},\mathbf{A}_{0}\right)},
\]
where $h$ is the kernel of $\mathcal{U}_{T}$ defined at the beginning
of this proof, whose derivative with respect to $\boldsymbol{\omega}$,
with $\mathbf{z}^{\prime}/\left|\mathbf{z}\right|$ as the derivative
of $\left|\mathbf{z}\right|$ ($\mathbf{0}^{\prime}$ at $\mathbf{z}=\mathbf{0}$),
is the kernel of $\mathcal{G}_{T}$, and $\mathbb{E}\left[d\left(\mathbf{w}_{1},\dots,\mathbf{w}_{4}\right)\right]=\mathcal{G}_{j}\left(\boldsymbol{\omega};\mathbf{S},\mathbf{A}\right)-\mathcal{G}_{j}\left(\boldsymbol{\omega}_{0};\mathbf{S}_{0},\mathbf{A}_{0}\right)=\mathcal{G}_{j}\left(\boldsymbol{\omega};\mathbf{S},\mathbf{A}\right)$.
Let 
\[
g\left(\mathbf{u},\mathbf{x}\right)\coloneqq\sum^{4}_{i=1}\left\{ \mathbb{E}\left[d\left(\mathbf{w}_{1},\dots,\mathbf{w}_{4}\right)\left|\mathbf{w}_{i}=\left(\mathbf{u}^{\prime},\mathbf{x}^{\prime}\right)^{\prime}\right.\right]-\mathbb{E}\left[d\left(\mathbf{w}_{1},\dots,\mathbf{w}_{4}\right)\right]\right\} 
\]
be the first-order projection of $d$. We decompose $d$ as 
\begin{align*}
d\left(\mathbf{w}_{1},\dots,\mathbf{w}_{4}\right) & =\mathbb{E}\left[d\left(\mathbf{w}_{1},\dots,\mathbf{w}_{4}\right)\right]+\sum^{4}_{i=1}\left\{ \mathbb{E}\left[d\left(\mathbf{w}_{1},\dots,\mathbf{w}_{4}\right)\left|\mathbf{w}_{i}\right.\right]-\mathbb{E}\left[d\left(\mathbf{w}_{1},\dots,\mathbf{w}_{4}\right)\right]\right\} \\
 & \quad+\mathrm{remainder},
\end{align*}
where the remainder, defined by difference, is a degenerate kernel:
its conditional expectation given any one of its arguments is zero.
We average the three terms on the right-hand side over the quadruples
of distinct indices $\left(t_{1},\dots,t_{4}\right)$, with $\mathbf{w}_{i}=\left(\mathbf{u}^{\prime}_{t_{i}},\mathbf{x}^{\prime}_{t_{i}}\right)^{\prime}$.
The first term is a constant. The $i$-th summand of the second term
depends only on $\left(\mathbf{u}^{\prime}_{t_{i}},\mathbf{x}^{\prime}_{t_{i}}\right)^{\prime}$,
and each index $t$ occupies the $i$-th position in the same number
of quadruples, so that the average of the second term is $T^{-1}\sum^{T}_{t=1}g\left(\mathbf{u}_{t},\mathbf{x}_{t}\right)$.
The average of the remainder, multiplied by $\sqrt{T}$, tends to
zero in probability \citep{Arcones-Yu-JTP-1994}. Therefore, 
\[
\sqrt{T}\left\{ \mathcal{G}_{Tj}\left(\boldsymbol{\omega};\mathbf{S},\mathbf{A}\right)-\mathcal{G}_{j}\left(\boldsymbol{\omega};\mathbf{S},\mathbf{A}\right)-\mathcal{G}_{Tj}\left(\boldsymbol{\omega}_{0};\mathbf{S}_{0},\mathbf{A}_{0}\right)\right\} =\frac{1}{\sqrt{T}}\sum^{T}_{t=1}g\left(\mathbf{u}_{t},\mathbf{x}_{t}\right)+o_{\mathbb{P}}\left(1\right).
\]
The left-hand side converges in distribution to $\mathbb{G}_{j}\left(\boldsymbol{\omega},\mathbf{S},\mathbf{A}\right)-\mathbb{G}_{j}\left(\boldsymbol{\omega}_{0},\mathbf{S}_{0},\mathbf{A}_{0}\right)$,
whose variance is $\rho_{j}\left(\boldsymbol{\omega},\mathbf{S},\mathbf{A}\right)^{2}$.
Hence $\rho_{j}\left(\boldsymbol{\omega},\mathbf{S},\mathbf{A}\right)^{2}$
is the variance of the limit in distribution of $T^{-1/2}\sum^{T}_{t=1}g\left(\mathbf{u}_{t},\mathbf{x}_{t}\right)$.

The variables $g\left(\mathbf{u}_{t},\mathbf{x}_{t}\right)$ are stationary
and, since $\left(\mathbf{u}^{\prime}_{t},\mathbf{x}^{\prime}_{t}\right)^{\prime}$
has the same distribution as each $\mathbf{w}_{i}$, have zero mean.
Moreover, 
\begin{align*}
\mathrm{Var}\left(\frac{1}{\sqrt{T}}\sum^{T}_{t=1}g\left(\mathbf{u}_{t},\mathbf{x}_{t}\right)\right) & =\frac{1}{T}\sum^{T}_{t=1}\sum^{T}_{s=1}\mathrm{Cov}\left(g\left(\mathbf{u}_{t},\mathbf{x}_{t}\right),g\left(\mathbf{u}_{s},\mathbf{x}_{s}\right)\right)\\
 & =\sum_{\left|\ell\right|<T}\left(1-\frac{\left|\ell\right|}{T}\right)\mathrm{Cov}\left(g\left(\mathbf{u}_{0},\mathbf{x}_{0}\right),g\left(\mathbf{u}_{\ell},\mathbf{x}_{\ell}\right)\right),
\end{align*}
because, by stationarity, the covariance depends only on $\ell=s-t$,
and $T-\left|\ell\right|$ pairs $\left(t,s\right)$ have $s-t=\ell$.
Being functions of $\left(\mathbf{u}^{\prime}_{t},\mathbf{x}^{\prime}_{t}\right)^{\prime}$,
the variables $g\left(\mathbf{u}_{t},\mathbf{x}_{t}\right)$ are strongly
mixing with coefficients $\alpha_{\ell}\leq\beta_{\ell}/2$, where
$\beta_{\ell}$ are the $\beta$-mixing coefficients of $\left(\mathbf{u}^{\prime}_{t},\mathbf{x}^{\prime}_{t}\right)^{\prime}$,
which decay geometrically by Assumption \ref{Ass-Red form mom} (ii).
By Davydov's covariance inequality \citep{Davydov-TPA-1968}, \citep[see also][Chapter~1]{Rio-BOOK-2017},
applied with moments of order $2+\eta/2$, 
\begin{align*}
\left|\mathrm{Cov}\left(g\left(\mathbf{u}_{0},\mathbf{x}_{0}\right),g\left(\mathbf{u}_{\ell},\mathbf{x}_{\ell}\right)\right)\right| & \leq C\alpha^{\eta/\left(4+\eta\right)}_{\left|\ell\right|}\left(\mathbb{E}\left|g\left(\mathbf{u}_{0},\mathbf{x}_{0}\right)\right|^{2+\eta/2}\right)^{4/\left(4+\eta\right)}\\
 & \leq C\beta^{\eta/\left(4+\eta\right)}_{\left|\ell\right|}\left(\mathbb{E}\left|g\left(\mathbf{u}_{0},\mathbf{x}_{0}\right)\right|^{2+\eta/2}\right)^{4/\left(4+\eta\right)}.
\end{align*}
By Minkowski's inequality and then Jensen's inequality for conditional
expectations, 
\begin{align*}
\left(\mathbb{E}\left|g\left(\mathbf{u}_{0},\mathbf{x}_{0}\right)\right|^{2+\eta/2}\right)^{2/\left(4+\eta\right)} & \leq\sum^{4}_{i=1}\left\{ \left(\mathbb{E}\left|\mathbb{E}\left[d\left|\mathbf{w}_{i}\right.\right]\right|^{2+\eta/2}\right)^{2/\left(4+\eta\right)}+\left|\mathbb{E}\left[d\right]\right|\right\} \\
 & \leq8\left(\mathbb{E}\left|d\left(\mathbf{w}_{1},\dots,\mathbf{w}_{4}\right)\right|^{2+\eta/2}\right)^{2/\left(4+\eta\right)},
\end{align*}
which is finite because $\left|d\right|$ is at most twice the envelope.
Since $\sum_{\ell}\beta^{\eta/\left(4+\eta\right)}_{\ell}<\infty$,
and hence $\sum_{\ell}\alpha^{\eta/\left(4+\eta\right)}_{\ell}<\infty$,
the series of covariances converges absolutely, the variance above
tends to the long-run variance of $g\left(\mathbf{u}_{t},\mathbf{x}_{t}\right)$
and, by the central limit theorem of \citet[Theorem~1.7]{Ibragimov-TPA-1962},
$T^{-1/2}\sum^{T}_{t=1}g\left(\mathbf{u}_{t},\mathbf{x}_{t}\right)$
converges in distribution to a centred normal variable with this variance.
Hence 
\begin{align*}
\rho_{j}\left(\boldsymbol{\omega},\mathbf{S},\mathbf{A}\right)^{2} & =\sum^{\infty}_{\ell=-\infty}\mathrm{Cov}\left(g\left(\mathbf{u}_{0},\mathbf{x}_{0}\right),g\left(\mathbf{u}_{\ell},\mathbf{x}_{\ell}\right)\right)\\
 & \leq C\sum^{\infty}_{\ell=0}\beta^{\eta/\left(4+\eta\right)}_{\ell}\left(\mathbb{E}\left|d\left(\mathbf{w}_{1},\dots,\mathbf{w}_{4}\right)\right|^{2+\eta/2}\right)^{4/\left(4+\eta\right)}.
\end{align*}
The expectation tends to zero as $\left(\boldsymbol{\omega},\mathbf{S},\mathbf{A}\right)\rightarrow\left(\boldsymbol{\omega}_{0},\mathbf{S}_{0},\mathbf{A}_{0}\right)$,
by dominated convergence, for two reasons. First, $d\rightarrow0$
almost surely: the kernel is continuous in $\left(\boldsymbol{\omega},\mathbf{S},\mathbf{A}\right)$
at every point where the arguments of its signs and norms are different
from zero, and at $\left(\boldsymbol{\omega}_{0},\mathbf{S}_{0},\mathbf{A}_{0}\right)$
these arguments, $\varepsilon_{k1}-\varepsilon_{k2}$, $\boldsymbol{\varepsilon}_{\left(k+1\right):K,1}-\boldsymbol{\varepsilon}_{\left(k+1\right):K,2}$,
$\boldsymbol{\varepsilon}_{\left(k+1\right):K,1}-\boldsymbol{\varepsilon}_{\left(k+1\right):K,3}$
and $\boldsymbol{\varepsilon}_{\left(k+1\right):K,3}-\boldsymbol{\varepsilon}_{\left(k+1\right):K,4}$,
are almost surely different from zero, since the components of $\boldsymbol{\varepsilon}_{t}$
have densities. Second, $\left|d\right|$ is at most twice the envelope,
whose moment of order $2+\eta/2$ is finite. Hence $\rho_{j}\left(\boldsymbol{\omega},\mathbf{S},\mathbf{A}\right)\rightarrow0$,
and (ii) follows. QED

\subsection{Proof of Theorem \ref{Th-Asy distCov gen}}\label{App-Pr Theo gen}

\emph{Proof of Theorem \ref{Th-Asy distCov gen}.} By Assumption \ref{Ass-Conv distCov},
$\left\Vert \widehat{\mathbf{S}}-\mathbf{S}_{0}\right\Vert _{F}+\left\Vert \widehat{\mathbf{A}}-\mathbf{A}_{0}\right\Vert _{F}=O_{\mathbb{P}}\left(T^{-\frac{1}{2}}\right)$;
in particular, $\left(\widehat{\mathbf{S}},\widehat{\mathbf{A}}\right)\in\mathcal{N}$
with probability approaching one, where $\mathcal{N}$ is as in Lemma
\ref{Lm-Uproc}.

\emph{First step (consistency).} By Assumption \ref{Ass-Red form mom}
(iii), $\mathcal{V}\left(\boldsymbol{\omega};\mathbf{S}_{0},\mathbf{A}_{0}\right)$
is zero if and only if the components of $\mathbf{O}\left(\boldsymbol{\omega}\right)\mathbf{S}_{0}\mathbf{u}_{t}=\mathbf{O}\left(\boldsymbol{\omega}\right)\mathbf{O}^{\prime}_{0}\boldsymbol{\varepsilon}_{t}$
are mutually independent \citep{Matteson-Tsay-JASA-2017}, i.e. by
\citet[Theorem~11]{Comon-SP-1994}, if and only if $\mathbf{O}\left(\boldsymbol{\omega}\right)\mathbf{O}^{\prime}_{0}$
is the product of a permutation matrix and a diagonal matrix, which
must be a signed permutation matrix since $\mathbf{O}\left(\boldsymbol{\omega}\right)\mathbf{O}^{\prime}_{0}$
is orthogonal. By Assumption \ref{Ass-Omat} (ii), $\boldsymbol{\omega}_{0}$
is the unique minimizer of $\mathcal{V}\left(\boldsymbol{\omega};\mathbf{S}_{0},\mathbf{A}_{0}\right)$
on $\Omega$; this function is continuous by Lemma \ref{Lm-Hessian}
(i). Moreover, by Lemma \ref{Lm-Uproc} (i) and the uniform continuity
of $\mathcal{V}$ on the compact set $\Omega\times\mathcal{N}$, 
\[
\sup_{\boldsymbol{\omega}\in\Omega}\left|\mathcal{U}_{T}\left(\boldsymbol{\omega};\widehat{\mathbf{S}},\widehat{\mathbf{A}}\right)-\mathcal{V}\left(\boldsymbol{\omega};\mathbf{S}_{0},\mathbf{A}_{0}\right)\right|\rightarrow_{\mathbb{P}}0.
\]
Therefore, $\widehat{\boldsymbol{\omega}}\rightarrow_{\mathbb{P}}\boldsymbol{\omega}_{0}$
\citep[Theorem~2.1]{Newey-McFadden-HoE-1994}.

\emph{Second step (Hoeffding projection of the gradient at $\left(\boldsymbol{\omega}_{0},\mathbf{S}_{0},\mathbf{A}_{0}\right)$).}
Since $\mathbf{y}_{t}-\mathbf{A}_{0}\mathbf{x}_{t}=\mathbf{u}_{t}$,
$\mathcal{G}_{T}\left(\boldsymbol{\omega}_{0};\mathbf{S}_{0},\mathbf{A}_{0}\right)$
is computed from the i.i.d.\ vectors $\mathbf{u}_{t}$. Here $X_{t}=\varepsilon_{kt}$
and $Y_{t}=\boldsymbol{\varepsilon}_{\left(k+1\right):K,t}$. From
the formula of the sample distance covariance in \citet[Section~2]{Huo-Szekely-Tech-2016},
the $j$-th component of $\mathcal{G}_{T}\left(\boldsymbol{\omega}_{0};\mathbf{S}_{0},\mathbf{A}_{0}\right)$
is $\sum^{K-1}_{k=1}$ of the sum of two $U$-statistics of degree
four, with kernels 
\begin{align*}
h_{1kj}\left(\mathbf{u}_{1},\mathbf{u}_{2},\mathbf{u}_{3},\mathbf{u}_{4}\right) & =\frac{1}{4}\sum_{1\le t,s\le4,t\neq s}f_{1kj}\left(\mathbf{u}_{t},\mathbf{u}_{s}\right)\left|Y_{t}-Y_{s}\right|\\
 & \quad-\frac{1}{4}\sum^{4}_{t=1}\left(\sum_{1\le r\le4,t\neq r}\left|Y_{t}-Y_{r}\right|\sum_{1\le s\le4,t\neq s}f_{1kj}\left(\mathbf{u}_{t},\mathbf{u}_{s}\right)\right)\\
 & \quad+\frac{1}{24}\left(\sum_{1\le t,s\le4,t\neq s}f_{1kj}\left(\mathbf{u}_{t},\mathbf{u}_{s}\right)\right)\left(\sum_{1\le v,r\le4,v\neq r}\left|Y_{v}-Y_{r}\right|\right),\\
h_{2kj}\left(\mathbf{u}_{1},\mathbf{u}_{2},\mathbf{u}_{3},\mathbf{u}_{4}\right) & =\frac{1}{4}\sum_{1\le t,s\le4,t\neq s}\left|X_{t}-X_{s}\right|f_{2kj}\left(\mathbf{u}_{t},\mathbf{u}_{s}\right)\\
 & \quad-\frac{1}{4}\sum^{4}_{t=1}\left(\sum_{1\le s\le4,t\neq s}\left|X_{t}-X_{s}\right|\sum_{1\le r\le4,t\neq r}f_{2kj}\left(\mathbf{u}_{t},\mathbf{u}_{r}\right)\right)\\
 & \quad+\frac{1}{24}\left(\sum_{1\le t,s\le4,t\neq s}\left|X_{t}-X_{s}\right|\right)\left(\sum_{1\le v,r\le4,v\neq r}f_{2kj}\left(\mathbf{u}_{v},\mathbf{u}_{r}\right)\right).
\end{align*}
By Lemma \ref{Lm-Fact0} and the product rule, the derivative with
respect to $\omega_{j}$, at $\left(\boldsymbol{\omega}_{0},\mathbf{S}_{0},\mathbf{A}_{0}\right)$,
of the kernel in the proof of Lemma \ref{Lm-Uproc} is the sum over
$k$ of two kernels of degree four of the form $a_{12}b_{12}-2a_{12}b_{13}+a_{12}b_{34}$,
with $a_{ts}=f_{1kj}\left(\mathbf{u}_{t},\mathbf{u}_{s}\right)$ and
$b_{ts}=\left|Y_{t}-Y_{s}\right|$ in the first, and $a_{ts}=\left|X_{t}-X_{s}\right|$
and $b_{ts}=f_{2kj}\left(\mathbf{u}_{t},\mathbf{u}_{s}\right)$ in
the second; in both, $a_{ts}=a_{st}$ and $b_{ts}=b_{st}$. These
two kernels are not symmetric in their four arguments. Indeed, swapping
$1$ and $2$ yields $a_{21}b_{21}-2a_{21}b_{23}+a_{21}b_{34}$, which
is equal to $a_{12}b_{12}-2a_{12}b_{13}+a_{12}b_{34}$ only if $a_{21}b_{23}=a_{12}b_{13}$,
and this is generally false. On the other hand, $h_{1kj}$ and $h_{2kj}$
are the averages of these kernels over the $24$ permutations $\left(t,s,r,v\right)$
of $\left(1,2,3,4\right)$, and hence they are symmetric. To prove
that they are these averages, note that each ordered pair $\left(t,s\right)$
of distinct elements of $\left\{ 1,2,3,4\right\} $ is the beginning
of $2$ permutations, and each ordered triple $\left(t,s,r\right)$
of $1$ permutation, so that 
\begin{align*}
 & \quad\frac{1}{24}\sum_{\left(t,s,r,v\right)}\left(a_{ts}b_{ts}-2a_{ts}b_{tr}+a_{ts}b_{rv}\right)\\
 & =\frac{1}{12}\sum_{t\neq s}a_{ts}b_{ts}-\frac{1}{12}\sum_{t,s,r\text{ distinct}}a_{ts}b_{tr}+\frac{1}{24}\sum_{t,s,r,v\text{ distinct}}a_{ts}b_{rv},
\end{align*}
where all the indices range over $\left\{ 1,2,3,4\right\} $. On the
other hand, since $a_{ts}=a_{st}$ and $b_{ts}=b_{st}$, 
\begin{align*}
\sum^{4}_{t=1}\left(\sum_{r\neq t}b_{tr}\right)\left(\sum_{s\neq t}a_{ts}\right) & =\sum_{t\neq s}a_{ts}b_{ts}+\sum_{t,s,r\text{ distinct}}a_{ts}b_{tr},\\
\left(\sum_{t\neq s}a_{ts}\right)\left(\sum_{v\neq r}b_{vr}\right) & =2\sum_{t\neq s}a_{ts}b_{ts}+4\sum_{t,s,r\text{ distinct}}a_{ts}b_{tr}+\sum_{t,s,r,v\text{ distinct}}a_{ts}b_{rv}.
\end{align*}
In the second line, the three sums collect the terms in which $\left\{ v,r\right\} $
coincides with $\left\{ t,s\right\} $, has exactly one element in
common with it, and is disjoint from it. Substituting these two expressions
in the definition of $h_{1kj}$ gives 
\[
h_{1kj}=\left(\frac{1}{4}-\frac{1}{4}+\frac{2}{24}\right)\sum_{t\neq s}a_{ts}b_{ts}+\left(-\frac{1}{4}+\frac{4}{24}\right)\sum_{t,s,r\text{ distinct}}a_{ts}b_{tr}+\frac{1}{24}\sum_{t,s,r,v\text{ distinct}}a_{ts}b_{rv},
\]
which coincides with the average above. The same computation applies
to $h_{2kj}$. Replacing a kernel by its average over the permutations
of its arguments does not change the $U$-statistic, because the $U$-statistic
averages the kernel over all the ordered quadruples of distinct indices
in $\left\{ 1,\dots,T\right\} $, and a permutation of the arguments
only changes the order of the terms of this average. Let $\mathbb{E}_{1}$
denote the expectation conditional on $\mathbf{u}_{1}$. Since $h_{1kj}$
and $h_{2kj}$ are the averages of $a_{ts}b_{ts}-2a_{ts}b_{tr}+a_{ts}b_{rv}$
over the $24$ permutations $\left(t,s,r,v\right)$ of $\left(1,2,3,4\right)$,
the first-order projections 
\[
H_{1kj}\left(\mathbf{u}_{1}\right)\coloneqq\mathbb{E}_{1}\left[h_{1kj}\left(\mathbf{u}_{1},\mathbf{u}_{2},\mathbf{u}_{3},\mathbf{u}_{4}\right)\right],\qquad H_{2kj}\left(\mathbf{u}_{1}\right)\coloneqq\mathbb{E}_{1}\left[h_{2kj}\left(\mathbf{u}_{1},\mathbf{u}_{2},\mathbf{u}_{3},\mathbf{u}_{4}\right)\right]
\]
are equal, with the two choices of $a_{ts}$ and $b_{ts}$, to 
\[
\frac{1}{24}\sum_{\left(t,s,r,v\right)}\mathbb{E}_{1}\left[a_{ts}b_{ts}-2a_{ts}b_{tr}+a_{ts}b_{rv}\right].
\]
The index $1$ is in the first position of the permutation ($t=1$)
in $6$ of the $24$ permutations, and the same holds for the second
($s=1$), the third ($r=1$) and the fourth ($v=1$) position. Once
the position of the index $1$ is fixed, the conditional expectation
in the sum does not depend on the order of the indices $2$, $3$
and $4$ in the other three positions, because $\mathbf{u}_{2}$,
$\mathbf{u}_{3}$ and $\mathbf{u}_{4}$ are independent and identically
distributed, and independent of $\mathbf{u}_{1}$. Therefore, taking
the permutations $\left(1,2,3,4\right)$, $\left(2,1,3,4\right)$,
$\left(2,3,1,4\right)$ and $\left(2,3,4,1\right)$ for the four positions,
each with weight $6/24=1/4$, 
\begin{align*}
H_{1kj}\left(\mathbf{u}_{1}\right) & =\frac{1}{4}\left\{ \mathbb{E}_{1}\left[a_{12}b_{12}-2a_{12}b_{13}+a_{12}b_{34}\right]+\mathbb{E}_{1}\left[a_{21}b_{21}-2a_{21}b_{23}+a_{21}b_{34}\right]\right.\\
 & \quad\left.+\mathbb{E}_{1}\left[a_{23}b_{23}-2a_{23}b_{21}+a_{23}b_{14}\right]+\mathbb{E}_{1}\left[a_{23}b_{23}-2a_{23}b_{24}+a_{23}b_{41}\right]\right\} ,
\end{align*}
and similarly for $H_{2kj}\left(\mathbf{u}_{1}\right)$. In this expression:
\begin{itemize}
\item $a_{21}=a_{12}$, $b_{21}=b_{12}$ and $b_{41}=b_{14}$;
\item $\mathbb{E}_{1}\left[a_{23}b_{23}\right]=\mathbb{E}\left[a_{23}b_{23}\right]$
and $\mathbb{E}_{1}\left[a_{23}b_{24}\right]=\mathbb{E}\left[a_{23}b_{24}\right]$,
because these terms do not involve $\mathbf{u}_{1}$;
\item $\mathbb{E}_{1}\left[a_{23}b_{14}\right]=\mathbb{E}_{1}\left[a_{34}b_{12}\right]$,
because the joint distribution of $\left(\mathbf{u}_{1},\mathbf{u}_{2},\mathbf{u}_{3},\mathbf{u}_{4}\right)$
is unchanged when $\mathbf{u}_{2}$, $\mathbf{u}_{3}$ and $\mathbf{u}_{4}$
are replaced by $\mathbf{u}_{3}$, $\mathbf{u}_{4}$ and $\mathbf{u}_{2}$,
respectively.
\end{itemize}
Collecting terms, $H_{1kj}\left(\mathbf{u}_{1}\right)$ and $H_{2kj}\left(\mathbf{u}_{1}\right)$
are equal, with the two choices of $a_{ts}$ and $b_{ts}$, to
\begin{align*}
 & \frac{1}{2}\left\{ \mathbb{E}_{1}\left[a_{12}b_{12}\right]-\mathbb{E}_{1}\left[a_{12}b_{13}\right]+\mathbb{E}_{1}\left[a_{12}b_{34}\right]-\mathbb{E}_{1}\left[a_{12}b_{23}\right]\right.\\
 & \quad\left.-\mathbb{E}_{1}\left[a_{23}b_{12}\right]+\mathbb{E}_{1}\left[a_{34}b_{12}\right]+\mathbb{E}\left[a_{23}b_{23}\right]-\mathbb{E}\left[a_{23}b_{24}\right]\right\} ,
\end{align*}
that is
\begin{align}
H_{1kj}\left(\mathbf{u}_{1}\right) & =\frac{1}{2}\mathbb{E}_{1}\frac{\left(\varepsilon_{k1}-\varepsilon_{k2}\right)}{\left|\varepsilon_{k1}-\varepsilon_{k2}\right|}\mathbf{e}^{\prime}_{k}\mathbf{O}_{j0}\left(\mathbf{v}_{1}-\mathbf{v}_{2}\right)\left|\boldsymbol{\varepsilon}_{\left(k+1\right):K,1}-\boldsymbol{\varepsilon}_{\left(k+1\right):K,2}\right|\nonumber \\
 & \quad-\frac{1}{2}\mathbb{E}_{1}\frac{\left(\varepsilon_{k1}-\varepsilon_{k2}\right)}{\left|\varepsilon_{k1}-\varepsilon_{k2}\right|}\mathbf{e}^{\prime}_{k}\mathbf{O}_{j0}\left(\mathbf{v}_{1}-\mathbf{v}_{2}\right)\left|\boldsymbol{\varepsilon}_{\left(k+1\right):K,1}-\boldsymbol{\varepsilon}_{\left(k+1\right):K,3}\right|\nonumber \\
 & \quad+\frac{1}{2}\mathbb{E}_{1}\frac{\left(\varepsilon_{k1}-\varepsilon_{k2}\right)}{\left|\varepsilon_{k1}-\varepsilon_{k2}\right|}\mathbf{e}^{\prime}_{k}\mathbf{O}_{j0}\left(\mathbf{v}_{1}-\mathbf{v}_{2}\right)\left|\boldsymbol{\varepsilon}_{\left(k+1\right):K,3}-\boldsymbol{\varepsilon}_{\left(k+1\right):K,4}\right|\nonumber \\
 & \quad-\frac{1}{2}\mathbb{E}_{1}\frac{\left(\varepsilon_{k1}-\varepsilon_{k2}\right)}{\left|\varepsilon_{k1}-\varepsilon_{k2}\right|}\mathbf{e}^{\prime}_{k}\mathbf{O}_{j0}\left(\mathbf{v}_{1}-\mathbf{v}_{2}\right)\left|\boldsymbol{\varepsilon}_{\left(k+1\right):K,2}-\boldsymbol{\varepsilon}_{\left(k+1\right):K,3}\right|\nonumber \\
 & \quad-\frac{1}{2}\mathbb{E}_{1}\frac{\left(\varepsilon_{k2}-\varepsilon_{k3}\right)}{\left|\varepsilon_{k2}-\varepsilon_{k3}\right|}\mathbf{e}^{\prime}_{k}\mathbf{O}_{j0}\left(\mathbf{v}_{2}-\mathbf{v}_{3}\right)\left|\boldsymbol{\varepsilon}_{\left(k+1\right):K,1}-\boldsymbol{\varepsilon}_{\left(k+1\right):K,2}\right|\nonumber \\
 & \quad+\frac{1}{2}\mathbb{E}_{1}\frac{\left(\varepsilon_{k3}-\varepsilon_{k4}\right)}{\left|\varepsilon_{k3}-\varepsilon_{k4}\right|}\mathbf{e}^{\prime}_{k}\mathbf{O}_{j0}\left(\mathbf{v}_{3}-\mathbf{v}_{4}\right)\left|\boldsymbol{\varepsilon}_{\left(k+1\right):K,1}-\boldsymbol{\varepsilon}_{\left(k+1\right):K,2}\right|\nonumber \\
 & \quad+\frac{1}{2}\mathbb{E}\frac{\left(\varepsilon_{k2}-\varepsilon_{k3}\right)}{\left|\varepsilon_{k2}-\varepsilon_{k3}\right|}\mathbf{e}^{\prime}_{k}\mathbf{O}_{j0}\left(\mathbf{v}_{2}-\mathbf{v}_{3}\right)\left|\boldsymbol{\varepsilon}_{\left(k+1\right):K,2}-\boldsymbol{\varepsilon}_{\left(k+1\right):K,3}\right|\nonumber \\
 & \quad-\frac{1}{2}\mathbb{E}\frac{\left(\varepsilon_{k2}-\varepsilon_{k3}\right)}{\left|\varepsilon_{k2}-\varepsilon_{k3}\right|}\mathbf{e}^{\prime}_{k}\mathbf{O}_{j0}\left(\mathbf{v}_{2}-\mathbf{v}_{3}\right)\left|\boldsymbol{\varepsilon}_{\left(k+1\right):K,2}-\boldsymbol{\varepsilon}_{\left(k+1\right):K,4}\right|,\label{Eq_h1kj}
\end{align}
and 
\begin{align}
H_{2kj}\left(\mathbf{u}_{1}\right) & =\frac{1}{2}\mathbb{E}_{1}\left|\varepsilon_{k1}-\varepsilon_{k2}\right|\frac{\left(\boldsymbol{\varepsilon}_{\left(k+1\right):K,1}-\boldsymbol{\varepsilon}_{\left(k+1\right):K,2}\right)^{\prime}}{\left|\boldsymbol{\varepsilon}_{\left(k+1\right):K,1}-\boldsymbol{\varepsilon}_{\left(k+1\right):K,2}\right|}\mathbf{E}^{\prime}_{k}\mathbf{O}_{j0}\left(\mathbf{v}_{1}-\mathbf{v}_{2}\right)\nonumber \\
 & \quad-\frac{1}{2}\mathbb{E}_{1}\left|\varepsilon_{k1}-\varepsilon_{k3}\right|\frac{\left(\boldsymbol{\varepsilon}_{\left(k+1\right):K,1}-\boldsymbol{\varepsilon}_{\left(k+1\right):K,2}\right)^{\prime}}{\left|\boldsymbol{\varepsilon}_{\left(k+1\right):K,1}-\boldsymbol{\varepsilon}_{\left(k+1\right):K,2}\right|}\mathbf{E}^{\prime}_{k}\mathbf{O}_{j0}\left(\mathbf{v}_{1}-\mathbf{v}_{2}\right)\nonumber \\
 & \quad+\frac{1}{2}\mathbb{E}\left|\varepsilon_{k3}-\varepsilon_{k4}\right|\mathbb{E}_{1}\frac{\left(\boldsymbol{\varepsilon}_{\left(k+1\right):K,1}-\boldsymbol{\varepsilon}_{\left(k+1\right):K,2}\right)^{\prime}}{\left|\boldsymbol{\varepsilon}_{\left(k+1\right):K,1}-\boldsymbol{\varepsilon}_{\left(k+1\right):K,2}\right|}\mathbf{E}^{\prime}_{k}\mathbf{O}_{j0}\left(\mathbf{v}_{1}-\mathbf{v}_{2}\right)\nonumber \\
 & \quad-\frac{1}{2}\mathbb{E}_{1}\left|\varepsilon_{k2}-\varepsilon_{k3}\right|\frac{\left(\boldsymbol{\varepsilon}_{\left(k+1\right):K,1}-\boldsymbol{\varepsilon}_{\left(k+1\right):K,2}\right)^{\prime}}{\left|\boldsymbol{\varepsilon}_{\left(k+1\right):K,1}-\boldsymbol{\varepsilon}_{\left(k+1\right):K,2}\right|}\mathbf{E}^{\prime}_{k}\mathbf{O}_{j0}\left(\mathbf{v}_{1}-\mathbf{v}_{2}\right)\nonumber \\
 & \quad-\frac{1}{2}\mathbb{E}_{1}\left|\varepsilon_{k1}-\varepsilon_{k2}\right|\frac{\left(\boldsymbol{\varepsilon}_{\left(k+1\right):K,2}-\boldsymbol{\varepsilon}_{\left(k+1\right):K,3}\right)^{\prime}}{\left|\boldsymbol{\varepsilon}_{\left(k+1\right):K,2}-\boldsymbol{\varepsilon}_{\left(k+1\right):K,3}\right|}\mathbf{E}^{\prime}_{k}\mathbf{O}_{j0}\left(\mathbf{v}_{2}-\mathbf{v}_{3}\right)\nonumber \\
 & \quad+\frac{1}{2}\mathbb{E}_{1}\left|\varepsilon_{k1}-\varepsilon_{k2}\right|\mathbb{E}\frac{\left(\boldsymbol{\varepsilon}_{\left(k+1\right):K,3}-\boldsymbol{\varepsilon}_{\left(k+1\right):K,4}\right)^{\prime}}{\left|\boldsymbol{\varepsilon}_{\left(k+1\right):K,3}-\boldsymbol{\varepsilon}_{\left(k+1\right):K,4}\right|}\mathbf{E}^{\prime}_{k}\mathbf{O}_{j0}\left(\mathbf{v}_{3}-\mathbf{v}_{4}\right)\nonumber \\
 & \quad+\frac{1}{2}\mathbb{E}\left|\varepsilon_{k2}-\varepsilon_{k3}\right|\frac{\left(\boldsymbol{\varepsilon}_{\left(k+1\right):K,2}-\boldsymbol{\varepsilon}_{\left(k+1\right):K,3}\right)^{\prime}}{\left|\boldsymbol{\varepsilon}_{\left(k+1\right):K,2}-\boldsymbol{\varepsilon}_{\left(k+1\right):K,3}\right|}\mathbf{E}^{\prime}_{k}\mathbf{O}_{j0}\left(\mathbf{v}_{2}-\mathbf{v}_{3}\right)\nonumber \\
 & \quad-\frac{1}{2}\mathbb{E}\left|\varepsilon_{k2}-\varepsilon_{k4}\right|\frac{\left(\boldsymbol{\varepsilon}_{\left(k+1\right):K,2}-\boldsymbol{\varepsilon}_{\left(k+1\right):K,3}\right)^{\prime}}{\left|\boldsymbol{\varepsilon}_{\left(k+1\right):K,2}-\boldsymbol{\varepsilon}_{\left(k+1\right):K,3}\right|}\mathbf{E}^{\prime}_{k}\mathbf{O}_{j0}\left(\mathbf{v}_{2}-\mathbf{v}_{3}\right).\label{Eq_h2kj}
\end{align}
The mean of $H_{1kj}\left(\mathbf{u}_{1}\right)+H_{2kj}\left(\mathbf{u}_{1}\right)$
is the mean of the kernel $h_{1kj}+h_{2kj}$, i.e.\ the derivative
of $\mathcal{V}\left(\mathbf{e}^{\prime}_{k}\mathbf{O}\left(\boldsymbol{\omega}\right)\mathbf{v}_{t},\mathbf{E}^{\prime}_{k}\mathbf{O}\left(\boldsymbol{\omega}\right)\mathbf{v}_{t}\right)$
with respect to $\omega_{j}$ at $\boldsymbol{\omega}_{0}$ (Lemma
\ref{Lm-Hessian} (i)). Summing over $k$, $\mathbb{E}\left[\mathbf{H}\left(\mathbf{u}_{t}\right)\right]=\mathcal{G}\left(\boldsymbol{\omega}_{0};\mathbf{S}_{0},\mathbf{A}_{0}\right)=\mathbf{0}$
by Lemma \ref{Lm-Hessian} (ii). The kernels have finite second moments
under Assumption \ref{Ass-Red form mom} (i) since, for instance,
\[
\mathbb{E}\left[f_{1kj}\left(\mathbf{u}_{1},\mathbf{u}_{2}\right)^{2}\left|Y_{1}-Y_{2}\right|^{2}\right]+\mathbb{E}\left[\left|X_{1}-X_{2}\right|^{2}f_{2kj}\left(\mathbf{u}_{1},\mathbf{u}_{2}\right)^{2}\right]\leq2\left\Vert \mathbf{O}_{j0}\right\Vert ^{2}_{F}\mathbb{E}\left|\mathbf{v}_{1}-\mathbf{v}_{2}\right|^{4},
\]
and similarly for the other terms. Therefore, by the Hoeffding decomposition
of $U$-statistics \citep[Section~5.3.4]{Serfling-BOOK-1980}, 
\[
\mathcal{G}_{T}\left(\boldsymbol{\omega}_{0};\mathbf{S}_{0},\mathbf{A}_{0}\right)=\frac{4}{T}\sum^{T}_{t=1}\mathbf{H}\left(\mathbf{u}_{t}\right)+O_{\mathbb{P}}\left(T^{-1}\right),
\]
where the factor $4$ is the degree of the kernels. In particular,
$\mathcal{G}_{T}\left(\boldsymbol{\omega}_{0};\mathbf{S}_{0},\mathbf{A}_{0}\right)=O_{\mathbb{P}}\left(T^{-\frac{1}{2}}\right)$.

\emph{Third step (quadratic expansion of the sample criterion).} Let
$\boldsymbol{\omega}$ belong to a closed ball centred at $\boldsymbol{\omega}_{0}$
and contained in $\Omega$ (Assumption \ref{Ass-Omat} (ii)). As a
function of $s\in\left[0,1\right]$, $\mathcal{U}_{T}$ evaluated
at $\boldsymbol{\omega}_{0}+s\left(\boldsymbol{\omega}-\boldsymbol{\omega}_{0}\right)$,
$\widehat{\mathbf{S}}$ and $\widehat{\mathbf{A}}$ is a finite sum
of products of terms of the form $\left|\mathbf{z}\left(s\right)\right|$,
where $\mathbf{z}\left(s\right)$ is a twice continuously differentiable
vector function (Assumption \ref{Ass-Omat} (i)). Each of these terms
is Lipschitz, and it is differentiable with derivative $\mathbf{z}\left(s\right)^{\prime}\mathbf{z}^{\prime}\left(s\right)/\left|\mathbf{z}\left(s\right)\right|$
(or $0$ if $\mathbf{z}\left(s\right)=\mathbf{0}$) at every $s$,
except at the points where $\mathbf{z}\left(s\right)=\mathbf{0}$
and $\mathbf{z}^{\prime}\left(s\right)\neq\mathbf{0}$, which are
isolated (if $\mathbf{z}\left(s\right)=\mathbf{0}$ and $\mathbf{z}^{\prime}\left(s\right)=\mathbf{0}$,
then $\left|\mathbf{z}\left(s+h\right)\right|=o\left(h\right)$).
Therefore, this function is absolutely continuous and, except at countably
many points, its derivative is the inner product of $\boldsymbol{\omega}-\boldsymbol{\omega}_{0}$
and $\mathcal{G}_{T}$ evaluated at the same point, so that 
\[
\mathcal{U}_{T}\left(\boldsymbol{\omega};\widehat{\mathbf{S}},\widehat{\mathbf{A}}\right)-\mathcal{U}_{T}\left(\boldsymbol{\omega}_{0};\widehat{\mathbf{S}},\widehat{\mathbf{A}}\right)=\left(\boldsymbol{\omega}-\boldsymbol{\omega}_{0}\right)^{\prime}\int^{1}_{0}\mathcal{G}_{T}\left(\boldsymbol{\omega}_{0}+s\left(\boldsymbol{\omega}-\boldsymbol{\omega}_{0}\right);\widehat{\mathbf{S}},\widehat{\mathbf{A}}\right)\mathrm{d}s.
\]
Let $\delta_{T}\rightarrow0$ be a deterministic sequence. We expand
$\mathcal{G}_{T}$ at the points $\left(\boldsymbol{\omega}_{0}+s\left(\boldsymbol{\omega}-\boldsymbol{\omega}_{0}\right);\widehat{\mathbf{S}},\widehat{\mathbf{A}}\right)$,
with $s\in\left[0,1\right]$ and $\left|\boldsymbol{\omega}-\boldsymbol{\omega}_{0}\right|\leq\delta_{T}$.
Lemma \ref{Lm-Uproc} (ii) cannot be applied directly at these points,
because its supremum is taken over a neighbourhood of $\left(\boldsymbol{\omega}_{0},\mathbf{S}_{0},\mathbf{A}_{0}\right)$
whose radius is a deterministic sequence, whereas $\widehat{\mathbf{S}}$
and $\widehat{\mathbf{A}}$ are random. However, $\left\Vert \widehat{\mathbf{S}}-\mathbf{S}_{0}\right\Vert _{F}+\left\Vert \widehat{\mathbf{A}}-\mathbf{A}_{0}\right\Vert _{F}=O_{\mathbb{P}}\left(T^{-\frac{1}{2}}\right)$
by Assumption \ref{Ass-Conv distCov} and $T^{-1/4}/T^{-1/2}=T^{1/4}\rightarrow\infty$,
so that the inequality 
\[
\left\Vert \widehat{\mathbf{S}}-\mathbf{S}_{0}\right\Vert _{F}+\left\Vert \widehat{\mathbf{A}}-\mathbf{A}_{0}\right\Vert _{F}\leq T^{-1/4}
\]
holds with probability approaching one. When it holds, all the points
above satisfy 
\[
\left|s\left(\boldsymbol{\omega}-\boldsymbol{\omega}_{0}\right)\right|+\left\Vert \widehat{\mathbf{S}}-\mathbf{S}_{0}\right\Vert _{F}+\left\Vert \widehat{\mathbf{A}}-\mathbf{A}_{0}\right\Vert _{F}\leq\delta_{T}+T^{-1/4},
\]
i.e.\ they belong to the neighbourhood of Lemma \ref{Lm-Uproc} (ii)
whose radius is the deterministic sequence $\delta_{T}+T^{-1/4}\rightarrow0$.
Therefore, Lemma \ref{Lm-Uproc} (ii) with this radius gives, uniformly
in $s\in\left[0,1\right]$ and $\left|\boldsymbol{\omega}-\boldsymbol{\omega}_{0}\right|\leq\delta_{T}$,
\[
\mathcal{G}_{T}\left(\boldsymbol{\omega}_{0}+s\left(\boldsymbol{\omega}-\boldsymbol{\omega}_{0}\right);\widehat{\mathbf{S}},\widehat{\mathbf{A}}\right)=\mathcal{G}\left(\boldsymbol{\omega}_{0}+s\left(\boldsymbol{\omega}-\boldsymbol{\omega}_{0}\right);\widehat{\mathbf{S}},\widehat{\mathbf{A}}\right)+\mathcal{G}_{T}\left(\boldsymbol{\omega}_{0};\mathbf{S}_{0},\mathbf{A}_{0}\right)+o_{\mathbb{P}}\left(T^{-\frac{1}{2}}\right),
\]
because a remainder that is $o_{\mathbb{P}}\left(T^{-\frac{1}{2}}\right)$
on events whose probability approaches one is $o_{\mathbb{P}}\left(T^{-\frac{1}{2}}\right)$.
Moreover, by Lemma \ref{Lm-Hessian} (ii), uniformly in the same set,
\[
\mathcal{G}\left(\boldsymbol{\omega}_{0}+s\left(\boldsymbol{\omega}-\boldsymbol{\omega}_{0}\right);\widehat{\mathbf{S}},\widehat{\mathbf{A}}\right)=s\mathbf{C}_{0}\left(\boldsymbol{\omega}-\boldsymbol{\omega}_{0}\right)+\mathbf{M}_{1}\mathrm{vec}\left(\widehat{\mathbf{S}}-\mathbf{S}_{0}\right)+o_{\mathbb{P}}\left(\left|\boldsymbol{\omega}-\boldsymbol{\omega}_{0}\right|+T^{-\frac{1}{2}}\right).
\]
Indeed, the remainder in Lemma \ref{Lm-Hessian} (ii) is $o\left(\left|s\left(\boldsymbol{\omega}-\boldsymbol{\omega}_{0}\right)\right|+\left\Vert \widehat{\mathbf{S}}-\mathbf{S}_{0}\right\Vert _{F}+\left\Vert \widehat{\mathbf{A}}-\mathbf{A}_{0}\right\Vert _{F}\right)$,
the argument of $o\left(\cdot\right)$ is bounded by $\delta_{T}+T^{-1/4}\rightarrow0$
with probability approaching one, and it is also bounded by $\left|\boldsymbol{\omega}-\boldsymbol{\omega}_{0}\right|+O_{\mathbb{P}}\left(T^{-\frac{1}{2}}\right)$.
Adding the last two displays gives, uniformly in $s\in\left[0,1\right]$
and $\left|\boldsymbol{\omega}-\boldsymbol{\omega}_{0}\right|\leq\delta_{T}$,
\[
\mathcal{G}_{T}\left(\boldsymbol{\omega}_{0}+s\left(\boldsymbol{\omega}-\boldsymbol{\omega}_{0}\right);\widehat{\mathbf{S}},\widehat{\mathbf{A}}\right)=s\mathbf{C}_{0}\left(\boldsymbol{\omega}-\boldsymbol{\omega}_{0}\right)+\mathbf{W}_{T}+o_{\mathbb{P}}\left(\left|\boldsymbol{\omega}-\boldsymbol{\omega}_{0}\right|+T^{-\frac{1}{2}}\right),
\]
where $\mathbf{W}_{T}\coloneqq\mathcal{G}_{T}\left(\boldsymbol{\omega}_{0};\mathbf{S}_{0},\mathbf{A}_{0}\right)+\mathbf{M}_{1}\mathrm{vec}\left(\widehat{\mathbf{S}}-\mathbf{S}_{0}\right)=O_{\mathbb{P}}\left(T^{-\frac{1}{2}}\right)$
by the second step and Assumption \ref{Ass-Conv distCov}. Hence,
\begin{align}
\mathcal{U}_{T}\left(\boldsymbol{\omega};\widehat{\mathbf{S}},\widehat{\mathbf{A}}\right)-\mathcal{U}_{T}\left(\boldsymbol{\omega}_{0};\widehat{\mathbf{S}},\widehat{\mathbf{A}}\right) & =\frac{1}{2}\left(\boldsymbol{\omega}-\boldsymbol{\omega}_{0}\right)^{\prime}\mathbf{C}_{0}\left(\boldsymbol{\omega}-\boldsymbol{\omega}_{0}\right)+\left(\boldsymbol{\omega}-\boldsymbol{\omega}_{0}\right)^{\prime}\mathbf{W}_{T}\nonumber \\
 & \quad+o_{\mathbb{P}}\left(\left|\boldsymbol{\omega}-\boldsymbol{\omega}_{0}\right|^{2}+\left|\boldsymbol{\omega}-\boldsymbol{\omega}_{0}\right|T^{-\frac{1}{2}}\right),\label{Eq_LimitedDevelopment}
\end{align}
uniformly in $\left|\boldsymbol{\omega}-\boldsymbol{\omega}_{0}\right|\leq\delta_{T}$,
in the sense that the supremum over $0<\left|\boldsymbol{\omega}-\boldsymbol{\omega}_{0}\right|\leq\delta_{T}$
of the ratio between the remainder and $\left|\boldsymbol{\omega}-\boldsymbol{\omega}_{0}\right|^{2}+\left|\boldsymbol{\omega}-\boldsymbol{\omega}_{0}\right|T^{-1/2}$
is $o_{\mathbb{P}}\left(1\right)$.

\emph{Fourth step (rate of convergence and linear representation).}
By the first step, we can choose $\delta_{T}$ so that $\mathbb{P}\left(\left|\widehat{\boldsymbol{\omega}}-\boldsymbol{\omega}_{0}\right|\leq\delta_{T}\right)\rightarrow1$
and $\sqrt{T}\delta_{T}\rightarrow\infty$ (if necessary, replace
$\delta_{T}$ by $\max\left\{ \delta_{T},T^{-1/4}\right\} $). Since
$\widehat{\boldsymbol{\omega}}$ minimizes $\mathcal{U}_{T}\left(\boldsymbol{\omega};\widehat{\mathbf{S}},\widehat{\mathbf{A}}\right)$
on $\Omega$, the left-hand side of (\ref{Eq_LimitedDevelopment}),
$\mathcal{U}_{T}\left(\boldsymbol{\omega};\widehat{\mathbf{S}},\widehat{\mathbf{A}}\right)-\mathcal{U}_{T}\left(\boldsymbol{\omega}_{0};\widehat{\mathbf{S}},\widehat{\mathbf{A}}\right)$,
is not positive at $\boldsymbol{\omega}=\widehat{\boldsymbol{\omega}}$.
Therefore, since $\mathbf{C}_{0}$ is positive definite (Assumption
\ref{Ass-Inv Cmat}), there is $c>0$, e.g., the smallest eigenvalue
of $\mathbf{C}_{0}$, such that, with probability approaching one,
\begin{align*}
\frac{1}{2}\left(\widehat{\boldsymbol{\omega}}-\boldsymbol{\omega}_{0}\right)^{\prime}\mathbf{C}_{0}\left(\widehat{\boldsymbol{\omega}}-\boldsymbol{\omega}_{0}\right)+\left(\widehat{\boldsymbol{\omega}}-\boldsymbol{\omega}_{0}\right)^{\prime}\mathbf{W}_{T}+o_{\mathbb{P}}\left(\left|\widehat{\boldsymbol{\omega}}-\boldsymbol{\omega}_{0}\right|^{2}+\left|\widehat{\boldsymbol{\omega}}-\boldsymbol{\omega}_{0}\right|T^{-\frac{1}{2}}\right) & \le0,\\
\left(\frac{c}{2}-o_{\mathbb{P}}\left(1\right)\right)\left|\widehat{\boldsymbol{\omega}}-\boldsymbol{\omega}_{0}\right|^{2}-\left(\left|\mathbf{W}_{T}\right|+o_{\mathbb{P}}\left(T^{-\frac{1}{2}}\right)\right)\left|\widehat{\boldsymbol{\omega}}-\boldsymbol{\omega}_{0}\right| & \le0.
\end{align*}
If $\widehat{\boldsymbol{\omega}}\neq\boldsymbol{\omega}_{0}$, dividing
the second inequality by $\left|\widehat{\boldsymbol{\omega}}-\boldsymbol{\omega}_{0}\right|$
gives 
\[
\left(\frac{c}{2}-o_{\mathbb{P}}\left(1\right)\right)\left|\widehat{\boldsymbol{\omega}}-\boldsymbol{\omega}_{0}\right|\le\left|\mathbf{W}_{T}\right|+o_{\mathbb{P}}\left(T^{-\frac{1}{2}}\right)=O_{\mathbb{P}}\left(T^{-\frac{1}{2}}\right),
\]
where the last equality holds because $\mathbf{W}_{T}=O_{\mathbb{P}}\left(T^{-\frac{1}{2}}\right)$
(third step). Since $c/2-o_{\mathbb{P}}\left(1\right)\geq c/4$ with
probability approaching one, it follows that $\widehat{\boldsymbol{\omega}}-\boldsymbol{\omega}_{0}=O_{\mathbb{P}}\left(T^{-\frac{1}{2}}\right)$.
Now let $\widetilde{\boldsymbol{\omega}}\coloneqq\boldsymbol{\omega}_{0}-\mathbf{C}^{-1}_{0}\mathbf{W}_{T}$.
We will compare the sample criterion at $\widehat{\boldsymbol{\omega}}$
and at $\widetilde{\boldsymbol{\omega}}$, using the fact that $\widehat{\boldsymbol{\omega}}$
minimizes it on $\Omega$; to this end, $\widetilde{\boldsymbol{\omega}}$
must belong to $\Omega$. Since $\boldsymbol{\omega}_{0}$ is an interior
point of $\Omega$ (Assumption \ref{Ass-Omat} (ii)), the closed ball
centred at $\boldsymbol{\omega}_{0}$ of the third step has a positive
radius and is contained in $\Omega$. Moreover, 
\[
\left|\widetilde{\boldsymbol{\omega}}-\boldsymbol{\omega}_{0}\right|=\left|\mathbf{C}^{-1}_{0}\mathbf{W}_{T}\right|\leq\left\Vert \mathbf{C}^{-1}_{0}\right\Vert _{F}\left|\mathbf{W}_{T}\right|=O_{\mathbb{P}}\left(T^{-\frac{1}{2}}\right)
\]
by the third step. Therefore, $\widetilde{\boldsymbol{\omega}}$ belongs
to this ball, and hence to $\Omega$, with probability approaching
one. Since $\sqrt{T}\delta_{T}\rightarrow\infty$, every $\boldsymbol{\omega}$
with $\boldsymbol{\omega}-\boldsymbol{\omega}_{0}=O_{\mathbb{P}}\left(T^{-\frac{1}{2}}\right)$,
in particular $\widehat{\boldsymbol{\omega}}$ and $\widetilde{\boldsymbol{\omega}}$,
satisfies $\left|\boldsymbol{\omega}-\boldsymbol{\omega}_{0}\right|\leq\delta_{T}$
with probability approaching one. For such $\boldsymbol{\omega}$,
we rewrite the right-hand side of (\ref{Eq_LimitedDevelopment}) in
two steps.

First, the remainder in (\ref{Eq_LimitedDevelopment}) is $o_{\mathbb{P}}\left(T^{-1}\right)$
at such points. We give the argument for $\widehat{\boldsymbol{\omega}}$;
it is the same for $\widetilde{\boldsymbol{\omega}}$ and for any
other point whose distance from $\boldsymbol{\omega}_{0}$ is $O_{\mathbb{P}}\left(T^{-\frac{1}{2}}\right)$.
Let $R_{T}\left(\boldsymbol{\omega}\right)$ be the remainder in (\ref{Eq_LimitedDevelopment}),
i.e.\ the difference between the left-hand side and the first two
terms of the right-hand side. By the uniformity in (\ref{Eq_LimitedDevelopment}),
\[
\sup_{0<\left|\boldsymbol{\omega}-\boldsymbol{\omega}_{0}\right|\leq\delta_{T}}\frac{\left|R_{T}\left(\boldsymbol{\omega}\right)\right|}{\left|\boldsymbol{\omega}-\boldsymbol{\omega}_{0}\right|^{2}+\left|\boldsymbol{\omega}-\boldsymbol{\omega}_{0}\right|T^{-\frac{1}{2}}}=o_{\mathbb{P}}\left(1\right).
\]
When $\left|\widehat{\boldsymbol{\omega}}-\boldsymbol{\omega}_{0}\right|\leq\delta_{T}$,
which happens with probability approaching one, 
\begin{equation}
\left|R_{T}\left(\widehat{\boldsymbol{\omega}}\right)\right|\leq\left(\sup_{0<\left|\boldsymbol{\omega}-\boldsymbol{\omega}_{0}\right|\leq\delta_{T}}\frac{\left|R_{T}\left(\boldsymbol{\omega}\right)\right|}{\left|\boldsymbol{\omega}-\boldsymbol{\omega}_{0}\right|^{2}+\left|\boldsymbol{\omega}-\boldsymbol{\omega}_{0}\right|T^{-\frac{1}{2}}}\right)\left(\left|\widehat{\boldsymbol{\omega}}-\boldsymbol{\omega}_{0}\right|^{2}+\left|\widehat{\boldsymbol{\omega}}-\boldsymbol{\omega}_{0}\right|T^{-\frac{1}{2}}\right).\label{Eq_Remainder-1}
\end{equation}
Indeed, if $\widehat{\boldsymbol{\omega}}\neq\boldsymbol{\omega}_{0}$,
the ratio $\left|R_{T}\left(\widehat{\boldsymbol{\omega}}\right)\right|/\left(\left|\widehat{\boldsymbol{\omega}}-\boldsymbol{\omega}_{0}\right|^{2}+\left|\widehat{\boldsymbol{\omega}}-\boldsymbol{\omega}_{0}\right|T^{-1/2}\right)$
is one of the ratios over which the supremum is taken; if $\widehat{\boldsymbol{\omega}}=\boldsymbol{\omega}_{0}$,
both sides of (\ref{Eq_Remainder-1}) are zero, because $R_{T}\left(\boldsymbol{\omega}_{0}\right)=0$
(at $\boldsymbol{\omega}=\boldsymbol{\omega}_{0}$, the left-hand
side and the first two terms of the right-hand side of (\ref{Eq_LimitedDevelopment})
vanish). Finally, since $\widehat{\boldsymbol{\omega}}-\boldsymbol{\omega}_{0}=O_{\mathbb{P}}\left(T^{-\frac{1}{2}}\right)$,
\[
\left|\widehat{\boldsymbol{\omega}}-\boldsymbol{\omega}_{0}\right|^{2}+\left|\widehat{\boldsymbol{\omega}}-\boldsymbol{\omega}_{0}\right|T^{-\frac{1}{2}}=O_{\mathbb{P}}\left(T^{-1}\right)+O_{\mathbb{P}}\left(T^{-\frac{1}{2}}\right)T^{-\frac{1}{2}}=O_{\mathbb{P}}\left(T^{-1}\right),
\]
so that, by (\ref{Eq_Remainder-1}), $R_{T}\left(\widehat{\boldsymbol{\omega}}\right)=o_{\mathbb{P}}\left(1\right)O_{\mathbb{P}}\left(T^{-1}\right)=o_{\mathbb{P}}\left(T^{-1}\right)$.

Second, we complete the square in the first two terms. The matrix
$\mathbf{C}_{0}$ is symmetric: in (\ref{Eq-Hessian}), exchanging
$j$ and $\ell$ exchanges the second and the third lines and leaves
the other lines unchanged, because $f_{3kj\ell}=f_{3k\ell j}$. Since
$\boldsymbol{\omega}-\widetilde{\boldsymbol{\omega}}=\left(\boldsymbol{\omega}-\boldsymbol{\omega}_{0}\right)+\mathbf{C}^{-1}_{0}\mathbf{W}_{T}$,
\begin{align*}
\frac{1}{2}\left(\boldsymbol{\omega}-\widetilde{\boldsymbol{\omega}}\right)^{\prime}\mathbf{C}_{0}\left(\boldsymbol{\omega}-\widetilde{\boldsymbol{\omega}}\right) & =\frac{1}{2}\left(\boldsymbol{\omega}-\boldsymbol{\omega}_{0}\right)^{\prime}\mathbf{C}_{0}\left(\boldsymbol{\omega}-\boldsymbol{\omega}_{0}\right)+\frac{1}{2}\left(\boldsymbol{\omega}-\boldsymbol{\omega}_{0}\right)^{\prime}\mathbf{C}_{0}\mathbf{C}^{-1}_{0}\mathbf{W}_{T}\\
 & \quad+\frac{1}{2}\mathbf{W}^{\prime}_{T}\mathbf{C}^{-1}_{0}\mathbf{C}_{0}\left(\boldsymbol{\omega}-\boldsymbol{\omega}_{0}\right)+\frac{1}{2}\mathbf{W}^{\prime}_{T}\mathbf{C}^{-1}_{0}\mathbf{C}_{0}\mathbf{C}^{-1}_{0}\mathbf{W}_{T}\\
 & =\frac{1}{2}\left(\boldsymbol{\omega}-\boldsymbol{\omega}_{0}\right)^{\prime}\mathbf{C}_{0}\left(\boldsymbol{\omega}-\boldsymbol{\omega}_{0}\right)+\left(\boldsymbol{\omega}-\boldsymbol{\omega}_{0}\right)^{\prime}\mathbf{W}_{T}+\frac{1}{2}\mathbf{W}^{\prime}_{T}\mathbf{C}^{-1}_{0}\mathbf{W}_{T},
\end{align*}
where we used $\left(\mathbf{C}^{-1}_{0}\right)^{\prime}=\mathbf{C}^{-1}_{0}$
and $\mathbf{W}^{\prime}_{T}\left(\boldsymbol{\omega}-\boldsymbol{\omega}_{0}\right)=\left(\boldsymbol{\omega}-\boldsymbol{\omega}_{0}\right)^{\prime}\mathbf{W}_{T}$.
Substituting these two facts in (\ref{Eq_LimitedDevelopment}) gives,
for every $\boldsymbol{\omega}$ with $\boldsymbol{\omega}-\boldsymbol{\omega}_{0}=O_{\mathbb{P}}\left(T^{-\frac{1}{2}}\right)$,
\[
\mathcal{U}_{T}\left(\boldsymbol{\omega};\widehat{\mathbf{S}},\widehat{\mathbf{A}}\right)-\mathcal{U}_{T}\left(\boldsymbol{\omega}_{0};\widehat{\mathbf{S}},\widehat{\mathbf{A}}\right)=\frac{1}{2}\left(\boldsymbol{\omega}-\widetilde{\boldsymbol{\omega}}\right)^{\prime}\mathbf{C}_{0}\left(\boldsymbol{\omega}-\widetilde{\boldsymbol{\omega}}\right)-\frac{1}{2}\mathbf{W}^{\prime}_{T}\mathbf{C}^{-1}_{0}\mathbf{W}_{T}+o_{\mathbb{P}}\left(T^{-1}\right).
\]
On the right-hand side, the second term does not depend on $\boldsymbol{\omega}$,
and the first term is zero at $\boldsymbol{\omega}=\widetilde{\boldsymbol{\omega}}$
and positive elsewhere; therefore, up to $o_{\mathbb{P}}\left(T^{-1}\right)$,
$\widetilde{\boldsymbol{\omega}}$ minimizes the sample criterion.
To compare it with $\widehat{\boldsymbol{\omega}}$, we write the
last display at $\boldsymbol{\omega}=\widehat{\boldsymbol{\omega}}$
and at $\boldsymbol{\omega}=\widetilde{\boldsymbol{\omega}}$ and
subtract the second equation from the first. The terms $\mathcal{U}_{T}\left(\boldsymbol{\omega}_{0};\widehat{\mathbf{S}},\widehat{\mathbf{A}}\right)$
and $-\frac{1}{2}\mathbf{W}^{\prime}_{T}\mathbf{C}^{-1}_{0}\mathbf{W}_{T}$
cancel, the first term vanishes at $\widetilde{\boldsymbol{\omega}}$,
and the difference of the two remainders is $o_{\mathbb{P}}\left(T^{-1}\right)$:
\[
\mathcal{U}_{T}\left(\widehat{\boldsymbol{\omega}};\widehat{\mathbf{S}},\widehat{\mathbf{A}}\right)-\mathcal{U}_{T}\left(\widetilde{\boldsymbol{\omega}};\widehat{\mathbf{S}},\widehat{\mathbf{A}}\right)=\frac{1}{2}\left(\widehat{\boldsymbol{\omega}}-\widetilde{\boldsymbol{\omega}}\right)^{\prime}\mathbf{C}_{0}\left(\widehat{\boldsymbol{\omega}}-\widetilde{\boldsymbol{\omega}}\right)+o_{\mathbb{P}}\left(T^{-1}\right).
\]
Since $\widehat{\boldsymbol{\omega}}$ minimizes the sample criterion
on $\Omega$ and $\widetilde{\boldsymbol{\omega}}\in\Omega$ with
probability approaching one, the left-hand side is not positive with
probability approaching one. Therefore, 
\[
\frac{c}{2}\left|\widehat{\boldsymbol{\omega}}-\widetilde{\boldsymbol{\omega}}\right|^{2}\leq\frac{1}{2}\left(\widehat{\boldsymbol{\omega}}-\widetilde{\boldsymbol{\omega}}\right)^{\prime}\mathbf{C}_{0}\left(\widehat{\boldsymbol{\omega}}-\widetilde{\boldsymbol{\omega}}\right)\leq o_{\mathbb{P}}\left(T^{-1}\right),
\]
where $c>0$ was introduced above, so that $\sqrt{T}\left(\widehat{\boldsymbol{\omega}}-\widetilde{\boldsymbol{\omega}}\right)=o_{\mathbb{P}}\left(1\right)$,
i.e. 
\begin{equation}
\sqrt{T}\left(\widehat{\boldsymbol{\omega}}-\boldsymbol{\omega}_{0}\right)=-\mathbf{C}^{-1}_{0}\left[\sqrt{T}\mathcal{G}_{T}\left(\boldsymbol{\omega}_{0};\mathbf{S}_{0},\mathbf{A}_{0}\right)+\mathbf{M}_{1}\sqrt{T}\mathrm{vec}\left(\widehat{\mathbf{S}}-\mathbf{S}_{0}\right)\right]+o_{\mathbb{P}}\left(1\right).\label{Eq_FinalGradient}
\end{equation}
This is the argument of \citet[Theorems~1 and 2]{Sherman-Econometrica-1993}.
It only uses the fact that $\widehat{\boldsymbol{\omega}}$ minimizes
the sample criterion, and not a first-order condition, which may fail
since the sample criterion is not differentiable everywhere.

\emph{Fifth step (conclusion).} By the second step and Assumption
\ref{Ass-Conv distCov}, (\ref{Eq_FinalGradient}) becomes 
\[
\sqrt{T}\left(\widehat{\boldsymbol{\omega}}-\boldsymbol{\omega}_{0}\right)=-\mathbf{C}^{-1}_{0}\frac{1}{\sqrt{T}}\sum^{T}_{t=1}\left(4\,\mathbf{H}\left(\mathbf{u}_{t}\right)+\mathbf{M}_{1}\mathbf{s}\left(\mathbf{u}_{t}\right)\right)+o_{\mathbb{P}}\left(1\right).
\]
The summands are i.i.d.\ with zero mean and variance $\mathbf{B}_{0}$,
and the result follows from the Lindeberg--Lévy central limit theorem.
QED

\subsection{Proof of Theorem \ref{Th-Asy distCov}{\normalsize}}\label{App-Pr Theo 1}

\emph{Proof of Theorem }\ref{Th-Asy distCov}\emph{.} Theorem \ref{Th-Asy distCov}
is the special case of Theorem \ref{Th-Asy distCov gen} in which
$\mathbf{x}_{t}=\left(\mathbf{y}^{\prime}_{t-1},\dots,\mathbf{y}^{\prime}_{t-P}\right)^{\prime}$,
$\widehat{\mathbf{A}}$ is the OLS estimator, $\mathbf{S}_{0}=\mathbf{D}^{-1}_{0}$
and $\widehat{\mathbf{S}}=\widehat{\mathbf{D}}^{-1}=\mathbf{D}^{-1}\left(\widehat{\boldsymbol{\sigma}}\right)$.
In this case, the functions $\mathcal{U}_{T}\left(\boldsymbol{\omega};\mathbf{S},\mathbf{A}\right)$
and $\mathcal{V}\left(\boldsymbol{\omega};\mathbf{S},\mathbf{A}\right)$
of Appendix \ref{App-Gen distCov}, evaluated at $\mathbf{S}=\mathbf{D}^{-1}\left(\boldsymbol{\sigma}\right)$,
are the functions $\mathcal{U}_{T}\left(\boldsymbol{\omega};\boldsymbol{\sigma},\mathbf{A}\right)$
and $\mathcal{V}\left(\boldsymbol{\omega};\boldsymbol{\sigma},\mathbf{A}\right)$
of Section \ref{Sec-Our Theo}, and the same holds for their gradients.
Hence, $\widehat{\boldsymbol{\omega}}$, $\mathbf{C}_{0}$ and $\mathbf{H}\left(\mathbf{u}_{t}\right)$
are the same in the two theorems. Moreover, by the chain rule, 
\[
\mathbf{M}_{\boldsymbol{\sigma}}=\left.\frac{\partial\mathcal{G}\left(\boldsymbol{\omega}_{0};\mathbf{S},\mathbf{A}_{0}\right)}{\partial\mathrm{vec}\left(\mathbf{S}\right)^{\prime}}\right|_{\mathbf{S}=\mathbf{D}^{-1}_{0}}\left.\frac{\partial\mathrm{vec}\left(\mathbf{D}^{-1}\left(\boldsymbol{\sigma}\right)\right)}{\partial\boldsymbol{\sigma}^{\prime}}\right|_{\boldsymbol{\sigma}=\boldsymbol{\sigma}_{0}}=\mathbf{M}_{1}\mathbf{S}_{\boldsymbol{\sigma}},
\]
where $\mathbf{M}_{1}$ is defined in (\ref{Eq-C0 M1 gen}) with $\mathbf{S}_{0}=\mathbf{D}^{-1}_{0}$.
We check Assumptions \ref{Ass-Red form mom}--\ref{Ass-Inv Cmat}.

Under Assumption \ref{Ass-RW_MA}, $\left\{ \mathbf{y}_{t}\right\} $
is strictly stationary and, by its Wold representation (Section~\ref{Sec-Ectr frame}),
$\mathbf{x}_{t}$ is a measurable function of $\mathbf{u}_{t-1},\mathbf{u}_{t-2},\dots$,
with absolutely summable coefficient matrices $\boldsymbol{\Phi}_{\ell}$.
Hence, Assumptions \ref{Ass-Red form four} and \ref{Ass-Conv distCov VAR}
imply Assumption \ref{Ass-Red form mom} (i) (the variance $\boldsymbol{\Sigma}_{\mathbf{u}}=\boldsymbol{\Gamma}^{-1}_{0}\boldsymbol{\Gamma}^{-1,\prime}_{0}$
is positive definite by Assumption \ref{Ass-NGIn} (iii)), and $\mathbb{E}\left|\mathbf{x}_{t}\right|^{4+\eta}<\infty$
by Minkowski's inequality. Moreover, since the components of $\boldsymbol{\varepsilon}_{t}$
are independent with densities $f_{\varepsilon_{k}}$ (Assumptions
\ref{Ass-NGIn} (i) and \ref{Ass-Red form mom VAR}) and $\boldsymbol{\Gamma}_{0}$
is invertible (Assumption \ref{Ass-NGIn} (iii)), $\mathbf{u}_{t}=\boldsymbol{\Gamma}^{-1}_{0}\boldsymbol{\varepsilon}_{t}$
has the density $\mathbf{u}\mapsto\left|\det\boldsymbol{\Gamma}_{0}\right|\prod^{K}_{k=1}f_{\varepsilon_{k}}\left(\mathbf{e}^{\prime}_{k}\boldsymbol{\Gamma}_{0}\mathbf{u}\right)$
on $\mathbb{R}^{K}$. As $\mathbf{u}_{t}$ is centred and integrable
(Assumption \ref{Ass-Red form four}) and the VAR is stable and stationary
(Assumption \ref{Ass-RW_MA}), $\left\{ \mathbf{y}_{t}\right\} $
is absolutely regular with geometrically decaying coefficients by
\citet[Theorem~5.1]{Mokkadem-AIHP-1990}, whose stability condition
is Assumption \ref{Ass-RW_MA} (i) with $z$ replaced by $1/z$; since
$\left(\mathbf{u}^{\prime}_{t},\mathbf{x}^{\prime}_{t}\right)^{\prime}$
is a measurable function of $\left(\mathbf{y}^{\prime}_{t},\dots,\mathbf{y}^{\prime}_{t-P}\right)^{\prime}$,
its $\beta$-mixing coefficient at lag $j>P$ is bounded by that of
$\left\{ \mathbf{y}_{t}\right\} $ at lag $j-P$, and Assumption \ref{Ass-Red form mom}
(ii) holds. Assumptions \ref{Ass-NGIn} and \ref{Ass-Red form mom VAR}
imply Assumption \ref{Ass-Red form mom} (iii), and Assumption \ref{Ass-Omat VAR}
is Assumption \ref{Ass-Omat}.

As to Assumption \ref{Ass-Conv distCov}, $\widehat{\mathbf{A}}-\mathbf{A}_{0}=O_{\mathbb{P}}\left(T^{-\frac{1}{2}}\right)$
and 
\[
\sqrt{T}\left(\widehat{\boldsymbol{\sigma}}-\boldsymbol{\sigma}_{0}\right)=\frac{1}{\sqrt{T}}\sum^{T}_{t=1}\mathrm{vech}\left(\mathbf{u}_{t}\mathbf{u}^{\prime}_{t}-\boldsymbol{\Sigma}_{\mathbf{u}}\right)+o_{\mathbb{P}}\left(1\right),
\]
since replacing $\mathbf{u}_{t}$ with $\widehat{\mathbf{u}}_{t}$
and $T$ with $T-KP$ only introduces terms of order $O_{\mathbb{P}}\left(T^{-1}\right)$
\citep[see][Chapter~3]{Luetkepohl-BOOK-2005}. Since $\boldsymbol{\sigma}\mapsto\mathrm{vec}\left(\mathbf{D}^{-1}\left(\boldsymbol{\sigma}\right)\right)$
is differentiable at $\boldsymbol{\sigma}_{0}$ with derivative $\mathbf{S}_{\boldsymbol{\sigma}}$,
the delta method gives 
\[
\sqrt{T}\mathrm{vec}\left(\widehat{\mathbf{D}}^{-1}-\mathbf{D}^{-1}_{0}\right)=\frac{1}{\sqrt{T}}\sum^{T}_{t=1}\mathbf{S}_{\boldsymbol{\sigma}}\mathrm{vech}\left(\mathbf{u}_{t}\mathbf{u}^{\prime}_{t}-\boldsymbol{\Sigma}_{\mathbf{u}}\right)+o_{\mathbb{P}}\left(1\right),
\]
i.e.\ Assumption \ref{Ass-Conv distCov} holds with $\mathbf{s}\left(\mathbf{u}_{t}\right)=\mathbf{S}_{\boldsymbol{\sigma}}\mathrm{vech}\left(\mathbf{u}_{t}\mathbf{u}^{\prime}_{t}-\boldsymbol{\Sigma}_{\mathbf{u}}\right)$,
which has finite second moments under Assumption \ref{Ass-Red form four}.
Assumption \ref{Ass-Inv Cmat} is Assumption \ref{Ass-Inv Cmat VAR}.
Finally, with this choice of $\mathbf{s}\left(\mathbf{u}_{t}\right)$,
\[
4\,\mathbf{H}\left(\mathbf{u}_{t}\right)+\mathbf{M}_{1}\mathbf{s}\left(\mathbf{u}_{t}\right)=4\,\mathbf{H}\left(\mathbf{u}_{t}\right)+\mathbf{M}_{1}\mathbf{S}_{\boldsymbol{\sigma}}\mathrm{vech}\left(\mathbf{u}_{t}\mathbf{u}^{\prime}_{t}-\boldsymbol{\Sigma}_{\mathbf{u}}\right)=4\,\mathbf{H}\left(\mathbf{u}_{t}\right)+\mathbf{M}_{\boldsymbol{\sigma}}\mathrm{vech}\left(\mathbf{u}_{t}\mathbf{u}^{\prime}_{t}-\boldsymbol{\Sigma}_{\mathbf{u}}\right),
\]
which is the vector $\mathbf{g}_{t}$ in (\ref{Eq-g B0}), and the
result follows from Theorem \ref{Th-Asy distCov gen}. QED

\subsection{Proof of Corollary \ref{Cor-Joint}}\label{App-Pr Cor}

Since $\mathbf{y}_{t}=\mathbf{A}_{0}\mathbf{x}_{t}+\mathbf{u}_{t}$,
we have $\widehat{\mathbf{A}}-\mathbf{A}_{0}=\left(\sum^{T}_{t=1}\mathbf{u}_{t}\mathbf{x}^{\prime}_{t}\right)\left(\sum^{T}_{t=1}\mathbf{x}_{t}\mathbf{x}^{\prime}_{t}\right)^{-1}$.
Vectorizing, and using $\mathrm{vec}\left(\mathbf{u}_{t}\mathbf{x}^{\prime}_{t}\right)=\mathbf{x}_{t}\otimes\mathbf{u}_{t}$,
\[
\sqrt{T}\left(\widehat{\boldsymbol{\alpha}}-\boldsymbol{\alpha}_{0}\right)=\left\{ \left(\frac{1}{T}\sum^{T}_{t=1}\mathbf{x}_{t}\mathbf{x}^{\prime}_{t}\right)^{-1}\otimes\mathbf{I}_{K}\right\} \frac{1}{\sqrt{T}}\sum^{T}_{t=1}\mathbf{x}_{t}\otimes\mathbf{u}_{t}.
\]
By the ergodic theorem, $T^{-1}\sum^{T}_{t=1}\mathbf{x}_{t}\mathbf{x}^{\prime}_{t}\rightarrow_{\mathbb{P}}\boldsymbol{\Sigma}_{\mathbf{x}}$,
which is nonsingular since $\boldsymbol{\Sigma}_{\mathbf{u}}$ is
positive definite, and $T^{-1/2}\sum^{T}_{t=1}\mathbf{x}_{t}\otimes\mathbf{u}_{t}=O_{\mathbb{P}}\left(1\right)$
by the central limit theorem below; this gives the first block of
(\ref{Eq-Joint lin}). The second block is obtained in the proof of
Theorem \ref{Th-Asy distCov}, and the third one is Theorem \ref{Th-Asy distCov}.

Let $\boldsymbol{\xi}_{t}$ be the summand in (\ref{Eq-Joint lin}),
and let $\mathcal{F}_{t}$ be the $\sigma$-field generated by $\left\{ \mathbf{u}_{s}:s\leq t\right\} $.
By the Wold representation, $\mathbf{x}_{t}$ is $\mathcal{F}_{t-1}$-measurable,
while $\mathbf{u}_{t}$ is independent of $\mathcal{F}_{t-1}$ and
$\mathbf{g}_{t}$ is a function of $\mathbf{u}_{t}$ only. Since $\mathbb{E}\left[\mathbf{u}_{t}\right]=\mathbf{0}$
and $\mathbb{E}\left[\mathbf{g}_{t}\right]=\mathbf{0}$ (see the proof
of Theorem \ref{Th-Asy distCov gen}), 
\[
\mathbb{E}\left[\boldsymbol{\xi}_{t}\left|\mathcal{F}_{t-1}\right.\right]=\left[\begin{array}{c}
\left(\boldsymbol{\Sigma}^{-1}_{\mathbf{x}}\otimes\mathbf{I}_{K}\right)\left(\mathbf{x}_{t}\otimes\mathbb{E}\left[\mathbf{u}_{t}\right]\right)\\
\mathbb{E}\left[\mathrm{vech}\left(\mathbf{u}_{t}\mathbf{u}^{\prime}_{t}-\boldsymbol{\Sigma}_{\mathbf{u}}\right)\right]\\
-\mathbf{C}^{-1}_{0}\mathbb{E}\left[\mathbf{g}_{t}\right]
\end{array}\right]=\mathbf{0},
\]
so that $\left\{ \boldsymbol{\xi}_{t}\right\} $ is a martingale difference
sequence. It is strictly stationary and ergodic, being a fixed function
of $\left(\mathbf{u}_{t},\mathbf{u}_{t-1},\dots\right)$, and it has
finite second moments, because $\mathbb{E}\left|\mathbf{x}_{t}\otimes\mathbf{u}_{t}\right|^{2}=\mathbb{E}\left|\mathbf{x}_{t}\right|^{2}\mathbb{E}\left|\mathbf{u}_{t}\right|^{2}$,
$\mathbb{E}\left|\mathbf{u}_{t}\right|^{4}<\infty$ and $\mathbb{E}\left|\mathbf{g}_{t}\right|^{2}<\infty$.
By the central limit theorem for stationary ergodic martingale differences
\citep{Billingsley-PAMS-1961} and the CramÃ©r--Wold device, $T^{-1/2}\sum^{T}_{t=1}\boldsymbol{\xi}_{t}\rightarrow_{\mathcal{D}}\mathcal{N}\left(\mathbf{0},\mathbb{E}\left[\boldsymbol{\xi}_{t}\boldsymbol{\xi}^{\prime}_{t}\right]\right)$.

As to the blocks of $\mathbb{E}\left[\boldsymbol{\xi}_{t}\boldsymbol{\xi}^{\prime}_{t}\right]$,
the independence of $\mathbf{x}_{t}$ and $\mathbf{u}_{t}$ gives
$\mathbb{E}\left[\left(\mathbf{x}_{t}\otimes\mathbf{u}_{t}\right)\left(\mathbf{x}_{t}\otimes\mathbf{u}_{t}\right)^{\prime}\right]=\mathbb{E}\left[\mathbf{x}_{t}\mathbf{x}^{\prime}_{t}\otimes\mathbf{u}_{t}\mathbf{u}^{\prime}_{t}\right]=\boldsymbol{\Sigma}_{\mathbf{x}}\otimes\boldsymbol{\Sigma}_{\mathbf{u}}$,
so that the first diagonal block is $\left(\boldsymbol{\Sigma}^{-1}_{\mathbf{x}}\otimes\mathbf{I}_{K}\right)\left(\boldsymbol{\Sigma}_{\mathbf{x}}\otimes\boldsymbol{\Sigma}_{\mathbf{u}}\right)\left(\boldsymbol{\Sigma}^{-1}_{\mathbf{x}}\otimes\mathbf{I}_{K}\right)=\boldsymbol{\Sigma}^{-1}_{\mathbf{x}}\otimes\boldsymbol{\Sigma}_{\mathbf{u}}$.
For the same reason, 
\begin{align*}
\mathbb{E}\left[\left(\mathbf{x}_{t}\otimes\mathbf{u}_{t}\right)\mathrm{vech}\left(\mathbf{u}_{t}\mathbf{u}^{\prime}_{t}-\boldsymbol{\Sigma}_{\mathbf{u}}\right)^{\prime}\right] & =\mathbb{E}\left[\mathbf{x}_{t}\right]\otimes\mathbb{E}\left[\mathbf{u}_{t}\mathrm{vech}\left(\mathbf{u}_{t}\mathbf{u}^{\prime}_{t}-\boldsymbol{\Sigma}_{\mathbf{u}}\right)^{\prime}\right],\\
\mathbb{E}\left[\left(\mathbf{x}_{t}\otimes\mathbf{u}_{t}\right)\mathbf{g}^{\prime}_{t}\right] & =\mathbb{E}\left[\mathbf{x}_{t}\right]\otimes\mathbb{E}\left[\mathbf{u}_{t}\mathbf{g}^{\prime}_{t}\right],
\end{align*}
and both are zero, because $\mathbb{E}\left[\mathbf{x}_{t}\right]=\mathbf{0}$
by the Wold representation. The other blocks follow from the definitions.

Finally, $\widehat{\boldsymbol{\Psi}}_{T}=\mathbf{D}\left(\widehat{\boldsymbol{\sigma}}\right)\mathbf{O}\left(\widehat{\boldsymbol{\omega}}\right)^{\prime}$
is a differentiable function of $\left(\widehat{\boldsymbol{\sigma}},\widehat{\boldsymbol{\omega}}\right)$.
Differentiating $\mathbf{D}\left(\boldsymbol{\sigma}\right)\mathbf{D}^{-1}\left(\boldsymbol{\sigma}\right)=\mathbf{I}_{K}$
gives $\mathrm{d}\mathbf{D}=-\mathbf{D}_{0}\left(\mathrm{d}\mathbf{D}^{-1}\right)\mathbf{D}_{0}$
at $\boldsymbol{\sigma}_{0}$. Vectorizing, and using $\mathbf{O}_{0}\mathbf{D}^{\prime}_{0}=\boldsymbol{\Psi}^{\prime}_{0}$,
\begin{align*}
\left.\frac{\partial\mathrm{vec}\left(\mathbf{D}\left(\boldsymbol{\sigma}\right)\mathbf{O}^{\prime}_{0}\right)}{\partial\boldsymbol{\sigma}^{\prime}}\right|_{\boldsymbol{\sigma}=\boldsymbol{\sigma}_{0}} & =-\left(\mathbf{O}_{0}\otimes\mathbf{I}_{K}\right)\left(\mathbf{D}^{\prime}_{0}\otimes\mathbf{D}_{0}\right)\mathbf{S}_{\boldsymbol{\sigma}}=-\left(\boldsymbol{\Psi}^{\prime}_{0}\otimes\mathbf{D}_{0}\right)\mathbf{S}_{\boldsymbol{\sigma}},\\
\left.\frac{\partial\mathrm{vec}\left(\mathbf{D}_{0}\mathbf{O}\left(\boldsymbol{\omega}\right)^{\prime}\right)}{\partial\omega_{j}}\right|_{\boldsymbol{\omega}=\boldsymbol{\omega}_{0}} & =\mathrm{vec}\left(\mathbf{D}_{0}\mathbf{O}^{\prime}_{j0}\right).
\end{align*}
The representation of $\sqrt{T}\,\mathrm{vec}\left(\widehat{\boldsymbol{\Psi}}_{T}-\boldsymbol{\Psi}_{0}\right)$
follows from the delta method applied to the second and third blocks
of (\ref{Eq-Joint lin}), and its limit from the central limit theorem
above. QED

\section{Comparison with FastICA and pseudo-maximum likelihood}\label{App-MC Comparison}

In this section, we compare the performance of the proposed estimator
with respect to others (semi-)nonparametric estimators. Using the
same designs, sample sizes and numbers of replications of Section
\ref{App-MC DGP}, we estimate the parameters of the impact matrix
$\boldsymbol{\Psi}_{0}$ on new simulated samples.

On each sample, all the estimators use the same OLS residuals and
the same Cholesky whitening $\widehat{\mathbf{D}}$. They differ only
in the estimation of the rotation. The estimators used for comparison
are the following: (i) FastICA (\citealp{Hyvarinen-Oja-NeuNet-2000,Moneta-et-al-OBES-2013});
(ii) PML-$t_{5}$ and PML-mix, the pseudo-maximum likelihood estimator
of \citet{Gourieroux-et-al-JoE-2017}. PML-$t_{5}$ uses a Student
$t_{5}$ pseudo-density for all the shocks, while the pseudo-density
functions of PML-mix. are distinct and asymmetric mixtures of Gaussian
distributions; (iii) maximum likelihood (ML), the same procedure with
the true densities of the shocks in place of the pseudo-densities.
Although this situation is infeasible in practice, it serves as an
efficiency benchmark.

We compute \emph{dCov} on the set $\Omega$ centred at the true rotation.
To give the other estimators the same advantage, each of them is started
both from its usual starting point and from the true rotation, and
it keeps the solution that its own criterion prefers. All the estimates
are then labelled by the signed permutation that is closest to the
true rotation.

Tables \ref{tab:K2} and \ref{tab:K3} report, for each design and
sample size, $\sqrt{T}$ times the root mean squared error (RMSE)
of $\widehat{\boldsymbol{\Psi}}_{T}$, averaged over Monte Carlo runs.
This is given in levels for \emph{dCov} and as a ratio to \emph{dCov} for
the other estimators; a ratio above 1 indicates that the estimator
is less precise than \emph{dCov}. Since the RMSE is sensitive to a few
large deviations, the tables also give the same ratio for the interquartile-range
standard deviation $s_{\mathrm{IQR}}$.

\begin{table}[!htbp]
\centering{\caption{Comparison of $\widehat{\boldsymbol{\Psi}}_T$ with $K=2$ and $R=10{,}000$ replications ($4000$ for $T=2000$).}
\label{tab:K2}}
\resizebox{\columnwidth}{!}{
\begin{tabular}{llrrrrrrrrr}
\toprule 
 &  & \foreignlanguage{english}{{\footnotesize \emph{dCov}}} & \multicolumn{4}{c}{\foreignlanguage{english}{{\footnotesize$\mathrm{RMSE}$ ratio}}} & \multicolumn{4}{c}{\foreignlanguage{english}{{\footnotesize$s_{\mathrm{IQR}}$ ratio}}}\tabularnewline
\foreignlanguage{english}{{\footnotesize Shocks}} & \foreignlanguage{english}{{\footnotesize$T$}} & \foreignlanguage{english}{{\footnotesize$\mathrm{RMSE}$}} & \foreignlanguage{english}{{\footnotesize FastICA}} & \foreignlanguage{english}{{\footnotesize PML-$t_{5}$}} & \foreignlanguage{english}{{\footnotesize PML-mix.}} & \foreignlanguage{english}{{\footnotesize ML}} & \foreignlanguage{english}{{\footnotesize FastICA}} & \foreignlanguage{english}{{\footnotesize PML-$t_{5}$}} & \foreignlanguage{english}{{\footnotesize PML-mix.}} & \foreignlanguage{english}{{\footnotesize ML}}\tabularnewline
\midrule 
\multirow{4}{*}{\foreignlanguage{english}{{\footnotesize Laplace}}} & \foreignlanguage{english}{{\footnotesize 250}} & \foreignlanguage{english}{{\footnotesize 1.61}} & \foreignlanguage{english}{{\footnotesize 0.80}} & \foreignlanguage{english}{{\footnotesize 0.80}} & \foreignlanguage{english}{{\footnotesize 0.83}} & \foreignlanguage{english}{{\footnotesize 0.75}} & \foreignlanguage{english}{{\footnotesize 0.96}} & \foreignlanguage{english}{{\footnotesize 0.96}} & \foreignlanguage{english}{{\footnotesize 0.99}} & \foreignlanguage{english}{{\footnotesize 0.89}}\tabularnewline
 & \foreignlanguage{english}{{\footnotesize 500}} & \foreignlanguage{english}{{\footnotesize 1.25}} & \foreignlanguage{english}{{\footnotesize 1.00}} & \foreignlanguage{english}{{\footnotesize 1.00}} & \foreignlanguage{english}{{\footnotesize 1.03}} & \foreignlanguage{english}{{\footnotesize 0.93}} & \foreignlanguage{english}{{\footnotesize 1.01}} & \foreignlanguage{english}{{\footnotesize 1.01}} & \foreignlanguage{english}{{\footnotesize 1.05}} & \foreignlanguage{english}{{\footnotesize 0.94}}\tabularnewline
 & \foreignlanguage{english}{{\footnotesize 1000}} & \foreignlanguage{english}{{\footnotesize 1.18}} & \foreignlanguage{english}{{\footnotesize 1.04}} & \foreignlanguage{english}{{\footnotesize 1.05}} & \foreignlanguage{english}{{\footnotesize 1.08}} & \foreignlanguage{english}{{\footnotesize 0.96}} & \foreignlanguage{english}{{\footnotesize 1.03}} & \foreignlanguage{english}{{\footnotesize 1.04}} & \foreignlanguage{english}{{\footnotesize 1.07}} & \foreignlanguage{english}{{\footnotesize 0.96}}\tabularnewline
 & \foreignlanguage{english}{{\footnotesize 2000}} & \foreignlanguage{english}{{\footnotesize 1.16}} & \foreignlanguage{english}{{\footnotesize 1.06}} & \foreignlanguage{english}{{\footnotesize 1.06}} & \foreignlanguage{english}{{\footnotesize 1.10}} & \foreignlanguage{english}{{\footnotesize 0.96}} & \foreignlanguage{english}{{\footnotesize 1.06}} & \foreignlanguage{english}{{\footnotesize 1.06}} & \foreignlanguage{english}{{\footnotesize 1.11}} & \foreignlanguage{english}{{\footnotesize 0.96}}\tabularnewline
\cline{2-11}
\multirow{4}{*}{\foreignlanguage{english}{{\footnotesize$t_{5}$}}} & \foreignlanguage{english}{{\footnotesize 250}} & \foreignlanguage{english}{{\footnotesize 3.17}} & \foreignlanguage{english}{{\footnotesize 0.57}} & \foreignlanguage{english}{{\footnotesize 0.54}} & \foreignlanguage{english}{{\footnotesize 0.67}} & \foreignlanguage{english}{{\footnotesize 0.54}} & \foreignlanguage{english}{{\footnotesize 0.67}} & \foreignlanguage{english}{{\footnotesize 0.66}} & \foreignlanguage{english}{{\footnotesize 0.77}} & \foreignlanguage{english}{{\footnotesize 0.66}}\tabularnewline
 & \foreignlanguage{english}{{\footnotesize 500}} & \foreignlanguage{english}{{\footnotesize 2.54}} & \foreignlanguage{english}{{\footnotesize 0.64}} & \foreignlanguage{english}{{\footnotesize 0.64}} & \foreignlanguage{english}{{\footnotesize 0.78}} & \foreignlanguage{english}{{\footnotesize 0.64}} & \foreignlanguage{english}{{\footnotesize 0.77}} & \foreignlanguage{english}{{\footnotesize 0.77}} & \foreignlanguage{english}{{\footnotesize 0.89}} & \foreignlanguage{english}{{\footnotesize 0.77}}\tabularnewline
 & \foreignlanguage{english}{{\footnotesize 1000}} & \foreignlanguage{english}{{\footnotesize 1.92}} & \foreignlanguage{english}{{\footnotesize 0.81}} & \foreignlanguage{english}{{\footnotesize 0.81}} & \foreignlanguage{english}{{\footnotesize 0.96}} & \foreignlanguage{english}{{\footnotesize 0.81}} & \foreignlanguage{english}{{\footnotesize 0.84}} & \foreignlanguage{english}{{\footnotesize 0.84}} & \foreignlanguage{english}{{\footnotesize 0.97}} & \foreignlanguage{english}{{\footnotesize 0.84}}\tabularnewline
 & \foreignlanguage{english}{{\footnotesize 2000}} & \foreignlanguage{english}{{\footnotesize 1.78}} & \foreignlanguage{english}{{\footnotesize 0.89}} & \foreignlanguage{english}{{\footnotesize 0.89}} & \foreignlanguage{english}{{\footnotesize 1.02}} & \foreignlanguage{english}{{\footnotesize 0.89}} & \foreignlanguage{english}{{\footnotesize 0.90}} & \foreignlanguage{english}{{\footnotesize 0.90}} & \foreignlanguage{english}{{\footnotesize 1.02}} & \foreignlanguage{english}{{\footnotesize 0.90}}\tabularnewline
\cline{2-11}
\multirow{4}{*}{\foreignlanguage{english}{{\footnotesize Gamma}}} & \foreignlanguage{english}{{\footnotesize 250}} & \foreignlanguage{english}{{\footnotesize 1.07}} & \foreignlanguage{english}{{\footnotesize 2.45}} & \foreignlanguage{english}{{\footnotesize 2.12}} & \foreignlanguage{english}{{\footnotesize 4.14}} & \foreignlanguage{english}{{\footnotesize 1.04}} & \foreignlanguage{english}{{\footnotesize 1.96}} & \foreignlanguage{english}{{\footnotesize 1.76}} & \foreignlanguage{english}{{\footnotesize 3.95}} & \foreignlanguage{english}{{\footnotesize 1.02}}\tabularnewline
 & \foreignlanguage{english}{{\footnotesize 500}} & \foreignlanguage{english}{{\footnotesize 1.07}} & \foreignlanguage{english}{{\footnotesize 2.14}} & \foreignlanguage{english}{{\footnotesize 1.95}} & \foreignlanguage{english}{{\footnotesize 4.71}} & \foreignlanguage{english}{{\footnotesize 1.02}} & \foreignlanguage{english}{{\footnotesize 1.83}} & \foreignlanguage{english}{{\footnotesize 1.75}} & \foreignlanguage{english}{{\footnotesize 3.59}} & \foreignlanguage{english}{{\footnotesize 1.00}}\tabularnewline
 & \foreignlanguage{english}{{\footnotesize 1000}} & \foreignlanguage{english}{{\footnotesize 1.06}} & \foreignlanguage{english}{{\footnotesize 1.87}} & \foreignlanguage{english}{{\footnotesize 1.83}} & \foreignlanguage{english}{{\footnotesize 4.87}} & \foreignlanguage{english}{{\footnotesize 1.01}} & \foreignlanguage{english}{{\footnotesize 1.78}} & \foreignlanguage{english}{{\footnotesize 1.73}} & \foreignlanguage{english}{{\footnotesize 3.02}} & \foreignlanguage{english}{{\footnotesize 0.98}}\tabularnewline
 & \foreignlanguage{english}{{\footnotesize 2000}} & \foreignlanguage{english}{{\footnotesize 1.05}} & \foreignlanguage{english}{{\footnotesize 1.80}} & \foreignlanguage{english}{{\footnotesize 1.77}} & \foreignlanguage{english}{{\footnotesize 4.49}} & \foreignlanguage{english}{{\footnotesize 1.00}} & \foreignlanguage{english}{{\footnotesize 1.83}} & \foreignlanguage{english}{{\footnotesize 1.78}} & \foreignlanguage{english}{{\footnotesize 2.40}} & \foreignlanguage{english}{{\footnotesize 0.99}}\tabularnewline
\cline{2-11}
\multirow{4}{*}{\foreignlanguage{english}{{\footnotesize Bimodal}}} & \foreignlanguage{english}{{\footnotesize 250}} & \foreignlanguage{english}{{\footnotesize 0.61}} & \foreignlanguage{english}{{\footnotesize 1.01}} & \foreignlanguage{english}{{\footnotesize 14.25}} & \foreignlanguage{english}{{\footnotesize 14.20}} & \foreignlanguage{english}{{\footnotesize 0.97}} & \foreignlanguage{english}{{\footnotesize 1.01}} & \foreignlanguage{english}{{\footnotesize 18.75}} & \foreignlanguage{english}{{\footnotesize 18.70}} & \foreignlanguage{english}{{\footnotesize 0.98}}\tabularnewline
 & \foreignlanguage{english}{{\footnotesize 500}} & \foreignlanguage{english}{{\footnotesize 0.60}} & \foreignlanguage{english}{{\footnotesize 1.01}} & \foreignlanguage{english}{{\footnotesize 20.67}} & \foreignlanguage{english}{{\footnotesize 20.62}} & \foreignlanguage{english}{{\footnotesize 0.98}} & \foreignlanguage{english}{{\footnotesize 1.02}} & \foreignlanguage{english}{{\footnotesize 26.98}} & \foreignlanguage{english}{{\footnotesize 26.93}} & \foreignlanguage{english}{{\footnotesize 0.98}}\tabularnewline
 & \foreignlanguage{english}{{\footnotesize 1000}} & \foreignlanguage{english}{{\footnotesize 0.59}} & \foreignlanguage{english}{{\footnotesize 1.02}} & \foreignlanguage{english}{{\footnotesize 29.70}} & \foreignlanguage{english}{{\footnotesize 29.65}} & \foreignlanguage{english}{{\footnotesize 0.98}} & \foreignlanguage{english}{{\footnotesize 1.03}} & \foreignlanguage{english}{{\footnotesize 39.09}} & \foreignlanguage{english}{{\footnotesize 39.05}} & \foreignlanguage{english}{{\footnotesize 0.99}}\tabularnewline
 & \foreignlanguage{english}{{\footnotesize 2000}} & \foreignlanguage{english}{{\footnotesize 0.60}} & \foreignlanguage{english}{{\footnotesize 1.01}} & \foreignlanguage{english}{{\footnotesize 41.95}} & \foreignlanguage{english}{{\footnotesize 41.91}} & \foreignlanguage{english}{{\footnotesize 0.98}} & \foreignlanguage{english}{{\footnotesize 1.01}} & \foreignlanguage{english}{{\footnotesize 54.52}} & \foreignlanguage{english}{{\footnotesize 54.49}} & \foreignlanguage{english}{{\footnotesize 0.98}}\tabularnewline
\cline{2-11}
\multirow{4}{*}{\begin{cellvarwidth}[t]
\foreignlanguage{english}{{\footnotesize Normal,}\\
{\footnotesize Laplace}}
\end{cellvarwidth}} & \foreignlanguage{english}{{\footnotesize 250}} & \foreignlanguage{english}{{\footnotesize 1.74}} & \foreignlanguage{english}{{\footnotesize 1.00}} & \foreignlanguage{english}{{\footnotesize 1.11}} & \foreignlanguage{english}{{\footnotesize 1.26}} & \foreignlanguage{english}{{\footnotesize 0.79}} & \foreignlanguage{english}{{\footnotesize 1.08}} & \foreignlanguage{english}{{\footnotesize 1.15}} & \foreignlanguage{english}{{\footnotesize 1.34}} & \foreignlanguage{english}{{\footnotesize 0.88}}\tabularnewline
 & \foreignlanguage{english}{{\footnotesize 500}} & \foreignlanguage{english}{{\footnotesize 1.41}} & \foreignlanguage{english}{{\footnotesize 1.14}} & \foreignlanguage{english}{{\footnotesize 1.23}} & \foreignlanguage{english}{{\footnotesize 1.63}} & \foreignlanguage{english}{{\footnotesize 0.91}} & \foreignlanguage{english}{{\footnotesize 1.15}} & \foreignlanguage{english}{{\footnotesize 1.20}} & \foreignlanguage{english}{{\footnotesize 1.50}} & \foreignlanguage{english}{{\footnotesize 0.90}}\tabularnewline
 & \foreignlanguage{english}{{\footnotesize 1000}} & \foreignlanguage{english}{{\footnotesize 1.32}} & \foreignlanguage{english}{{\footnotesize 1.20}} & \foreignlanguage{english}{{\footnotesize 1.25}} & \foreignlanguage{english}{{\footnotesize 1.83}} & \foreignlanguage{english}{{\footnotesize 0.93}} & \foreignlanguage{english}{{\footnotesize 1.19}} & \foreignlanguage{english}{{\footnotesize 1.22}} & \foreignlanguage{english}{{\footnotesize 1.56}} & \foreignlanguage{english}{{\footnotesize 0.92}}\tabularnewline
 & \foreignlanguage{english}{{\footnotesize 2000}} & \foreignlanguage{english}{{\footnotesize 1.30}} & \foreignlanguage{english}{{\footnotesize 1.22}} & \foreignlanguage{english}{{\footnotesize 1.26}} & \foreignlanguage{english}{{\footnotesize 1.88}} & \foreignlanguage{english}{{\footnotesize 0.94}} & \foreignlanguage{english}{{\footnotesize 1.22}} & \foreignlanguage{english}{{\footnotesize 1.27}} & \foreignlanguage{english}{{\footnotesize 1.56}} & \foreignlanguage{english}{{\footnotesize 0.93}}\tabularnewline
\cline{2-11}
\multirow{4}{*}{\foreignlanguage{english}{{\footnotesize$t_{10}$}}} & \foreignlanguage{english}{{\footnotesize 250}} & \foreignlanguage{english}{{\footnotesize 4.78}} & \foreignlanguage{english}{{\footnotesize 0.73}} & \foreignlanguage{english}{{\footnotesize 0.60}} & \foreignlanguage{english}{{\footnotesize 0.71}} & \foreignlanguage{english}{{\footnotesize 0.59}} & \foreignlanguage{english}{{\footnotesize 0.57}} & \foreignlanguage{english}{{\footnotesize 0.48}} & \foreignlanguage{english}{{\footnotesize 0.59}} & \foreignlanguage{english}{{\footnotesize 0.47}}\tabularnewline
 & \foreignlanguage{english}{{\footnotesize 500}} & \foreignlanguage{english}{{\footnotesize 5.75}} & \foreignlanguage{english}{{\footnotesize 0.58}} & \foreignlanguage{english}{{\footnotesize 0.49}} & \foreignlanguage{english}{{\footnotesize 0.66}} & \foreignlanguage{english}{{\footnotesize 0.48}} & \foreignlanguage{english}{{\footnotesize 0.52}} & \foreignlanguage{english}{{\footnotesize 0.48}} & \foreignlanguage{english}{{\footnotesize 0.63}} & \foreignlanguage{english}{{\footnotesize 0.48}}\tabularnewline
 & \foreignlanguage{english}{{\footnotesize 1000}} & \foreignlanguage{english}{{\footnotesize 5.83}} & \foreignlanguage{english}{{\footnotesize 0.48}} & \foreignlanguage{english}{{\footnotesize 0.45}} & \foreignlanguage{english}{{\footnotesize 0.66}} & \foreignlanguage{english}{{\footnotesize 0.44}} & \foreignlanguage{english}{{\footnotesize 0.58}} & \foreignlanguage{english}{{\footnotesize 0.58}} & \foreignlanguage{english}{{\footnotesize 0.74}} & \foreignlanguage{english}{{\footnotesize 0.56}}\tabularnewline
 & \foreignlanguage{english}{{\footnotesize 2000}} & \foreignlanguage{english}{{\footnotesize 4.65}} & \foreignlanguage{english}{{\footnotesize 0.52}} & \foreignlanguage{english}{{\footnotesize 0.51}} & \foreignlanguage{english}{{\footnotesize 0.75}} & \foreignlanguage{english}{{\footnotesize 0.49}} & \foreignlanguage{english}{{\footnotesize 0.68}} & \foreignlanguage{english}{{\footnotesize 0.68}} & \foreignlanguage{english}{{\footnotesize 0.89}} & \foreignlanguage{english}{{\footnotesize 0.65}}\tabularnewline
\bottomrule 
\end{tabular}
}

\vspace{0.2cm}

\begin{minipage}{1\textwidth}
\footnotesize \textit{Notes}: For \emph{dCov}, $\mathrm{RMSE}$ is $\sqrt{T}$ times the root mean squared error of $\widehat{\boldsymbol{\Psi}}_{T}$, averaged over replications.
For the other estimators, the first group of columns gives the ratio
of their $\mathrm{RMSE}$ to that of \emph{dCov}, and the second group
the same ratio for $s_{\mathrm{IQR}}$, the interquartile-range standard
deviation.
\end{minipage}
\end{table}

\begin{table}[!htbp]
\centering{\footnotesize\caption{Comparison of $\widehat{\boldsymbol{\Psi}}_T$ with $K=3$ and $R=5000$ replications ($3000$ for $T=1000$).}
\label{tab:K3}}
\resizebox{\columnwidth}{!}{
\begin{tabular}{llrrrrrrrrr}
\toprule 
 &  & \foreignlanguage{english}{{\footnotesize \emph{dCov}}} & \multicolumn{4}{c}{\foreignlanguage{english}{{\footnotesize$\mathrm{RMSE}$ ratio}}} & \multicolumn{4}{c}{\foreignlanguage{english}{{\footnotesize$s_{\mathrm{IQR}}$ ratio}}}\tabularnewline
\foreignlanguage{english}{{\footnotesize Shocks}} & \foreignlanguage{english}{{\footnotesize$T$}} & \foreignlanguage{english}{{\footnotesize$\mathrm{RMSE}$}} & \foreignlanguage{english}{{\footnotesize FastICA}} & \foreignlanguage{english}{{\footnotesize PML-$t_{5}$}} & \foreignlanguage{english}{{\footnotesize PML-mix.}} & \foreignlanguage{english}{{\footnotesize ML}} & \foreignlanguage{english}{{\footnotesize FastICA}} & \foreignlanguage{english}{{\footnotesize PML-$t_{5}$}} & \foreignlanguage{english}{{\footnotesize PML-mix.}} & \foreignlanguage{english}{{\footnotesize ML}}\tabularnewline
\midrule 
\multirow{3}{*}{\foreignlanguage{english}{{\footnotesize Laplace}}} & \foreignlanguage{english}{{\footnotesize 250}} & \foreignlanguage{english}{{\footnotesize 2.22}} & \foreignlanguage{english}{{\footnotesize 0.60}} & \foreignlanguage{english}{{\footnotesize 0.60}} & \foreignlanguage{english}{{\footnotesize 0.62}} & \foreignlanguage{english}{{\footnotesize 0.56}} & \foreignlanguage{english}{{\footnotesize 0.82}} & \foreignlanguage{english}{{\footnotesize 0.82}} & \foreignlanguage{english}{{\footnotesize 0.83}} & \foreignlanguage{english}{{\footnotesize 0.75}}\tabularnewline
 & \foreignlanguage{english}{{\footnotesize 500}} & \foreignlanguage{english}{{\footnotesize 1.42}} & \foreignlanguage{english}{{\footnotesize 0.89}} & \foreignlanguage{english}{{\footnotesize 0.90}} & \foreignlanguage{english}{{\footnotesize 0.91}} & \foreignlanguage{english}{{\footnotesize 0.82}} & \foreignlanguage{english}{{\footnotesize 0.95}} & \foreignlanguage{english}{{\footnotesize 0.95}} & \foreignlanguage{english}{{\footnotesize 0.97}} & \foreignlanguage{english}{{\footnotesize 0.87}}\tabularnewline
 & \foreignlanguage{english}{{\footnotesize 1000}} & \foreignlanguage{english}{{\footnotesize 1.24}} & \foreignlanguage{english}{{\footnotesize 1.00}} & \foreignlanguage{english}{{\footnotesize 1.01}} & \foreignlanguage{english}{{\footnotesize 1.03}} & \foreignlanguage{english}{{\footnotesize 0.91}} & \foreignlanguage{english}{{\footnotesize 1.02}} & \foreignlanguage{english}{{\footnotesize 1.02}} & \foreignlanguage{english}{{\footnotesize 1.04}} & \foreignlanguage{english}{{\footnotesize 0.92}}\tabularnewline
\cline{2-11}
\multirow{3}{*}{\begin{cellvarwidth}[t]
{\footnotesize Laplace,}\\
{\footnotesize Gamma,}\\
{\footnotesize Bimodal}
\end{cellvarwidth}} & \foreignlanguage{english}{{\footnotesize 250}} & \foreignlanguage{english}{{\footnotesize 1.05}} & \foreignlanguage{english}{{\footnotesize 1.24}} & \foreignlanguage{english}{{\footnotesize 4.68}} & \foreignlanguage{english}{{\footnotesize 4.11}} & \foreignlanguage{english}{{\footnotesize 0.93}} & \foreignlanguage{english}{{\footnotesize 1.21}} & \foreignlanguage{english}{{\footnotesize 5.76}} & \foreignlanguage{english}{{\footnotesize 4.34}} & \foreignlanguage{english}{{\footnotesize 0.91}}\tabularnewline
 & \foreignlanguage{english}{{\footnotesize 500}} & \foreignlanguage{english}{{\footnotesize 0.99}} & \foreignlanguage{english}{{\footnotesize 1.24}} & \foreignlanguage{english}{{\footnotesize 6.82}} & \foreignlanguage{english}{{\footnotesize 5.52}} & \foreignlanguage{english}{{\footnotesize 0.95}} & \foreignlanguage{english}{{\footnotesize 1.24}} & \foreignlanguage{english}{{\footnotesize 8.51}} & \foreignlanguage{english}{{\footnotesize 4.49}} & \foreignlanguage{english}{{\footnotesize 0.93}}\tabularnewline
 & \foreignlanguage{english}{{\footnotesize 1000}} & \foreignlanguage{english}{{\footnotesize 0.96}} & \foreignlanguage{english}{{\footnotesize 1.25}} & \foreignlanguage{english}{{\footnotesize 9.74}} & \foreignlanguage{english}{{\footnotesize 7.39}} & \foreignlanguage{english}{{\footnotesize 0.94}} & \foreignlanguage{english}{{\footnotesize 1.24}} & \foreignlanguage{english}{{\footnotesize 12.34}} & \foreignlanguage{english}{{\footnotesize 4.54}} & \foreignlanguage{english}{{\footnotesize 0.92}}\tabularnewline
\cline{2-11}
\multirow{3}{*}{\begin{cellvarwidth}[t]
\foreignlanguage{english}{{\footnotesize Normal, }\\
{\footnotesize Laplace,}\\
{\footnotesize$t_{5}$}}
\end{cellvarwidth}} & \foreignlanguage{english}{{\footnotesize 250}} & \foreignlanguage{english}{{\footnotesize 3.01}} & \foreignlanguage{english}{{\footnotesize 0.72}} & \foreignlanguage{english}{{\footnotesize 0.77}} & \foreignlanguage{english}{{\footnotesize 0.89}} & \foreignlanguage{english}{{\footnotesize 0.61}} & \foreignlanguage{english}{{\footnotesize 0.80}} & \foreignlanguage{english}{{\footnotesize 0.84}} & \foreignlanguage{english}{{\footnotesize 0.94}} & \foreignlanguage{english}{{\footnotesize 0.69}}\tabularnewline
 & \foreignlanguage{english}{{\footnotesize 500}} & \foreignlanguage{english}{{\footnotesize 2.35}} & \foreignlanguage{english}{{\footnotesize 0.83}} & \foreignlanguage{english}{{\footnotesize 0.92}} & \foreignlanguage{english}{{\footnotesize 1.12}} & \foreignlanguage{english}{{\footnotesize 0.70}} & \foreignlanguage{english}{{\footnotesize 0.91}} & \foreignlanguage{english}{{\footnotesize 0.96}} & \foreignlanguage{english}{{\footnotesize 1.08}} & \foreignlanguage{english}{{\footnotesize 0.79}}\tabularnewline
 & \foreignlanguage{english}{{\footnotesize 1000}} & \foreignlanguage{english}{{\footnotesize 1.96}} & \foreignlanguage{english}{{\footnotesize 0.94}} & \foreignlanguage{english}{{\footnotesize 1.01}} & \foreignlanguage{english}{{\footnotesize 1.25}} & \foreignlanguage{english}{{\footnotesize 0.80}} & \foreignlanguage{english}{{\footnotesize 0.98}} & \foreignlanguage{english}{{\footnotesize 1.00}} & \foreignlanguage{english}{{\footnotesize 1.14}} & \foreignlanguage{english}{{\footnotesize 0.83}} \\
\bottomrule
\end{tabular}
}

\vspace{0.2cm}

\begin{minipage}{1\textwidth}
\footnotesize \textit{Notes}: RMSE, RMSE ratio and $s_{\mathrm{IQR}}$ ratio are the same measures as in Table \ref{tab:K2}.
\end{minipage}
\end{table}

\selectlanguage{english}%
Let us state some considerations on the results. In the Bimodal design
the shocks are sub-Gaussian, while the $t_{5}$ density and the mixtures
of the example are super-Gaussian. With these pseudo-densities the
estimator converges to a wrong rotation. The $\mathrm{RMSE}$ of PML-$t_{5}$
and of PML-mix. is $14$ times that of \emph{dCov} for $T=250$ and $42$
times for $T=2000$. The ratio grows by a factor of $\sqrt{T}$, because
the error does not vanish. The same happens with $K=3$ in the design
(Laplace, Gamma, Bimodal), which contains one bimodal shock: there
the ratios are between $4$ and $10$. Conversely, \emph{dCov}, FastICA
and ML are not affected.

In the Gamma design, the estimators based on symmetric criteria lose
the information contained in the skewness. The $\mathrm{RMSE}$ of
FastICA is between $1.8$ and $2.5$ times that of \emph{dCov}, that of
PML-$t_{5}$ between $1.8$ and $2.1$ times, and that of PML-mix.\ between
$4.1$ and $4.9$ times. ML is not more precise than \emph{dCov}: the
ratio is between $1.00$ and $1.04$.

For $T\geq500$, in the Laplace design with $K=2$, FastICA and PML-$t_{5}$
have the same precision as \emph{dCov}, or are up to $6\%$ less precise.
In the (Normal, Laplace) design, FastICA is $14\%$ to $22\%$ less
precise than \emph{dCov}, PML-$t_{5}$ $23\%$ to $26\%$ and PML-mix.
$63\%$ to $88\%$. With $K=3$, in the design (Laplace, Gamma, Bimodal),
FastICA is $24\%$ to $25\%$ less precise than \emph{dCov}.

In the $t_{5}$ design, the ratio for FastICA, PML-$t_{5}$ and ML
increases from about $0.54$ for $T=250$ to $0.89$ for $T=2000$.
In this design PML-$t_{5}$ coincides with ML. In the $t_{10}$ design,
where identification by \emph{dCov} is weak ($\mathbf{C}_{0}=0.007$),
\emph{dCov} is less precise with respect to FastICA and pseudo-maximum
likelihood. The weak identification of \emph{dCov} is connected to the
fact that the curvature of the sample criterion is variable when $T$
is small (see Section \ref{App-MC Res}). This is also evident in
the Laplace design with $K=2$, where the $\mathrm{RMSE}$ ratio of
FastICA is $0.80$, while its $s_{\mathrm{IQR}}$ ratio is $0.96$.
and $K=3$, where the two ratios are $0.60$ and $0.82$.

Overall, \emph{dCov} has many strengths: (i) it does not require the choice
of a pseudo-density; (ii) it is consistent in all the designs, including
those with sub-Gaussian, skewed or Gaussian shocks; (iii) it is practically
efficient when the shocks are skewed or bimodal, and it is competitive
with FastICA when they are Laplace.

On the other hand, the performances of \emph{dCov} deteriorate when the
shocks are heavy-tailed and approach Gaussianity ($t_{10}$) and the
sample sizes are small. FastICA does not fail in these designs, but
it ignores skewness. The pseudo-likelihood estimator depends critically
on the pseudo-density: it is inconsistent with super-Gaussian pseudo-densities
when a shock is sub-Gaussian, and it loses much precision with symmetric
pseudo-densities when the shocks are skewed.

\selectlanguage{american}%

\newpage{}

\bibliographystyle{chicago}
\bibliography{bib}

\end{document}